\documentclass[aps,prl,reprint,superscriptaddress,amsmath,amssymb,
  nofootinbib,floatfix,balancelastpage,longbibliography,preprintnumbers]{revtex4-2}
\usepackage{bm}
\usepackage{graphicx}
\usepackage[pass]{geometry}
\usepackage{tikz}
\usetikzlibrary{arrows.meta,decorations.pathmorphing}
\usepackage[expansion=false]{microtype}
\definecolor{umber}{HTML}{884523}
\definecolor{iron}{HTML}{414A52}
\definecolor{rulegrey}{HTML}{CBC8C4}
\usepackage[colorlinks=true,linkcolor=iron,citecolor=umber,urlcolor=umber,bookmarksnumbered=true,
 pdfauthor={Arpan Bhattacharyya, Saptaswa Ghosh, Sounak Pal, Anisha Sharma},
 pdftitle={The Missing Axion in Extremal Black Hole Scattering}]{hyperref}
\DeclareRobustCommand{\xref}[1]{\textcolor{iron}{#1}}

\newcommand{\vc}[1]{\boldsymbol{#1}}

\newcommand{\laa}{\lambda_a}
\newcommand{\arccosh}{\operatorname{arccosh}}
\newcommand{\topic}[1]{\textit{#1.}---}
\newcommand{\instG}{Department of Physics, Indian Institute of Technology Gandhinagar,
 Palaj, Gandhinagar, Gujarat 382055, India}
\newcommand{\instB}{Centre for High Energy Physics, Indian Institute of Science,
 Bangalore, Karnataka 560012, India}
\definecolor{axInk}{HTML}{263D53}
\definecolor{axRust}{HTML}{A44317}
\tikzset{
 axpicture/.style={x=1pt,y=1pt,line cap=round,line join=round,
    every node/.style={text=axInk,inner sep=1.25pt},font=\small},
 worldline/.style={draw=axInk,line width=.86pt,line cap=round,
    dash pattern=on 0pt off 2.45pt},
 photon/.style={draw=axInk,line width=.64pt,decorate,
    decoration={snake,amplitude=1.06pt,segment length=4.65pt,
       pre length=.75pt,post length=.75pt}},
 axion/.style={draw=axRust,line width=.87pt,dash pattern=on 3.4pt off 2.1pt},
 flow/.style={-{Stealth[length=3.8pt,width=3.1pt]},draw=axInk,line width=.47pt},
 bgfield/.style={draw=black,line width=.6pt},
 shiftfield/.style={line cap=butt,draw=axInk,double=white,double distance=1.34pt,line width=.50pt},
 axnum/.style={font=\small,inner sep=.8pt},
 axpanel/.style={text=black,font=\small,inner sep=0pt},
 axdot/.style={circle,inner sep=0pt,outer sep=0pt,minimum size=3.38pt,fill=axInk},
 axinsert/.style={axdot,minimum size=4.8pt,fill=axRust},
 panel/.style={font=\small,text=black,anchor=west,inner sep=0pt}}
\newcommand{\axLineKey}[2]{%
 \begin{tikzpicture}[axpicture,font=\footnotesize]
  \foreach \xx/\axStyle/\axText in {0/#1/{#2},96/photon/{Photon},174/axion/{Axion},
                                    247/shiftfield/{Shift},316/bgfield/{Background}}{
   \draw[\axStyle] (\xx,0)--++(24,0);
   \node[anchor=west,text=black] at (\xx+28,0) {\axText};}
 \end{tikzpicture}}
\newcommand{\axsource}[3]{%
 \begin{tikzpicture}[axpicture,baseline=-.55ex,font=\footnotesize]
  \draw[photon] (0,12)--(25,0);
  \draw[photon] (0,-12)--(25,0);
  \draw[axion] (25,0)--(49,0);
  \foreach \yy in {12,-12}\node[axdot] at (0,\yy) {};
  \node[axdot] at (25,0) {};
  \node[left=2pt] at (0,12) {$H$};
  \node[left=2pt] at (0,-12) {$#1$};
  \node[above=1.3pt,text=axRust] at (37,0) {$a$};
  #3
 \end{tikzpicture}}
\newcommand{\axExchange}[2]{%
 \begin{tikzpicture}[axpicture,scale=#1,
   font=\ifdim#1pt<1pt\footnotesize\else\small\fi]
  \foreach \yy/\body in {35/H,-35/L}{
   \draw[worldline] (0,\yy)--(150,\yy);
   \node[left=2pt] at (0,\yy) {$\body$};
   \foreach \xx in {34,103}{
     \draw[photon] (\xx,\yy)--(\xx,0);
     \node[axdot] at (\xx,\yy) {};}}
  \draw[axion] (34,0)--(103,0);
  \foreach \xx in {34,103}\node[axdot] at (\xx,0) {};
  \draw[flow] (24,28)--node[left=1pt] {$k$} (24,7);
  \draw[flow] (24,-28)--node[left=1pt] {$\ell$} (24,-7);
  \draw[flow] (113,7)--node[right=1pt] {$k-q$} (113,28);
  \draw[flow] (113,-7)--node[right=1pt] {$\ell+q$} (113,-28);
  \draw[flow,axRust] (52,7)--node[above=1pt,text=axRust] {$k+\ell$} (85,7);
  \node[below=2pt,text=axRust] at (68.5,0) {$a$};
  \node[text=black] at (171,0) {$\displaystyle\equiv$};
  \draw[photon] (202,0)--(257,0);
  \draw[axion]  (257,0)--(316,0);
  \draw[photon] (316,0)--(371,0);
  \foreach \xx/\lbl in {202/j_0,257/#2,316/#2,371/j_0}{
    \node[axdot] at (\xx,0) {};
    \node[below=3pt] at (\xx,0) {$\lbl$};}
  \foreach \xx in {229.5,343.5}\node[above=3pt] at (\xx,0) {$\gamma$};
  \node[above=3pt,text=axRust] at (286.5,0) {$a$};
 \end{tikzpicture}}

\makeatletter
\newcommand{\suppstyle}{%
 \setcounter{secnumdepth}{1}%
 \def\section{\@startsection{section}{1}{\z@}%
  {-2.45ex \@plus -.4ex \@minus -.2ex}{1.32ex \@plus .2ex}%
  {\normalfont\large\bfseries\raggedright}}%
 \def\@hangfrom@section##1##2##3{\@hangfrom{##1##2}##3}%
 \def\@hangfroms@section##1##2{##1##2}%
 \def\@seccntformat##1{\csname the##1\endcsname\hspace{.75em}}%
 \def\fnum@figure{FIG.~\thefigure}%
 \def\fnum@table{TABLE~\thetable}%
 \raggedbottom
 \setlength{\abovedisplayskip}{8pt plus 2pt minus 2pt}%
 \setlength{\belowdisplayskip}{8pt plus 2pt minus 2pt}%
 \setlength{\abovedisplayshortskip}{4pt plus 1pt}%
 \setlength{\belowdisplayshortskip}{6pt plus 1pt minus 1pt}%
 \setlength{\intextsep}{12pt plus 2pt minus 2pt}%
 \setlength{\abovecaptionskip}{5pt}%
 \setlength{\belowcaptionskip}{0pt}%
 \setlength{\jot}{3.5pt}\allowdisplaybreaks[1]%
 \clubpenalty=10000\widowpenalty=10000\displaywidowpenalty=5000%
 \setlength{\emergencystretch}{1em}\relax}
\makeatother

\newcommand{\axpoint}[3]{%
  \node[axdot,fill=#3] at (#1,0) {};
  \node[below=3pt,text=#3] at (#1,0) {$#2$};}
\newcommand{\axnewpoint}[2]{%
  \node[axinsert] at (#1,0) {};
  \node[below=3pt,text=axRust] at (#1,0) {$#2$};}
\newcommand{\worldpair}[1]{%
 \node[axpanel] at (0,0) {(#1)};
 \foreach \yy/\body in {33/H,-33/L}{
   \draw[worldline] (44,\yy)--(188,\yy);
   \node[left=3pt] at (44,\yy) {$\body$};
   \draw[photon] (161,\yy)--(161,0);
   \node[axdot] at (161,\yy) {};}
 \draw[photon] (87,33)--(87,0);
 \node[axdot] at (87,33) {};
 \draw[axion] (87,0)--(161,0);
 \node[axdot] at (161,0) {};
 \node[axpanel] at (213,0) {$\displaystyle\equiv$};
 \draw[photon] (382,0)--(427,0);
 \axpoint{427}{j_0}{axInk}
 \node[below=3pt] at (382,0) {$M_1$};
 \node[above=3pt] at (404.5,0) {$\gamma$};}
\newcommand{\plainleft}{%
 \draw[photon] (87,-33)--(87,0);
 \node[axdot] at (87,-33) {};}
\newcommand{\fourrule}{\par\vspace{9pt}{\color{axInk!22}\hrule height .32pt}\vspace{9pt}}

\newcommand{\SMsetup}{%
 \setcounter{equation}{0}\setcounter{section}{0}\setcounter{figure}{0}\setcounter{table}{0}%
 \renewcommand{\theequation}{S\arabic{equation}}%
 \renewcommand{\thesection}{S\arabic{section}}%
 \renewcommand{\thefigure}{S\arabic{figure}}%
 \renewcommand{\thetable}{S\arabic{table}}%
 \renewcommand{\theHequation}{S\arabic{equation}}%
 \renewcommand{\theHsection}{S\arabic{section}}%
 \renewcommand{\theHfigure}{S\arabic{figure}}%
 \renewcommand{\theHtable}{S\arabic{table}}%
 \definecolor{rulegrey}{gray}{0.74}%
}
\newcommand{\SMtopic}{\renewcommand{\topic}[1]{\par\addvspace{.68\baselineskip}\noindent\textit{##1.}---\ignorespaces}}

\begin{document}

\preprint{Report No: IISc/CHEP/2026/6}

\title{The Missing Axion in Extremal Black Hole Scattering}
\author{Arpan Bhattacharyya}
\email{abhattacharyya@iitgn.ac.in}
\affiliation{\instG}
\author{Saptaswa Ghosh}
\email{saptaswag@iisc.ac.in}
\affiliation{\instB}
\author{Sounak Pal}
\email{palsounak@iitgn.ac.in}
\affiliation{\instG}
\author{Anisha Sharma}
\email{anisha.sharma@iitgn.ac.in}
\affiliation{\instG}

\begin{abstract}
We study the role of the heterotic axion in the low-velocity scattering of
extremal dilatonic black holes. At the string value of the dilaton coupling, the moduli space metric obtained in Ref.~\cite{Shiraishi:1992nq} gives a deflection independent of the mass ratio. We show that Einstein--Maxwell--dilaton theory alone
does not have this property. The mass ratio enters at third post-Minkowskian order. The axion, sourced by the relative motion of the black holes, removes this dependence, and we recover the metric to all
orders in Newton's constant for specified boundary conditions, in agreement with the known supersymmetric result. Hence the axion is not a
correction to this metric. It is required for it. The calculation is classical and involves only the bosonic fields. It fixes the magnitude of the axion coupling without using supersymmetry or a string amplitude. We also obtain the axion contribution through fourth post-Minkowskian order at arbitrary velocity.
In the low-velocity limit the cancellation persists at this order.
\end{abstract}
\maketitle

\topic{Introduction}
Two extremal black holes with electric charges of the same sign can
stay at rest at any separation. Suppose we now set them in relative motion at low velocity, keeping the total mass $M$ and the impact parameter
$b$ fixed. Does the deflection depend on how the mass is divided
between them? In this paper we show that in Einstein--Maxwell--dilaton
(EMD) theory at unit dilaton coupling it does. The mass ratio first
enters the $v_\infty^0$ term of the conservative angle at third
post-Minkowskian (3PM) order, where $v_\infty$ is the incident speed.
Once we include the heterotic axion, this dependence
disappears. This is surprising at first sight, since the two theories
admit the same static electrically charged black
hole~\cite{Gibbons:1987ps,Garfinkle:1990qj,SenRotating,Sen1994duality,SenTorus} (Sec.~\ref{SM:sec:chi}).
The reason is simple. One can set the axion to zero
consistently only when $\boldsymbol E\cdot\boldsymbol B$ vanishes. This
is true for the static solution, but not for two black holes in
relative motion.

We first recall why low-velocity motion is special. When the static forces
balance, the leading velocity-dependent interaction defines a metric on
the space of static
solutions~\cite{Manton:1981mp,Gibbons:1986cp,Ferrell:1987gf}, and the
black holes move along its geodesics. In 1993
Shiraishi~\cite{Shiraishi:1992nq} considered the EMD theory, which
contains no axion, and obtained
\begin{equation}
 \Theta_{\rm S}=2\arctan z,\qquad
 z=\frac{GM}{b}.
 \label{eq:shiraishi}
\end{equation}
Note that at fixed $M$ and $b$ this angle is independent of the mass
ratio. Shiraishi's calculation keeps terms through $O(v^2)$ at
arbitrary separations, so it is an expansion in the velocities of the
black holes and not in Newton's constant. In four spacetime dimensions
the interaction Lagrangian in Eq.~\xref{(18)} of
Ref.~\cite{Shiraishi:1992nq} contains the full harmonic function raised
to the power $2(1-\alpha^2)/(1+\alpha^2)$, where $\alpha$ denotes the
dilaton coupling. At $\alpha=1$ the exponent vanishes and only a
pairwise $1/r$ interaction survives (see also Ref.~\cite{Shiraishi:1995manybody}). {For supersymmetric black holes the same pairwise form was obtained from the field equations of $\mathcal N=2$ supergravity, with the scalars free to respond to the motion~\cite{Gutowski:2000} (see also Refs.~\cite{HKT,Michelson}).} The embeddings of dilatonic
black holes in extended supergravity were studied in
Refs.~\cite{Rahmfeld,KhuriOrtin}.

The choice of the fields which enter such a calculation is important.
Gibbons and Kallosh~\cite{GK} had already drawn attention to it. For a
single electrically charged black hole
$\boldsymbol E\cdot\boldsymbol B$ vanishes even after a boost. However,
for two black holes in relative motion the electric field of one can
have a component along the magnetic field of the other. Khuri and
Myers~\cite{Khuri:1995xq} pointed out that this sources the heterotic
axion, and on dimensional grounds they estimated an interaction of
order $G^3m^4v^2/r^3$. Their four-point amplitude for massive heterotic string states was, however, sensitive only to the leading $1/r$
interaction. As a result, neither the coefficient of the axion
contribution nor its effect on the moduli space metric was known.

In this paper, we first consider pure EMD. The shift is determined by its curl, which must be divergence-free. For generic relative motion the expression in Eq.~\xref{(16)} of Ref.~\cite{Shiraishi:1992nq}, obtained by an algebraic extremisation, does not satisfy this condition by itself. Once we impose it, an additional term appears, and
we find
\begin{equation}
 \Theta_{\rm EMD}-\Theta_{\rm S}
 =-\frac{16}{3}\nu z^3+O\bigl(z^4\log(1/z)\bigr),
 \label{eq:discrepancy}
\end{equation}
where $M=M_H+M_L$ and $\nu=M_HM_L/M^2$. For the coefficient of $z^3$ we thus find $-2/3$ in the
probe limit and $-2$ for equal masses. The part proportional
to $\nu$ gives the first-order self-force correction.

\begin{figure*}[t]
\centering
\includegraphics[height=126.60144pt]{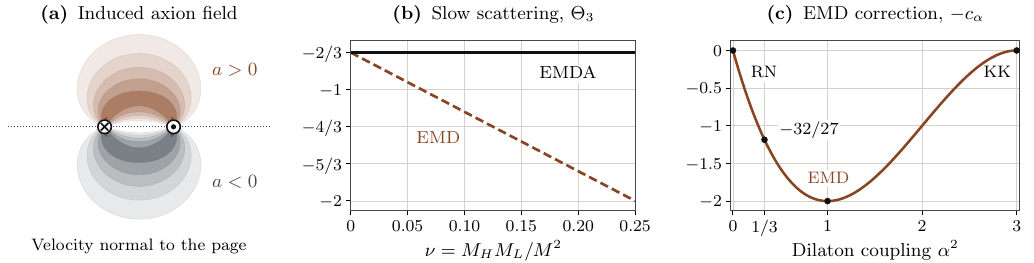}
\caption{(a) The axion induced by two extremal centres moving out of
($\odot$) and into ($\otimes$) the page. Contours of
$|a|r^2/(4G^2M_HM_L v)$ run from $0.34$ to $0.94$ in steps of $0.12$. Here $r$ is the separation of the centres and $v$ their relative speed.
(b) Coefficient of $(GM/b)^3$ in the deflection at low velocity and unit dilaton
coupling, with (EMDA) and without (EMD) the axion.
(c) Additional term in the EMD Lagrangian at $O(v^2)$ in units of
$G^3 M_H^2M_L^2 v_\perp^2/r^3$ relative to the algebraic
substitution of Ref.~\cite{Shiraishi:1992nq}. At 3PM it vanishes in the
Reissner--Nordstr\"om (RN) and Kaluza--Klein (KK) cases.}
\label{fig:motion}
\end{figure*}

Now, the axion supplies precisely the longitudinal part
which a curl cannot have. Solving the coupled constraints, we recover
Shiraishi's metric at $O(v^2)$ to all orders in $G$, for the boundary
conditions given in Sec.~\ref{SM:sec:boundaries} of the Supplementary Material. As an independent check we also
compute the 3PM exchange graph, and its low-velocity limit is exactly the
opposite of Eq.~\eqref{eq:discrepancy} (Fig.~\ref{fig:motion}). Reference~\cite{Khuri:1995xq} anticipated that the axion contributes at this order. It does, though not as a correction. The term of order $G^3$ is already present in EMD, and the axion removes it. The pairwise metric is therefore the metric of the theory with the axion, and not of EMD alone. Furthermore, one can turn
the argument around. The pairwise metric {of the supersymmetric theory~\cite{HKT,Michelson,Gutowski:2000}} is obtained only for
$\laa^2=1$ in Eq.~\eqref{eq:action}. Hence classical scattering fixes
the magnitude of the axion coupling to its heterotic value, without a
string amplitude calculation. We do not use supersymmetry at any step. The calculation is classical and uses only the bosonic action of Eq.~\eqref{eq:action}, with the axion coupling left free, and the supersymmetric value is its outcome. For Reissner--Nordstr\"om black holes no
such term arises, since the corrections required by the constraint cancel at 3PM.

Next, we examine how far the result depends on the field close to each
black hole. At 3PM it does not, and point charges suffice. At fourth post-Minkowskian
(4PM) order, however, the exterior integral depends logarithmically on
the radius of a sphere about each centre, so we must specify what lies
inside. We match~\cite{GoldbergerRothstein} to the regular magnetic
dipole of a nonspinning black hole. The only frame dragging is then the one
induced by the applied field. The static and extremal limits commute for
this response (Sec.~\ref{SM:sec:four-match}). In the low-velocity limit we then find for the deflection
\[
 \Theta_{\rm EMD}^{(4)}=-\Delta\Theta_a^{(4)}
 =6\pi\nu z^4(\ell_b+c_4),
\]
where $\ell_b=\sum_{A=H,L}(M_A/M)\log[b/(GM_A)]$ and
$c_4=-1.95356586\ldots$. We calculate the two terms separately, the first in pure EMD and the second from axion exchange, with the same matching condition at each centre (Secs.~\ref{SM:sec:four-emd}--\ref{SM:sec:four-match}).
The logarithm and the finite term cancel separately in the
action, before we integrate along the orbit.
Note that the coefficient of the logarithm
does not depend on the dipole response of the centres. The finite term
does, and it cancels when the same regular dipole is used in both
theories.

Finally, we obtain the axion contribution at arbitrary relative
velocity through 4PM. It is the difference between the deflections in the two
theories and involves only graphs with an axion line. The moduli space
metric is a statement at $O(v^2)$, so the comparison between the two
theories is needed in the low-velocity limit alone. The complete 4PM deflection
of either theory at finite velocity does not enter. In the initial rest frame of $H$ the change in
the angle is largest at $v=0.79018$ at 3PM. At 4PM this speed increases
by an amount which depends neither on the mass ratio nor on the dipole
response. Throughout, the prefix S refers to the Supplementary Material~\cite{SMarXiv}, which includes
Refs.~\cite{DlapaRR,Tkachov,ChetyrkinTkachov,Laporta,LiteRed,HennCanonical,LeeCanonical,BDDT,Goncharov,ABSW}.

\topic{The curl constraint}
We work in four spacetime dimensions. In the Einstein frame the action is
\begin{equation}
\begin{aligned}
16\pi G S=\int d^4x\,\sqrt{-g}\,\bigg[&
 -R+2(\partial\phi)^2-\tfrac12 e^{-2\alpha\phi}\mathcal F^2\\
 &+\tfrac12 e^{4\phi}(\partial a)^2
 +\tfrac{\laa}{2}a\mathcal F_{\mu\nu}\widetilde{\mathcal F}^{\mu\nu}
 \bigg].
\end{aligned}
\label{eq:action}
\end{equation}
We use signature $(+---)$, $\kappa^2=8\pi G$,
$\mathcal A=-\kappa A_{\rm can}$, $a=\sqrt2\kappa a_{\rm can}$,
$\mathcal F=d\mathcal A$ and $\widetilde{\mathcal F}^{\mu\nu}
=\varepsilon^{\mu\nu\rho\sigma}\mathcal F_{\rho\sigma}/(2\sqrt{-g})$
with $\varepsilon^{0123}=1$. Both scalars vanish at infinity.
We first set $a=\laa=0$ and allow arbitrary $\alpha$. Later we
restore the axion at $\alpha=1$, where $\laa=1$ gives the
heterotic theory (EMDA)~\cite{SenRotating,Sen1994duality,SenTorus,Khuri:1995xq}.

For an extremal black hole of mass $M_A$ the field at
distance $r_A=|\vc x-\vc x_A|$ is determined by
$h_A=d_A/r_A$, where $d_A=2GM_A/n$ and
$n=2/(1+\alpha^2)$. When the centres move, we need the
velocity-weighted sum in addition to the harmonic function,
\begin{equation}
\begin{aligned}
 H&=1+\sum_A h_A,\qquad \vc D=\sum_A h_A\vc v_A,\\
 \dot H&=-\nabla\cdot\vc D,\qquad \vc W=\nabla\times\vc D .
\end{aligned}
\label{eq:harm}
\end{equation}
The charges are $q_A=\kappa M_A/\sqrt n$, the static
forces balance and $2\phi=-n\alpha\log H$.
At fixed masses and charges the second-order fields multiply
the vanishing first variation of the static action
\cite{Ferrell:1987gf,Shiraishi:1992nq} and therefore drop out. Hence
we need only the shift $\vc s$ and the spatial potential $\vc A$ to
first order in $\vc v_A=\dot{\vc x}_A$,
\begin{equation}
\begin{aligned}
 ds^2&=H^{-n}dt^2-H^n(d\vc x+\vc s\,dt)^2,\\
 \mathcal A&=(\sqrt n/H+\vc s\cdot\vc A)\,dt+\vc A\cdot d\vc x .
\end{aligned}
\label{eq:adm}
\end{equation}
It is convenient to rescale the shift and to combine it with
the spatial gauge potential,
\[
 \vc\omega=H^{2n}\vc s,\qquad
 \vc\beta=\vc A+\sqrt n\,\vc\omega/H .
\]
Their curls $\vc Y=\nabla\times\vc\omega$ and
$\vc K=\nabla\times\vc\beta$ must both be divergence-free. As we shall
see, this simple requirement is the origin of our result. Up to surface
terms, the part of the Lagrangian density which depends on the curls is, in units of $1/(16\pi G)$,
\begin{equation}
 \mathcal V=\frac{Y^2}{2H^{2n}}-H^{2-2n}
 \left|\vc K-\frac{\sqrt n}{H}\vc Y\right|^2+2\sqrt n\,\vc K\cdot\vc W .
 \label{eq:general}
\end{equation}
If we treat the curls as independent vectors and extremise, we get the
expressions in Eqs.~\xref{(15) and (16)} of Ref.~\cite{Shiraishi:1992nq},
\begin{equation}
\begin{aligned}
 \vc K_0&=-\sqrt n(2n-1)H^{2n-2}\vc W,\\
 \vc Y_0&=-2nH^{2n-1}\vc W .
\end{aligned}
 \label{eq:trial}
\end{equation}
At unit coupling $\vc K_0$ is the curl of $-\vc D$, so the first of
these causes no difficulty.
Can $\vc Y_0=-2H\vc W$ also be a curl? Since
$\nabla\cdot\vc W=0$, its divergence is $-2S_W$, where
\begin{equation}
 S_W\equiv\nabla H\cdot\vc W=
 (\vc v_L-\vc v_H)\cdot(\nabla h_H\times\nabla h_L)
 \label{eq:obstruction}
\end{equation}
for two centres. This vanishes for a common boost or a
head-on encounter. For transverse motion, however, it is generically
nonzero even away from the centres. In other words, for such motion the algebraic solution is not by itself a closed two-form. This does not depend on the gauge or on the regularisation at the centres. Only at $\alpha^2=3$ is $\vc Y_0$ divergence-free for
arbitrary motion. In addition, a global curl must have zero flux
through each small sphere (Sec.~\ref{SM:sec:boundaries}).

To restore the constraint, we vary the potentials instead of the
curls. This allows the derivatives of $\mathcal V$
with respect to the curls to be gradients. Now, the divergences
in Eq.~\eqref{eq:trial} start at $O(G^2)$, where the Hessian
at $H=1$ is constant and invertible. The corrections are
therefore gradients at this order,
\begin{equation}
\begin{aligned}
 \delta\vc K&=\sqrt n(2n-1)(2n-2)\nabla\chi,\\
 \delta\vc Y&=2n(2n-1)\nabla\chi,\qquad \nabla^2\chi=S_W .
\end{aligned}
 \label{eq:project}
\end{equation}
Here $\delta\vc K=\vc K-\vc K_0$, and likewise for $\vc Y$.
The solution for $\chi$ is unique. Two solutions differ by a harmonic function.
Decay at infinity excludes those which grow, and a finite value of
$\int d^3x\,|\nabla\chi|^2$ excludes those which are singular as
$r_A^{-\ell-1}$ at a centre. Since
Eq.~\eqref{eq:trial} extremises $\mathcal V$ algebraically,
the first change in the action is quadratic in the field
corrections. Including the overall $1/G$, we find at 3PM
\begin{equation}
 16\pi G\,\delta L_{\rm EMD}^{(3)}
 =2n(n-2)(2n-1)^2\int d^3x\,|\nabla\chi|^2 ,
 \label{eq:emd-norm}
\end{equation}
where $\delta L_{\rm EMD}^{(3)}$ is the additional 3PM term relative to the Lagrangian of Ref.~\cite{Shiraishi:1992nq}.
For a binary we write $\vc r=\vc x_H-\vc x_L$,
$\vc v=\vc v_H-\vc v_L$ and $v_\perp=|\vc r\times\vc v|/r$.
The integral in Eq.~\eqref{eq:emd-norm} is then
$\pi d_H^2d_L^2v_\perp^2/r^3$ [Eqs.~\eqref{SM:eq:chi}--\eqref{SM:eq:norm}], and hence
\begin{equation}
 \delta L_{\rm EMD}^{(3)}=-c_\alpha
 \frac{G^3M_H^2M_L^2}{r^3}v_\perp^2,\qquad
 c_\alpha=\tfrac12\alpha^2(3-\alpha^2)^2 .
 \label{eq:calpha}
\end{equation}
Note that the correction depends only on the transverse velocity. Since
$|\nabla\chi|\sim 1/r_A$ near a centre, a ball of
radius $d_A$ first contributes at 4PM [Eqs.~\eqref{SM:eq:local-chi}--\eqref{SM:eq:ball-action}].
For $\alpha=1$ the axion sourced by the two charges gives exactly
the opposite of Eq.~\eqref{eq:calpha} at the heterotic
coupling [Eq.~\eqref{SM:eq:La}]. Neither calculation at 3PM requires
a condition at the horizon. Dipole radiation does not interfere
either. For equal charge-to-mass ratios the electric and scalar
dipoles are proportional to the centre of mass position [Eq.~\eqref{SM:eq:dipoles}],
so neither radiates at this order~\cite{JuliRadiation,KhalilEMD}.
In pure EMD, Eq.~\eqref{eq:calpha} gives an additional contribution to the metric considered for classical and quantum scattering~\cite{ShiraishiScat,Sakamoto} and for the gravitational wave signal~\cite{McCarthy:2018zze}.

Furthermore, the correction is not a sum over pairs. Since $\chi$ itself
is a sum over pairs, the squared gradient in
Eq.~\eqref{eq:emd-norm} couples different pairs. To see this,
place $B$ and $C$ at rest on the same ray from $A$, with
$R_{AB}<R_{AC}$, where $R_{AB}=|\vc x_A-\vc x_B|$,
and let $A$ move transversely. At $\alpha=1$ we find the
three-body interaction
\begin{equation}
 \delta L_{ABC}^{(3)}=-\frac{4G^3 M_A^2 M_B M_C}{R_{AB}R_{AC}^2}\,v_A^2 .
 \label{eq:three}
\end{equation}

No such term is present in the Lagrangian obtained
by substituting Eq.~\eqref{eq:trial} at unit coupling,
\begin{equation}
 L_{\rm S}=\frac12\sum_A M_A v_A^2+
 G\sum_{A<B}\frac{M_AM_B}{R_{AB}}|\vc v_A-\vc v_B|^2 .
 \label{eq:pairs}
\end{equation}
For two centres of reduced mass $\mu=\nu M$ the relative
Lagrangian is $\mu(1+2GM/r)v^2/2$. The radial equation
$p_r^2=\mu^2 v_\infty^2(1+2GM/r)-J^2/r^2$ then gives the
Kepler deflection of Eq.~\eqref{eq:shiraishi}. We now show how
Eq.~\eqref{eq:discrepancy} follows. The correction in
Eq.~\eqref{eq:calpha} is already cubic in $G$, so we can
evaluate it on a straight orbit, where
$\int dt\,v_\perp^2/r^3=4v_\infty/(3b^2)$.
Differentiating the action with respect to $J=\mu b v_\infty$
and reversing the sign, we get Eq.~\eqref{eq:discrepancy}.
Note that a change of radial coordinate can alter the form of
Eq.~\eqref{eq:calpha}, but it cannot change the deflection at
fixed energy and angular momentum.

\topic{Restoring the axion}
We now include the axion. At $\alpha=1$ we have $n=1$,
$H=e^{-2\phi}$ and $\delta\vc K=\vc K+\vc W$.
The axion enters the shift equation through
\[
 \vc T=\frac{2\vc K}{H}-\frac{\vc Y+\laa\nabla a}{H^2}.
\]
Including the surface contributions from the moving
spheres [Eqs.~\eqref{SM:eq:kinetic}--\eqref{SM:eq:pair-fields}], we obtain at $O(v^2)$
\begin{equation}
\begin{aligned}
 16\pi G(L-L_{\rm S})=\int d^3x\,\bigg[
 &|\delta\vc K|^2-\frac{H^2}{2}|\vc T|^2\\
 &-\frac{1-\laa^2}{2H^2}|\nabla a|^2\bigg].
\end{aligned}
\label{eq:squares}
\end{equation}
The vector equations require both $\vc T$ and
$\delta\vc K-H\vc T$ to be curl-free. In EMD we have
$\vc T=-2\nabla\chi+O(G^3)$, which is the correction found above.
At $\laa=1$, however, the axion equation gives
$\nabla\cdot\vc T=0$ in addition, so that $\vc T$ is harmonic. The
bounds in Sec.~\ref{SM:sec:boundaries} make its singularities removable, and
decay at infinity then sets $\vc T=0$. The same
argument now gives $\delta\vc K=0$. Hence
\begin{equation}
 \vc K=-\vc W,\quad \vc Y+\nabla a=-2H\vc W,\quad a=-2\chi .
 \label{eq:sol}
\end{equation}
The longitudinal part of $-2H\vc W$ is the gradient of
the axion, while its transverse part is the curl of the rescaled
shift. Both squares in
Eq.~\eqref{eq:squares} vanish. Thus $L=L_{\rm S}$ at $O(v^2)$ for any
number of centres. This holds to all orders in $G$ for the action of Eq.~\eqref{eq:action}, in the region outside the centres and subject to the bounds specified in Sec.~\ref{SM:sec:boundaries}. Higher-derivative corrections are not included.
At this point, we comment on the horizon.
The zero-area extremal horizon is singular~\cite{Herdeiro:2021}.
These are the small black holes of heterotic string theory, whose
index has been obtained from a regular rotating
saddle~\cite{Chowdhury:2024ngg,Chen:2024gmc}.
The regular nonextremal dipole provides a check for stationary perturbations only, and the bounds on the full multicentre
solution are separate boundary conditions.

Also, the supersymmetric moduli potential gives the same pairwise
interaction~\cite{HKT,Michelson,Gutowski:2000} (Sec.~\ref{SM:sec:boundaries}). The calculation above also explains why the three-body term
in Eq.~\eqref{eq:three} survives in pure EMD. In EMDA the
$SL(2,\mathbb R)$ symmetry leaves the Einstein frame metric
unchanged. The result also holds for dyons obtained by rotating both like-sign electric charges together, provided this duality rotation preserves the asymptotic moduli and
boundary conditions~\cite{Sen1994duality,SenTorus}.

\topic{Reissner--Nordstr\"om black holes}
A correction to the fields need not change the action, as
the case $\alpha=0$ shows. Both curls require
corrections there, and yet $n=2$
makes Eq.~\eqref{eq:emd-norm} vanish before integration, for
any number of centres. This statement, like Eq.~\eqref{eq:calpha}, holds at $O(v^2)$. For a binary it agrees with the low-velocity limit of the independent 3PM calculation~\cite{Wilson-Gerow:2023syq}. For three black holes the corresponding agreement is known at 2PM~\cite{JS}. We do not study more than two black holes beyond 3PM~\cite{MSS}.
We therefore expect the gravitational wave signal of colliding extremal
Reissner--Nordstr\"om black holes~\cite{Camps:2017gxz} to
be unchanged at this order.

The zeros of $c_\alpha$ have a simple interpretation. At
$\alpha=0$ and $\alpha^2=3$ the EMD action is complete by itself.
The first is Einstein--Maxwell theory, and the second is the
Kaluza--Klein reduction of five-dimensional gravity~\cite{Gibbons:1987ps,KhuriOrtin}, which has no
pseudoscalar to source. Between them $c_\alpha$ has a single
maximum, and it lies precisely at the string value $\alpha=1$.

\begin{figure}[t]
\centering
\axExchange{.60}{M_1}
\par\smallskip
\includegraphics[height=86.61804pt]{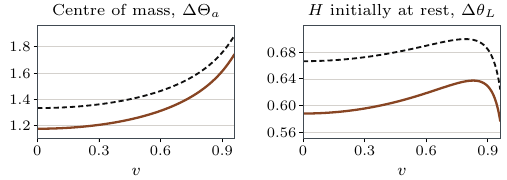}
\caption{Top, the 3PM graph and its equivalent with the photons
from $H$ absorbed in $M_1$. Dotted lines denote worldlines, wavy lines photons and the dashed line the axion. The unperturbed current of $L$ is $j_0$.
Bottom, the conservative shifts in the centre of mass and laboratory angles
in $\mu\mathrm{rad}$ for equal
masses at $b=100GM$, at 3PM (dashed) and through 4PM (solid).}
\label{fig:axion-graph}
\end{figure}

\topic{Axion exchange at arbitrary velocity}
So far the velocities were small. We now compute the axion term at
arbitrary velocity. For this we turn to relativistic
scattering, which gives access to the conservative two-body dynamics
through amplitudes and worldline
methods~\cite{DamourPM,CheungRothsteinSolon,KMOC,PMEFT,WQFT,Bern3PM}.
We keep the charges and velocities arbitrary at
$\alpha=1$ and write $q_A=\kappa M_A\eta_A$, so that
$\eta_A=1$ for an extremal black hole of positive charge. With the canonical
coupling $g_a=\sqrt2\kappa\laa$, the two vertices of
Fig.~\ref{fig:axion-graph} give $g_a^2q_H^2q_L^2\propto G^3$.
The relative boost $\sigma=u_H\cdot u_L$ fixes the total energy
and the centre of mass momentum,
\[
 \Gamma=\frac EM=\sqrt{1+2\nu(\sigma-1)},\quad
 p_{\rm cm}=\frac{\mu\rho}{\Gamma},\quad
 \rho=\sqrt{\sigma^2-1}.
\]
The first axion graph occurs at 3PM.
To see why photons from lines $A$ and $B$ must come
from different black holes, consider the vertex in
Fig.~\ref{fig:axion-graph}. Its factor
$\varepsilon_{\mu\nu\alpha\beta}u_A^\mu u_B^\nu k^\alpha\ell^\beta$
vanishes by antisymmetry for $A=B$. Each black hole
must therefore supply one photon to each vertex.
In the rest frame of $H$, taking $L$ along $z$, the worldline delta functions
give $k=(0,\vc k_\perp,k_z)$ and
$\ell=(\rho\ell_z,\vc\ell_\perp,\sigma\ell_z)$. With
$N(\vc k,\vc\ell)=(\vc k_\perp\times\vc\ell_\perp)_z$,
\[
 \axsource{H}{umber}{}=0,\qquad
 \axsource{L}{black}{
   \node at (14,13) {$k$};
   \node at (14,-13) {$\ell$};
 }\ \propto\ \rho N(\vc k,\vc\ell).
\]

In the self-force expansion~{\cite{GrallaLobo,Cheung:2023lnj,Cheung:2024byb,Wilson-Gerow:2023syq}}
the same graph has a simple meaning. A photon is converted into an
axion and back in the Coulomb field of $H$. Now, using
the time-symmetric propagator, we
obtain the scattering action including both the incoming and the outgoing parts of the orbit
[Eqs.~\eqref{SM:eq:straight-potentials}--\eqref{SM:eq:three-slow}],
\begin{equation}
 \Delta I_a^{(3)}=
 \frac{8\laa^2 G^3 M_H^2 M_L^2}{b^2}\eta_H^2\eta_L^2
 \frac{\sigma}{\rho^2}
 \big(\sigma\arccosh\sigma-\rho\big).
 \label{eq:axion}
\end{equation}
Reversing either charge reverses the axion field and leaves
Eq.~\eqref{eq:axion} unchanged. The leading low-velocity field in the
near zone is dipolar at distances large compared with
the separation (Sec.~\ref{SM:sec:boundaries}). Since $J=bp_{\rm cm}$, at fixed energy and masses we have $-\partial_J=-p_{\rm cm}^{-1}\partial_b$.
The conservative change in the angle is therefore
\begin{equation}
 \Delta\Theta_a^{(3)}=
 16\laa^2\nu z^3\eta_H^2\eta_L^2
 \frac{\Gamma\sigma}{\rho^3}
 (\sigma\arccosh\sigma-\rho).
 \label{eq:exactangle}
\end{equation}
For $\eta_H=\eta_L=\laa=1$ we use
$\arccosh\sigma=\operatorname{arcsinh}\rho$ and get
\begin{equation}
 \Delta\Theta_a^{(3)}=\frac{16\nu z^3}{3}
 \left[1+\left(\frac1{10}+\frac{\nu}{2}\right)\rho^2
 +O(\rho^4)\right].
 \label{eq:diffangle}
\end{equation}
In the low-velocity limit the axion thus shifts the coefficient of $z^3$ for equal masses from $-2$ to $-2/3$. For arbitrary masses the deflection then
differs from Eq.~\eqref{eq:shiraishi} by $-16(1-\laa^2)\nu z^3/3$
at 3PM. Hence, within the theory of Eq.~\eqref{eq:action}, only the heterotic
magnitude $|\laa|=1$ removes this dependence at fixed masses and charges. This is the coupling of $\mathcal N=4$
supergravity~\cite{Sen1994duality}. Note, however, that the 3PM graph
probes only the
asymptotic normalisation of the axion kinetic term. Its
dilaton dependence remains unconstrained at this order.
For comparison, Ref.~\cite{PRZ} includes all exchanges in
maximal supergravity.

\topic{The fourth-order deflection}
We now examine whether the cancellation survives at the next order.
Here the field near each black hole matters.
Near $A$ the extra factor $d_A/r_A$ at 4PM changes
the radial integral in Eq.~\eqref{eq:emd-norm} from $\int dr_A$
to $\int dr_A/r_A$. Matching to the regular magnetic dipole of a
nonspinning black hole, we get at $O(v^2)$ for $\eta_H=\eta_L=\laa=1$
[Eqs.~\eqref{SM:eq:four-emd-result} and~\eqref{SM:eq:four-direct}]
\[
 \begin{aligned}
 \delta L_{\rm EMD}^{(4)}&=-\Delta L_a^{(4)}\\
 &=\sum_{A=H,L}\frac{d_A^3d_B^2v_\perp^2}{6G r^4}
 \left(\log\frac{r}{d_A}+\frac53+c_4\right),
 \end{aligned}
\]
where $B$ is the companion of $A$ and $d_A=2GM_A$.
Since the 3PM terms cancel for any $\vc r$ and $\vc v$ at this
order in velocity, their variations along the first-order orbit
also cancel.

For $\eta_H=\eta_L=\laa=1$ at fixed $\rho$, the
applied field
varies on the time scale $b/\rho\gg d_A$ [Eq.~\eqref{SM:eq:four-boost-norm}].
The conservative dipole response at low
frequency tends to the static value selected above, since the static
and extremal limits commute for the linear response of each centre (Secs.~\ref{SM:sec:boundaries}, \ref{SM:sec:four-match} and \ref{SM:sec:four-families}). Also, at 4PM the distinction between potential and radiation modes is important even in general relativity~\cite{Bern4PM,DlapaPotential,Bern4PMTail,DlapaTail,Dlapa4PM}.
We take the real part of the product of Feynman propagators
and retain the term with two lines on shell (Sec.~\ref{SM:sec:four-families}). In units of the integrated dipole strength the
residues of (b) and (d) in Fig.~\ref{SM:fig:four} are $-1/2$
and $1/4$, and the inner solution adds $1/4$ at each centre. The pole
therefore cancels and $\ell_b$ remains [Eqs.~\eqref{SM:eq:cut-family}--\eqref{SM:eq:cut-normalisation}, \eqref{SM:eq:four-poles} and \eqref{SM:eq:ibp-action-laurent}].

Subtracting the low-velocity limit of each graph and summing, we get
$\mathcal F(\rho)$ in the same units. The conservative change
in the centre of mass angle at arbitrary relative velocity is then
[Eqs.~\eqref{eq:exactangle} and \eqref{SM:eq:four-F-analytic}--\eqref{SM:eq:four-fixed-boost}]
\begin{equation}
 \begin{aligned}
 \Delta\Theta_a&\equiv\Theta_{\rm EMDA}-\Theta_{\rm EMD}\\
 &=16\nu\Gamma z^3\,\frac{\sigma}{\rho^3}
      (\sigma\arccosh\sigma-\rho)\\
 &\quad-6\pi\nu\Gamma z^4
       [\ell_b+c_4-\mathcal F(\rho)]+O(G^5).
 \end{aligned}
 \label{eq:four-boost}
\end{equation}
We obtain $\mathcal F$ in closed form in terms of a length-two
elliptic multiple polylogarithm, dilogarithms and logarithms
[Eqs.~\eqref{SM:eq:ordered-word}--\eqref{SM:eq:Fclosed}]. This is not unexpected, since elliptic integrals also enter
the 4PM conservative scattering angle in general relativity~\cite{Bern4PMTail,DlapaTail}.
Interestingly, the elliptic terms in (b) and
(d) cancel for every velocity. For $u=(\sigma-1)/(\sigma+1)$
the region with two radiation modes in (d) gives
\[
 \frac{3u}{4}\left[\log(1-u)-\frac{u(2-u)}{1-u}\right]\log u .
\]
As $\rho\to0$ we have
$\mathcal F\to0$ and $\Gamma\to1$, so the quartic term cancels
the EMD contribution in Eq.~\eqref{SM:eq:four-angle}. This is the regime
of the moduli space metric, and the cancellation is to be tested there. At finite
speed we make no statement about a cancellation, since the moduli space
description does not apply there. Equation~\eqref{eq:four-boost}
gives the axion contribution alone. We do not need
the full 4PM angle in pure EMD for this test.

Finally, we find the speed at which the axion changes the deflection
most. For conservative scattering in the initial rest frame
of $H$ the transverse impulse is
unchanged, and the incident momentum is $M_L\rho$. Hence
$\Delta\theta_L=M_H\Delta\Theta_a/(M\Gamma)$ through 4PM
(Fig.~\ref{fig:axion-graph}). The factor $\Gamma$ cancels in the boost. The dipole
term is then constant as a function of $v=\rho/\sigma$.
Varying the mass ratio at fixed $M$ and $b$ changes the
height of the peak while leaving its position fixed. Expanding about
the 3PM maximum, we get
\[
 v_{\rm peak}=0.79018+4.5020\,\frac{GM}{b}+\cdots
\]
through 4PM (Sec.~\ref{SM:sec:lab}, Fig.~\ref{SM:fig:peak}).

\topic{Discussion}
The effect of the heterotic axion on the moduli space metric of
extremal dilatonic black holes had remained undetermined since the work
of Khuri and Myers~\cite{Khuri:1995xq}. In this paper, we have
determined it. We find that the axion does not correct Shiraishi's
metric. It is needed to obtain it. The resulting metric agrees with the one found for supersymmetric black holes~\cite{Gutowski:2000}. Supersymmetry gives this metric at the heterotic coupling. Our calculation does not use it, and shows the converse: among the bosonic theories of Eq.~\eqref{eq:action}, only $\laa^2=1$ gives a deflection independent of the mass ratio. In pure EMD the constraint on the
shift leaves a term at 3PM which depends on the mass ratio, with the
coefficient given in Eq.~\eqref{eq:calpha}, and the axion cancels this
term exactly at the heterotic coupling. Hence the static black hole
does not distinguish EMD from the heterotic theory, but a slowly moving
pair does. More generally, a truncation which is consistent for static
configurations need not be consistent for a binary~\cite{Duff:1996qp}. This also explains the zeros of $c_\alpha$. It vanishes at $\alpha=0$ and $\alpha=\sqrt3$, the two couplings at which the motion sources no pseudoscalar in the supergravity embedding (Sec.~\ref{SM:sec:boundaries}), and not at $\alpha=1$, where it sources the axion. Our result also
fixes the magnitude of the axion coupling from a classical observable.
At 4PM the cancellation persists in the low-velocity limit once each black hole is
matched to its regular magnetic dipole, and the finite part then probes
the magnetic response of the black hole. These are statements about low-velocity motion,
where the moduli space description applies. At arbitrary velocity we have
given the contribution of the axion alone. For nonextremal charges the
interaction in Eq.~\eqref{SM:eq:La} is still present. In the monopole approximation it
first affects bound
orbits~\cite{EMD2PN,Julie:2017rpw,KhalilEMD,HirschmannEMD} at third
post-Newtonian order. Dyonic black holes with unequal charge ratios
remain to be examined. We leave this for future study.

\topic{Acknowledgments} A.B. is supported by the Core Research Grant (CRG/2023/005112) of ANRF (erstwhile SERB), Government of India. S.G. is grateful to Aninda Sinha for generously providing computational resources, which were used for the 4PM calculations. S.G.  acknowledges support from the ANRF grant ANRF/ARG/2025/001338/PS. S.P. (PMRF ID: 1703278) is supported by the Prime Minister's Research Fellowship of the Government of India.\par

\topic{AI statement} OpenAI's ChatGPT (Codex) and Anthropic's Claude assisted with the derivations, algebraic and numerical checks, figure preparation and drafting of the manuscript and editing the overall scientific language.%

\noindent\emph{Data availability.} Figure~\ref{fig:motion} follows from
Eqs.~\eqref{SM:eq:pair-fields}, \eqref{eq:discrepancy} and~\eqref{eq:calpha}.
Sections~\ref{SM:sec:four-families}--\ref{SM:sec:lab} give the angle, peak speed and master
integrals. The ancillary files supply the differential systems,
boundary data, the IBP reduction coefficients of the
graphs and verification scripts.

\makeatletter\immediate\write\@auxout{\string\citation{ReferenceStyle}}\makeatother
\bibliographystyle{apsrev4-2}
\bibliography{References}

\onecolumngrid
\vspace{14pt}
\SMsetup
\pdfbookmark[0]{Supplementary Material}{supp}
\begin{center}
{\large\bfseries Supplementary Material}
\end{center}
\suppstyle\SMtopic

The prefix S refers to the Supplementary Material. Numbers without
this prefix refer to the main text. In Sec.~\ref{SM:sec:chi} we compute the constraint
field $\chi$ and use it to obtain Eq.~\eqref{eq:discrepancy} of the main text.
In Secs.~\ref{SM:sec:loop} and~\ref{SM:sec:rad} we compute the axion exchange
at 3PM for arbitrary velocities and discuss the absence of dipole radiation.
In Sec.~\ref{SM:sec:boundaries} we evaluate the surface terms on the moving
spheres and specify the boundary conditions at the centres.
In Secs.~\ref{SM:sec:four-emd}--\ref{SM:sec:angle} we first compute the two
contributions to the 4PM deflection in the low-velocity limit separately. In
Secs.~\ref{SM:sec:four-families}--\ref{SM:sec:lab} we give the 4PM axion contribution
at arbitrary relative velocity, the master integrals and the speed at which
the change in the laboratory angle is largest.
The ancillary note \texttt{DifferentialEquations.pdf} describes the differential equations and their solution. The complete expansions of the master integrals
through $\varepsilon^2$ are in the ancillary notebook \texttt{MasterIntegrals.nb}. The ancillary script
\texttt{checks\_supplemental.py} checks the main equations of
Secs.~\ref{SM:sec:chi}--\ref{SM:sec:angle} symbolically or numerically.

\section{The axion field of two moving charges}
\label{SM:sec:chi}
\topic{The static solution in the two theories}
We first show that the static solution is common to EMD and EMDA.
Varying Eq.~\eqref{eq:action} with respect to the axion and the gauge
potential, we get
\[
 \nabla_\mu\big(e^{4\phi}\nabla^\mu a\big)
 =\frac{\laa}{2}\,\mathcal F_{\mu\nu}\widetilde{\mathcal F}^{\mu\nu},\qquad
 \nabla_\mu\big(e^{-2\alpha\phi}\mathcal F^{\mu\nu}\big)
 =\laa\,\widetilde{\mathcal F}^{\mu\nu}\,\partial_\mu a .
\]
The term $a\mathcal F_{\mu\nu}\widetilde{\mathcal F}^{\mu\nu}$ in the action
depends neither on the metric nor on the dilaton. Hence the axion enters the
Einstein and dilaton equations only through terms quadratic in $\partial a$.
A solution of EMD is therefore a solution of Eq.~\eqref{eq:action} with $a=0$
if and only if $\mathcal F_{\mu\nu}\widetilde{\mathcal F}^{\mu\nu}=0$.
For centres at rest Eq.~\eqref{eq:adm} gives $\mathcal A=\sqrt n\,dt/H$.
Only the electric components $\mathcal F_{i0}$ are nonzero, so that
$\mathcal F_{\mu\nu}\widetilde{\mathcal F}^{\mu\nu}$ vanishes identically.
At $\alpha=1$ the static solution
\[
 ds^2=H^{-1}dt^2-H\,d\vc x^2,\qquad e^{-2\phi}=H,\qquad
 \mathcal A=\frac{dt}{H},\qquad \nabla^2H=0,
\]
is thus common to the two theories, with vanishing
axion~\cite{Gibbons:1987ps,Garfinkle:1990qj,SenRotating,Shiraishi:1992nq}.
It was already noted in Ref.~\cite{Duff:1996qp} that the pseudoscalar is
required for consistency in general, but does not contribute to
nonrotating black holes. For centres in relative motion
$\mathcal F_{\mu\nu}\widetilde{\mathcal F}^{\mu\nu}$ no longer vanishes
[Eq.~\eqref{SM:eq:em-source}], and the axion is sourced. This is the
case we now consider.

At unit dilaton coupling the same quantity $S_W$ that sources the axion
in Eq.~\eqref{eq:sol} determines whether the field $\vc Y_0$ in Eq.~\eqref{eq:trial} can be
a curl~\cite{Shiraishi:1992nq,Khuri:1995xq}. Indeed, $\nabla\cdot\vc Y_0=-2S_W$. The spatial dependence of
$S_W$ will allow us to use the same integral for both terms at 3PM.
We shall see why the field close to either black hole first enters at 4PM.

\begin{figure}[!htb]
\centering
\raisebox{13pt}{%
\begin{tikzpicture}[x=1pt,y=1pt,font=\small]
 \node[panel] at (0,100) {(a)};
 \begin{scope}[shift={(21,25)}]
 \draw[axInk!45,dashed] (-19,0)--(170,0);
 \draw[axInk,line width=.85pt] (0,0)--(150,0);
 \draw[bgfield] (0,0)--node[above left=1pt] {$r_H$} (63,70)
                     --node[above right=1pt] {$r_L$} (150,0);
 \draw[flow] (63,0)--node[right=1pt] {$y$} (63,68);
 \draw[axInk!65] (63,6)--(69,6)--(69,0);
 \draw[axInk!60] (0,-6)--(0,-22) (150,-6)--(150,-22);
 \draw[flow,<->] (0,-16)--node[fill=white,inner sep=1.5pt] {$R$}(150,-16);
 \fill[axRust] (0,0) circle (2.25pt) node[above left=2pt] {$H$};
 \fill[axInk] (150,0) circle (2.25pt) node[above right=2pt] {$L$};
 \fill[axInk] (63,70) circle(1.85pt) node[above=1.5pt] {$\vc x$};
 \end{scope}
\end{tikzpicture}}%
\hspace{13pt}%
\includegraphics[height=120.61272pt]{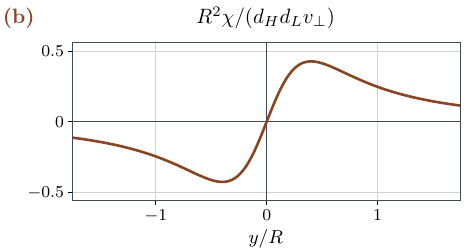}
\caption{(a) A section through the two centres normal to the orbital plane.
The positive $y$ axis is along $\vc R\times\vc v$.
(b) The potential on the perpendicular bisector, obtained by setting
$r_H=r_L=\sqrt{R^2/4+y^2}$ in Eq.~\eqref{SM:eq:chi}. The axion changes sign
on crossing the orbital plane.}
\label{SM:fig:geometry}
\end{figure}

Let $\vc R=\vc x_H-\vc x_L$, $R=|\vc R|$ and $\vc v=\dot{\vc R}$.
The vector $\vc T=\vc R\times\vc v$ has magnitude $Rv_\perp$.
At unit coupling $d_A=2GM_A$. For $h_A=d_A/r_A$ we have $\nabla h_A=-d_A(\vc x-\vc x_A)/r_A^3$. Since
$\vc x-\vc x_L=\vc x-\vc x_H+\vc R$, the source in Eq.~\eqref{eq:obstruction} is
\begin{equation}
 S_W=(\vc v_L-\vc v_H)\cdot(\nabla h_H\times\nabla h_L)
 =-\frac{d_Hd_L\,\vc T\cdot(\vc x-\vc x_H)}{r_H^3r_L^3}.
 \label{SM:eq:SW}
\end{equation}
The source vanishes for radial motion. For a transverse velocity
it changes sign across the orbital plane. The solution
of Eq.~\eqref{eq:project} bounded at the centres and vanishing at infinity is
\begin{equation}
 \chi=\frac{d_Hd_L\,\vc T\cdot(\vc x-\vc x_H)}
 {R\,r_Hr_L\,(r_H+r_L+R)} .
 \label{SM:eq:chi}
\end{equation}
Here $\chi=\nabla\cdot\vc\Psi$ in the notation of Eq.~\eqref{SM:eq:pair-fields}.
Let $y$ be the height above the orbital plane, so that
$\vc T\cdot(\vc x-\vc x_H)=Rv_\perp y$. The potential is odd in $y$,
bounded at the centres and falls off as $1/|\vc x|^2$ at infinity
(Fig.~\ref{SM:fig:geometry}). At the heterotic coupling $a=-2\chi$,
which gives the contours in Fig.~\ref{fig:motion}(a) of the main text.

To compute the correction in Eq.~\eqref{eq:emd-norm}, we integrate by
parts and use the equation for $\chi$. Since $|\nabla\chi|=O(1/r_A)$
and $\chi$ is bounded, the surface integral about either centre vanishes
as we shrink the sphere. Hence, we get
\begin{equation}
 \int d^3x\,|\nabla\chi|^2=-\int d^3x\,\chi S_W
 =d_H^2d_L^2Rv_\perp^2\!\int\!
 \frac{y^2\,d^3x}{r_H^4r_L^4(r_H+r_L+R)} .
\label{SM:eq:norm-integral}
\end{equation}
In prolate spheroidal coordinates $r_H+r_L=R\xi$ and $r_L-r_H=Rw$.
With $\varphi$ the azimuth about the line of centres,
\[
 y^2=\frac{R^2}{4}(\xi^2-1)(1-w^2)\sin^2\varphi,\quad
 r_Hr_L=\frac{R^2}{4}(\xi^2-w^2),\quad
 d^3x=\frac{R^3}{8}(\xi^2-w^2)\,d\xi\,dw\,d\varphi .
\]
Now, the only dependence on the azimuthal angle comes from the
numerator. Integrating over this angle, we get
\begin{equation}
 \int d^3x\,|\nabla\chi|^2
 =\frac{8\pi d_H^2d_L^2v_\perp^2}{R^3}
 \int_1^\infty\!d\xi\int_{-1}^{1}\!dw\,
 \frac{(\xi-1)(1-w^2)}{(\xi^2-w^2)^3}
 =\frac{\pi d_H^2d_L^2v_\perp^2}{R^3}.
 \label{SM:eq:norm}
\end{equation}
To obtain the last equality we expand $(1-w^2/\xi^2)^{-3}$ and
integrate term by term. The remaining sum is
\[
 \sum_{n=0}^{\infty}
 \frac{2(n+1)(n+2)}{(2n+1)(2n+3)(2n+4)(2n+5)}=\frac18.
\]
The same result follows from Eq.~\eqref{SM:eq:series} when the two pairs coincide, $B=C$ and $p=q$.

\topic{Derivation of Eq.~\eqref{eq:discrepancy}}\label{SM:sec:proof}
At $\alpha=1$ we have $n=1$ and $d_A=2GM_A$. Equations~\eqref{eq:emd-norm}
and~\eqref{SM:eq:norm} then give
\begin{equation}
 \delta L_{\rm EMD}^{(3)}=-\frac{1}{8\pi G}\int d^3x\,|\nabla\chi|^2
 =-\frac{2G^3M_H^2M_L^2}{R^3}\,v_\perp^2 ,
 \label{SM:eq:proof-L}
\end{equation}
which is Eq.~\eqref{eq:calpha} with $c_1=2$. Since this term is cubic in $G$, we need only
the straight orbit $R^2=b^2+v^2t^2$ with
$v_\perp=bv/R$. The bending of the orbit first contributes at 4PM.
At fixed energy and angular momentum the first-order change in the action is
\begin{equation}
 \delta I=\int_{-\infty}^{\infty}\!dt\,\delta L_{\rm EMD}^{(3)}
 =-2G^3M_H^2M_L^2\,b^2v^2\!\int_{-\infty}^{\infty}\!\frac{dt}{(b^2+v^2t^2)^{5/2}}
 =-\frac{8G^3M_H^2M_L^2\,v}{3b^2},
 \label{SM:eq:proof-I}
\end{equation}
since $\int_{-\infty}^{\infty}dx\,(1+x^2)^{-5/2}=4/3$. In the low-velocity limit $J=\mu vb$,
so that $-\partial_J=-(\mu v)^{-1}\partial_b$ at fixed energy. Hence
\begin{equation}
 \Theta_{\rm EMD}-\Theta_{\rm S}=-\frac{\partial\,\delta I}{\partial J}
 =-\frac{16}{3}\,\frac{G^3M_H^2M_L^2}{\mu b^3}
 =-\frac{16}{3}\,\nu z^3 ,
 \label{SM:eq:proof-angle}
\end{equation}
where we used $M_H^2M_L^2=\mu\nu M^3$ and $z=GM/b$. This is Eq.~\eqref{eq:discrepancy}.
With $\Theta_{\rm S}=2\arctan z=2z-\tfrac23z^3+\cdots$ the coefficient of $z^3$
is $-\tfrac23-\tfrac{16}{3}\nu$, which is $-2$ for equal masses. The region near
either centre first contributes at 4PM, as we show next.

\topic{Sensitivity to the field near a centre}\label{SM:sec:centre}
How much of the above integral comes from the vicinity of one of the black 
holes? For this purpose we expand Eq.~\eqref{SM:eq:chi} about $H$ and get
\begin{equation}
 \chi\to\frac{d_H}{2}\,\vc n_H\cdot\vc W_H,\qquad
 \vc W_H=\frac{d_L\vc T}{R^3},
\label{SM:eq:local-chi}
\end{equation}
with $\vc n_H=\nabla r_H$ and $|\vc W_H|=d_Lv_\perp/R^2$. Note that the limiting value depends on the direction of approach. Differentiating the angular dependence, we get
$\nabla\chi\simeq(d_H/2r_H)[\vc W_H-\vc n_H(\vc n_H\cdot\vc W_H)]$
and a ball of radius $\varrho\ll R$ around $H$ contributes
\begin{equation}
 \int_{r_H<\varrho}d^3x\,|\nabla\chi|^2
 =\frac{2\pi}{3}\,\varrho\,\frac{d_H^2d_L^2v_\perp^2}{R^4}
 \left[1+O(\varrho/R)\right].
 \label{SM:eq:smallball}
\end{equation}
Taking $\varrho=d_H$ in this estimate, we find from Eq.~\eqref{eq:emd-norm} at $n=1$
\begin{equation}
 \delta L_{\rm ball}=-\frac{d_H^3d_L^2v_\perp^2}{12\,G R^4}
 =-\frac83\,\frac{G^4M_H^3M_L^2}{R^4}\,v_\perp^2 .
\label{SM:eq:ball-action}
\end{equation}
Thus the field at distances of order $d_H$ first affects the action at
4PM. A change in the inner boundary condition can induce a dipole
$\vc p\cdot\vc n_H/r_H^2$ with $|\vc p|=O(d_H^3|\vc W_H|)$.
It changes Eq.~\eqref{SM:eq:norm} by $O(d_H^3 W_H^2)$. At 3PM it suffices
to treat the centres as point sources.

\topic{Axion exchange at small velocities}\label{SM:sec:flat}
We now compute the axion contribution independently using the
electromagnetic fields of the two charges. For this calculation we
need not impose extremality.
For arbitrary charges $q_A=\kappa M_A\eta_A$, the relevant
terms of Eq.~\eqref{eq:action} in canonically normalised fields are
\begin{equation}
 \mathcal L=-\tfrac14F_{\mu\nu}F^{\mu\nu}
 +\tfrac12(\partial a_{\rm can})^2
 +\tfrac{g_a}{4}\,a_{\rm can}F_{\mu\nu}\widetilde F^{\mu\nu},
 \label{SM:eq:Lcan}
\end{equation}
where $g_a=\sqrt2\kappa\laa$. The dilaton factors contribute at higher
orders in $G$. To first order in the velocities,
\begin{equation}
 \vc E_A=-\frac{\eta_A}{\kappa}\nabla h_A,\qquad
 \vc B_A=\vc v_A\times\vc E_A ,
\label{SM:eq:em-fields}
\end{equation}
where $h_A=2GM_A/r_A$. The magnetic field of either charge is
perpendicular to its own electric field. Hence, on evaluating
$\vc E\cdot\vc B$, we are left with the two cross terms,
\begin{equation}
 \vc E\cdot\vc B=(\vc v_L-\vc v_H)\cdot(\vc E_L\times\vc E_H)
 =-\frac{\eta_H\eta_L}{\kappa^2}\,S_W .
\label{SM:eq:em-source}
\end{equation}
With
$F_{\mu\nu}\widetilde F^{\mu\nu}=-4\vc E\cdot\vc B$, the
equation for the axion is
$\nabla^2a_{\rm can}=g_a\vc E\cdot\vc B$ to this order. In
terms of $a=\sqrt2\kappa\,a_{\rm can}$,
\begin{equation}
 \nabla^2a=-2\laa\eta_H\eta_L S_W,\qquad
 a=-2\laa\eta_H\eta_L\,\chi ,
\label{SM:eq:axion-source}
\end{equation}
where $\chi$ is given in Eq.~\eqref{SM:eq:chi}. For $\laa=\eta_H=\eta_L=1$
we recover Eq.~\eqref{eq:sol}. The sign of $a$ depends on the orientation convention
and drops out of $16\pi G L_a=\tfrac12\int d^3x\,|\nabla a|^2$. Using
Eq.~\eqref{SM:eq:norm}, we obtain
\begin{equation}
 L_a=2\laa^2\eta_H^2\eta_L^2\,
 \frac{G^3M_H^2M_L^2}{R^3}\,v_\perp^2 .
 \label{SM:eq:La}
\end{equation}
For $\laa=\eta_H=\eta_L=1$ this cancels Eq.~\eqref{eq:calpha} at $\alpha=1$.
For equal charge-to-mass ratios we can also write $L_a/\mu=2hu^3v_\perp^2$,
where $h=\laa^2\nu\eta^4$ and $u=GM/R$ in this expression.

\section{Axion exchange at 3PM for arbitrary velocities}
\label{SM:sec:loop}
In the previous section we expanded the fields in the velocities before
integrating out the axion. Now, we keep the velocities arbitrary and
take the low-velocity limit of the scattering action at the end.
We use the worldline description of classical scattering~\cite{PMEFT,WQFT,KMOC}, with the electromagnetic and axion
couplings of Eq.~\eqref{eq:action}. The two photons entering an axion vertex must come from
different charges. If both came from the same straight worldline,
the vertex would contain
$\varepsilon_{\mu\nu\rho\sigma}u_A^\mu u_A^\nu k^\rho\ell^\sigma=0$.
This leaves the graph of Fig.~\ref{SM:fig:third}, shown also in
Fig.~\ref{fig:axion-graph} of the main text. We parametrise the relative
motion by $\sigma=u_H\cdot u_L$ and $\rho=\sqrt{\sigma^2-1}$.

\begin{figure}[!htb]
\centering
\axExchange{1.08}{B_1}
\caption{Axion exchange at 3PM. Each vertex receives a photon from each
worldline. Absorbing the two photons from $H$ into the background
gives the insertions $B_1$ on the right.}
\label{SM:fig:third}
\end{figure}

We add the sources
$-\sum_Aq_A\int d\tau\,u_A\cdot A$ to Eq.~\eqref{SM:eq:Lcan}. On
the straight orbits $x_A=b_A+u_A\tau$ the potentials are
\begin{equation}
 A_A^\mu(x)=q_Au_A^\mu\!\int\!\frac{d^4k}{(2\pi)^4}\,
 2\pi\delta(k\cdot u_A)\,
 \frac{e^{-ik\cdot(x-b_A)}}{-k^2}.
\label{SM:eq:straight-potentials}
\end{equation}
The axion couples to
$J=\tfrac{g_a}{4}F\widetilde F$. The cross term is
$J=g_a\varepsilon^{\mu\nu\rho\sigma}
\partial_\mu A^H_\nu\partial_\rho A^L_\sigma$. Eliminating the
axion with the time-symmetric propagator gives
\begin{equation}
 \Delta I_a^{(3)}=\frac12\int\!\frac{d^4p}{(2\pi)^4}\,
 J(p)J(-p)\,{\rm P}\frac{1}{-p^2},
 \label{SM:eq:eff}
\end{equation}
where P denotes the principal value. In the rest frame of $H$,
with $L$ moving along $z$, the constraint $k\cdot u_H=0$ gives
$k=(0,\vc k_\perp,k_z)$. We solve $\ell\cdot u_L=0$ by
$\ell=(\rho\ell_z,\vc\ell_\perp,\sigma\ell_z)$. The Jacobian is
unity and $-\ell^2=\vc\ell_\perp^2+\ell_z^2\equiv\vc\ell^2$. In
these variables
$\varepsilon^{\mu\nu\rho\sigma}k_\mu u_{H\nu}\ell_\rho u_{L\sigma}
=\pm\rho N(\vc k,\vc\ell)$ and
\begin{equation}
 -(k+\ell)^2=(\vc\ell+\vc V)^2-w^2\equiv D,
\label{SM:eq:wave}
\end{equation}
with $\vc V=(\vc k_\perp,\sigma k_z)$ and $w=\rho|k_z|$. The
momenta leaving the second vertex are $k-q$ and $\ell+q$.
The transfer obeys $q\cdot u_H=q\cdot u_L=0$, giving
$\int d^4q\,\delta(q\cdot u_H)\delta(q\cdot u_L)
=\rho^{-1}\int d^2\vc q$. Each vertex contributes a factor of
$\rho$ and the interchange of the two vertices gives the factor
$1/2$ in Eq.~\eqref{SM:eq:eff}. Writing
$N(\vc k,\vc\ell)=(\vc k_\perp\times\vc\ell_\perp)_z$, we obtain for Fig.~\ref{SM:fig:third}
\begin{equation}
\begin{aligned}
 \Delta I_a^{(3)}
 &=\frac{g_a^2q_H^2q_L^2\,\rho}{2}
 \int\!\frac{d^2\vc q}{(2\pi)^2}\,
 e^{i\vc q\cdot\vc b}\,\mathcal I(\vc q),\\[2pt]
 \mathcal I(\vc q)
 &=\operatorname{Re}\!\int\!\frac{d^3\vc k\,d^3\vc\ell}{(2\pi)^6}\,
 \frac{N(\vc k,\vc\ell)\,N(\vc k-\vc q,\vc\ell+\vc q)}
 {\vc k^2(\vc k-\vc q)^2\,\vc\ell^2(\vc\ell+\vc q)^2\,(D-i0)} .
\end{aligned}
\label{SM:eq:loop}
\end{equation}
Only the axion can go on shell. The real part implements the
principal value in Eq.~\eqref{SM:eq:eff}. At nonzero transfer the
numerator suppresses each soft photon. It also vanishes quadratically
as $\vc k_\perp+\vc\ell_\perp\to0$. Taking just one loop momentum
large gives $\int^\infty dk/k^2$. The logarithm comes from scaling
both momenta together. With an ultraviolet cutoff $\Lambda$,
\begin{equation}
 \mathcal I(\vc q)=-\frac{c}{2}\log\frac{\vc q^2}{\Lambda^2}
 +\text{const}.
\label{SM:eq:transfer-log}
\end{equation}
For finite impact parameter we need only the coefficient of the
logarithm, since the Fourier transform of the constant has support at
$b=0$. Hence we set $\vc q=0$ only in the large-momentum region and
read off $c$ from the radial integral,
\begin{equation}
 c\int\!\frac{dk}{k}=\operatorname{Re}\!\int\!
 \frac{d^3\vc k}{(2\pi)^3}\frac{1}{\vc k^4}
 \int\!\frac{d^3\vc\ell}{(2\pi)^3}\,
 \frac{N(\vc k,\vc\ell)^2}{\vc\ell^4\,(D-i0)} .
 \label{SM:eq:c}
\end{equation}

Let us first do the integral over $\vc\ell$. Choosing the $x$ axis along
$\vc k_\perp$, we have $N=k_\perp\ell_y$ and $\vc V$ has no component
along $y$. Hence the shift of the loop momentum leaves the numerator
unchanged. Introducing a Feynman parameter $x$ and shifting to
$\vc L=\vc\ell+x\vc V$, we get
\begin{equation}
 \frac{1}{\vc\ell^4D}=\int_0^1\!dx\,
 \frac{2(1-x)}{(\vc L^2+\Delta)^3},\qquad
 \Delta=x\vc V^2(1-x-\alpha_0),
\label{SM:eq:parameter}
\end{equation}
where $\alpha_0=w^2/\vc V^2<1$. Using
$\int d^3\vc L\,L_y^2/(\vc L^2+\Delta)^3
=\pi^2/(4\sqrt\Delta)$,
\begin{equation}
 \operatorname{Re}\!\int\!\frac{d^3\vc\ell}{(2\pi)^3}
 \frac{\ell_y^2}{\vc\ell^4D}
 =\frac{1}{16\pi|\vc V|}\int_0^{1-\alpha_0}\!
 \frac{(1-x)\,dx}{\sqrt{x(1-\alpha_0-x)}}
 =\frac{1+\alpha_0}{32|\vc V|}.
\label{SM:eq:integrated-bubble}
\end{equation}
Note that the upper limit follows from taking the real part.
For $x>1-\alpha_0$ the square root is imaginary and this interval
does not contribute to the principal value.

For the remaining integration let $y=k_z/|\vc k|$. Then
$k_\perp^2=\vc k^2(1-y^2)$,
$|\vc V|=|\vc k|\sqrt{1+\rho^2y^2}$ and
$1+\alpha_0=(1+2\rho^2y^2)/(1+\rho^2y^2)$. Equation
\eqref{SM:eq:c} becomes
\begin{equation}
 c=\frac{2\pi}{(2\pi)^3}\,\frac{1}{32}\int_{-1}^{1}\!dy\,
 \frac{(1-y^2)(1+2\rho^2y^2)}{(1+\rho^2y^2)^{3/2}}
 =\frac{\mathcal A(\rho)}{128\pi^2},
\label{SM:eq:angular}
\end{equation}
with
$\mathcal A(\rho)=4\sigma\rho^{-3}(\sigma\arccosh\sigma-\rho)$.
Together with Eq.~\eqref{SM:eq:transfer-log} this fixes the logarithm in $\mathcal I(\vc q)$.

We can now do the Fourier transform with respect to the momentum transfer. For $b>0$ we use
$\int d^2\vc q\,e^{i\vc q\cdot\vc b}\log\vc q^2/(2\pi)^2
=-1/(\pi b^2)$. Hence
\begin{equation}
 \Delta I_a^{(3)}=\frac{g_a^2q_H^2q_L^2\,\rho\,\mathcal A(\rho)}
 {512\pi^3b^2}
 =\frac{2\laa^2G^3M_H^2M_L^2}{b^2}\,\eta_H^2\eta_L^2\,
 \rho\,\mathcal A(\rho),
\label{SM:eq:three-action}
\end{equation}
where we used $g_a^2=2\kappa^2\laa^2$,
$q_A^2=\kappa^2M_A^2\eta_A^2$ and $\kappa^6=512\pi^3G^3$. This
reproduces Eq.~\eqref{eq:axion}. Differentiating at fixed energy gives
Eq.~\eqref{eq:exactangle}, whose low-velocity expansion at the heterotic coupling is
Eq.~\eqref{eq:diffangle} for extremal charges. Since $\mathcal A(0)=4/3$,
\begin{equation}
 \Delta I_a^{(3)}\to\frac83\,\laa^2\eta_H^2\eta_L^2\,
 \frac{G^3M_H^2M_L^2}{b^2}\,\rho .
\label{SM:eq:three-slow}
\end{equation}
Integrating Eq.~\eqref{SM:eq:La} along the straight orbit gives
the same result since $\int dt\,v_\perp^2/R^3=4v_\infty/(3b^2)$
and $\rho=v_\infty+O(v_\infty^3)$.

\section{Absence of dipole radiation}
\label{SM:sec:rad}

Let us check whether the motion of the charges gives rise to electric
or scalar dipole radiation at the order considered above. For this
purpose we write the two moments as
\begin{equation}
 \vc D_e=\sum_Aq_A\vc x_A,\qquad
 \vc D_\phi=\sum_A\alpha_AM_A\vc x_A ,
\label{SM:eq:dipoles}
\end{equation}
where $\alpha_A=d\log m_A/d\phi$ is the scalar charge per unit
mass~\cite{Julie:2017rpw,KhalilEMD,JuliRadiation}. At unit coupling $\alpha_A=\eta_A^2$. For
$\eta_H=\eta_L$ both moments are proportional to
$\sum_AM_A\vc x_A=M\vc x_{\rm cm}$, whose second time derivative
vanishes at this order. In the centre of mass frame both leading dipole moments vanish. Hence the electric and scalar dipoles
do not radiate. Quadrupole losses are of higher
order in velocity and leave the $O(v^2)$ conservative action unchanged.

\section{Moving boundaries and the fields of the centres}
\label{SM:sec:boundaries}
The exterior of a moving binary changes with time. Consequently
a time derivative in the action contributes a flux through the
small spheres surrounding the centres. We retain this flux
before taking their radii to zero. In this section $r$ denotes
the separation and $R$ the radial coordinate of a single black hole.

Using the fields in Eqs.~\eqref{eq:harm} and \eqref{eq:adm}, let $U=\dot H-\vc s\cdot\nabla H$, $S_{ij}=\partial_{(i}s_{j)}$,
$\vartheta=S_{ii}$ and $\vc B=\nabla\times\vc A$. Before
including the axion the velocity-dependent density is
\begin{align}
 \mathcal L_2={}&n(1-2n)H^{2n-2}U^2+2nH^{2n-1}U\vartheta\nonumber\\
 &+H^{2n}(S_{ij}S_{ij}-\vartheta^2)-H^{2-2n}B^2\nonumber\\
 &+2\sqrt n\,\nabla H\cdot(\dot{\vc A}-\mathcal L_{\vc s}\vc A).
\label{SM:eq:kinetic}
\end{align}
We wish to separate the terms which give the equations for the
curls from those which contribute on the boundaries.
Here $\mathcal L_{\vc s}$ acts on a one-form. Away from the centres
$\nabla\dot H=-\nabla\times\vc W$. For arbitrary $\vc s$ and
$\vc A$, integrating by parts and using this identity, we get
$\mathcal V+n(1-2n)H^{2n-2}\dot H^2$ plus
$2\sqrt n\,\partial_t(\nabla H\cdot\vc A)+\nabla\cdot\vc{\mathcal J}$,
where the current is
\begin{equation}
\begin{aligned}
 \vc{\mathcal J}={}&H^{2n}[(\vc s\cdot\nabla)\vc s-\vartheta\vc s]
 +nH^{2n-1}(2\dot H\vc s-s^2\nabla H)\\
 &+2\sqrt n\,[\vc W\times\vc\beta-(\vc s\cdot\vc A)\nabla H].
\end{aligned}
 \label{SM:eq:adm-current}
\end{equation}
At $n=1$ the axion adds $-\laa a(2\vc K/H-\vc Y/H^2)$ to the
current and completes Eq.~\eqref{eq:squares}.

The spheres move with the centres. To determine the surface term,
let $D(t)$ be the exterior, $\vc n$ its outward normal and
$f=\nabla H\cdot\vc A$. The coordinate radius of each $S_A$ is fixed, but its centre moves with the black hole. Differentiating the integral over this time-dependent domain, we get
\begin{equation}
 \int_{D(t)}\partial_t f\,d^3x
 =\frac{d}{dt}\int_{D(t)}f\,d^3x
 -\sum_A\int_{S_A}f\,\vc v_A\cdot\vc n\,dS .
 \label{SM:eq:transport}
\end{equation}
Only the first term is a total time derivative. The second adds
$-2\sqrt n\,\vc v_A f$ to the current on each sphere, with the
normal pointing into the ball.

To evaluate the flux in the rest frame of each centre, we subtract $nH^{2n-1}\nabla E_v$, $E_v=\sum_A h_A v_A^2$,
from this current and add its divergence to the bulk. With
$\vc t=\vc s+\vc v_A$ the singular boost terms linear in $\vc t$
form $\nabla\times(H^{2n}\vc v_A\times\vc t)$. The terms left
at $\vc t=0$ are $H^{2n-1}$ times regular curls and harmonic
gradients. Their flux vanishes since the angular dependence
of $H$ starts at relative order $r_A^2$. At $n=1$ the
bounds below remove the remaining flux. The subtraction
at infinity provides the kinetic energy of the free particles, giving the action of the algebraic solution on spheres of vanishing radius
\begin{equation}
 L_0=\frac12\sum_A M_Av_A^2+
 \frac{n(2n-1)}{16\pi G}\operatorname{FP}\!\int d^3x\,H^{2n-2}
 \big(\nabla H\cdot\nabla E_v-\dot H^2-W^2\big).
\label{SM:eq:baseline}
\end{equation}
Here FP denotes the finite part. At $n=1$ integration by parts gives Eq.~\eqref{eq:pairs}. Let us check the coefficient of the interaction for two black holes. In the rest frame of $B$ the
bracket is $v_A^2\nabla h_A\cdot\nabla h_B$. The spatial integral
is $4\pi d_A d_B v_A^2/R_{AB}$, giving precisely the coefficient
$GM_AM_B/R_{AB}$ at unit coupling.

\topic{The axion and the shift}
We now construct the fields entering Eq.~\eqref{eq:sol} and check
their behaviour near each of the moving boundaries.
A divergence-free field with zero flux through each small
sphere is a global curl. These conditions suffice since
the spheres generate the second homology of the punctured
space and the dual two-form is then exact.
To exhibit the solution at all
centres, put $\vc R_{AB}=\vc x_A-\vc x_B$, $s_{AB}=r_A+r_B$,
$\vc T_{AB}=\vc R_{AB}\times(\vc v_A-\vc v_B)$ and
$\Phi_{AB}=-R_{AB}^{-2}\log(1+R_{AB}/s_{AB})$. With
$\vc\Psi=\sum_{A<B}d_A d_B\vc T_{AB}\Phi_{AB}$, the identity
$\nabla^2\Phi_{AB}=1/(r_A r_B s_{AB}^2)$ gives
$\chi=\nabla\cdot\vc\Psi$. At $\laa=1$, $\vc\beta=-\vc D$ and
\begin{equation}
\begin{aligned}
 a&=-2\nabla\cdot\vc\Psi,\\
 \vc\omega&=2\nabla\times\vc\Psi-2\vc D-\sum_A h_A^2\vc v_A\\
 &\quad-2\sum_{A<B}\frac{d_A d_B}{s_{AB}}
 \left(\frac{\vc v_A}{r_A}+\frac{\vc v_B}{r_B}\right).
\end{aligned}
\label{SM:eq:pair-fields}
\end{equation}
At distances large compared with the separation and small compared
with a radiation wavelength, the instantaneous dipole field is
\[
 a\simeq-\frac{4G^2M}{R_{HL}}\,
          \frac{\vc L\cdot\hat{\vc x}}{r^2},
 \qquad \vc L=\mu\,\vc T_{HL},\qquad r=|\vc x| .
\]
Here $\vc L$ is the mechanical angular momentum. The conserved
angular momentum of Eq.~\eqref{eq:pairs} is $(1+2GM/R_{HL})\vc L$.
Even on a straight orbit the dipole changes as $R_{HL}$ varies.
The outgoing field can therefore contain a radiative $1/r$ term.
For a circular orbit this leading dipole is constant.

Near each centre we require $\vc s+\vc v_A=O(r_A^2)$,
$\vc A=\vc A_A+O(r_A)$, $a=O(1)$ and the corresponding
derivative bounds. Equation~\eqref{SM:eq:pair-fields} satisfies these bounds. Using $\vc k=\delta\vc K$ as in Sec.~\ref{SM:sec:four-emd}, we get at $n=1$
\[
\begin{aligned}
 \vc k&=\vc B+\nabla\times(H\vc t)+
 \sum_{B\ne A}\nabla h_B\times(\vc v_B-\vc v_A),\\
 \vc T&=\nabla\times\vc t+2\vc B/H-\nabla a/H^2
 \qquad(\laa=1).
\end{aligned}
\]
Hence $\vc k=O(1)$ and $\vc T=O(r_A)$. The singularities of
$\vc T$ and, once $\vc T=0$, of $\vc k$ are removable.
In the surface current the curl linear in $\vc t$ has zero flux.
The terms $H^2t\,\partial t$, $Ht^2\partial H$ and
$a(\vc T+\nabla a/H^2)$ are all $O(r_A)$. The potential in the comoving frame and the area of the boundary are $O(r_A)$, while the lapse times the spatial mean curvature stays bounded on a boundary orthogonal to the time slices~\cite{Hawking:1996}.
We keep the extremal
masses and charges fixed.

{\topic{Dependence on the excised region}
Does the 3PM correction depend on the choice of the excised region?
To see why it does not, consider first Eq.~\eqref{eq:emd-norm}. It is a convergent
integral over all space. Since $|\nabla\chi|=O(1/r_A)$, any region within a
distance $\varrho$ of a centre contributes $O(\varrho)$
[Eq.~\eqref{SM:eq:smallball}], and the flux of $\chi\nabla\chi$ through its
boundary is also $O(\varrho)$. The 3PM coefficient is therefore the same for
every excised region which shrinks to the centre, whatever its shape and
whether or not it moves. The moving boundary enters only through
the transport identity~\eqref{SM:eq:transport}. The centres must be excluded
at all times, so the domain necessarily follows them. The axion term
at 3PM is also obtained from the fields of two point charges in flat space,
where there is no boundary [Eq.~\eqref{SM:eq:La}]. It is equal and opposite to
Eq.~\eqref{eq:calpha} at $\alpha=1$, and both are governed by the same potential
$\chi$. At 4PM, where the region near a centre first matters, the
matching radius drops out [Eqs.~\eqref{SM:eq:four-outer}
and~\eqref{SM:eq:four-inner}], and the mode at the centre is the limit of the
regular solution at a nonextremal horizon (Sec.~\ref{SM:sec:four-match}).
The statement to all orders in $G$ uses the bounds stated above.}

\topic{Overlap of two pairs}
For the binary we needed only the integral of $|\nabla\chi|^2$ for a single pair.
For three centres we also need the cross term between the fields of
two pairs having one centre in common.
For Eq.~\eqref{eq:three} put $s=r_A$, $x=p/q$ and
$u_\ell=s_<^\ell/s_>^{\ell+1}$ with $s_<,s_>$ the lesser
and greater of $s,p$. About the ray the coefficients of
$\sin\varphi\,P_\ell^1(\cos\theta)$ in $-S_{AB}$ and
$\chi_{AB}$, up to a common factor $\pm d_A d_B v_A$, are
\[
 \frac{u_\ell}{s^3},\qquad
 \left(\frac{1}{2\ell s_<}-\frac{1}{2(\ell+1)s_>}\right)u_\ell .
\]
The second solves the radial Poisson equation with continuous
first derivative at $p$. For $I_{pq}=-\int\chi_{AB}S_{AC}\,d^3x$,
orthogonality and radial integration split at $p,q$ give
\begin{equation}
\begin{aligned}
 \frac{q^3 I_{pq}}{\pi d_A^2d_Bd_Cv_A^2}
 &=\sum_{\ell=1}^\infty\frac{x^{\ell-2}}2
 \left(\frac{\ell+1}{2\ell-1}-x+\frac{\ell x^2}{2\ell+3}\right)\\
 &=1/x .
\end{aligned}
\label{SM:eq:series}
\end{equation}
Shifting the summation indices cancels every power except
$x^{-1}$. With $p=R_{AB}$ and $q=R_{AC}$ this is
\[
 \int\!d^3x\,\nabla\chi_{AB}\cdot\nabla\chi_{AC}
 =\frac{\pi d_A^2d_Bd_Cv_A^2}{R_{AB}R_{AC}^2},
\]
which gives Eq.~\eqref{eq:three}. The diagonal $p=q$ gives the result for the binary.
Since $|\nabla\chi|=O(1/r_A)$, excising a region of size
$d_A$ changes the action by $O(d_A^3d_B^2v^2/(G R_{AB}^4))$.
This is 4PM. For general $\alpha$ Eq.~\eqref{eq:calpha}
is an exterior result at fixed masses and charges.

\topic{Dipole at a nonextremal horizon}\label{SM:sec:dip}
The axion obtained above has a direction-dependent limit at either
centre. To see how this behaviour arises from a regular horizon, we
first solve for the stationary dipole away from extremality.
For a nonextremal centre let $d=r_-$, $\Delta=r_+-r_->0$,
$R=r_{\rm GM}-d$, $Q^2=d(d+\Delta)$ and $C_R=R(R+d)$.
The static metric is $Fdt^2-dR^2/F-C_Rd\Omega^2$, where
$F=(R-\Delta)/(R+d)$, $H=1+d/R$, $\mathcal A_t=QF/(d+\Delta)$.
The horizon is at $R=\Delta$. An applied magnetic field $B_0$ perturbs the metric,
the gauge field and the axion. We write
\begin{equation}
 g_{t\varphi}=C_R\,\Omega\sin^2\theta,\qquad
 \mathcal A_\varphi=\mathcal B\sin^2\theta,\qquad
 a=\alpha_1\cos\theta .
 \label{SM:eq:dipole-ansatz}
\end{equation}
We take the black hole to be nonspinning, so that it rotates only in
response to the applied field. With $\laa=1$ this gives
\begin{equation}
\begin{aligned}
 C_R^2\Omega'&=2Q\mathcal B,\\
 [(1-\Delta/R)\mathcal B']'&=
 \frac{2\mathcal B}{R^2}+Q\Omega'+\frac{Q\alpha_1}{(R+d)^2},\\
 [R(R-\Delta)H^{-2}\alpha_1']'&=
 \frac{2\alpha_1}{H^2}+\frac{4Q\mathcal B}{(R+d)^2}.
\end{aligned}
\label{SM:eq:dipole}
\end{equation}
For an applied field $B_0$, with no applied axion gradient, the regular solution is
\begin{equation}
 \mathcal B=\frac{B_0R^2}{2},\qquad
 \Omega=\frac{QB_0F}{d+\Delta}=\frac{QB_0(R-\Delta)}{(d+\Delta)(R+d)},\qquad
 \alpha_1=-QB_0 .
 \label{SM:eq:regular-sol}
\end{equation} As $\Delta\to0^+$ we recover the dipole
$-d\vc n_A\cdot\vc W_{\rm reg}$ of Eq.~\eqref{SM:eq:pair-fields}
in the rest frame of $A$, where $\vc n_A=\nabla r_A$.
To check uniqueness, we take the difference of two solutions with
the same applied field and no axion gradient at infinity. Denoting the
differences of the magnetic and axion perturbations by $b_1,a_1$, we
multiply the last two equations by $4b_1,a_1$, respectively, and
integrate by parts. We get
\begin{equation}
\begin{aligned}
0=\int_\Delta^\infty dR\,\bigg[&
4(1-\Delta/R)b_1'^2+\frac{R(R-\Delta)}{H^2}a_1'^2\\
&+\frac{8b_1^2}{R^2}
+\frac{2}{H^2}\left(a_1+\frac{2Qb_1}{R^2}\right)^2\bigg].
\end{aligned}
 \label{SM:eq:regular}
\end{equation}
Regularity at the horizon and decay of the difference at
infinity remove the surface terms. Hence $b_1=a_1=0$.
The first equation then fixes $\Omega$ up to a rigid rotation.
We choose the frame in which $\Omega(\Delta)=0$.
This argument concerns the stationary dipole only.

\topic{Supersymmetric embedding}
Finally, let us compare the pairwise interaction in Eq.~\eqref{eq:pairs}
with the one obtained from the supersymmetric moduli space action.
The embedding of dilatonic black holes in extended supergravity is
discussed in Refs.~\cite{KhuriOrtin,HKT,SenTorus}.
In Sen's $\mathcal N=4$
theory~\cite{Sen1994duality} take equal momentum and winding
charges~\cite{Khuri:1995xq,Rahmfeld}. Set $\mathsf M=1$,
$F^I=e^I\mathcal F/\sqrt2$, where $e=(e_1+e_7)/\sqrt2$ is a
unit eigenvector of the $O(6,22)$ metric $\mathsf L$ with
$\mathsf L e=e$. Since $\{\delta\mathsf M,\mathsf L\}=0$,
$e^T\delta\mathsf M e=0$. The remaining moduli are unsourced
whereas $e^T\mathsf L e=1$ retains the axion coupling.
In the Bogomol'nyi--Prasad--Sommerfield (BPS) moduli
potential of Gutowski and Papadopoulos~\cite{Gutowski:2000},
we set two of the four harmonic functions in Eq.~(8.31) to unity and the other two to $H$. The potential reduces to $\int d^3x\,H^2$ up to normalisation. That potential was derived with the scalars perturbed at first order in the velocities, see Eq.~(8.11) of Ref.~\cite{Gutowski:2000}. The perturbation is imaginary, about a static background with real sections and an imaginary prepotential. On that background the coefficient $\mathrm{Re}\,\mathcal N_{IJ}$ of the $\epsilon^{\mu\nu\rho\sigma}F^I_{\mu\nu}F^J_{\rho\sigma}$ term vanishes, and an imaginary shift of the sections turns it on at first order. The perturbation is therefore along the pseudoscalar directions. For $H_0=H_1=H$ and $H_2=H_3=1$, motion excites the real part of $S=i\sqrt{X^2X^3/X^0X^1}$. On the static solution the imaginary part is $H=e^{-2\phi}$. This is the axion of Eq.~\eqref{eq:action}, with the same normalisation. Writing $X^I=(1,-TU,-SU,-ST)$ one has $e^{-K}\propto\mathrm{Im}S\,\mathrm{Im}T\,\mathrm{Im}U$, and at $T=U=i$ the two active fields couple through $\mathcal N_{00}+2\mathcal N_{01}+\mathcal N_{11}=S$, up to a sign convention. The components which mix active and inactive fields vanish there, and so do the sources of $T$ and $U$. With $S=a+ie^{-2\phi}$ the scalar and vector terms are those of Eq.~\eqref{eq:action} with $\laa^2=1$. With $k$ of the four harmonic functions equal to $H$ one has $n=k/2$, and the active gauge fields source the pseudoscalars through the sum of $\delta\,\mathrm{Re}\,\mathcal N_{IJ}$ over the active fields. This sum vanishes identically for $k=1$ and $k=4$, which are $\alpha=\sqrt3$ and $\alpha=0$, and not for $k=2$, which is $\alpha=1$. These are the zeros of Eq.~\eqref{eq:emd-norm}.
A quadratic potential can couple at most two centres. In Eq.~(3.1) of Michelson~\cite{Michelson}
putting $Q_{1A}=Q_{RA}=d_A$, $Q_{5A}=Q_{EA}=0$ gives
$d_Ad_B/(4G)=GM_AM_B$ for each pair.

\section{Low-velocity scattering in pure EMD at 4PM}
\label{SM:sec:four-emd}
At 4PM the dipole field gives a logarithm of the separation.
Its coefficient can be found far from the horizon, whereas the
constant accompanying it depends on the solution near the black hole.
We calculate the two terms separately in pure EMD and for
axion exchange. Both calculations use $\alpha=1$, fixed masses and charges, and the same regular dipole prescription for a nonspinning black hole.
This choice matters because the extremal horizon has zero
area~\cite{Herdeiro:2021}. Here $r$ is the separation, $z=GM/b\ll1$ and $\vc T$ denotes
the constraint field of the main text.

Let $A$ be at rest and $B$ its companion. Write $s=r_A$,
$d=d_A=2GM_A$ and $B_0=|\vc W(\vc x_A)|=d_Bv_\perp/r^2$.
Axion exchange requires two photons from each body. In the low-velocity limit the deflection of a probe has no quartic term. The remaining mass factors are
$M_A^3M_B^2$ and $M_B^3M_A^2$, with logarithms of the individual
radii. We retain the term quadratic in $M_B$ and add its image
under $A\leftrightarrow B$.
We put $\mathcal N_A=d^3B_0^2/(6G)$ and define
\begin{equation}
 p_*=\frac{1+\sqrt{17}}2,\qquad
 C_*=\gamma_E+\psi(p_*),
 \label{SM:eq:four-norm}
\end{equation}
where $\psi$ is the digamma function. Each contribution includes
its power of $G$.

\topic{The action at fourth order}
Let us first see how the cancellation arises in Eq.~\eqref{eq:squares}.
At $\alpha=1$ we have $\vc K_0=-\vc W$ and $\vc Y_0=-2H\vc W$.
The axion first enters $\vc T$ at order $G^2$ through a gradient.
At this order we can set $H=1$ in the coefficient of $\nabla a$,
so that taking the curl removes this term from the vector equations.
Hence Eq.~\eqref{eq:project} still gives the leading corrections to
both curls. For $\eta_H=\eta_L=\laa=1$, using Eq.~\eqref{SM:eq:axion-source}
at a fixed point away from the centres, we get
\[
 \delta\vc K=O(G^3),\qquad
 \delta\vc Y+\nabla a
 =2\nabla\chi-2\nabla\chi+O(G^3)=O(G^3).
\]
Now $H\vc T=2\delta\vc K-(\delta\vc Y+\nabla a)/H$.
Both squares in Eq.~\eqref{eq:squares} are therefore $O(G^6)$ or higher.
Even with the overall factor $1/(16\pi G)$, neither contributes
at order $G^4v^2$ in this expansion.
The expansion in $d_A/s$, however, fails for $s\sim d_A$.
Since $d_A^3 B_0^2/G$ is itself of order $G^4v^2$, we must
still evaluate the contribution from this region. We do so
separately in pure EMD and for the change on including the axion.

\topic{Radial Green functions}
With $\laa=0$ put $\vc T=\nabla\tau$ and $\vc k=\delta\vc K$. Both $\vc k$ and $\vc Y$
are curls. Hence
\begin{equation}
 \begin{aligned}
 \nabla\cdot(2H\vc k-H^2\nabla\tau)&=2S_W,\\
 \nabla\times(\vc k-H\nabla\tau)&=0 .
 \end{aligned}
 \label{SM:eq:four-constraints}
\end{equation}
The second constraint gives $\int k^2=\int H\vc k\cdot\nabla\tau$.
Substituting in Eq.~\eqref{eq:squares} and integrating by parts
using the first constraint, we get
\[
 16\pi G\Delta L
 =\frac12\int d^3x\,(2H\vc k-H^2\nabla\tau)\cdot\nabla\tau
 =-\int d^3x\,\tau S_W .
\]
In the EMD dipole
$\vc k$ can be $O(1/s)$, whereas $\tau=O(s)$ up to a constant.
The surface terms vanish with the radius of the sphere. We have
not imposed the stronger bound on $\vc k$ used in deriving
Eq.~\eqref{eq:sol} with the axion.

In the operator in Eq.~\eqref{SM:eq:four-constraints}
we retain $H=1+d/s$. Indeed, the source $S_W=\nabla h_A\cdot\vc W$
already contains one power of $M_B$ and occurs twice in the on-shell
action. Including the field of the companion in the operator would
therefore give higher powers of $M_B$. We put $\xi_A=d/r$ and $y=s/r$,
$L_\ell=\ell(\ell+1)$ and $q_\ell=\sqrt{2L_\ell}$.
For a harmonic $Y_\ell=P_\ell^1(\cos\theta)\sin\varphi$ as in
Eq.~\eqref{SM:eq:series}, suppress the factor $d_Bv_\perp/r$ and write
\[
 \tau=\tau_\ell Y_\ell,\quad
 r\vc k=\frac{L_\ell g_\ell}{y^2}Y_\ell\vc n_A
       +\frac{g_\ell'}{y}\nabla_\Omega Y_\ell .
\]
Here a prime denotes $d/dy$. With $u_\ell=y_<^\ell/y_>^{\ell+1}$,
where $y_<,y_>$ are the lesser and greater of $y,1$, choose
the azimuth so that $r^2S_W=-\xi_A u_\ell Y_\ell/y^3$.
The equations for the two radial functions are coupled. To decouple
them we add and subtract the two radial equations with the relative
normalisation fixed by the angular eigenvalue.
The two combinations $w_\pm=(y+\xi_A)\tau_\ell\pm q_\ell g_\ell$
obey
\begin{equation}
 \begin{aligned}
 {\cal D}_\pm w_\pm&=\frac{2\xi_A u_\ell}{y(y+\xi_A)},\\
 {\cal D}_\pm&=\frac{d^2}{dy^2}-\frac{L_\ell}{y^2}
 \pm\frac{q_\ell\xi_A}{y^2(y+\xi_A)} .
 \end{aligned}
 \label{SM:eq:four-radial}
\end{equation}
Let $U_\pm$ be regular at the centre and $V_\pm$ decay at infinity.
Normalise them at large $y$ to $y^{\ell+1}$ and $y^{-\ell}$,
respectively. Their Wronskian is $-(2\ell+1)$. Writing
$f_\ell(y)=2\xi_A u_\ell(y)/[y(y+\xi_A)]$, the radial
integrals with these boundary conditions are
\begin{equation}
 w_\pm(y)=-\frac{1}{2\ell+1}\left[
 V_\pm(y)\int_0^y U_\pm(t)f_\ell(t)\,dt
 +U_\pm(y)\int_y^\infty V_\pm(t)f_\ell(t)\,dt\right].
 \label{SM:eq:radial-green}
\end{equation}
One can do both integrations without using the explicit forms of the
homogeneous solutions. For this purpose we act with the same radial
operator on the Coulomb multipole.
The derivative of $yu_\ell$ jumps by $-(2\ell+1)$ at $y=1$.
In fact $\mathcal D_\pm(yu_\ell)=\pm q_\ell f_\ell/2
-(2\ell+1)\delta(y-1)$. Using this relation in the Green function and integrating by parts, we get
\begin{equation}
 w_\pm(y)=\frac{\pm2}{q_\ell}
 \big[yu_\ell(y)-U_\pm(y_<)V_\pm(y_>)\big].
 \label{SM:eq:radial-solution}
\end{equation}
Using $\int Y_\ell^2d\Omega=2\pi L_\ell/(2\ell+1)$ and
$\tau_\ell=(w_++w_-)/[2(y+\xi_A)]$ in the action, we obtain
\begin{equation}
 16\pi G\left.\Delta L\right|_{M_B^2}
 =\frac{d_B^2v_\perp^2}{r}
 \sum_{\ell\ge1}\frac{\pi L_\ell}{2(2\ell+1)}
 \int_0^\infty f_\ell(y)\big[w_+(y)+w_-(y)\big]\,dy .
 \label{SM:eq:emd-partial-integral}
\end{equation}
To do the remaining radial integral, we again apply $\mathcal D_\pm$ to $yu_\ell$
and integrate by parts. The regular and decaying solutions remove
the surface terms at zero and infinity, respectively. We obtain
\[
 \int_0^\infty f_\ell w_\pm\,dy
 =\frac{\pm2}{q_\ell}\left[
 \int_0^\infty f_\ell\,y u_\ell\,dy+(2\ell+1)w_\pm(1)\right].
\]
The first integral is common to the two modes and cancels in the sum. Substituting
Eq.~\eqref{SM:eq:radial-solution} in the remaining term gives
\begin{equation}
 16\pi G\left.\Delta L\right|_{M_B^2}
 =-\frac{\pi d_B^2v_\perp^2}{r}\sum_{\ell\ge1}{\cal P}_\ell,\qquad
 {\cal P}_\ell=\sum_{\pm} U_\pm(1)V_\pm(1)-2 .
 \label{SM:eq:four-modes}
\end{equation}

Hence we need the product of the regular and decaying solutions only
at the position of the companion. We can now expand this product in
the ratio of the gravitational radius to the separation.
We expand the two homogeneous solutions of Eq.~\eqref{SM:eq:four-radial}
as $y^\beta\sum_{j\ge0}a_j(\xi_A/y)^j$. For $\beta=\ell+1,-\ell$ and $a_0=1$, equating coefficients of the same power gives
\[
 j(j+1-2\beta)a_j=\mp q_\ell\sum_{k=1}^j(-1)^{k-1}a_{j-k}.
\]
For $\ell\ge2$ the two exponents differ by at least five.
Through the required order this gives
\begin{equation}
 {\cal P}_\ell=\frac{6\xi_A^2}{(2\ell-1)(2\ell+3)}
 -\frac{4(3L_\ell-1)\xi_A^3}
 {(\ell-1)(\ell+2)(2\ell-1)(2\ell+3)}
 +O(\xi_A^4).
 \label{SM:eq:four-higher}
\end{equation}
For the dipole the recursion degenerates at $j=3$. The two
asymptotic powers differ by three, so that the cubic correction
to the growing mode can mix with the decaying solution. We must
therefore fix the dipole at the centre before expanding it.
Here $U_+=y(y+\xi_A)$. For the
other sign, with $x=y/\xi_A$, the regular solution is
\[
 \frac{U_-}{\xi_A^2}
 =\frac{\Gamma(p_*+1)\Gamma(p_*+2)}{2\Gamma(2p_*)}\,
 x^{p_*}\,{}_2F_1(p_*-2,p_*+1;2p_*;-x).
\]
The large-$x$ expansion starts with $x^2-x+2$. The next term
is $8[-\log x-25/12+2C_*]/(3x)$. Combining it with the
decaying solution, we find
\begin{equation}
 {\cal P}_1=\frac65\xi_A^2+
 \frac83\xi_A^3
 \left(\log\xi_A-\frac{97}{60}+2C_*\right)
 +o(\xi_A^3).
 \label{SM:eq:four-lone}
\end{equation}
The quadratic coefficients sum to 2, reproducing
Eq.~\eqref{eq:calpha}. The cubic coefficients for $\ell\ge2$
sum to $-86/45$ by partial fractions. Restoring the second
centre only in the fourth-order term gives
\begin{equation}
 \delta L_{\rm EMD}^{(4)}
 =\sum_{A=H,L}{\cal N}_A
 \left(\log\frac{r}{d_A}+\frac73-2C_*\right).
 \label{SM:eq:four-emd-result}
\end{equation}
With $c_4=\tfrac23-2C_*$ the constant is $\tfrac53+c_4$. Only the dipole
contributes to the logarithm. There are two contributions to the angle at this order. Integrating
Eq.~\eqref{SM:eq:four-emd-result} on a straight line and
Eq.~\eqref{eq:calpha} on the orbit corrected to first order
in $G$ gives, respectively, the two terms in
\begin{equation}
 \Theta_{\rm EMD}^{(4)}
 =6\pi\nu z^4\left(\ell_b+\tfrac{17}{12}-2C_*\right)
 -\tfrac{9\pi}{2}\nu z^4 .
 \label{SM:eq:four-theta-emd}
\end{equation}
Here $\ell_b=\sum_A(M_A/M)\log[b/(GM_A)]$.
We evaluate both orbit integrals in Sec.~\ref{SM:sec:angle}.

\section{Axion exchange at 4PM in the low-velocity limit}
\label{SM:sec:four-graphs}
We now compute the change in the action on including the axion.
As in pure EMD, we have to distinguish the change in the orbit
from the correction to the interaction at a given separation.
One additional insertion in the 3PM graph gives the four
contributions shown in Fig.~\ref{SM:fig:four}. Denote the photon--axion part of $B_1$ by $M_1$ and the free EMD
and axion propagators by $D_0$ and $D_a$. Expanding the quadratic
kernel and the source gives
\[
 {\cal K}=
 \begin{pmatrix}
 D_0^{-1}+V_1 & M_1+M_2\\
 (M_1+M_2)^T & D_a^{-1}+U_1
 \end{pmatrix},\qquad
 j=\begin{pmatrix} j_0+j_1 \\ 0 \end{pmatrix}.
\]
The lower entry of $j$ vanishes since neither body carries an
axion charge. With $X=M_1^TD_0j_0$ the exchange at 3PM is
$-X^TD_aX/2$. Expanding $-j^T{\cal K}^{-1}j/2$ one order further gives
\begin{equation}
 \begin{aligned}
 I_{(a)}&=-X^T D_a M_1^T D_0j_1,\\
 I_{(b)}&=-X^T D_a M_2^T D_0j_0,\\
 I_{(c)}&= X^T D_a M_1^T D_0 V_1D_0j_0,\\
 I_{(d)}&=\tfrac12 X^T D_a U_1D_a X .
 \end{aligned}
 \label{SM:eq:four-graphs}
\end{equation}
Here $j_1$ is the variation of the current on the first-order orbit,
$M_2$ comes from the second-order electric field, $V_1$ mixes the
shift and the photon, and $U_1$ acts on the axion line. The reflected
graphs give the same contribution in (a)--(c). Only (d) retains
the factor $1/2$. We display both representations in
Fig.~\ref{SM:fig:four}. In (b)--(d) the positions are held fixed. A second pair
of photon--axion conversions would first enter at 5PM.

Let us first identify the three insertions at fixed separation
directly in the action.
Put $h=d/s$, $\vc D=h_B(\vc v_B-\vc v_A)$ and $S_W=\nabla h\cdot\vc W$.
At the order required the spatial Green function is
$(-\nabla^2)^{-1}$ and $a_0=-2\chi$. In units of $1/(16\pi G)$
the relevant terms in the density are
\[
 -\frac{|\nabla a|^2}{2H^2}-2a\,\nabla H^{-1}\cdot\vc B .
\]
Expanding $H^{-1}=1-h+h^2+\cdots$ gives $M_2$, while the term
$h|\nabla a|^2$ gives $U_1$. The origin of (c) is slightly different. The coefficient of
$B^2$ in the magnetic action is independent of $H$ at $n=1$.
There is, however, a term $2\vc B\cdot(\nabla h\times\vc s)$
from the Lie derivative in the action for the moving centres.
The shift of the moving charge is $-2\vc D$ to lowest order.
The transverse photon propagator therefore gives
\begin{equation}
 \delta\vc B=-2\bigl(\nabla h\times\vc D+\nabla\chi\bigr).
 \label{SM:eq:four-B}
\end{equation}
Indeed $\nabla\cdot(\nabla h\times\vc D)=-S_W$. Only
$-2\nabla\chi$ survives contraction with $\nabla h$. Neither
a longitudinal photon nor the translation of the central
electric monopole produces a radial magnetic field. Terms
involving retardation are of higher order in velocity.

To separate the two regions choose a sphere of radius
$\varrho$ about $A$, with $d\ll\varrho\ll\sqrt{dr}$.
We project the photon in all of space before restricting the
vertex integral to $s>\varrho$.

\topic{Momentum integrals}
At this order the potential propagators are instantaneous. Let
$\vc x_A=0$, $\vc R_{BA}=\vc x_B-\vc x_A$ and
$\vc v_{BA}=\vc v_B-\vc v_A$. We use
$g(\vc x)=\int_{\vc k}e^{i\vc k\cdot\vc x}\widetilde g(\vc k)$,
where $\int_{\vc k}=\int d^3\vc k/(2\pi)^3$. The two Coulomb factors, with $k=|\vc k|$, are
\begin{equation}
 \widetilde h(\vc k)=\frac{4\pi d}{k^2},\qquad
 \widetilde{\vc D}(\vc k)=\frac{4\pi d_B}{k^2}
 \vc v_{BA}e^{-i\vc k\cdot\vc R_{BA}} .
 \label{SM:eq:four-coulomb}
\end{equation}
The source and its Poisson solution are
\begin{equation}
 \begin{aligned}
 \widetilde S_W(\vc k)
 &=-\int_{\vc p}\widetilde h(\vc p)\,
 \vc p\cdot\big[(\vc k-\vc p)\times\widetilde{\vc D}(\vc k-\vc p)\big],\\
 \widetilde\chi(\vc k)&=-\widetilde S_W(\vc k)/k^2 .
 \end{aligned}
 \label{SM:eq:four-source}
\end{equation}

For Fig.~\ref{SM:fig:four}(a) we vary the velocity and phase of the moving source,
\[
 \delta\widetilde{\vc D}(\vc k)
 =\frac{4\pi d_B}{k^2} e^{-i\vc k\cdot\vc R_{BA}}
 \big[\delta\vc v_{BA}-i(\vc k\cdot\delta\vc R_{BA})\vc v_{BA}\big].
\]
Let $\delta\widetilde S_W$ be Eq.~\eqref{SM:eq:four-source} with
$\widetilde{\vc D}$ replaced by this variation. The variation of the
3PM exchange gives
\begin{equation}
 16\pi G I_{(a)}
 =4\operatorname{Re}\int_{-\infty}^\infty\!dt
 \int_{\vc k}\frac{\widetilde S_W(-\vc k)\,\delta\widetilde S_W(\vc k)}{k^2}.
 \label{SM:eq:four-j-integral}
\end{equation}
The two terms vary the velocity and position, respectively. The
3PM integral is finite, so the integration in Eq.~\eqref{SM:eq:four-j-integral}
extends over all space. Its value is given in Eq.~\eqref{SM:eq:four-current}.

For the other three diagrams we have to exclude the interior of the
matching sphere. In momentum space we implement this restriction by
subtracting the Fourier transform of the ball from that of all space.
This gives
\begin{equation}
 W_\varrho(\vc k)=\int_{s>\varrho} d^3x\,e^{i\vc k\cdot\vc x}
 =(2\pi)^3\delta^{(3)}(\vc k)
 -4\pi\,\frac{\sin(k\varrho)-k\varrho\cos(k\varrho)}{k^3}.
 \label{SM:eq:four-window}
\end{equation}
In particular, the restriction acts at the insertion and leaves the
propagators in Eq.~\eqref{SM:eq:four-source} unchanged.

\topic{The four insertions}
Only (a) changes the orbit. We evaluate (b)--(d) at fixed
separation before integrating over time. In the figure
$L_\varrho=\log(r/\varrho)$ and
$\mathcal I_4=G^4MM_H^2M_L^2v_\infty/b^3$.

\begin{figure}[!htbp]
\centering\small
\axLineKey{worldline}{Worldline}\par\medskip
\begin{tikzpicture}[axpicture]
 \worldpair{a}
 \plainleft
 \node[axdot] at (87,0) {};
 \node[axinsert] at (87,-33) {};
 \node[above right=2pt,text=axRust] at (87,-33) {$j_1$};
 \draw[flow,axRust] (106,7)--node[above=1pt,text=axRust] {$\vc k$} (142,7);
 \node[below=2pt,text=axRust] at (124,0) {$a$};
 \draw[photon] (247,0)--(292,0);
 \draw[axion] (292,0)--(382,0);
 \node[axdot] at (382,0) {};
 \axnewpoint{247}{j_1}
 \axpoint{292}{M_1}{axInk}
 \node[above=3pt] at (269.5,0) {$\gamma$};
 \node[above=3pt,text=axRust] at (337,0) {$a$};
\end{tikzpicture}
\par\smallskip
\(\displaystyle 16\pi G I_{(a)}=
 4\,\operatorname{Re}\!\int dt\int_{\vc k}
 \frac{\widetilde S_W(-\vc k)\,\delta\widetilde S_W(\vc k)}{k^2},
 \qquad \frac{I_{(a)}}{\mathcal I_4}=\frac{3\pi}{2} .\)
\fourrule
\begin{tikzpicture}[axpicture]
 \worldpair{b}
 \plainleft
 \draw[bgfield] (53,33)--(87,0);
 \node[axdot] at (53,33) {};
 \node[text=black] at (73,25) {$h$};
 \node[axinsert] at (87,0) {};
 \draw[flow] (49,25)--node[below left=.8pt] {$\vc k$} (71,3.65);
 \draw[flow,axRust] (142,7)--node[above=1pt,text=axRust] {$\vc p$} (106,7);
 \node[below=2pt,text=axRust] at (124,0) {$a$};
 \draw[photon] (247,0)--(292,0);
 \draw[axion] (292,0)--(382,0);
 \node[axdot] at (382,0) {};
 \axpoint{247}{j_0}{axInk}
 \axnewpoint{292}{M_2}
 \node[above=3pt] at (269.5,0) {$\gamma$};
 \node[above=3pt,text=axRust] at (337,0) {$a$};
\end{tikzpicture}
\par\smallskip
\(\displaystyle 16\pi G L_{(b)}=
 8\int_{s>\varrho}\!d^3x\,h\chi S_W,\qquad
 \frac{L_{(b)}}{\mathcal N_H}=-2L_\varrho-\frac23 .\)
\fourrule
\begin{tikzpicture}[axpicture]
 \worldpair{c}
 \draw[photon] (54,33)--(54,-9);
 \draw[shiftfield] (54,-33)--(54,-9);
 \draw[photon] (54,-9)--(87,0);
 \foreach \yy in {33,-33}\node[axdot] at (54,\yy) {};
 \node[axinsert] at (54,-9) {};
 \node[axdot] at (87,0) {};
 \draw[flow] (96,26)--node[right=1pt] {$\vc k$} (96,7);
 \draw[flow,axRust] (147,7)--node[above=1pt,text=axRust] {$\vc p$} (117,7);
 \draw[flow] (61,-15)--node[below=1.4pt] {$\vc q$} (85,-8.45);
 \node[below=2pt,text=axRust] at (124,0) {$a$};
 \draw[shiftfield] (247,0)--(292,0);
 \draw[photon] (292,0)--(337,0);
 \draw[axion] (337,0)--(382,0);
 \node[axdot] at (382,0) {};
 \axpoint{247}{j_0}{axInk}
 \axnewpoint{292}{V_1}
 \axpoint{337}{M_1}{axInk}
 \node[above=3pt] at (269.5,0) {$\vc s$};
 \node[above=3pt] at (314.5,0) {$\gamma$};
 \node[above=3pt,text=axRust] at (359.5,0) {$a$};
\end{tikzpicture}
\par\smallskip
\(\displaystyle 16\pi G L_{(c)}=
 8\int_{s>\varrho}\!d^3x\,\chi\,\nabla h\cdot\nabla\chi,\qquad
 \frac{L_{(c)}}{\mathcal N_H}=\frac12 .\)
\fourrule
\begin{tikzpicture}[axpicture]
 \worldpair{d}
 \plainleft
 \draw[bgfield] (124,33)--(124,0);
 \node[axdot] at (124,33) {};
 \node[right=2pt,text=black] at (124,19) {$h$};
 \node[axdot] at (87,0) {};
 \node[axinsert] at (124,0) {};
 \draw[flow] (114,27)--node[left=1pt] {$\vc k$} (114,7);
 \draw[flow,axRust] (93,-7)--node[below=1pt,text=axRust] {$\vc q$} (118,-7);
 \draw[flow,axRust] (155,-7)--node[below=1pt,text=axRust] {$\vc p$} (130,-7);
 \draw[photon] (247,0)--(292,0);
 \draw[axion] (292,0)--(382,0);
 \node[axdot] at (382,0) {};
 \axpoint{247}{j_0}{axInk}
 \axpoint{292}{M_1}{axInk}
 \axnewpoint{337}{U_1}
 \node[above=3pt] at (269.5,0) {$\gamma$};
 \node[above=3pt,text=axRust] at (314.5,0) {$a$};
 \node[above=3pt,text=axRust] at (359.5,0) {$a$};
\end{tikzpicture}
\par\smallskip
\(\displaystyle 16\pi G L_{(d)}=
 4\int_{s>\varrho}\!d^3x\,h|\nabla\chi|^2,\qquad
 \frac{L_{(d)}}{\mathcal N_H}=L_\varrho+\frac1{12} .\)
\par\medskip
\caption{Axion exchange at 4PM to quadratic order in the velocities.
The brown vertex marks (a) the change in the current, (b) the correction
to the electric background at the mixing vertex, (c) the conversion of the
gravitational shift into a photon and (d) the correction to the axion
propagator. The thin solid line in (b) and (d) denotes an insertion of the
static field $h=d_H/r_H$ of the heavy black hole. The double line in (c)
denotes the gravitational shift $\vc s$ introduced in Eq.~\eqref{eq:adm}.
In (b)--(d) the momenta are those of Eq.~\eqref{SM:eq:four-mom}.
In (b) $\vc q$ is the sum of the two photon momenta entering $M_2$.
Reflections of (a)--(c) are included. In (a) we vary the relative
orbit. For (b)--(d) the ordering shown is $A=H$, $B=L$ and the
term with $H$ and $L$ interchanged is to be added.}
\label{SM:fig:four}
\end{figure}
Using Eq.~\eqref{SM:eq:four-window} in the last three graphs of
Fig.~\ref{SM:fig:four}, we find for the ordering $d_A^3d_B^2$
\begin{equation}
 \begin{pmatrix}
 16\pi G L_{(b)}\\ 16\pi G L_{(c)}\\ 16\pi G L_{(d)}
 \end{pmatrix}
 =\int_{\vc k}\int_{\vc p}\int_{\vc q}
 W_\varrho(\vc k+\vc p+\vc q)\,
 \widetilde h(\vc k)\widetilde\chi(\vc p)\widetilde\chi(\vc q)
 \begin{pmatrix}
 -8q^2\\ -8\vc k\cdot\vc q\\ -4\vc p\cdot\vc q
 \end{pmatrix}.
 \label{SM:eq:four-mom}
\end{equation}
In the first line $-q^2\widetilde\chi(\vc q)=\widetilde S_W(\vc q)$.
The second line follows after transverse projection of the photon in
Eq.~\eqref{SM:eq:four-B}. The derivatives on the two scalar lines give
the last line. One may symmetrise the first two integrands in
$\vc p,\vc q$ without an additional factor of two. The integrals are
understood as Fourier transforms of the spatial integrals below,
with a common smooth regulator on the Coulomb fields removed at fixed
$\varrho$. For each of these insertions, $I_{(i)}=\int dt\,L_{(i)}$.

\topic{Exterior integrals in position space}
The last three rows of Fig.~\ref{SM:fig:four} follow by Fourier
transforming Eq.~\eqref{SM:eq:four-mom}. In units of $1/(16\pi G)$
they give $-8A_1$, $8A_2$ and $4A_3$, respectively. We put
$P=\pi d^3 B_0^2$ and evaluate
\begin{equation}
 \begin{aligned}
 A_1&=-\int_{s>\varrho}\!d^3x\,h\chi S_W,&
 A_2&=\int_{s>\varrho}\!d^3x\,\chi\,\nabla h\cdot\nabla\chi,&
 A_3&=\int_{s>\varrho}\!d^3x\,h|\nabla\chi|^2 .
 \end{aligned}
 \label{SM:eq:four-A}
\end{equation}
We start with the first integral. The second
integral reduces to a surface term. We can obtain the third from the
first two by integrating by parts.
To display the integrals explicitly put $u=r_A/r$, $w=r_B/r$ and
$\delta=\varrho/r$. The triangle inequality implies
$|1-u|\leq w\leq1+u$. In units of $r$, the squared distance
from the line of centres is $Z$ and the cosine of the angle between
$\nabla r_A$ and $\nabla r_B$ is $c$,
\[
 Z=\frac{[(u+w)^2-1][1-(u-w)^2]}{4},\qquad
 c=\frac{u^2+w^2-1}{2uw},\qquad Q(u,w)=\frac{1}{uw(1+u+w)} .
\]
Choose the azimuth so that the dimensionless height above the
orbital plane is $\sqrt Z\sin\varphi$. Equation~\eqref{SM:eq:chi} gives
$\chi=(d_A d_B v_\perp/r^2)\sqrt Z\sin\varphi\,Q$ and
$d^3x=r^3uw\,du\,dw\,d\varphi$. With $Q_u=\partial_u Q$ and
$Q_w=\partial_w Q$, the azimuthal integration gives
\begin{equation}
 \begin{aligned}
 \frac{A_1}{P}
 &=\int_\delta^\infty\!du\int_{|1-u|}^{1+u}\!dw\,
 \frac{(u+w-1)[1-(u-w)^2]}{4u^4 w^3},\\
 \frac{A_2}{P}
 &=-\int_\delta^\infty\!du\int_{|1-u|}^{1+u}\!dw\,
 \frac{wZQ}{u}\left(\frac{Q}{u}+Q_u+c Q_w\right),\\
 \frac{A_3}{P}
 &=\int_\delta^\infty\!du\int_{|1-u|}^{1+u}\!dw\,w
 \left\{2Q^2+Z\left[2Q\left(\frac{Q_u}{u}+\frac{Q_w}{w}\right)
       +Q_u^2+Q_w^2+2c Q_u Q_w\right]\right\}.
 \end{aligned}
 \label{SM:eq:four-uw}
\end{equation}
Let us consider the first line. At fixed $u$ we first integrate
over $w$. Since the lower limit changes at $u=1$, we have to
split the remaining integral at this point. We get
\begin{equation}
 \left.\frac{A_1}{P}\right|_{\delta<u<1}
 =\frac23 L_\varrho+\frac{17}{36}-\frac23\log2+o(1),
 \qquad
 \left.\frac{A_1}{P}\right|_{u>1}
 =-\frac14+\frac23\log2 .
 \label{SM:eq:four-split}
\end{equation}
Note that the logarithm of the cutoff comes entirely from the first range.
The second range contributes to the finite part and hence has to
be retained in matching.
For $A_2$, since $\nabla h=-d\vc n_A/s^2$, the entire answer comes
from the lower endpoint. Take the polar axis along $\vc W(\vc x_A)$.
There $\chi\to d B_0\cos\theta/2$, giving
\begin{equation}
 A_2=-\frac d2\int d\Omega\int_\varrho^\infty ds\,\partial_s\chi^2
 =\frac{d^3B_0^2}{8}\int d\Omega\,\cos^2\theta+o(P)
 =\frac P6+o(P).
 \label{SM:eq:four-A2}
\end{equation}
The surface term in the integral of $\nabla\cdot(h\chi\nabla\chi)$
vanishes as $\delta\to0$, since the leading dipole has no radial
derivative. Thus $A_3=A_1-A_2+o(P)$ and
\begin{equation}
 \frac{A_1}{P}=\frac23 L_\varrho+\frac29,\qquad
 \frac{A_2}{P}=\frac16,\qquad
 \frac{A_3}{P}=\frac23 L_\varrho+\frac1{18},
 \label{SM:eq:four-values}
\end{equation}
up to terms vanishing in the overlap. Using $16\pi G{\cal N}_A=8P/3$
we find
\begin{equation}
 \begin{aligned}
 \frac{L_{(b)}}{{\cal N}_A}&=-2L_\varrho-\tfrac23,\quad
 \frac{L_{(c)}}{{\cal N}_A}=\tfrac12,\quad
 \frac{L_{(d)}}{{\cal N}_A}=L_\varrho+\tfrac1{12},\\
 L_{\rm out}^{(4)}&=-{\cal N}_A\left(L_\varrho+\tfrac1{12}\right).
 \end{aligned}
 \label{SM:eq:four-outer}
\end{equation}
This is the result in the spherical
cutoff prescription. In Sec.~\ref{SM:sec:four-families} we show
how the same sum follows in dimensional regularisation after matching. Since
$|\nabla\chi|\sim1/s$ near $A$, the extra factor $d/s$ at 4PM
changes the radial measure from $ds$ to $ds/s$. This is the origin
of the logarithm.

\section{Matching the magnetic dipole}
\label{SM:sec:four-match}
\begin{figure}[!htb]
\centering
\raisebox{7pt}{%
\begin{tikzpicture}[x=1pt,y=1pt,font=\small,>=latex,
  every node/.style={inner sep=1.2pt},line cap=round,line join=round]
 \node[anchor=west,font=\small\bfseries] at (0,54) {(a)};
 \begin{scope}[shift={(52,2)}]
  \fill[axRust!3] (0,0) circle (36pt);
  \fill[axRust!12,even odd rule] (0,0) circle (46pt) (0,0) circle (26pt);
  \draw[axRust!45,line width=.4pt] (0,0) circle (26pt) (0,0) circle (46pt);
  \draw[axRust,dash pattern=on 2.8pt off 2pt,line width=.85pt] (0,0) circle (36pt);
  \draw[axInk!60,line width=.45pt] (0,0)--(139,0);
  \draw[axInk!60,line width=.45pt] (0,-6)--(0,-59) (139,-6)--(139,-59);
  \draw[axInk,<->,line width=.6pt] (0,-55)--(139,-55)
    node[midway,fill=white,text=black,inner sep=2.5pt] {$r$};
  \draw[axRust,->,line width=.68pt] (0,0)--(113:36)
    node[pos=.45,left=2pt,text=black] {$\varrho$};
  \fill[axRust] (0,0) circle (2.4pt);
  \node[below right=2.2pt] at (0,0) {$A$};
  \fill[axInk] (139,0) circle (2.25pt);
  \node[above=3pt] at (139,0) {$B$};
  \draw[axRust,line width=.65pt] (14,12)--(50,38)--(63,38);
  \fill[axRust] (14,12) circle (1.65pt);
  \node[anchor=west,text=axRust] at (65,38) {Inner dipole};
  \node[anchor=west] at (65,23) {$s<\varrho$};
  \draw[axInk,line width=.65pt] (48,-12)--(58,-21)--(63,-21);
  \fill[axInk] (48,-12) circle (1.65pt);
  \node[anchor=west,text=axInk] at (65,-21) {Exterior field};
  \node[anchor=west] at (65,-36) {$s>\varrho$};
 \end{scope}
\end{tikzpicture}}%
\hspace{11pt}%
\includegraphics[height=127.09836pt]{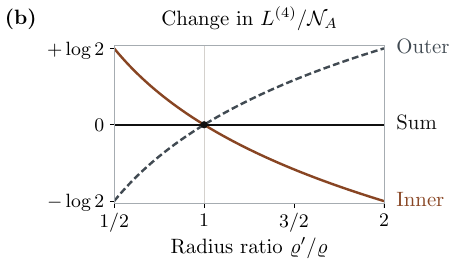}
\caption{(a) Section through the matching sphere, $d_A\ll\varrho\ll\sqrt{d_A r}$.
(b) Moving the sphere within the overlap changes the inner and outer terms
by $-\mathcal N_A\log(\varrho'/\varrho)$ and $+\mathcal N_A\log(\varrho'/\varrho)$,
respectively. The sum of the contributions in Eqs.~\eqref{SM:eq:four-outer} and \eqref{SM:eq:four-inner} is independent of $\varrho$.}
\label{SM:fig:matching}
\end{figure}

The exterior contribution still depends on where we place the
sphere. We now calculate the change in the action inside the same
sphere, keeping the magnetic field on its surface fixed.
The matching radius $\varrho$
lies in the shaded annulus of Fig.~\ref{SM:fig:matching}. Outside we expand
in $d/s$. Inside we retain the full $d/s$ dependence and treat the companion's
field as uniform. Matching in the overlap fixes the dipole response
in the worldline action~\cite{GoldbergerRothstein,PMEFT}.

With $s=r_A$ and $H=1+d/s$, let $m=\mathcal B_\lambda$ be the radial
potential in Eq.~\eqref{SM:eq:dipole} at $\laa=\lambda$. Integrating the
extremal action over the angles gives
\begin{equation}
 \begin{aligned}
 16\pi G L_{s<\varrho}=\frac{4\pi}{3}\int_0^\varrho ds\,\bigg[
 &s^2(s+d)^2\Omega'^2-4d m\Omega'
 -2m'^2-\frac{4m^2}{s^2}\\
 &-\frac{4\lambda d\,m\alpha_1}{(s+d)^2}
 -\frac{s^2\alpha_1'^2+2\alpha_1^2}{2H^2}\bigg].
 \end{aligned}
 \label{SM:eq:four-radial-action}
\end{equation}
Here the primes denote $s$ derivatives. The spin of the black hole is
the integration constant in the equation for $\Omega$. Setting it to zero,
we have
$s^2(s+d)^2\Omega'=2d m$. Eliminating $\Omega'$ in the magnetic
equation gives
\begin{equation}
 \mathcal B_\lambda''-
 \left[\frac2{s^2}+\frac{2d^2}{s^2(s+d)^2}\right]\mathcal B_\lambda
 =\frac{\lambda d\,\alpha_1}{(s+d)^2}.
 \label{SM:eq:four-mag}
\end{equation}
To compare the two theories we must fix the same boundary value
of the magnetic potential, since it is the companion which supplies
the applied field.
We impose $\mathcal B_\lambda(\varrho)=B_0\varrho^2/2$ with no applied
axion gradient. For $\lambda=1$, Eq.~\eqref{SM:eq:dipole} gives
$\mathcal B_1=B_0s^2/2$ and $\alpha_1=-dB_0$. For $\lambda=0$, set
$x=s/d$ and $X_\varrho=\varrho/d$. The regular solution is
$\mathcal B_0(s)=\mathcal B_0(\varrho)F(x)/F(X_\varrho)$, with
\begin{equation}
 F(x)=\frac{\Gamma(p_*)\Gamma(p_*+3)}{2\Gamma(2p_*)}
 \frac{x^{p_*}}{1+x}\,{}_2F_1(p_*-3,p_*;2p_*;-x).
 \label{SM:eq:four-F}
\end{equation}
The other solution behaves as $x^{1-p_*}$ at the centre. The
normalisation in Eq.~\eqref{SM:eq:four-F} gives $F(x)\sim x^2$ at
large $x$.

\topic{The static limit in pure EMD}
We have chosen the solution regular at the centre. Let us check
whether we obtain the same solution by approaching extremality
from a nonextremal black hole. We first set the frequency to zero
at $\Delta>0$. Putting $x=R/d$, $\delta=\Delta/d$,
we denote the magnetic potential by $m$. Eliminating $\Omega'$ for a
nonspinning black hole in pure EMD gives
\[
 \big[(1-\delta/x)m'\big]'=
 \frac{2m}{x^2}\left[1+\frac{1+\delta}{(1+x)^2}\right],
 \qquad \left.\frac{xm'}{m}\right|_{x=\delta}
 =2+\frac{2}{1+\delta}.
\]
A positive horizon value gives a positive increasing solution, as
follows by integrating once. Put $h=xm'/m-2$ locally.
Then
\[
 xh'=\frac{2(1+\delta)}{(1+x)^2(1-\delta/x)}
       -\left(3+\frac{\delta}{x-\delta}\right)h-h^2 .
\]
For $x>\delta$ the right-hand side is positive at $h=0$ and negative
at $h=2$. Thus $2\le xm'/m\le4$ throughout the exterior. On compact
intervals of $x>0$ the equation also bounds the derivative of $h$
uniformly as $\delta\to0^+$. Every limiting solution obeys the same
bounds. An admixture of $x^{1-p_*}$ would give $xm'/m\to1-p_*<0$
at the origin. The limiting logarithmic derivative is therefore
that of Eq.~\eqref{SM:eq:four-F}.

It remains to check the finite part of the surface action. Convergence
at fixed radius alone does not suffice, since we have to evaluate this
term at the outer end of the inner solution. With $Z=x^3h/4$ and
$A=(1+\delta)/2$ the exact equation is
\[
 xZ'=\frac{Ax^3}{(1+x)^2(1-\delta/x)}
        -\frac{\delta Z}{x-\delta}-\frac{4Z^2}{x^3}.
\]
For $x\ge1$ and $0<\delta<1/2$, positivity first gives $Z=O(x)$
uniformly. Substitution gives $Z=Ax+O(1+\log x)$ and then
$[Z-A(x-2\log x)]'=O((1+\log x)/x^2)$. The latter bound is
integrable uniformly at infinity. Hence the subtracted constant tends
to $K_*$ below. This establishes the static limit in the specified
radial coordinate. We now turn to nonzero frequency.

\topic{Frequency and extremality limits}
We now check that these two limits commute for the linear dipole
response. Let $\delta g_{t\varphi}=h_0\sin^2\theta$,
$\delta g_{R\varphi}=h_1\sin^2\theta$,
$\delta\mathcal A_\varphi=\mathcal B\sin^2\theta$ and $a=\alpha_1\cos\theta$
depend on $t$ and $R$. Linearising the field equations of
Eq.~\eqref{eq:action} about the nonextremal solution, the $(t\varphi)$ and
$(R\varphi)$ Einstein equations give
$\partial_R(\Psi-2Q\mathcal B)=\partial_t(\Psi-2Q\mathcal B)=0$, where
$\Psi=C_R(h_0'-\dot h_1)-C_R'h_0$. For a nonspinning black hole we therefore have
$\Psi=2Q\mathcal B$ at any frequency. For a mode $e^{-i\omega t}$ the
remaining equations are
\[
\begin{aligned}
 \Big[\Big(1-\frac{\Delta}{R}\Big)\mathcal B'\Big]'
 +\frac{\omega^2(R+d)^2}{R(R-\Delta)}\,\mathcal B
 &=\frac{2\mathcal B}{R^2}+\frac{2Q^2\mathcal B}{C_R^2}
   +\frac{\laa Q\,\alpha_1}{(R+d)^2},\\
 \Big[\frac{R(R-\Delta)}{H^2}\,\alpha_1'\Big]'
 +\frac{\omega^2R^3}{R-\Delta}\,\alpha_1
 &=\frac{2\alpha_1}{H^2}+\frac{4\laa Q\,\mathcal B}{(R+d)^2}.
\end{aligned}
\]
At $\omega=0$ they reduce to Eq.~\eqref{SM:eq:dipole}. At $\Delta=0$ the
solutions near the centre are powers, $\mathcal B\propto R^s$, with
\[
 s=\tfrac12\pm\tfrac12\sqrt{17-4\omega^2d^2}\quad(\laa=0),\qquad
 s=\tfrac12\pm\tfrac12\sqrt{25-4\omega^2d^2},\ \
   \tfrac12\pm\tfrac12\sqrt{9-4\omega^2d^2}\quad(\laa=1).
\]
The exponents are real for $\omega d<3/2$. Hence the solutions do not oscillate near the extremal centre, and the solutions regular there are analytic in
$\omega^2$. For $\Delta>0$ and $\laa=0$ the solution ingoing at the horizon
contains the singular power only with weight
$(\Delta/R)^{\sqrt{17-4\omega^2d^2}}$ at fixed $R$. Integrating the equations
numerically for $\omega d\le0.2$, we find at $R=3d$ that the ingoing solutions
differ from the regular ones by terms of order $\Delta/d$, and that the regular
solutions differ from the static ones by terms of order $(\omega d)^2$, both
for $\laa=0$ and for $\laa=1$. The response is therefore continuous at
$\omega=\Delta=0$, and the two limits commute. In the scattering problem
$\omega d_A\sim d_A\rho/b\ll1$. This concerns the linear response of a single
centre. The bounds on the full multicentre solution remain separate
conditions.

\topic{The surface action}
We can now evaluate the action without integrating the full radial
solution. Using the equations of motion and integrating the quadratic
action by parts, we are left with the magnetic
surface term $-8\pi\mathcal B_\lambda\mathcal B_\lambda'/3$
in $16\pi G L$. The factor $8\pi/3$ comes from the angular
integral of $\sin^2\theta$. The scalar surface term vanishes
since $\alpha_1'=0$, and the momentum conjugate to $\Omega$
vanishes for a nonspinning black hole. At the common boundary value the change
on switching on the axion is therefore
\begin{equation}
 \frac{\Delta L_{s<\varrho}}{{\cal N}_A}
 =\frac{X_\varrho^4}{4}\left[
 \frac{F'(X_\varrho)}{F(X_\varrho)}-\frac{2}{X_\varrho}\right],
 \label{SM:eq:four-surface}
\end{equation}
where $F'$ denotes $dF/dx$. We can equivalently express the difference
of the two radial derivatives in terms of the axion source. For this
purpose, we multiply the magnetic equation in each theory by the
solution in the other and subtract. Using Eq.~\eqref{SM:eq:four-mag},
we then get
\[
 (\mathcal B_1\mathcal B_0'-\mathcal B_0\mathcal B_1')'
 =-\frac{d\,\mathcal B_0\alpha_1}{(s+d)^2}.
\]
The Wronskian vanishes at the centre. Its value on the
sphere gives an equivalent expression for the change in the
action,
\begin{equation}
 \frac{\Delta L_{s<\varrho}}{{\cal N}_A}
 =\frac{X_\varrho^2}{2F(X_\varrho)}
 \int_0^{X_\varrho}\frac{F(x)}{(1+x)^2}\,dx .
 \label{SM:eq:four-wronskian}
\end{equation}
The leading term $X_\varrho/2$ is already included in the
3PM exchange. Indeed it is the integral of $2|\nabla\chi|^2$
inside the sphere divided by $16\pi G{\cal N}_A$
[Eq.~\eqref{SM:eq:smallball}]. Subtracting this common contribution once, we get the part of the inner action required at 4PM,
\begin{equation}
 \begin{aligned}
 \frac{L_{\rm in}^{(4)}}{{\cal N}_A}&=-\log X_\varrho+K_*,\\
 K_*&=\frac12\int_0^\infty\!
 \frac{F(x)-x^2+1}{(1+x)^2}\,dx .
 \end{aligned}
 \label{SM:eq:four-inner}
\end{equation}
Corrections due to the common boundary value and spatial
variation of the applied field are suppressed by $d/\varrho$
and $\varrho^2/(dr)$, respectively. For instance, taking
$\varrho=d^{2/3}r^{1/3}$ makes both of order $(d/r)^{1/3}$.

Using $x^2F''-2F=2F/(1+x)^2$, we find a primitive for the integrand of $K_*$,
\begin{equation}
 \frac{x^2F'-2xF}{4}-\frac x2+\log(1+x).
 \label{SM:eq:four-primitive}
\end{equation}
The lower endpoint gives zero. At the upper endpoint the leading
growing solution cancels between the two terms containing $F$.
Hence, to obtain the constant we need the subleading terms in the
large-distance expansion,
\begin{equation}
 F(x)=x^2-1+\frac{\tfrac43\log x+c_F}{x}+o(x^{-1}),\qquad
 c_F=1+\tfrac43\bigl(\tfrac{11}{6}-2C_*\bigr).
 \label{SM:eq:four-Fasym}
\end{equation}
Writing $F=x^2 I(1/x)/(1+1/x)$, the Euler
integral for Eq.~\eqref{SM:eq:four-F} gives
\begin{equation}
 \frac{I'''(u)}8=\int_0^1
 \frac{t^{p_*-1}(1-t)^{p_*-1}}{(t+u)^{p_*}}\,dt
 =-\log u-2C_*+o(1).
 \label{SM:eq:four-euler}
\end{equation}
Write $(1-t)^{p_*-1}=[(1-t)^{p_*-1}-1]+1$.
The difference gives $-C_*$ as $u\to0$. For the remaining
integral the substitution $w=t/(t+u)$ gives $-\log u-C_*$
to the same accuracy. Integrating three times with
$I(0)=I'(0)=1$, $I''(0)=-2$ gives
Eq.~\eqref{SM:eq:four-Fasym}. Hence
$K_*=1/3-3c_F/4=2C_*-9/4=-c_4-\tfrac{19}{12}$.
The two logarithms in Eqs.~\eqref{SM:eq:four-outer}
and~\eqref{SM:eq:four-inner} now combine into $-\log(r/d_A)$.
Adding the contribution from the other centre, we obtain
\begin{equation}
 \Delta L_a^{(4)}
 =-\sum_{A=H,L}{\cal N}_A
 \left(\log\frac r{d_A}+\frac73-2C_*\right).
 \label{SM:eq:four-direct}
\end{equation}
\topic{Cancellation in the action}
We can compare Eqs.~\eqref{SM:eq:four-emd-result} and~\eqref{SM:eq:four-direct}
at each centre without evaluating $c_F$.
Indeed the regular dipoles in the two calculations are related by
\[
 \frac{U_-(\xi_A x)}{\xi_A^2}
 =xF'(x)-\left(1+\frac{1}{1+x}\right)F(x).
\]
The right-hand side satisfies Eq.~\eqref{SM:eq:four-radial} by
virtue of the equation for $F$. It is regular at the centre and
has leading term $x^2$ at infinity.
Using Eq.~\eqref{SM:eq:four-Fasym} in this relation, we get
\[
 \frac{U_-(\xi_A x)}{\xi_A^2}
 =x^2-x+2+\frac{1}{x}
 \left(\frac43-\frac83\log x-2c_F\right)+o(x^{-1}).
\]
Substituting in Eq.~\eqref{SM:eq:four-modes} and adding the higher
multipoles in Eq.~\eqref{SM:eq:four-higher}, we obtain the first
line below. The remaining two follow from Eqs.~\eqref{SM:eq:four-outer}
and~\eqref{SM:eq:four-inner}. In units of $\mathcal N_A$, the contributions
at centre $A$ are
\[
 \begin{array}{l@{\qquad}r@{\qquad}l}
   &\text{Logarithmic term}&\text{Finite term}\\[2pt]\hline
 \rule{0pt}{2.9ex}\text{Pure EMD}
    &\log(r/d_A)&-\tfrac14+\tfrac34 c_F\\[2pt]
 \text{Axion, }s>\varrho
    &-\log(r/\varrho)&-\tfrac1{12}\\[2pt]
 \text{Axion, }s<\varrho
    &-\log(\varrho/d_A)&\phantom{-}\tfrac13-\tfrac34 c_F
 \end{array}
\]
The dependence on the matching radius drops out between the two
axion terms. The remaining logarithm cancels the one in pure EMD.
For the finite part it is essential that we use the same regular
dipole of a nonspinning black hole in both calculations. Hence, at
fixed $\vc r$ and $\vc v$, we find
\[
 \delta L_{\rm EMD}^{(4)}+\Delta L_a^{(4)}=0
 \qquad\text{at }O(v^2).
\]
There is also a contribution of order $G^4$ from varying the cubic
interaction along the first-order orbit. Equations~\eqref{SM:eq:proof-L}
and~\eqref{SM:eq:La} give $\delta L_{\rm EMD}^{(3)}+\Delta L_a^{(3)}=0$
as a function of $\vc r$ and $\vc v$. Its first variation therefore
vanishes for any change in the trajectory. This accounts for
Fig.~\ref{SM:fig:four}(a) and its EMD counterpart without using the
deflection angle.

\section{The 4PM scattering angle in the low-velocity limit}
\label{SM:sec:angle}
We have already seen that the two contributions cancel in the action.
To obtain their separate values in the scattering angle we now
integrate along the orbit.
The direct interaction in Eq.~\eqref{SM:eq:four-direct} is already
of fourth order in Newton's constant. Hence we evaluate it on the
straight orbit, $r=bf$ and $v_\perp=v_\infty/f$, where $T=v_\infty t/b$ and $f=\sqrt{1+T^2}$. Put $X_A=M_A/M$.
The result for the axion is
\begin{equation}
 I_{a,\mathrm{dir}}^{(4)}
 =-\frac{16}{3}\mathcal I_4\sum_A X_A
 \int_{-\infty}^{\infty}\frac{dT}{(1+T^2)^3}
 \left[\log\frac{b}{d_A}+\frac12\log(1+T^2)
       +\frac73-2C_*\right].
 \label{SM:eq:four-direct-orbit}
\end{equation}
We can obtain the integral containing the logarithm by differentiating
the one without it. For this purpose we use
$J(n)=\int_{-\infty}^\infty dT\,(1+T^2)^{-n}
=\sqrt\pi\,\Gamma(n-1/2)/\Gamma(n)$ for $n>1/2$. Evaluating the integral and its first derivative at $n=3$, we get
\begin{equation}
 \int_{-\infty}^\infty\frac{dT}{f^6}=J(3)=\frac{3\pi}{8},\qquad
 \int_{-\infty}^\infty\frac{\log f}{f^6}\,dT
 =-\frac12 J'(3)=\frac{3\pi}{8}\left(\log2-\frac7{12}\right).
 \label{SM:eq:four-moments}
\end{equation}
Since $d_A=2GM_A$, the $\log2$ in the second integral cancels
that in $\log(b/d_A)$. Thus
$I_{a,\mathrm{dir}}^{(4)}=-2\pi\mathcal I_4(\ell_b+7/4-2C_*)$.
The EMD term in Eq.~\eqref{SM:eq:four-emd-result} gives its negative.

\topic{Change of the orbit}
At this order we must also vary the 3PM interaction along the
first-order orbit of Eq.~\eqref{eq:pairs}. For the axion this is
Fig.~\ref{SM:fig:four}(a). Since
$\delta L_{\rm EMD}^{(3)}=-\Delta L_a^{(3)}$ for any $\vc r$ and
$\vc v$, the same variation in pure EMD gives the opposite result.
We get
\begin{equation}
 I_{(a)}=\frac{3\pi}{2}\,\mathcal I_4,\qquad
 I_{\rm EMD,it}^{(4)}=-\frac{3\pi}{2}\,\mathcal I_4 .
 \label{SM:eq:four-current}
\end{equation}
The second value gives the last term in Eq.~\eqref{SM:eq:four-theta-emd}.
These terms account for the iteration of the 3PM interaction on the
1PM orbit. A further iteration would count them twice. The ancillary
script \texttt{checks\_supplemental.py} evaluates both orbit integrals.

\topic{Scattering angle}
In units of $2\pi\mathcal I_4$ the two
contributions to the radial action are
\[
\begin{array}{l@{\qquad}c@{\qquad}c}
 \text{4PM action} & \text{Pure EMD}
                  & \text{Change on including the axion}\\[2pt]\hline
 \rule{0pt}{2.7ex}\text{Direct} & \ell_b+7/4-2C_* & -\ell_b-7/4+2C_*\\
 \text{Iteration} & -3/4 & 3/4\\[2pt]\hline
 \rule{0pt}{2.7ex}\text{Total} & \ell_b+1-2C_* & -\ell_b-1+2C_*
\end{array}
\]
The direct terms cancel before the correction to the trajectory is
included. At fixed energy $-\partial_J=-(\mu v_\infty)^{-1}\partial_b$.
Using $\mathcal I_4\propto b^{-3}$ and $b\,\partial_b\ell_b=1$, we find
\begin{equation}
 \begin{aligned}
 \Delta I_a^{(4)}&=-2\pi{\cal I}_4(\ell_b+1-2C_*),\\
 \Delta\Theta_a^{(4)}&=-6\pi\nu z^4(\ell_b+c_4),\\
 c_4&=\tfrac23-2\gamma_E-2\psi(p_*).
 \end{aligned}
 \label{SM:eq:four-angle}
\end{equation}
Differentiating $\ell_b$
changes $1$ in the action to $2/3$ in the angle. Adding the pure
EMD result~\eqref{SM:eq:four-theta-emd} gives $\Theta_{\rm EMDA}^{(4)}=0$ in the low-velocity limit,
as in Eq.~\eqref{eq:shiraishi}. The logarithm
and the constant cancel separately at any mass ratio. Neither calculation uses Eq.~\eqref{eq:shiraishi}.

\section{Axion exchange at 4PM for arbitrary velocities}
\label{SM:sec:four-families}
We derive the fourth-order term in Eq.~\eqref{eq:four-boost} of the main text for $\eta_H=\eta_L=\laa=1$.
The four diagrams are again those of Fig.~\ref{SM:fig:four}.
We have already computed their sum in the low-velocity limit. To separate
out the additional velocity dependence, we first divide each
contribution by the integrated dipole strength in
Eq.~\eqref{SM:eq:four-boost-norm}. We then subtract the value of this ratio at threshold, $\rho\to0$. Adding the four differences $\delta_i$ gives
$\mathcal F(\rho)$.
The comparison with pure EMD in Eq.~\eqref{SM:eq:four-angle} is restricted to the low-velocity limit, which is the regime of the moduli space metric. At finite velocity the result of this section is the contribution of the axion alone.

For the ordering $d_A^3d_B^2$ write
$u=u_A$, $v=u_B$ and $Q^2=-q^2>0$, with $q\cdot u=q\cdot v=0$.
Here $n=D-1=3-2\varepsilon$ denotes the spatial dimension
and $\hat\delta(x)=2\pi\delta(x)$.
The momenta $(\ell_1,\ell_2,\ell_3)=(k,\ell,w)$ are
constrained by $(u_1,u_2,u_3)=(u,v,u)$, respectively. With these constraints we write the three-loop integrals in the form
\begin{equation}
 {\cal J}_{m,\bm a}[N]=
 \mu_{\rm R}^{6\varepsilon}
 \int\!\prod_{i=1}^3
 \left[\frac{d^D\ell_i}{(2\pi)^D}\,
       \hat\delta(\ell_i\cdot u_i)\right]
 \frac{N(\ell_i,q)}
      {(v\cdot w)^m\prod_{j=1}^7 D_j^{a_j}}.
 \label{SM:eq:cut-family}
\end{equation}
Here $\mu_{\rm R}$ is the regularisation scale. We use $\varepsilon$
for the dimensional regulator, distinct from the nonextremality parameter $\Delta$ of Eq.~\eqref{SM:eq:dipole}. A zero index removes a line.
The double pole for $m=2$ is the finite part
$-\partial_x{\rm PV}(1/x)$ at $x=v\cdot w$. It comes from solving
the equation for the first variation of the orbit. Put $W=\ell+w$,
$P=k+W$ and $D_j=-p_j^2-i0$, with
\begin{equation}
 (p_1,\ldots,p_7)=(w,k,\ell,k+w-q,\ell+q,W,P).
 \label{SM:eq:cut-lines}
\end{equation}
At 3PM only the axion propagator could go on shell. At 4PM we
have to examine the two lines on either side of the insertion.
Only $W$ and $P$ can carry radiation. Since $u\cdot k=0$, they have
the same energy in the rest frame of $A$. For the conservative angle
we use the Feynman prescription and take the real part after multiplying
the propagators~\cite{Dlapa4PM,Bern4PMTail,DlapaTail}.
With $X=-W^2$ and $Y=-P^2$ we get, on separating the real and imaginary parts of each propagator,
\[
 \operatorname{Re}\frac1{(X-i0)(Y-i0)}
 ={\rm PV}\frac1X\,{\rm PV}\frac1Y-\pi^2\delta(X)\delta(Y).
\]
At fixed nonzero common energy the product of the two retarded
kernels is the Feynman product or its complex conjugate, according
to the sign of that energy. Averaging with the advanced product
thus keeps the double cut. Taking a principal value on each line
would omit it. It is present in (a), (c) and (d), whereas (b) has only one radiation propagator. In (a) we use the symmetric Green function for the orbit,
as specified below Eq.~\eqref{SM:eq:cut-family}. The full retarded impulse
also requires radiation reaction~\cite{DlapaRR,Dlapa4PM}.

Write $E(U,V,p,l)=\varepsilon_{\mu\nu\alpha\beta}
U^\mu V^\nu p^\alpha l^\beta$. All four numerators contain the
second conversion vertex $E'=E(u,v,k+w-q,\ell+q)$. Before continuing
the integral we contract the pair by the rule
\[
 E(X_1,X_2,X_3,X_4)\,E(Y_1,Y_2,Y_3,Y_4)
 =-\det\!\big[X_i\cdot Y_j\big]_{i,j=1}^{4}.
\]
The minus sign follows from the signature. We use this determinant
as the definition in $D=4-2\varepsilon$. All scalar products of
$k,\ell,w,u,v,q$ are taken in $D$ dimensions with the stated cuts
and fixed external invariants. No four-dimensional Gram relation
is imposed on the loop momenta. Terms proportional to $D-4$ are retained until the poles are subtracted, since they can multiply a
pole and contribute to the finite part.
The first vertex
depends on where the extra field is inserted,
\begin{equation}
\renewcommand{\arraystretch}{1.18}
\begin{array}{c@{\quad}c@{\quad}c@{\qquad}l}
 \text{Graph} &m& (a_1,\ldots,a_7)& N/E'\\ \hline
 (a)&2&(1,1,0,1,1,1,1)&E(u,V_a,k,W)\\
 (b)&0&(1,1,1,1,1,0,1)&-E(u,v,k+w,\ell)\\
 (c)&0&(1,1,1,1,1,1,1)&E(u,V_c,k,W)\\
 (d)&0&(1,1,1,1,1,1,1)&
 [(u\cdot W)(u\cdot P)-W\cdot P]\,E(u,v,w,\ell)
\end{array}
\label{SM:eq:cut-graphs}
\end{equation}
For the current and the mixed photon insertion, respectively, we have
\begin{equation}
 \begin{aligned}
 f&=\sigma(\sigma-1)w-(v\cdot w)[(2\sigma-1)u-\sigma^2v],\\
 V_a&=(W\cdot f)v-(v\cdot w)f,\qquad
 T(U,V,p)=(U\cdot p)V-(U\cdot V)p,\\
 V_c&=2\!\!\sum_{(U,V,p)}\![(W\cdot U)T(U,V,p)-U(W\cdot T(U,V,p))].
 \end{aligned}
 \label{SM:eq:cut-currents}
\end{equation}
The sum runs over $(u,v,\ell)$ and $(v,u,w)$. Both currents are
transverse to $W$. The other assignment of the momenta in (a) contracts the magnetic
field of a perturbed charge with its own radial electric field.
In its rest frame the magnetic field has no radial component to
first order in the displacement. This contribution therefore vanishes.

Denote the four rows of Eq.~\eqref{SM:eq:cut-graphs} by $\mathcal J_i$.
In four dimensions the exterior action, with the short-distance
subtraction understood, is normalised as
\begin{equation}
 I_{(i),A}=\frac{4(4\pi)^5d_A^3d_B^2}{16\pi G\,\rho}
 \int\!\frac{d^2\vc q}{(2\pi)^2}\,
 e^{i\vc q\cdot\vc b}\operatorname{Re}{\cal J}_i .
 \label{SM:eq:cut-normalisation}
\end{equation}
The factor $1/\rho$ is the Jacobian of the change of variables in Sec.~\ref{SM:sec:loop}.
The reflected insertions and the factor $1/2$ in (d) are included.
Interchanging $A$ and $B$ gives the other mass ordering.

Let us illustrate the reduction for the recoil graph. We first
remove the double pole coming from the change in the orbit.
For (a) let $x=w_z$ in the rest frame of $A$, with the $z$ axis along
the motion of $B$. Write $G_a$ for the product of the six inverse
quadratic denominators in this row and $N_a$ for its numerator.
Since $v\cdot w=-\rho x$, an integration by parts on the cut gives
\begin{equation}
 \begin{aligned}
 \int dx\,{\rm Pf}\frac{1}{(v\cdot w)^2}\,G_a N_a
 &=\frac{1}{\rho^2}\int dx\,{\rm PV}\frac1x\,G_a
 \left[\partial_x N_a-2N_a\!
 \sum_{j=1,4,6,7}\frac{p_{j,z}}{D_j}\right].
 \end{aligned}
 \label{SM:eq:recoil-cut-ibp}
\end{equation}
The derivative is at fixed $k,\ell$ and $\vc w_\perp$.
No derivative of a worldline delta function occurs. The double pole
has been traded for a simple pole and squared quadratic propagators.

For (c) and (d) we can simplify the numerators before using the
integration-by-parts (IBP) identities. We rewrite scalar products in
terms of the denominators already present in the graph.
Put $s=u\cdot\ell$ and $r=v\cdot w$ only in the following identities.
Antisymmetry allows us to drop any component of $V_c$ parallel to
$u$ or $W$ in the first vertex. Using $2W\cdot w=D_3-D_1-D_6$
and $P-W=k$, we obtain
\begin{equation}
 \begin{aligned}
 \tfrac12 E(u,V_c,k,W)
 &=\left[s(s-r)+\tfrac{\sigma}{2}(D_3-D_1-D_6)\right]E(u,v,k,W)\\
 &\quad+\sigma(r-s)E(u,\ell,k,W),\\
 (u\cdot W)(u\cdot P)-W\cdot P
 &=s^2+\tfrac12(D_6+D_7-D_2).
 \end{aligned}
 \label{SM:eq:cd-pinches}
\end{equation}
Each $D_j$ on the right cancels one line of the seven-propagator
graph. In particular the $s^2$ term in (d) retains both propagating
lines. It measures the time dependence of the axion field.

\topic{Cancellation of the matching poles}
In the calculation at small velocities we introduced a sphere about each centre.
Let us see how the dependence on the radius of this sphere is
replaced by a pole in dimensional regularisation. For this purpose
we need the dipole field in the region where the inner and exterior
solutions overlap.
In the rest frame of $A$ the magnetic field due to $B$ on the undeflected orbit is
\begin{equation}
 B_0(\tau)=\frac{d_B\rho b}{(b^2+\rho^2\tau^2)^{3/2}},
 \qquad
 {\cal S}_A\equiv\int d\tau\,{\cal N}_A(\tau)
 =\frac{\pi d_A^3d_B^2\rho}{16G b^3}.
 \label{SM:eq:four-boost-norm}
\end{equation}
The local field is uniform to leading order in $s/b$ at fixed boost.
The frequencies of the applied field are of order $\rho/b$. Our matching
uses the zero-frequency response at $\Delta>0$, followed by
$\Delta\to0^+$ (Secs.~\ref{SM:sec:boundaries} and~\ref{SM:sec:four-match}).
For the linear response the order of these two limits does not matter,
and the solutions regular at the extremal centre are analytic in the
square of the frequency (Sec.~\ref{SM:sec:four-match}). Hence for
$d_A\rho/b\ll1$ the real part of the response approaches this value, with
corrections suppressed by powers of $d_A\rho/b$.
As $\rho\to0$, $\rho\tau/b\to T$ on the rescaled orbit and
$\sum_A{\cal S}_A\to2\pi{\cal I}_4$ at leading order. The two radiation propagators then reduce to the spatial Green functions of
Eq.~\eqref{SM:eq:four-mom} at the order quadratic in velocities.

We give the Laurent expansion of the spatial integrals in
Eq.~\eqref{SM:eq:four-A}. It is useful to specify the continuation,
since a finite term can move between the graphs. We continue the
radial dipole in $n=3-2\varepsilon$ spatial dimensions, with measure
$\mu_{\rm R}^{-2\varepsilon}d^n x$. We keep the applied field fixed
and normalise the Coulomb potential as $h_n=d_A\mu_{\rm R}^{2\varepsilon}s^{2-n}$.
Writing $\theta$ for the angle with the magnetic field, we have near $A$
\begin{equation}
 \nabla_n^2\chi_n=B_0\,\partial_s h_n\cos\theta,\qquad
 \chi_n=\tfrac12 d_A B_0(\mu_{\rm R}s)^{2\varepsilon}\cos\theta
 +\text{terms regular and vanishing at the centre}.
 \label{SM:eq:four-continued-dipole}
\end{equation}
Indeed the angular eigenvalue of $\cos\theta$ is $-(n-1)$.
Put $P_n=3\Omega_{n-1}d_A^3B_0^2/(4n)$, where
$\Omega_{n-1}=2\pi^{n/2}/\Gamma(n/2)$, so that $P_3=P$.
Substituting the leading dipole in the three spatial integrals
and doing the angular integration, we get their singular radial
parts in the same order,
\begin{equation}
 \frac{1}{P_n}\begin{pmatrix}dA_1\\dA_2\\dA_3\end{pmatrix}_{\!\rm sing}
 =\frac{(\mu_{\rm R}s)^{4\varepsilon}}{3}\frac{ds}{s}
 \begin{pmatrix}
 2(n-2)\\ -(n-2)(3-n)\\ n-1+(3-n)^2
 \end{pmatrix}.
 \label{SM:eq:four-shell-eps}
\end{equation}
The radial measure is $s^{n-1}s^{3(2-n)}ds=s^{-1+4\varepsilon}ds$.
We subtract these terms up to $s=r$. The finite remainders are
those of Eq.~\eqref{SM:eq:four-values}. The common radial integral is
\[
 {\cal L}_\varepsilon(R)=
 \mu_{\rm R}^{4\varepsilon}\int_0^R ds\,s^{-1+4\varepsilon}
 =\frac{1}{4\varepsilon}+\log(\mu_{\rm R}R)+O(\varepsilon).
\]
Adding back the integrated subtraction terms gives
\begin{equation}
 \frac{A_1}{P_n}=\frac23{\cal L}_\varepsilon(r)-\frac19,\qquad
 \frac{A_2}{P_n}=0,\qquad
 \frac{A_3}{P_n}=\frac23{\cal L}_\varepsilon(r)-\frac19
 \qquad\text{through }O(\varepsilon^0).
 \label{SM:eq:four-continued-A}
\end{equation}
Note that it would be incorrect to put the spatial dimension
equal to three in the angular integral at the outset. Consider, for
example, the mixed photon diagram.
The second singular term in Eq.~\eqref{SM:eq:four-shell-eps} contributes $-(2\varepsilon/3)/(4\varepsilon)
=-1/6$, which cancels the surface term in Eq.~\eqref{SM:eq:four-A2}.
This accounts for the different finite part of (c) with a spherical
cutoff. The sum of the three singular terms in units of $8P_n/(3\cdot16\pi G)$ has
coefficient $-1+\varepsilon+O(\varepsilon^2)$. It also occurs at
large radius in the inner solution, where the radial integral from
$d_A$ to infinity is $-{\cal L}_\varepsilon(d_A)$ by analytic
continuation. The $O(\varepsilon)$ term gives $-1/4$ there. Adding
the convergent remainder $K_*$ of Eq.~\eqref{SM:eq:four-inner}, we find
\begin{equation}
 \begin{aligned}
 \text{Outside the sphere}\quad&-\frac{1}{4\varepsilon}
 -\log(\mu_{\rm R}r)+\frac16+O(\varepsilon),\\
 \text{Inside the sphere}\quad&\phantom{-}\frac{1}{4\varepsilon}
 +\log(\mu_{\rm R}d_A)+K_*-\frac14+O(\varepsilon).
 \end{aligned}
 \label{SM:eq:four-poles}
\end{equation}
The ultraviolet pole of the exterior integral cancels the infrared
pole of the inner solution at each centre. The sum is
$-\log(r/d_A)+K_*-1/12$, as with a spherical cutoff. The infrared
endpoint here is the large-radius limit of the dipole solution.

\topic{From the cut integrals to the masters}
Dividing by $\mathcal S_A$ removes the boost dependence of the logarithm in the local term. Denoting the finite part by $[\,\cdot\,]_0$, we put
\begin{equation}
 \delta_i(\rho)=\left[\frac{I_{(i),A}}{\mathcal S_A}\right]_0(\rho)
 -\lim_{\rho'\to0}\left[\frac{I_{(i),A}}{\mathcal S_A}\right]_0(\rho').
 \label{SM:eq:sub-graph}
\end{equation}
Here we take the threshold limit only after dividing by
$\mathcal S_A$, since the latter vanishes at threshold. A local term
proportional to the integrated dipole strength therefore drops out of
the difference.

\topic{The surface term in the axion insertion}
We can relate part of diagram (d) to diagram (b) before evaluating
the momentum integrals. Let us first use the spherical cutoff.
Integrating $h|\nabla a_2|^2$ by parts in the exterior and using
the leading axion equation, we get
\begin{equation}
 \left.\frac{I_{(d),A}+I_{(b),A}/2}{\mathcal S_A}\right|_{\rm sphere}
 =-\frac14+
 \frac{1}{16\pi G\mathcal S_A}\operatorname{Re}
 \int_{s>\varrho}d^4x\,h(\partial_t a_2)^2 .
 \label{SM:eq:frequency-identity}
\end{equation}
The constant is the surface contribution
$-4A_2/(16\pi G\mathcal N_A)=-1/4$ in
Eq.~\eqref{SM:eq:four-values}, integrated along the orbit and divided
by $\mathcal S_A$. In the radial continuation of
Eq.~\eqref{SM:eq:four-continued-A} it is zero. Indeed at threshold
Eq.~\eqref{SM:eq:four-outer} gives $1/12-(2/3)/2=-1/4$, whereas the
finite parts in Eq.~\eqref{SM:eq:ibp-action-laurent} give
$-1/6+(1/3)/2=0$. The logarithms cancel in both cases. In dimensional
regularisation the residues also cancel, $1/4+(-1/2)/2=0$.

The frequency integral is locally convergent since the leading
dipole is bounded at the centre. Its normalised value vanishes at
threshold. Thus in either prescription Eq.~\eqref{SM:eq:sub-graph} gives
\[
 \delta_d+\tfrac12\delta_b
 =\frac{1}{16\pi G\mathcal S_A}
  \operatorname{Re}\!\int d^4x\,h(\partial_t a_2)^2 .
\]
We take the real part of the product at fixed frequency, as below Eq.~\eqref{SM:eq:cut-lines}.

\topic{The mixed photon}
For (c) we need to determine which part of the integrand at large
loop momenta is removed by the threshold subtraction. We work in
the rest frame of $A$.
Set $v=(\sigma,\rho\hat{\vc z})$ and
$\ell=(\rho\ell_z,\vc\ell_\perp,\sigma\ell_z)$.
Scale $\vc k,\vc w$ by a common factor $\Lambda$ at fixed $\ell,q$.
Dropping terms parallel to $u$ and $W$ in the first vertex of
Eq.~\eqref{SM:eq:cd-pinches}, its spatial vector can be taken to be
\[
 \frac{\vc V_c}{2\rho}= -\sigma\Lambda^2\vc w^2\hat{\vc z}
 -\Lambda\left\{\sigma\big[(\vc w_\perp\cdot\vc\ell_\perp)
 \hat{\vc z}+w_z\vc\ell_\perp\big]
 +(1+\sigma^2)w_z\ell_z\hat{\vc z}\right\}+O(1).
\]
The second vertex divided by $\rho$ contains only transverse
momenta. The leading power is odd under simultaneous reversal of
$\vc k,\vc w$. At the next power the only extra boost factors
multiply $\ell_z$, including those from expanding $D_6,D_7$.
They integrate to zero since $D_3,D_5$ are even in $\ell_z$.
This argument uses scalar products and holds before expanding in
$\varepsilon$.

For the normalised integrand $C(\sigma)$, including the measure,
the large-momentum projection is thus $\sigma$ times its static
value. We subtract the projection before integrating and evaluate it
separately. The remaining integral is convergent. Hence, we get
\[
 \delta_c=\operatorname{Re}\!\int [C(\sigma)-\sigma C(1)]
                 +\frac{\sigma-1}{2}.
\]
Indeed the static value of the projection integrates to $1/2$ both in the
spherical prescription, by Eq.~\eqref{SM:eq:four-outer}, and in the momentum integral before matching, by Eq.~(9) of the ancillary note.
Adding back $\sigma/2$ and subtracting $1/2$ accounts for the last
term. Replacing that projection by zero would alter the velocity
dependence. The zero in the radial prescription refers only to the entry at threshold after matching in Eq.~\eqref{SM:eq:ibp-action-laurent}.

\topic{Conversion between prescriptions}
We now compare the finite parts obtained with the two prescriptions.
For the subtraction used above to be useful, the change in the
normalised local term must be independent of the relative velocity.
For (b) and (d) the logarithmic term contains the uniform magnetic field twice. In the rest frame of $A$ the leading source is
proportional to $\vc n_A\cdot\vc B_0$. The angular average
$\langle n_A^i n_A^j\rangle=\delta^{ij}/n$ leaves only $B_0^2$.
Equivalently, with the vertex defined through the Gram determinant, the spatial magnetic two-form enters through $F_{ij}F_{ij}/2$, equal to $B_0^2$ in
three dimensions. The angular factors, including their
$O(\varepsilon)$ parts, depend only on $n$. Terms containing a
derivative of the applied field are integrable at the centre.
The variation of the 3PM integral in the recoil graph is also finite. Thus the change in the local term, after restoring the projection subtracted in (c), is proportional to $d_A^3\int d\tau\, B_0^2/G$. Division by
$\mathcal S_A$ makes it boost independent. We use the momentum
integrals for the differences and the radial prescription for the constants at threshold.

With the same logarithm from the orbit integral, the finite parts at threshold change
from Eq.~\eqref{SM:eq:four-outer} to Eq.~\eqref{SM:eq:ibp-action-laurent}
by the following amounts in units of $\mathcal S_A$,
\[
  \underbrace{1}_{\text{(b)}}-
  \underbrace{\tfrac12}_{\text{(c)}}-
  \underbrace{\tfrac14}_{\text{(d)}}-
  \underbrace{\tfrac14}_{\text{inner solution}}=0 .
\]
The sum after matching is unchanged.

\topic{Normalisation of the masters}
We measure momenta in units of $Q$. With $Q=1$, the common normalisation of the three cut integrals is
\begin{equation}
 \frac{e^{(3\gamma_E-\log4)\varepsilon}}{\pi^{5/2}}
 \prod_{i=1}^3\frac{d^n\vc\ell_i}{\pi^{n/2}} .
 \label{SM:eq:unit-measure}
\end{equation}
Each momentum is integrated in the rest frame of its worldline. Let us consider (b) first. The two Coulomb momenta enter the
remaining propagators through their sum. Hence we
perform the Coulomb bubble integral at fixed $K=k+w$. Putting $p=-\ell$,
the indices of $M_{abcd}$ are the powers of the lines $p,K-q,p-q,K-p$.
Restoring $Q$ gives
\begin{equation}
 M_{abcd}=
 \frac{512\pi^2 Q^{2(a+b+c+d)-5}}
 {[4(4\pi e^{-\gamma_E})^3(\mu_{\rm R}/Q)^6]^\varepsilon}
 \operatorname{Re}{\cal J}_{0,(1,1,a,b,c,0,d)}[1].
 \label{SM:eq:electric-masters}
\end{equation}
For (a), (c) and (d) we specify the numerator and the lines omitted
from $\prod_j D_j$ in Table~\ref{SM:tab:acd}. In both cases we differentiate
the column $\vc M$ of master integrals with respect to $x=\rho^2$
and reduce the derivatives by IBP identities~\cite{Tkachov,ChetyrkinTkachov,Laporta}, using operators generated
with \textsc{LiteRed}~\cite{LiteRed}. We now choose an
$\varepsilon$-factorised basis~\cite{HennCanonical,LeeCanonical}.
In this basis we need only the solution at the preceding order
to obtain the derivative at a given order. The two systems take the form
\begin{equation}
 x\frac{d\vc Z}{dx}=\varepsilon\,\mathsf A(x)\vc Z,\qquad
 \vc Z=\mathcal T(x,\varepsilon)\vc M,\qquad
 \partial_\varepsilon\mathsf A=0 .
 \label{SM:eq:canonical-full}
\end{equation}
We order the integrals in each system starting with the lower
sectors. The matrices in the differential equations are then block lower
triangular. Once we solve for the lower sectors, we can use them
as sources in the remaining equations.
For (b) we have eleven masters. For (a), (c) and (d), 35 components
suffice to reconstruct the original 48 integrals. The ancillary file
\texttt{quotient35.json} gives the original system, the retained components and
their embedding. Several masters
are common to both systems. For example, the reflection
\begin{equation}
 (k,\ell,w)\longmapsto(k,-q-\ell,q-k-w)
 \label{SM:eq:cut-reflection}
\end{equation}
interchanges $D_1$ with $D_4$, $D_3$ with $D_5$ and $D_6$ with $D_7$.
The scalar integral with $D_3,D_7$ omitted is therefore $M_{1101}$.

Let us illustrate the change of basis for (b). We first consider the
diagonal blocks, leaving out the sources from the lower sectors.
In the rational blocks we take linear combinations of the masters
so that the homogeneous equations have an overall factor of the
regulator. For the elliptic block the homogeneous solution still
depends on the velocity when we set the regulator to zero.
In particular, the regular solution for $M_{1101}$ is proportional
to the square of the period in Eq.~\eqref{SM:eq:master-period}.
We divide this master by the squared period and use suitably
rescaled derivatives of the resulting function for the other two
components.
In the last component we subtract a multiple of the first to
remove the term independent of the regulator generated on
differentiating the period.

After this change of basis the homogeneous equations have an
overall factor of $\varepsilon$. We still have to account for the
sources from the lower sectors. For instance, we must retain
$M_{0101}$ in the elliptic sector even though it vanishes at
$\varepsilon=0$.

Let us see how we remove a term independent of $\varepsilon$
from the source. The first nine components enter the equations for
the last two in (b). We multiply the latter two by a common function
of $\varepsilon$ to clear the denominators in the source. At order
$\varepsilon^0$ we are left with a single term, proportional to the
third component, in the equation for the eleventh. We add the third
component multiplied by $(6\sigma^2-7)/(32\rho\sigma)$ to the
eleventh, keeping the other components unchanged. The first matrix in \texttt{shifts} in \texttt{S11.m}
has only this nonzero entry. When $x\,d/dx$ acts
on the multiplier, it cancels the source at this order. When it
acts on the third component, we get a term proportional to
$\varepsilon$. This unipotent transformation leaves the diagonal blocks unchanged. We determine its remaining coefficients starting from the highest power of $\varepsilon$
in the source. For (a), (c) and (d) we proceed similarly, keeping
the terms induced by the intermediate blocks.

The ancillary note \texttt{DifferentialEquations.pdf} discusses the common elliptic sector, the $\varepsilon$-factorised form of the two systems, their boundary conditions and their solution. The systems are in \texttt{S11.m} and \texttt{canonical48}, and the IBP reduction coefficients of the graphs are in \texttt{contract35.json}. The scripts \texttt{check\_weights.py}, \texttt{exact\_check.py} and \texttt{verify.py} check the weights, the series and the closed forms.

\begin{figure}[!htb]
\centering
\axLineKey{flow}{Transfer $q$}\par\medskip
\begin{tikzpicture}[axpicture]
 \def\axEnds#1{%
   \coordinate (L) at (-38,0); \coordinate (R) at (#1,0);
   \coordinate (T) at (0,23); \coordinate (C) at (0,0);
   \coordinate (B) at (0,-23);
   \draw[flow] (-56,0)--(-40,0);
   \draw[flow] (R)--(56,0);
   \foreach \xx in {-61,61}\node[axnum] at (\xx,0) {$q$};}
 \def\axDots#1{\foreach \ptname in {#1}\node[axdot] at (\ptname) {};}
 \def\axID#1#2#3{\node[axnum] at (#1,#2) {$#3$};}
 \def\axAID#1#2#3{\node[axnum,text=axRust] at (#1,#2) {$#3$};}
 \def\axBGID#1#2#3{\node[axnum,text=black] at (#1,#2) {$#3$};}
 \def\axName#1{\node[axpanel] at (0,-43) {#1};}
 \def\axLower{%
   \draw[photon] (L)..controls(-29,-16)and(-15,-23)..(B);
   \draw[photon] (B)..controls(15,-23)and(29,-16)..(R);
   \axID{-22}{-26}{4}\axID{22}{-26}{5}}
 \def\axUpper#1#2{%
   \draw[#1] (L)..controls(-29,16)and(-15,23)..(T);
   \draw[#2] (T)..controls(15,23)and(29,16)..(R);}
 \begin{scope}
   \axEnds{38}\axLower
   \draw[bgfield] (L)..controls(-29,16)and(-15,23)..(T)
                       ..controls(15,23)and(29,16)..(R);
   \draw[photon] (L)--(C);
   \draw[photon] (C)--(R);
   \draw[axion] (C)--(B);
   \draw[bgfield] (-17,15.5)--(-20,23) (-14,16.6)--(-17,24.1);
   \axBGID{0}{30}{1}\axID{-19}{7}{2}\axID{19}{7}{6}\axAID{6}{-11.5}{7}
   \axDots{L,C,B}\node[axinsert] at (R) {};
   \axName{(a) Recoil}
 \end{scope}
 \begin{scope}[shift={(157,0)}]
   \axEnds{38}\axUpper{photon}{shiftfield}\axLower
   \draw[photon] (L)--(C);
   \draw[photon] (T)--(C);
   \draw[axion] (C)--(B);
   \axID{-22}{26}{1}\axID{22}{26}{3}\axID{-19}{7}{2}
   \axID{6}{11.5}{6}\axAID{6}{-11.5}{7}
   \axDots{L,C,B,R}\node[axinsert] at (T) {};
   \axName{(c) Mixed photon}
 \end{scope}
 \begin{scope}[shift={(314,0)}]
   \axEnds{38}\axUpper{photon}{photon}\axLower
   \draw[bgfield] (L)--(C);
   \draw[axion] (T)--(C);
   \draw[axion] (C)--(B);
   \axID{-22}{26}{1}\axID{22}{26}{3}\axBGID{-19}{6}{2}
   \axAID{6}{11.5}{6}\axAID{6}{-11.5}{7}
   \axDots{L,T,B,R}\node[axinsert] at (C) {};
   \axName{(d) Axion kinetic term}
 \end{scope}
 \begin{scope}[shift={(0,-101)}]
   \axEnds{38}
   \draw[bgfield] (L)..controls(-29,16)and(-15,23)..(T)
                       ..controls(15,23)and(29,16)..(R);
   \draw[photon] (L)--(R);
   \draw[axion] (L)..controls(-29,-16)and(-15,-23)..(B)
                    ..controls(15,-23)and(29,-16)..(R);
   \axBGID{0}{30}{K}\axID{0}{7}{5}\axAID{0}{-29}{7}
   \axDots{L,R}\axName{$M_{0011},\,M_{0012},\,M_{0021}$}
 \end{scope}
 \begin{scope}[shift={(157,-101)}]
   \axEnds{38}
   \coordinate (U) at (0,15);
   \draw[bgfield] (L)..controls(-36,20)and(-16,32)..(U);
   \draw[photon] (U)..controls(15,20)and(30,14)..(R);
   \draw[axion] (L)..controls(-20,-5)and(-7,1)..(U);
   \draw[photon] (L)..controls(-20,-29)and(20,-29)..(R);
   \axBGID{-23}{29}{K}\axID{22}{23}{3}\axAID{-16}{-8}{7}\axID{0}{-29}{5}
   \axDots{L,U,R}\axName{$M_{1011}$}
 \end{scope}
 \begin{scope}[shift={(314,-101)}]
   \axEnds{25}
   \draw[bgfield] (L)..controls(-22,26)and(8,26)..(R);
   \draw[photon] (R)..controls(8,-26)and(-22,-26)..(L);
   \draw[axion] (R)..controls(16,14)and(21,27)..(34,27)
                    ..controls(49,27)and(54,6)..(R);
   \axBGID{-7}{26.5}{K}\axID{-7}{-27}{4}\axAID{53}{16}{7}
   \axDots{L,R}\axName{$M_{0101}$}
 \end{scope}
 \begin{scope}[shift={(0,-202)}]
   \axEnds{38}
   \coordinate (U) at (0,15);
   \draw[bgfield] (L)..controls(-30,14)and(-15,20)..(U);
   \draw[photon] (U)..controls(16,32)and(36,20)..(R);
   \draw[axion] (U)..controls(7,1)and(20,-5)..(R);
   \draw[photon] (L)..controls(-20,-29)and(20,-29)..(R);
   \axBGID{-22}{22}{K}\axID{23}{30}{3}\axAID{16}{-8}{7}\axID{0}{-29}{4}
   \axDots{L,U,R}\axName{$M_{1101},\,M_{1102},\,M_{1201}$}
 \end{scope}
 \begin{scope}[shift={(157,-202)}]
   \axEnds{38}
   \draw[bgfield] (L)..controls(-35,25)and(-6,25)..(C);
   \draw[photon] (L)..controls(-35,-25)and(-6,-25)..(C);
   \draw[photon] (C)..controls(6,25)and(35,25)..(R);
   \draw[photon] (C)..controls(6,-25)and(35,-25)..(R);
   \axBGID{-19}{26}{K}\axID{-19}{-27}{4}\axID{19}{27}{3}\axID{19}{-27}{5}
   \axDots{L,C,R}\axName{$M_{1110}$}
 \end{scope}
 \begin{scope}[shift={(314,-202)}]
   \axEnds{38}\axUpper{bgfield}{photon}\axLower
   \draw[axion] (T)--(B);
   \axBGID{-22}{26}{K}\axID{22}{26}{3}\axAID{6}{0}{7}
   \axDots{L,T,B,R}\axName{$M_{1111},\,M_{1112}$}
 \end{scope}
\end{tikzpicture}
\caption{Momentum topologies at 4PM. We use the line conventions of
Fig.~\ref{SM:fig:four} and number the propagators as in Eq.~\eqref{SM:eq:cut-lines}.
The arrows indicate the momentum transfer $q$. In (a) the two strokes across
line 1 denote $\mathrm{Pf}(v\cdot w)^{-2}$. In (c) we show the shift on line 3.
Line 6 carries a photon in (a) and (c) and an axion in (d).
The lower two rows give the masters of (b) in Eq.~\eqref{SM:eq:electric-masters}.
The solid line labelled $K=k+w$ represents the electric background after
integrating the Coulomb bubble. We suppress numerators, propagator powers
and worldline delta functions.}
\label{SM:fig:ibp-chain}
\end{figure}

\topic{The electric insertion}
We illustrate how to obtain the finite part of a diagram from
the masters. We have to expand the coefficients of the reduction
as well as the integrals, since a pole in either can multiply
a higher-order term in the other.
Let $\mathcal C_b$ denote the contribution of (b) in units of
$\mathcal S_A$ after removing the scale factor in Eq.~\eqref{SM:eq:electric-masters}.
The double pole cancels and the residue is $-1/2$.
With $M^{(j)}=[\varepsilon^j]M$, the finite part is
\begin{equation}
\begin{aligned}
 {}[\mathcal C_b]_0={}&
 \left(\frac1x-1\right)M_{0011}^{(0)}
 +\left(\frac{1}{4x}-\frac12\right)M_{0012}^{(0)}
 +\left(-\frac23+\frac{5}{6x}\right)M_{0012}^{(-1)}\\
 &+\frac{M_{0021}^{(1)}}{2x}+\frac{77M_{0021}^{(0)}}{12x}
 +\left(\frac{3}{64x}+\frac{1}{8x^2}\right)M_{0101}^{(3)}\\
 &+\left(\frac{11}{32x}+\frac{73}{192x^2}\right)M_{0101}^{(2)}
 -\left(\frac{35}{48x}+\frac{177}{16x^2}\right)M_{0101}^{(1)}\\
 &-\left(\frac1x+\frac12\right)M_{1011}^{(0)}
 +\left(-\frac16+\frac{26}{3x}\right)M_{1011}^{(-1)}
 -\frac12M_{1101}^{(0)}\\
 &+\left(\frac14+\frac{2}{3x}\right)M_{1102}^{(1)}
 +\left(\frac23+\frac{20}{3x}\right)M_{1102}^{(0)}
 +\left(34+\frac{136}{3x}\right)M_{1102}^{(-1)}\\
 &+\frac{M_{1110}^{(0)}}{x}-\frac{2M_{1110}^{(-1)}}{3x}
 -\frac{M_{1111}^{(0)}}{x}
 -\left(2+\frac{22}{3x}\right)M_{1111}^{(-1)}\\
 &+2M_{1112}^{(0)}-\frac{10}{3}M_{1112}^{(-1)}
 -\frac{10}{3x}M_{1201}^{(0)} .
\end{aligned}
\label{SM:eq:electric-finite-ibp}
\end{equation}
For example, the coefficient of $M_{0101}^{(3)}$ comes from a
third-order pole in the reduction. Substituting the entries of
Table~\ref{SM:tab:master-results} and the higher coefficients given
below it, we find that the dilogarithms and the terms involving
$\operatorname{arcsinh}\rho$ and $\log(32\rho)$ cancel. Finally,
subtracting the threshold value $-8/3$, we get
\begin{equation}
\begin{aligned}
 \delta_b(\rho)={}&\frac{4}{3\rho^4}
 \big[16\sigma^2\mathbf E^2
 -2\sigma(3\sigma+5)(1+\sigma)\mathbf E\mathbf K+(3\sigma+1)(1+\sigma)^2\mathbf K^2\big]\\
 &+\frac{2(\sigma^2+1)}{\rho^2}\log\frac{1+\sigma}{2}
 -\frac{\sigma^2+6\sigma+1}{2(1+\sigma)^2},
 \qquad
 (\mathbf K,\mathbf E)=
 (K,E)\left(\frac{1-\sigma}{2}\right).
\end{aligned}
\label{SM:eq:delta-b-closed}
\end{equation}
Here $K$ and $E$ are complete elliptic integrals in the
parameter convention. The separate terms contain inverse powers of the
velocity. To take the limit we expand the complete elliptic integrals
and the logarithm about $\sigma=1$ and add the terms of the same order. We get
\begin{equation}
 \delta_b=\left(\frac18-\frac{9\pi^2}{128}\right)\rho^2
 +\left(\frac5{96}+\frac{195\pi^2}{4096}\right)\rho^4
 +O(\rho^6).
 \label{SM:eq:delta-b-slow}
\end{equation}

\topic{From the poles to the deflection}
We now restore the scale dependence and add the inner contribution
to the four exterior diagrams. The logarithm in the local interaction
has to be integrated along the orbit before differentiating with
respect to the angular momentum.
With $\Lambda_b=\log(2\mu_{\rm R}b)-7/12$ from
Eq.~\eqref{SM:eq:four-moments}, we find for each mass ordering
\begin{equation}
 \renewcommand{\arraystretch}{1.2}
 \begin{array}{l@{\qquad}c@{\qquad}l}
 \text{Contribution in units of }\mathcal S_A&
 \text{Residue}&\text{Finite part}\\ \hline
 \text{(a) Recoil} &0& 3/4+\delta_a\\
 \text{(b) Electric field}&-1/2& -2\Lambda_b+1/3+\delta_b\\
 \text{(c) Mixed photon}&0&\delta_c\\
 \text{(d) Axion kinetic term}&1/4&\Lambda_b-1/6+\delta_d\\
 \text{Inner dipole}&1/4&\log(\mu_{\rm R}d_A)+K_*-1/4\\ \hline
 \text{Sum}&0&-\log(2b/d_A)-1+2C_*+\mathcal F(\rho)
 \end{array}
 \label{SM:eq:ibp-action-laurent}
\end{equation}
At threshold the table uses dimensional continuation of the radial integral. Before this matching, the finite parts of the momentum integrals at threshold, with the scale factor removed, are $(3/4,-8/3,1/2,4/3)$ for (a)--(d), respectively.
In particular the constants $4/3$ and $-8/3$ obey the relation between (d) and (b) without the surface term. The poles and the scale
$\mu_{\rm R}$ cancel at each centre. Adding both
mass orderings, we have
\begin{equation}
 \mathcal F(\rho)=\delta_a+\delta_b+\delta_c+\delta_d,\qquad
 \sum_A\mathcal S_A=\frac{2\pi G^4M_H^2M_L^2M\rho}{b^3}.
 \label{SM:eq:four-F-analytic}
\end{equation}
We now multiply the last row of Eq.~\eqref{SM:eq:ibp-action-laurent}
by the corresponding dipole strength and sum over the two centres. With $p_{\rm cm}=\mu\rho/\Gamma$ and $\Gamma=\sqrt{1+2\nu(\sigma-1)}$,
we obtain the action. Differentiating with respect to the angular momentum at fixed energy, we also get the change in the angle,
\begin{align}
 \Delta I_a^{(4)}
 &=\frac{2\pi G^4 M_H^2M_L^2 M\rho}{b^3}
 \left[-\ell_b-1+2C_*+\mathcal F(\rho)\right],\label{SM:eq:fixed-action}\\
 \Delta\Theta_a^{(4)}
 &=-6\pi\nu\Gamma z^4
 \left[\ell_b+\frac23-2C_*-\mathcal F(\rho)\right].
 \label{SM:eq:four-fixed-boost}
\end{align}
Equation~\eqref{SM:eq:four-fixed-boost} gives the $z^4$ term of Eq.~\eqref{eq:four-boost} of the main text with
$c_4=2/3-2C_*$. The result for (b) follows from Eq.~\eqref{SM:eq:delta-b-closed}.
For (a), (c) and (d) we contract the numerators in Eq.~\eqref{SM:eq:cut-graphs}
with the masters of Sec.~\ref{SM:sec:masters}. The rational coefficients contain poles
through $\varepsilon^{-3}$ for (a) and $\varepsilon^{-4}$ for (c) and
(d). As in the electric graph, the order to which we expand a master depends on the pole multiplying it. The tables through $\varepsilon^2$ alone do not suffice for
these contractions. We keep the higher orders required by each
pole before taking the finite part, as detailed in the ancillary note. Terms with one radiation mode give no real finite contribution to these contractions. Two radiation modes in (d) give the logarithm of the velocity. The closed form is given in
Eqs.~\eqref{SM:eq:ordered-word}--\eqref{SM:eq:Fclosed}. Expanding it for small $\rho$ gives
\[
 \mathcal F(\rho)=\left(\frac{41\pi^2}{256}-\frac78\right)\rho^2+
 \left[-\frac{2165}{1536}+\frac{1143\pi^2}{16384}
 -\frac{9}{64}\log\frac{\rho^2}{4}\right]\rho^4+O(\rho^6\log\rho).
\]

\topic{Low-velocity limit}
The velocity-dependent remainder thus vanishes at threshold.
To compare with the calculation at small velocities we still have
to account for the recoil term. Dividing $I_{(a)}$ in
Eq.~\eqref{SM:eq:four-current} by the integrated dipole
strength, we get
\begin{equation}
 \lim_{\rho\to0}\frac{I_{(a)}}{\sum_A\mathcal S_A}
 =\tfrac34 .
 \label{SM:eq:four-recoil-limit}
\end{equation}
Thus the first row of Eq.~\eqref{SM:eq:ibp-action-laurent} includes the
orbit correction. Since $\mathcal F(0)=0$ and $\Gamma\to1$, we find
\begin{equation}
 \lim_{\rho\to0}\frac{\Delta\Theta_a^{(4)}}{z^4}
 =-6\pi\nu\left[\sum_{A=H,L}\frac{M_A}{M}
             \log\frac{b}{GM_A}+\frac23-2C_*\right]
 =-\lim_{\rho\to0}\frac{\Theta_{\rm EMD}^{(4)}}{z^4}.
 \label{SM:eq:four-fixed-boost-slow}
\end{equation}
The logarithm and the constant cancel separately, as in Eq.~\eqref{SM:eq:four-angle}. At finite velocity Eq.~\eqref{SM:eq:four-fixed-boost} is the contribution of the axion alone.
A comparison of the complete deflections at finite velocity lies outside the moduli space
approximation and is not needed for the statements of this paper.

\topic{Closed form at arbitrary relative velocity}
Let us now give the function whose expansion we used above.
Since all four diagrams involve the same elliptic curve, it is
convenient to express the complete elliptic integrals in terms
of a common argument. We use
\[
 u=-t=\frac{\sigma-1}{\sigma+1},\qquad
 L_\pm=\log(1\pm u),\qquad 0<u<1 .
\]
Here $u$ is a scalar. It is the square of the hyperbolic tangent of half the relative
rapidity. The complete integrals in Eq.~\eqref{SM:eq:delta-b-closed} have parameter
$-u/(1-u)$. Transforming them to $u$ multiplies $K(u)$ by $\sqrt{1-u}$
and $E(u)$ by $1/\sqrt{1-u}$.

At $\varepsilon=0$ the homogeneous equation for $M_{1101}$ is the symmetric square of the equation for the regular elliptic period. This suggests using a single elliptic multiple
polylogarithm. On the curve $Y^2=X(1-X)(1-uX)$ take the positive branch between
$0$ and $1$. In the notation of Ref.~\cite{BDDT} the holomorphic differential is
$\omega=dX/(2Y)$. We need the length-two integral
\begin{equation}
 \Phi(u)=2\,{\rm E}_3\!\left(\begin{smallmatrix}0&0\\0&0\end{smallmatrix}
          \,;1\right)
 =2\int_0^1\omega(X)\int_0^X\omega(X')=K^2(u).
 \label{SM:eq:ordered-word}
\end{equation}
To get the last equality, we interchange the two integration
variables. The two orderings give equal contributions and together
cover the square. Hence the ordered integral can be written in
terms of the square of the period. Now, putting $D=u\,d/du$ and
differentiating the period, we obtain
\begin{equation}
 K E=(1-u)(\Phi+D\Phi),\qquad
 E^2=(1-u)\big[\Phi+2D\big((1-u)(\Phi+D\Phi)\big)\big].
 \label{SM:eq:word-derivatives}
\end{equation}
Thus $\Phi,D\Phi,D^2\Phi$ span the elliptic part. In particular, no
irreducible elliptic multiple polylogarithm of higher length is needed in
the finite angle.

For each diagram we write $\delta_i=R_i+P_i\Phi+Q_iD\Phi+T_iD^2\Phi$.
Here the derivatives act on $\Phi$ alone. To compare the electric
insertion with the insertion on the axion line we first collect
the coefficients of the three elliptic terms,
\begin{equation}
\renewcommand{\arraystretch}{1.45}
\begin{array}{c|ccc}
 i & \dfrac{uP_i}{1-u}&\dfrac{uQ_i}{(1-u)^2}
    &\dfrac{u^2 T_i}{(1-u)^3}\\ \hline
 (a)&1-2u^2-2u^3& (7u^2+13u+8)/2 & -(u+1)(3u+4)/2\\
 (b)&-2(1-u)(4u^2+5u+2)/3 & -2(u+1)(8u+3)/3 &8(u+1)^2/3\\
 (c)&(8u^3-10u^2+15u-4)/3 &-(16u^2-17u+21)/3& (8u^2-11u+8)/3\\
 (d)&-uP_b/(1-u)&-uQ_b/(1-u)^2&-u^2T_b/(1-u)^3
\end{array}
\label{SM:eq:emplitable}
\end{equation}
Comparing the second and fourth rows, we see that the coefficients
cancel column by column. Hence only (a) and (c) contribute to the
elliptic part of the sum. The other
terms in the recoil and electric graphs are
\begin{align}
 R_a={}&\frac{6u^3-2u^2-7u-1}{8}
 -\frac{(1+u)(5u^2-8u+1)}{8u}L_- \notag\\
 &+\frac{3(u^2-4u-1)}{8}
 \bigg[\bigg(\frac{1+u^2}{u}L_- -2u^2+2u+1\bigg)
       \frac{\operatorname{arctanh}\sqrt u}{\sqrt u}\notag\\
 &\hspace{39mm}+\sqrt u\big(\operatorname{Li}_2(\sqrt u)
                     -\operatorname{Li}_2(-\sqrt u)\big)\bigg],
 \label{SM:eq:ra}\\
 R_b={}&\frac{u^2-2}{2}-\frac{1+u^2}{u}L_- .
 \label{SM:eq:rb}
\end{align}
The dependence on $\sqrt u$ in the recoil graph is even. The apparent
poles at $u=0$ cancel in each graph.

The mixed photon graph contains dilogarithms of both $u$ and $-u$. In
the normalisation of Eq.~\eqref{SM:eq:four-F-analytic} we obtain
\begin{align}
 R_c={}&\frac{2u^7+27u^6-13u^5-652u^3-33u^2+183u-90}{24u(1-u^2)^2}
       +\frac{\pi^2 u(5-u)(1+u)^2}{8(1-u)^3}\notag\\
 &+\frac{7u^5-19u^4+8u^3+49u^2-27u+6}{4u(1-u)^2}L_-
      -\frac{9(1+u^2)}{8u}L_-^2\notag\\
 &-\frac{7u^6-25u^5+35u^4+60u^3-67u^2+53u-15}{4u^2(1-u)^2}L_+\notag\\
 &+\frac{3u(u^3-3u^2-3u-3)}{4(1-u)^3}\operatorname{Li}_2(u)
 +\frac{3(u^5-3u^4+10u^3-2u^2+3u-1)}{2u(1-u)^3}
   \operatorname{Li}_2(-u).
 \label{SM:eq:rc}
\end{align}
For the insertion on the axion line we find
\begin{align}
 R_d={}&\frac{79u^4-62u^3-50u^2+3u+66}{48u(1-u)}
    +\frac{\pi^2u(u^2-2u-1)}{8(1-u)^2}\notag\\
 &-\frac{1+u}{8u^2(1-u)}
 \big[(u^4+3u^3-5u^2+10u-6)L_-+(1+u^2)(5u^2-13u+5)L_+\big]\notag\\
 &+\frac{3}{4u(1-u)^2}
 \big[(u^4-2u^3+u^2+2u-1)\operatorname{Li}_2(u)
       +(u^4-2u^3-2u+1)\operatorname{Li}_2(-u)\big]\notag\\
 &+\frac{3u}{4}\left[L_--\frac{u(2-u)}{1-u}\right]\log u .
 \label{SM:eq:rd}
\end{align}
The last line comes from the region with two radiation modes.
It starts as $-9u^2\log u/4$. This logarithm of the velocity is distinct
from $\ell_b$, which survives at threshold and is fixed by matching to the dipole.

Combining the remaining elliptic terms with the four expressions above, we get the function in Eq.~\eqref{eq:four-boost} of the main text,
\begin{equation}
\begin{aligned}
 \mathcal F(\rho)={}&R_a+R_b+R_c+R_d
 -\frac{(1-u)^2(2u^2-14u+1)}{3u}\,\Phi\\
 &-\frac{(1-u)^2(11u^2-73u+18)}{6u}\,D\Phi
 +\frac{(1-u)^3(7u^2-43u+4)}{6u^2}\,D^2\Phi .
\end{aligned}
\label{SM:eq:Fclosed}
\end{equation}
Equations~\eqref{SM:eq:ordered-word} and~\eqref{SM:eq:word-derivatives} allow
one to evaluate this expression with ordinary dilogarithms and complete
elliptic integrals. The ancillary script \texttt{angle.py} evaluates the four
$\delta_i$, their sum $\mathcal F$ and the resulting change in the angle.
Each $\delta_i$ already has its threshold value subtracted.
In particular, the constant $c_4$ must be included only once, as in
Eq.~\eqref{SM:eq:four-fixed-boost}. The result applies at fixed finite $\sigma$
in the post-Minkowskian expansion, for $d_A\rho/b\ll1$.

\topic{Dependence on the dipole response}
To see which part of the angle depends on the choice of the regular dipole, suppose a different inner
response changes the local difference of the two actions by
$\delta L=\sum_A\Delta c_A\mathcal N_A$, with frequency-independent
coefficients $\Delta c_A$. Since $\mathcal S_A\propto b^{-3}$,
\[
 \delta I=\sum_A\Delta c_A\mathcal S_A,\qquad
 \delta\Delta\Theta_a^{(4)}
 =\frac{3\,\delta I}{b\,p_{\rm cm}}
 =6\pi\nu\Gamma z^4\sum_A\frac{M_A}{M}\Delta c_A .
\]
Such a change shifts the finite part, leaving the logarithm and
the position of the maximum of the conservative laboratory angle unchanged. If only the pure EMD calculation is changed, the shifts in
$\Theta_{\rm EMD}$ and $\Delta\Theta_a$ are opposite.
These coefficients compare different boundary value problems.
The specified regular solution leaves no free coefficient in the dipole.

\section{Laurent expansions of the master integrals}
\label{SM:sec:masters}
We now give the Laurent coefficients used in the preceding section.
Before reading off the coefficients it is useful to identify the
integrals common to the two reductions.
Six of the eleven electric integrals occur unchanged among the 35
retained components for (a), (c) and (d). The 46 labels thus give
40 distinct expressions. This count does not
establish minimality of a joint basis.
Tables~\ref{SM:tab:master-results} and~\ref{SM:tab:acd} give the residue and the finite
part. For each integral we use the expansion
\begin{equation}
 M=\frac{M^{(-1)}}{\varepsilon}+M^{(0)}
        +\varepsilon M^{(1)}+\varepsilon^2 M^{(2)}+O(\varepsilon^3).
 \label{SM:eq:master-sum}
\end{equation}
The coefficients hold for $1<\sigma<\infty$. The ancillary notebook
\texttt{MasterIntegrals.nb} gives all 46 expansions through $\varepsilon^2$ in closed form,
together with the definitions of the functions which enter, and evaluates them
numerically. The same expansions are in \texttt{MasterIntegrals.wl} and
\texttt{ELi\_full.json}, and \texttt{evaluate.py} is an independent numerical
implementation. The order of the electric masters is that of Table~\ref{SM:tab:master-results} and of \texttt{S11.m}.
In the coefficients we use
\[
 w=\sqrt u=\frac{\rho}{1+\sigma},\qquad y=\operatorname{arcsinh}\rho,\qquad
 H=-\log(1-u),\qquad L=\log(32\rho).
\]
In Table~\ref{SM:tab:acd} each master integral is Eq.~\eqref{SM:eq:cut-family} with the
numerator shown and with all seven denominators of Eq.~\eqref{SM:eq:cut-lines} at unit
power, except those listed in the column ``Omitted $D_j$''. For example, the entry 234 in
row 1 means that $D_2$, $D_3$ and $D_4$ are absent, so that the integrand is
$1/(D_1D_5D_6D_7)$. A dash means that no denominator is omitted.
The momenta $w$ and $q$ in the numerator column of Table~\ref{SM:tab:acd}
retain the meaning of Eq.~\eqref{SM:eq:cut-lines}. In the expressions for
the elliptic integrals $q$ denotes the derivative of the period,
\begin{equation}
 m=\frac{1-\sigma}{2},\qquad k=\frac{2}{\pi}\mathbf K(m),\qquad
 q=x\frac{dk}{dx}=\frac{\mathbf E(m)-(1-m)\mathbf K(m)}{\pi\sigma}.
 \label{SM:eq:master-period}
\end{equation}

\topic{Logarithms and polylogarithms}
The iterated-integral convention follows Ref.~\cite{Goncharov}.
We use the convention $G(a,\ldots;w)=\int_0^w ds\,G(\ldots;s)/(s-a)$,
with letters $0,\pm1,\pm i$. For instance, the finite part of row 13 reads
\[
 M_{13}^{(0)}=\frac4\rho\left[\operatorname{Li}_2(w)-
 \operatorname{Li}_2(-w)-y\log w\right].
\]
Note that the two dilogarithms enter with opposite arguments.
Their difference vanishes linearly at $w=0$, whereas the term
containing the rapidity leaves a logarithm after division by the
velocity variable. For row 24 we can use the angular average in
the recoil integral to express the result in terms of an electric
master. We get
\begin{equation}
 M_{24}=\left[\frac{3\pi^2}{32}-1+
 \frac{\varepsilon}{8}\big\{(6\log2-7)\pi^2+42\zeta(3)-28\big\}\right]
 M_{0101}+O(\varepsilon^3).
 \label{SM:eq:recoil-boundary}
\end{equation}
Here $M_{0101}$ starts at order $\varepsilon$, so the term linear in
$\varepsilon$ in the bracket suffices.

\topic{Elliptic multiple polylogarithms}
The simplification in the finite angle occurs after adding the diagrams. For the individual masters through $\varepsilon^2$ we need elliptic
polylogarithms of depth at most two. We use the $\operatorname{ELi}$ functions of
Ref.~\cite{ABSW}, and change the integration variable as follows,
\[
 \mathfrak q=\exp\!\left[-\frac{\pi\mathbf K(1-u)}{2\mathbf K(u)}\right],
 \qquad d\log\mathfrak q=\frac{dw}{w k^2},\qquad
 \mathfrak q=\frac w4+O(w^3).
\]
In our formulas the first group of arguments consists entirely of ones, and
\begin{align*}
 \operatorname{ELi}_{a;b}(1;1;z)
 &=\sum_{j,l\ge1}\frac{z^{jl}}{j^a l^b},\\
 \operatorname{ELi}_{a,b;0,c;2h}(1,1;\xi,\eta;z)
 &=\sum_{j,l,r,t\ge1}
 \frac{\xi^l\eta^t z^{jl+rt}}{j^a r^b t^c(jl+rt)^h}.
\end{align*}
The arguments $z$ are powers of $\mathfrak q$ and $\xi,\eta$ are eighth roots of unity.
In integrating the differential equations we must fix the constant
at threshold in the original variable. For instance, the primitive
of $dw/(w k^2)$ with vanishing constant term in $\log w$ is
$\log(4\mathfrak q)$. The factor of four follows from the leading
term in the expansion of $\mathfrak q$. The period itself satisfies
$k^2=4(1-u)\Phi(u)/\pi^2$ by Eq.~\eqref{SM:eq:ordered-word}.

In changing variables we find that the kernels $k^2\,dw/(w-1)$ and
$k^2\,dw/(w+1)$ occur with equal coefficients. Their sum is
$-2w^2 k^4\,d\log\mathfrak q/(1-w^2)$. Jacobi's identities then reduce
the nonconstant parts of the kernels to sums of divisors and their cubes.
For a nonconstant Fourier mode, integrating with respect to
$\log\mathfrak q$ divides its coefficient by its frequency. Summing
over these modes gives a depth-one $\operatorname{ELi}$. Now consider two successive
integrations. After the first integration we multiply by the second
kernel. The frequencies of the two modes then add, so that the
second integration introduces the sum of the frequencies in the
denominator. This is the additional factor in the depth-two
function of Ref.~\cite{ABSW}. The full expressions involve
only powers of $\mathfrak q$ and eighth roots of unity as arguments of these
functions. In the finite scattering angle the elliptic terms simplify further
to the products of periods in Eqs.~\eqref{SM:eq:ordered-word} and~\eqref{SM:eq:word-derivatives}.

\begin{table}[!htbp]
\caption{Electric insertion (b). The ancillary notebook gives the expansions through $\varepsilon^2$.
The indices are the propagator powers in Eq.~\eqref{SM:eq:electric-masters}.}
\label{SM:tab:master-results}
\centering
\smallskip
\setlength{\tabcolsep}{5pt}
\renewcommand{\arraystretch}{1.62}
\newcommand{\brule}{\noalign{\vskip3pt{\color{rulegrey}\hrule height .45pt}\vskip3pt}}
\newcommand{\bmr}[3]{$M_{#1}$&$#2$&$#3$\\}
\begin{tabular*}{\linewidth}{@{\extracolsep{\fill}}rcl@{}}
\hline
Master&$M^{(-1)}$&$M^{(0)}$\\
\brule
\bmr{0011}{0}{-4/(1+\sigma)}
\bmr{0012}{-\dfrac{1}{2\rho}}{(L-2y)/\rho}
\bmr{0021}{0}{\rho-2\sigma}
\bmr{1011}{1}{6-4H}
\brule
\bmr{0101}{0}{0}
\bmr{1101}{0}{4\mathbf K^2}
\bmr{1102}{-\dfrac{1}{2\rho}}{(L-4)/\rho}
\bmr{1201}{0}{\rho+4\mathbf E(\mathbf K-\mathbf E)}
\bmr{1110}{1}{6}
\brule
\bmr{1111}{-\dfrac y\rho}{\dfrac{\operatorname{Li}_2(1-e^{-2y})-8\operatorname{Li}_2(-e^{-y})
 +8y\log2-2\pi^2/3}{\rho}}
\noalign{\vskip 6pt}
\bmr{1112}{\dfrac{\sigma-y/\rho}{2x}-\dfrac{9}{8\rho}}{\begin{aligned}
 \frac{1}{4\rho^3}\big[&2\rho M_{1111}^{(0)}+(21\sigma-8)\rho+(9L-49)x\\
 &-(17+10x+4\sigma\rho)y+8\sigma\rho H\big]
 \end{aligned}}
\noalign{\vskip 5pt}
\hline
\end{tabular*}
\end{table}

To evaluate the finite part in Eq.~\eqref{SM:eq:electric-finite-ibp}
we also need the following coefficients at first order in $\varepsilon$,
\begin{align*}
 M_{0021}^{(1)}&=8+4\sigma(y-1-2H)+2\rho(1+2y-L),\\[3pt]
 M_{1102}^{(1)}&=\frac{48+13\pi^2/12-2(4-L)^2}{2\rho}
 +\frac8x\big[2\mathbf E-(1+\sigma)\mathbf K\big]^2 .
\end{align*}
The reduction coefficient of $M_{0101}$ has a third-order pole.
For this integral we give one additional order,
\[
 M_{0101}=\frac{8\rho}{3}\left\{\varepsilon+
 \left(\frac{46}{3}-2L\right)\varepsilon^2+
 \left[\frac12\left(\frac{46}{3}-2L\right)^2+
 \frac{518}{9}-\frac{13\pi^2}{12}\right]\varepsilon^3\right\}
 +O(\varepsilon^4).
\]
For comparison, the purely static integral has the expansion
\[
 M_{1110}=\frac1\varepsilon+6+
 \left(36-\frac{3\pi^2}4\right)\varepsilon+
 \left(216-\frac{9\pi^2}2-59\zeta(3)\right)\varepsilon^2+O(\varepsilon^3).
\]
Finally, consider the elliptic master $M_{14}=M_{1101}$ common to
the two systems. Dividing its first correction by the squared period, we get
\begin{align*}
 \frac{M_{1101}^{(1)}}{k^2}
 &=\frac{4\pi^2}{3}\log\frac{\rho}{\mathfrak q}
       -64\operatorname{ELi}_{0;3}(1;1;\mathfrak q)\\
 &\quad+72\operatorname{ELi}_{0;3}(1;1;\mathfrak q^2)
       -8\operatorname{ELi}_{0;3}(1;1;\mathfrak q^4).
\end{align*}
Since $\mathfrak q=\rho/8+O(\rho^3)$ and
$\operatorname{ELi}_{0;3}(1;1;z)=z+O(z^2)$, the term linear in $\rho$
comes entirely from the first elliptic polylogarithm. This gives the
radiation contribution $-8\rho$ discussed in the ancillary note.

\begin{table}[!p]
\caption{Coupled basis for (a), (c) and (d). Each digit in the second column removes one denominator
of Eq.~\eqref{SM:eq:cut-lines}. The ancillary notebook gives the expansions through $\varepsilon^2$. Identifications with Table~\ref{SM:tab:master-results} hold at every order.}
\label{SM:tab:acd}
\centering
\fontsize{9}{10.8}\selectfont
\setlength{\tabcolsep}{2.8pt}\renewcommand{\arraystretch}{1.15}
\newcommand{\sepblock}{\noalign{\vskip2pt{\color{rulegrey}\hrule height .45pt}\vskip2pt}}
\newcommand{\mmrow}[6]{$#1$&$#2$&$#3$&$#4$&$#5$\\}
\begin{tabular*}{\linewidth}{@{\extracolsep{\fill}}rcccl@{}}
\hline
\noalign{\vskip3pt}
$i$ & Omitted $D_j$ & Numerator & $M_i^{(-1)}$ & $M_i^{(0)}$\\
\sepblock
\mmrow{1}{234}{1}{0}{2u}{1}
\mmrow{2}{234}{D_2}{0}{-u^2(5u^2-12u+9)/[3(1-u)^2]}{2}
\mmrow{3}{234}{D_3}{0}{u^2}{3}
\mmrow{4}{235}{1}{0}{-2(1-u)^2/(1+u)}{4}
\mmrow{5}{235}{D_2}{0}{-\frac{(1-u)^2}{9(1+u)^5}(5u^5+33u^4+92u^3+132u^2+23u+3)}{5}
\mmrow{6}{235}{D_3}{0}{-\frac{(1-u)^2}{9(1+u)^3}(u+3)(u^2+4u+1)}{6}
\mmrow{7}{235}{D_2^2}{0}{\begin{aligned}-\frac{(1-u)^2}{225(1+u)^9}\big[&63u^{10}+665u^9+3278u^8+10040u^7\\&+21388u^6+33340u^5+41128u^4\\&+3140u^3+1793u^2+335u+30\big]\end{aligned}}{7}
\mmrow{8}{124}{1}{0}{x/2}{8}
\mmrow{9}{346}{1}{0}{M_{0011}^{(0)}}{0011}
\mmrow{10}{346}{D_3}{0}{u^2-1}{10}
\mmrow{11}{346}{D_3^2}{0}{2(u^3-1)/3}{11}
\mmrow{12}{356}{1}{0}{M_{0101}^{(0)}=0}{0101}
\sepblock
\mmrow{13}{35}{1}{0}{4[\operatorname{Li}_2(w)-\operatorname{Li}_2(-w)-y\log w]/\rho}{13}
\mmrow{14}{37}{1}{0}{M_{1101}^{(0)}=\pi^2 k^2}{1101}
\mmrow{15}{37}{D_3}{0}{\frac{\pi^2}{2}[k^2+4q^2(1+u)^2/u]}{15}
\mmrow{16}{37}{D_3^2}{0}{\frac{\pi^2}{12}[5k^2+4kq(1+u)^2/u+4q^2(1+u)^2(2u^2+7u+2)/u^2]}{16}
\mmrow{17}{17}{1}{1}{M_{1011}^{(0)}}{1011}
\mmrow{18}{67}{1}{1}{M_{1110}^{(0)}}{1110}
\sepblock
\mmrow{19}{234}{\frac{k\cdot v}{w\cdot v}}{0}{w(1+u)y/(1-u)^2-2u}{19}
\mmrow{20}{235}{\frac{k\cdot v}{w\cdot v}}{0}{(u-1)(3u^2+1)[1/(1+u)-y/(2w)]/u}{20}
\mmrow{21}{235}{\frac{\ell\cdot u}{w\cdot v}}{0}{[(3u^2-1)y/\rho+(1-u)^2]/u}{21}
\mmrow{22}{346}{\frac{k\cdot v}{w\cdot v}}{0}{(1-u^2)/u-(1-u)^2(1+u)y/(2w^3)}{22}
\mmrow{23}{346}{\frac{\ell\cdot u}{w\cdot v}}{0}{[(u^2+1)y/\rho+u^2-1]/u}{23}
\mmrow{24}{356}{\frac{k\cdot v}{w\cdot v}}{0}{0}{24}
\sepblock
\mmrow{25}{3}{1}{0}{-2y/\rho}{25}
\mmrow{26}{3}{D_3}{0}{M_{13}^{(0)}-8H/x-2y/\rho+4(1-u)\log w}{26}
\mmrow{27}{3}{D_3^2}{0}{\frac94 M_{13}^{(0)}-16H/x-2y/\rho+1+\frac{8u^2-15u+9}{1-u}\log w}{27}
\mmrow{28}{3}{(k\cdot v)^2}{-\rho y/4}{\frac{x}{2}M_{34}^{(0)}+\frac72\rho y-4\sigma(H+2L_+)+8u/(1-u)}{28}
\mmrow{29}{6}{1}{-y/\rho}{M_{1111}^{(0)}}{1111}
\mmrow{30}{6}{D_6^2}{0}{\begin{aligned}&2y/\rho-2H+\frac{2(3u^3-9u^2+10u-3)}{3(1-u)^2}\\&\quad+\frac{\pi^2q(1+u)^2}{2u(1-u)^2}[ku+4q(u^2-u+1)]\end{aligned}}{30}
\mmrow{31}{3}{\frac{k\cdot v}{w\cdot v}}{0}{\begin{aligned}&2(u-1)-\tfrac2\rho[2Hy+4G(-1,1;w)-4G(1,-1;w)\\&\qquad +2\operatorname{Li}_2(w)-2\operatorname{Li}_2(-w)-5y]\end{aligned}}{31}
\mmrow{32}{3}{\frac{\ell\cdot u}{w\cdot v}}{0}{2(1-u^2)H/u-4y(H+\log w)/\rho+4(1-u)\log w}{32}
\mmrow{33}{\text{--}}{1}{0}{-4y/\rho}{33}
\mmrow{34}{\text{--}}{k\cdot\ell}{-\frac{y}{2\rho}}{\begin{aligned}&1-u-\tfrac1\rho[2G(-1,1;w)+2\log^2(1-w)-3\log^2(1+w)\\&\quad+3\operatorname{Li}_2(w)-3\operatorname{Li}_2(-w)+y]\end{aligned}}{34}
\mmrow{35}{\text{--}}{(k\cdot\ell)^2}{-\frac{y}{2\rho}}{\begin{aligned}&2-\tfrac{7y}{2\rho}-3H+\tfrac1\rho[2G(-1,1;w)-4G(1,-1;w)\\&\quad+\operatorname{Li}_2(w)-\operatorname{Li}_2(-w)+\log^2(1+w)]\end{aligned}}{35}
\noalign{\vskip3pt}
\hline
\end{tabular*}
\end{table}

\clearpage
\section{At what speed is the change in the deflection largest?}
\label{SM:sec:lab}
\begin{figure}[!ht]
\centering
\includegraphics[height=132.19048pt]{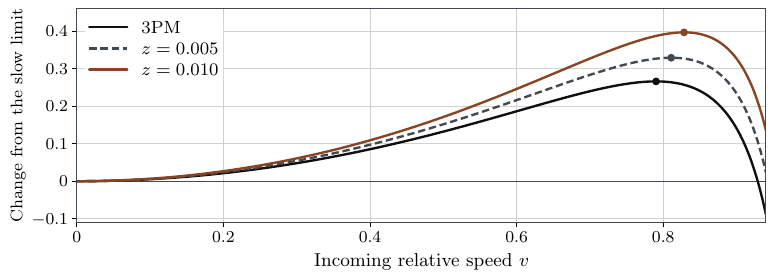}
\caption{The left hand side of Eq.~\eqref{SM:eq:peak-profile} at 3PM and including
the 4PM correction for two values of $z=GM/b$. Dots mark the maxima of the
truncated curves. Equation~\eqref{SM:eq:peak-shift} gives their locations
through first order in $z$. The curves apply to all $0<\nu\leq1/4$.}
\label{SM:fig:peak}
\end{figure}

The matching fixes a constant in the fourth-order angle. We now
show why this constant does not enter the speed at which the
change in the deflection is largest.
Consider the conservative deflection $\theta_L$ of $L$ in the initial rest frame of $H$.
We compare the two theories at the same incident relative speed $v=\rho/\sigma$,
impact parameter $b$ and masses. A boost along the incident direction leaves
the transverse momentum unchanged. If $\Theta$ denotes the centre of mass
angle, elastic scattering gives $M_L\rho\sin\theta_L=p_{\rm cm}\sin\Theta$
to linear order in the deflection. More precisely, the outgoing longitudinal
momentum differs from $M_L\rho$ by $O(\Theta^2)$, so
\[
 \theta_L=\frac{M_H}{M\Gamma}\Theta+O(\Theta^3),\qquad
 \Delta\theta_L=\frac{M_H}{M\Gamma}\Delta\Theta_a
 \quad\text{through 4PM}.
\]
Note that when we take the difference between the two theories, the cubic term changes only at 5PM since $\Theta=O(G)$ and
$\Delta\Theta_a$ starts at $O(G^3)$. For a given $M$ and $b$, subtracting
the low-velocity limit after boosting Eq.~\eqref{eq:four-boost} of the main text removes the entire dipole term fixed by the matching. The boost also cancels the factor $\Gamma$ in the centre of mass angle. Hence, through 4PM, we get
\begin{equation}
 \frac{M[\Delta\theta_L(v)-\Delta\theta_L(0)]}{M_H\nu z^3}
 =P(v)-\frac{16}{3}+6\pi z\,\mathcal F(\rho),\qquad
 P(v)=16\sqrt{1-v^2}\,\frac{\operatorname{arctanh}v-v}{v^3}.
 \label{SM:eq:peak-profile}
\end{equation}
Here $\Delta\theta_L(0)$ denotes a limit. At small speeds $P(v)=16/3+8v^2/15+O(v^4)$,
whereas $P(v)$ tends to zero as $v\to1$. The sign of $P'(v)$ for $0<v<1$
is the sign of $v^3/(3-2v^2)-\operatorname{arctanh}v+v$. The derivative of this
last expression is $v^4(1-2v^2)/[(1-v^2)(3-2v^2)^2]$. Hence there is a
unique interior maximum at $v_0=0.790183317\ldots$. To obtain the shift of this maximum, we differentiate with respect to $v$ and expand about the stationary point of the 3PM
term. Keeping the first correction to its position, we get
\begin{equation}
 v_{\rm peak}=v_0-\frac{6\pi z}{P''(v_0)}
       \left.\frac{\mathrm{d}\mathcal F(\rho(v))}{\mathrm{d} v}\right|_{v_0}+\cdots
       =v_0+4.50200\,z+\cdots .
 \label{SM:eq:peak-shift}
\end{equation}
We differentiate Eq.~\eqref{SM:eq:Fclosed} and use $P''(v_0)=-9.8738643\ldots$ and $\mathrm{d}\mathcal F/\mathrm{d} v|_{v_0}=2.3582605\ldots$.
The mass ratio thus enters the overall factor in the angle but
drops out of the shift of the peak. This is the displacement of the maximum which reduces to $v_0$ as $GM/b\to0$. Locating the maximum of the truncated
curve in Fig.~\ref{SM:fig:peak} without expanding its position includes
higher powers of $z$. A dissipative deflection would require the
radiation reaction impulse. The expansion at fixed boost need
not be uniform as $v\to1$.

\end{document}


\nocite{Gibbons:1987ps,Garfinkle:1990qj,SenRotating,Sen1994duality,SenTorus,Manton:1981mp,Gibbons:1986cp,Ferrell:1987gf}
\nocite{Shiraishi:1992nq,HKT,Michelson,Gutowski:2000,Rahmfeld,KhuriOrtin,GK,Khuri:1995xq}
\nocite{GoldbergerRothstein,SM,DlapaRR,Tkachov,ChetyrkinTkachov,Laporta,LiteRed,HennCanonical}
\nocite{LeeCanonical,BDDT,AdamsWeinzierl,EllipticEpsilon,BroedelDuhrMatthes,PoegelWangWeinzierl2022,CYPeriods,CYScattering}
\nocite{BenekeSmirnov,Goncharov,ABSW,JuliRadiation,KhalilEMD,ShiraishiScat,Sakamoto,McCarthy:2018zze}
\nocite{Herdeiro:2021,Chowdhury:2024ngg,Chen:2024gmc,Wilson-Gerow:2023syq,JS,MSS,Camps:2017gxz,DamourPM}
\nocite{CheungRothsteinSolon,KMOC,PMEFT,WQFT,Bern3PM,GrallaLobo,Cheung:2024byb,PRZ}
\nocite{Bern4PM,DlapaPotential,Bern4PMTail,DlapaTail,Dlapa4PM,CaronHuotZahraee,EMD2PN,Julie:2017rpw}
\nocite{HirschmannEMD,KPboundary,InverseRadial,Sen:2026cutoff,Hawking:1996}

\linespread{1.045}\selectfont
\title{\texorpdfstring{{\normalfont\small\textsc{Supplemental Material}}\\[3pt]}{}%
\texorpdfstring{\Large}{ }The Missing Axion in Extremal Black Hole Scattering}
\author{Arpan Bhattacharyya}
\affiliation{Physics, Indian Institute of Technology Gandhinagar,
 Palaj, Gandhinagar, Gujarat 382055, India}
\author{Saptaswa Ghosh}
\affiliation{Centre for High Energy Physics, Indian Institute of Science,
 Bangalore, Karnataka 560012, India}
\author{Sounak Pal}
\affiliation{Physics, Indian Institute of Technology Gandhinagar,
 Palaj, Gandhinagar, Gujarat 382055, India}
\author{Anisha Sharma}
\affiliation{Physics, Indian Institute of Technology Gandhinagar,
 Palaj, Gandhinagar, Gujarat 382055, India}
\maketitle
\suppstyle

\section{The axion field of two moving charges}
\label{sec:chi}
At unit dilaton coupling the same quantity $S_W$ that sources the axion
in Eq.~\xref{(15)} determines whether the field $\vc Y_0$ in Eq.~\xref{(7)} can be
a curl~\cite{Shiraishi:1992nq,Khuri:1995xq}. Indeed, $\nabla\cdot\vc Y_0=-2S_W$. The spatial dependence of
$S_W$ explains the cancellation at 3PM and why the field close to each
black hole first enters at 4PM. Equation and figure numbers without
the prefix S refer to the Letter unless a different source is cited.
Citation numbers also follow the Letter.

\begin{figure}[!htb]
\centering
\raisebox{13pt}{%
\begin{tikzpicture}[x=1pt,y=1pt,font=\small]
 \node[panel] at (0,100) {(a)};
 \begin{scope}[shift={(21,25)}]
 \draw[iron!45,dashed] (-19,0)--(170,0);
 \draw[iron,line width=.85pt] (0,0)--(150,0);
 \draw[bgfield] (0,0)--node[above left=1pt] {$r_H$} (63,70)
                     --node[above right=1pt] {$r_L$} (150,0);
 \draw[flow] (63,0)--node[right=1pt] {$y$} (63,68);
 \draw[iron!65] (63,6)--(69,6)--(69,0);
 \draw[iron!60] (0,-6)--(0,-22) (150,-6)--(150,-22);
 \draw[flow,<->] (0,-16)--node[fill=white,inner sep=1.5pt] {$R$}(150,-16);
 \fill[umber] (0,0) circle (3.1pt) node[above left=2pt] {$H$};
 \fill (150,0) circle (3.1pt) node[above right=2pt] {$L$};
 \fill[iron] (63,70) circle(1.85pt) node[above=1.5pt] {$\vc x$};
 \end{scope}
\end{tikzpicture}}%
\hspace{13pt}%
\includegraphics[height=120.61272pt]{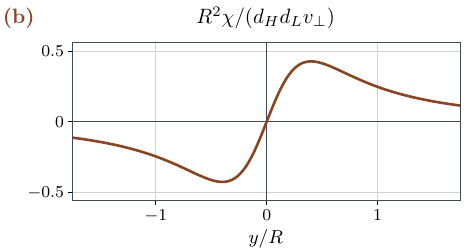}
\caption{(a) A section through the two centres normal to the orbital plane.
The positive $y$ axis is along $\vc R\times\vc v$.
(b) The potential on the perpendicular bisector, obtained by setting
$r_H=r_L=\sqrt{R^2/4+y^2}$ in Eq.~\eqref{eq:chi}. The axion changes sign
on crossing the orbital plane.}
\label{fig:geometry}
\end{figure}

Let $\vc R=\vc x_H-\vc x_L$, $R=|\vc R|$ and $\vc v=\dot{\vc R}$.
The vector $\vc T=\vc R\times\vc v$ has magnitude $Rv_\perp$.
At unit coupling $d_A=2GM_A$. For $h_A=d_A/r_A$ we have $\nabla h_A=-d_A(\vc x-\vc x_A)/r_A^3$. Since
$\vc x-\vc x_L=\vc x-\vc x_H+\vc R$, the source in Eq.~\xref{(8)} is
\begin{equation}
 S_W=(\vc v_L-\vc v_H)\cdot(\nabla h_H\times\nabla h_L)
 =-\frac{d_Hd_L\,\vc T\cdot(\vc x-\vc x_H)}{r_H^3r_L^3}.
 \label{eq:SW}
\end{equation}
The source vanishes for radial motion. For a transverse velocity
it changes sign across the orbital plane. The solution
of Eq.~\xref{(9)} bounded at the centres and vanishing at infinity is
\begin{equation}
 \chi=\frac{d_Hd_L\,\vc T\cdot(\vc x-\vc x_H)}
 {R\,r_Hr_L\,(r_H+r_L+R)} .
 \label{eq:chi}
\end{equation}
Here $\chi=\nabla\cdot\vc\Psi$ in the notation of Eq.~\xref{(24)}.
Let $y$ be the height above the orbital plane, so that
$\vc T\cdot(\vc x-\vc x_H)=Rv_\perp y$. The potential is odd in $y$,
bounded at the centres and falls off as $1/|\vc x|^2$ at infinity
(Fig.~\ref{fig:geometry}). At the heterotic coupling $a=-2\chi$,
which gives the contours in Fig.~\xref{1(a)} of the Letter.

Since $|\nabla\chi|=O(1/r_A)$ near each centre, there are no
surface terms and
\begin{equation}
 \int d^3x\,|\nabla\chi|^2=-\int d^3x\,\chi S_W
 =d_H^2d_L^2Rv_\perp^2\!\int\!
 \frac{y^2\,d^3x}{r_H^4r_L^4(r_H+r_L+R)} .
\label{eq:norm-integral}
\end{equation}
In prolate spheroidal coordinates $r_H+r_L=R\xi$ and $r_L-r_H=Rw$.
With $\varphi$ the azimuth about the line of centres,
\[
 y^2=\frac{R^2}{4}(\xi^2-1)(1-w^2)\sin^2\varphi,\quad
 r_Hr_L=\frac{R^2}{4}(\xi^2-w^2),\quad
 d^3x=\frac{R^3}{8}(\xi^2-w^2)\,d\xi\,dw\,d\varphi .
\]
Integrating over the azimuth we find
\begin{equation}
 \int d^3x\,|\nabla\chi|^2
 =\frac{8\pi d_H^2d_L^2v_\perp^2}{R^3}
 \int_1^\infty\!d\xi\int_{-1}^{1}\!dw\,
 \frac{(\xi-1)(1-w^2)}{(\xi^2-w^2)^3}
 =\frac{\pi d_H^2d_L^2v_\perp^2}{R^3}.
 \label{eq:norm}
\end{equation}
Expanding $(1-w^2/\xi^2)^{-3}$ and integrating term by term gives
\[
 \sum_{n=0}^{\infty}
 \frac{2(n+1)(n+2)}{(2n+1)(2n+3)(2n+4)(2n+5)}=\frac18.
\]
The same result follows from Eq.~\xref{(25)} for coincident partners
$B=C$ and $p=q$.

\topic{Sensitivity to the field near a centre}\label{sec:centre}
Near $H$ Eq.~\eqref{eq:chi} gives
\begin{equation}
 \chi\to\frac{d_H}{2}\,\vc n_H\cdot\vc W_H,\qquad
 \vc W_H=\frac{d_L\vc T}{R^3},
\label{eq:local-chi}
\end{equation}
with $\vc n_H=\nabla r_H$ and $|\vc W_H|=d_Lv_\perp/R^2$. Thus
$\nabla\chi\simeq(d_H/2r_H)[\vc W_H-\vc n_H(\vc n_H\cdot\vc W_H)]$
and a ball of radius $\varrho\ll R$ around $H$ contributes
\begin{equation}
 \int_{r_H<\varrho}d^3x\,|\nabla\chi|^2
 =\frac{2\pi}{3}\,\varrho\,\frac{d_H^2d_L^2v_\perp^2}{R^4}
 \left[1+O(\varrho/R)\right].
 \label{eq:smallball}
\end{equation}
Taking $\varrho=d_H$ in this estimate, we find from Eq.~\xref{(10)} at $n=1$
\begin{equation}
 \delta L_{\rm ball}=-\frac{d_H^3d_L^2v_\perp^2}{12\,G R^4}
 =-\frac83\,\frac{G^4M_H^3M_L^2}{R^4}\,v_\perp^2 .
\label{eq:ball-action}
\end{equation}
Thus the field at distances of order $d_H$ first affects the action at
4PM. A change in the inner boundary condition can induce a dipole
$\vc p\cdot\vc n_H/r_H^2$ with $|\vc p|=O(d_H^3|\vc W_H|)$.
It changes Eq.~\eqref{eq:norm} by $O(d_H^3 W_H^2)$. At 3PM it suffices
to treat the centres as point sources.

\topic{Axion exchange at small velocities}\label{sec:flat}
For arbitrary charges $q_A=\kappa M_A\eta_A$, the relevant
terms of Eq.~\xref{(3)} in canonically normalised fields are
\begin{equation}
 \mathcal L=-\tfrac14F_{\mu\nu}F^{\mu\nu}
 +\tfrac12(\partial a_{\rm can})^2
 +\tfrac{g_a}{4}\,a_{\rm can}F_{\mu\nu}\widetilde F^{\mu\nu},
 \label{eq:Lcan}
\end{equation}
where $g_a=\sqrt2\kappa\laa$. The dilaton factors contribute at higher
orders in $G$. To first order in the velocities,
\begin{equation}
 \vc E_A=-\frac{\eta_A}{\kappa}\nabla h_A,\qquad
 \vc B_A=\vc v_A\times\vc E_A ,
\label{eq:em-fields}
\end{equation}
where $h_A=2GM_A/r_A$. Only the cross terms contribute to
$\vc E\cdot\vc B$,
\begin{equation}
 \vc E\cdot\vc B=(\vc v_L-\vc v_H)\cdot(\vc E_L\times\vc E_H)
 =-\frac{\eta_H\eta_L}{\kappa^2}\,S_W .
\label{eq:em-source}
\end{equation}
With
$F_{\mu\nu}\widetilde F^{\mu\nu}=-4\vc E\cdot\vc B$, the
equation for the axion is
$\nabla^2a_{\rm can}=g_a\vc E\cdot\vc B$ to this order. In
terms of $a=\sqrt2\kappa\,a_{\rm can}$,
\begin{equation}
 \nabla^2a=-2\laa\eta_H\eta_L S_W,\qquad
 a=-2\laa\eta_H\eta_L\,\chi ,
\label{eq:axion-source}
\end{equation}
where $\chi$ is given in Eq.~\eqref{eq:chi}. For $\laa=\eta_H=\eta_L=1$
we recover Eq.~\xref{(15)}. The sign of $a$ depends on the orientation convention
and drops out of $16\pi G L_a=\tfrac12\int d^3x\,|\nabla a|^2$. Using
Eq.~\eqref{eq:norm}, we obtain
\begin{equation}
 L_a=2\laa^2\eta_H^2\eta_L^2\,
 \frac{G^3M_H^2M_L^2}{R^3}\,v_\perp^2 .
 \label{eq:La}
\end{equation}
For $\laa=\eta_H=\eta_L=1$ this cancels Eq.~\xref{(11)} at $\alpha=1$.
For equal charge-to-mass ratios, $L_a/\mu=2hu^3v_\perp^2$ with
$h=\laa^2\nu\eta^4$ and $u=GM/R$, as in the Letter.

\section{Axion exchange at 3PM for arbitrary velocities}
\label{sec:loop}
We use the worldline description of classical scattering~\cite{PMEFT,WQFT,KMOC}, with the electromagnetic and axion
couplings of Eq.~\xref{(3)}. The two photons entering an axion vertex must come from
different charges. If both came from the same straight worldline,
the vertex would contain
$\varepsilon_{\mu\nu\rho\sigma}u_A^\mu u_A^\nu k^\rho\ell^\sigma=0$.
This leaves the graph of Fig.~\ref{fig:third}, shown also in Fig.~\xref{2} of the Letter. We keep
$\sigma=u_H\cdot u_L$ and $\rho=\sqrt{\sigma^2-1}$ arbitrary
until we compare with the slow orbit.

\begin{figure}[!htb]
\centering
\begin{tikzpicture}[x=1pt,y=1pt,font=\small]
 \draw[umber,line width=1.1pt] (0,41)--(157,41);
 \draw[black,line width=1.1pt] (0,-41)--(157,-41);
 \node[left=3pt,text=umber] at (0,41) {$H$};
 \node[left=3pt] at (0,-41) {$L$};
 \foreach \x in {35,108} {
   \draw[photon] (\x,41)--(\x,0);
   \draw[photon] (\x,-41)--(\x,0);
   \fill[umber] (\x,41) circle (2.5pt);
   \fill (\x,-41) circle (2.5pt);}
 \draw[axion] (35,0)--(108,0);
 \foreach \x in {35,108} \node[dotmix] at (\x,0) {};
 \draw[flow] (24,34)--node[left,inner sep=2pt] {$k$} (24,8);
 \draw[flow] (24,-34)--node[left,inner sep=2pt] {$\ell$} (24,-8);
 \draw[flow] (119,8)--node[right,inner sep=2pt] {$k-q$} (119,34);
 \draw[flow] (119,-8)--node[right,inner sep=2pt] {$\ell+q$} (119,-34);
 \draw[flow] (53,8)--node[above,inner sep=1.6pt] {$k+\ell$} (90,8);
 \node[text=umber,below=1pt] at (71.5,0) {$a$};
 \node at (183,0) {$\displaystyle\equiv$};
 \node[source] (jl) at (216,0) {$j_0$};
 \node[mix] (ml) at (269,0) {$B_1$};
 \node[mix] (mr) at (332,0) {$B_1$};
 \node[source] (jr) at (385,0) {$j_0$};
 \draw[photon] (jl)--(ml);
 \draw[axion] (ml)--(mr);
 \draw[photon] (mr)--(jr);
 \node[above=3pt] at (242.5,0) {$\gamma$};
 \node[above=3pt,text=umber] at (300.5,0) {$a$};
 \node[above=3pt] at (358.5,0) {$\gamma$};
\end{tikzpicture}
\caption{Axion exchange at 3PM. Each vertex receives a photon from each
worldline. Absorbing the two photons from $H$ into the background
gives the insertions $B_1$ on the right.}
\label{fig:third}
\end{figure}

We add the sources
$-\sum_Aq_A\int d\tau\,u_A\cdot A$ to Eq.~\eqref{eq:Lcan}. On
the straight orbits $x_A=b_A+u_A\tau$ the potentials are
\begin{equation}
 A_A^\mu(x)=q_Au_A^\mu\!\int\!\frac{d^4k}{(2\pi)^4}\,
 2\pi\delta(k\cdot u_A)\,
 \frac{e^{-ik\cdot(x-b_A)}}{-k^2}.
\label{eq:straight-potentials}
\end{equation}
The axion couples to
$J=\tfrac{g_a}{4}F\widetilde F$. The cross term is
$J=g_a\varepsilon^{\mu\nu\rho\sigma}
\partial_\mu A^H_\nu\partial_\rho A^L_\sigma$. Eliminating the
axion with the time-symmetric propagator gives
\begin{equation}
 \Delta I_a^{(3)}=\frac12\int\!\frac{d^4p}{(2\pi)^4}\,
 J(p)J(-p)\,{\rm P}\frac{1}{-p^2},
 \label{eq:eff}
\end{equation}
where P denotes the principal value. In the rest frame of $H$,
with $L$ moving along $z$, the constraint $k\cdot u_H=0$ gives
$k=(0,\vc k_\perp,k_z)$. We solve $\ell\cdot u_L=0$ by
$\ell=(\rho\ell_z,\vc\ell_\perp,\sigma\ell_z)$. The Jacobian is
unity and $-\ell^2=\vc\ell_\perp^2+\ell_z^2\equiv\vc\ell^2$. In
these variables
$\varepsilon^{\mu\nu\rho\sigma}k_\mu u_{H\nu}\ell_\rho u_{L\sigma}
=\pm\rho N(\vc k,\vc\ell)$ and
\begin{equation}
 -(k+\ell)^2=(\vc\ell+\vc V)^2-w^2\equiv D,
\label{eq:wave}
\end{equation}
with $\vc V=(\vc k_\perp,\sigma k_z)$ and $w=\rho|k_z|$. The
momenta leaving the second vertex are $k-q$ and $\ell+q$.
The transfer obeys $q\cdot u_H=q\cdot u_L=0$, giving
$\int d^4q\,\delta(q\cdot u_H)\delta(q\cdot u_L)
=\rho^{-1}\int d^2\vc q$. Each vertex contributes a factor of
$\rho$ and the interchange of the two vertices gives the factor
$1/2$ in Eq.~\eqref{eq:eff}. Writing
$N(\vc k,\vc\ell)=(\vc k_\perp\times\vc\ell_\perp)_z$, we obtain
Eq.~\xref{(28)} of the Letter for Fig.~\ref{fig:third},
\[
\begin{aligned}
 \Delta I_a^{(3)}
 &=\frac{g_a^2q_H^2q_L^2\,\rho}{2}
 \int\!\frac{d^2\vc q}{(2\pi)^2}\,
 e^{i\vc q\cdot\vc b}\,\mathcal I(\vc q),\\[2pt]
 \mathcal I(\vc q)
 &=\operatorname{Re}\!\int\!\frac{d^3\vc k\,d^3\vc\ell}{(2\pi)^6}\,
 \frac{N(\vc k,\vc\ell)\,N(\vc k-\vc q,\vc\ell+\vc q)}
 {\vc k^2(\vc k-\vc q)^2\,\vc\ell^2(\vc\ell+\vc q)^2\,(D-i0)} .
\end{aligned}
\]
Only the axion can go on shell. The real part implements the
principal value in Eq.~\eqref{eq:eff}. At nonzero transfer the
numerator suppresses each soft photon. It also vanishes quadratically
as $\vc k_\perp+\vc\ell_\perp\to0$. Taking just one loop momentum
large gives $\int^\infty dk/k^2$. The logarithm comes from scaling
both momenta together. With an ultraviolet cutoff $\Lambda$,
\begin{equation}
 \mathcal I(\vc q)=-\frac{c}{2}\log\frac{\vc q^2}{\Lambda^2}
 +\text{const}.
\label{eq:transfer-log}
\end{equation}
The constant contributes only at $b=0$. Setting $\vc q=0$ in the
large-momentum region isolates $c$,
\begin{equation}
 c\int\!\frac{dk}{k}=\operatorname{Re}\!\int\!
 \frac{d^3\vc k}{(2\pi)^3}\frac{1}{\vc k^4}
 \int\!\frac{d^3\vc\ell}{(2\pi)^3}\,
 \frac{N(\vc k,\vc\ell)^2}{\vc\ell^4\,(D-i0)} .
 \label{eq:c}
\end{equation}

Take the $x$ axis along
$\vc k_\perp$. Then $N=k_\perp\ell_y$ and $\vc V$ has no
component along $y$. With a Feynman parameter $x$ and
$\vc L=\vc\ell+x\vc V$,
\begin{equation}
 \frac{1}{\vc\ell^4D}=\int_0^1\!dx\,
 \frac{2(1-x)}{(\vc L^2+\Delta)^3},\qquad
 \Delta=x\vc V^2(1-x-\alpha_0),
\label{eq:parameter}
\end{equation}
where $\alpha_0=w^2/\vc V^2<1$. Using
$\int d^3\vc L\,L_y^2/(\vc L^2+\Delta)^3
=\pi^2/(4\sqrt\Delta)$,
\begin{equation}
 \operatorname{Re}\!\int\!\frac{d^3\vc\ell}{(2\pi)^3}
 \frac{\ell_y^2}{\vc\ell^4D}
 =\frac{1}{16\pi|\vc V|}\int_0^{1-\alpha_0}\!
 \frac{(1-x)\,dx}{\sqrt{x(1-\alpha_0-x)}}
 =\frac{1+\alpha_0}{32|\vc V|}.
\label{eq:integrated-bubble}
\end{equation}
The interval $x>1-\alpha_0$ contributes only to the imaginary
part. The substitution $x\to1-x$ gives Eq.~\xref{(29)}.

For the remaining integration let $y=k_z/|\vc k|$. Then
$k_\perp^2=\vc k^2(1-y^2)$,
$|\vc V|=|\vc k|\sqrt{1+\rho^2y^2}$ and
$1+\alpha_0=(1+2\rho^2y^2)/(1+\rho^2y^2)$. Equation
\eqref{eq:c} becomes
\begin{equation}
 c=\frac{2\pi}{(2\pi)^3}\,\frac{1}{32}\int_{-1}^{1}\!dy\,
 \frac{(1-y^2)(1+2\rho^2y^2)}{(1+\rho^2y^2)^{3/2}}
 =\frac{\mathcal A(\rho)}{128\pi^2},
\label{eq:angular}
\end{equation}
with
$\mathcal A(\rho)=4\sigma\rho^{-3}(\sigma\arccosh\sigma-\rho)$.
This gives Eq.~\xref{(30)}.

For $b>0$,
$\int d^2\vc q\,e^{i\vc q\cdot\vc b}\log\vc q^2/(2\pi)^2
=-1/(\pi b^2)$. Hence
\begin{equation}
 \Delta I_a^{(3)}=\frac{g_a^2q_H^2q_L^2\,\rho\,\mathcal A(\rho)}
 {512\pi^3b^2}
 =\frac{2\laa^2G^3M_H^2M_L^2}{b^2}\,\eta_H^2\eta_L^2\,
 \rho\,\mathcal A(\rho),
\label{eq:three-action}
\end{equation}
where we used $g_a^2=2\kappa^2\laa^2$,
$q_A^2=\kappa^2M_A^2\eta_A^2$ and $\kappa^6=512\pi^3G^3$. This
reproduces Eq.~\xref{(16)}. Differentiating at fixed energy gives
Eq.~\xref{(17)}, whose slow expansion at the heterotic coupling is
Eq.~\xref{(18)} for extremal charges. Since $\mathcal A(0)=4/3$,
\begin{equation}
 \Delta I_a^{(3)}\to\frac83\,\laa^2\eta_H^2\eta_L^2\,
 \frac{G^3M_H^2M_L^2}{b^2}\,\rho .
\label{eq:three-slow}
\end{equation}
Integrating Eq.~\eqref{eq:La} along the straight orbit gives
the same result since $\int dt\,v_\perp^2/R^3=4v_\infty/(3b^2)$
and $\rho=v_\infty+O(v_\infty^3)$.

\section{Dipole radiation and weakly bound orbits}
\label{sec:rad}

For equal charge-to-mass ratios the two leading dipoles vanish in
the centre-of-mass frame. To see this, consider the vector and
scalar moments
\begin{equation}
 \vc D_e=\sum_Aq_A\vc x_A,\qquad
 \vc D_\phi=\sum_A\alpha_AM_A\vc x_A ,
\label{eq:dipoles}
\end{equation}
where $\alpha_A=d\log m_A/d\phi$ is the scalar charge per unit
mass~\cite{Julie:2017rpw,KhalilEMD,JuliRadiation}. At unit coupling $\alpha_A=\eta_A^2$. For
$\eta_H=\eta_L$ both moments are proportional to
$\sum_AM_A\vc x_A=M\vc x_{\rm cm}$, whose second time derivative
vanishes at this order. The electric and scalar dipoles therefore
do not radiate. Quadrupole losses enter at higher order in velocity
and do not affect the conservative action at $O(v^2)$.

\topic{Binding energy and periastron advance}\label{sec:bound}
The relation between scattering data and bound-orbit invariants
has been discussed in Refs.~\cite{KPboundary,InverseRadial,PMEFT}.
In maximal supergravity the periastron advance provides a test of
hidden symmetry~\cite{CaronHuotZahraee,PRZ}.
At exact extremality there is no Newtonian attraction to support
a Kepler orbit. We therefore first calculate the two frequencies
for $\eta_H=\eta_L=\eta$ with $\eta^2<1$. Let
$\mathcal C=(1-\eta^2)^2$ and $j=J/(GM\mu)$. In units $GM=1$
we have $u=1/R$. The term $2hu^3v_\perp^2$ in the reduced Lagrangian
changes the angular kinetic energy. Allowing also for a static term,
the perturbation in Eq.~\xref{(20)} gives
\begin{equation}
 \frac{\mathcal H}{\mu}=\frac{p_r^2}{2}+\mathcal W(u),\qquad
 \mathcal W=\frac{j^2u^2}{2}-\mathcal Cu
 -\frac12g\,\mathcal Cu^4-2hj^2u^5 .
\label{eq:circular-H}
\end{equation}
We keep terms linear in $g$ and $h$ and suppress lower-order
post-Newtonian terms independent of these coefficients.
For a circular orbit $d\mathcal W/du=0$, which gives
\begin{equation}
 \frac{j^2u}{\mathcal C}=1+(10h+2g)u^3 .
\label{eq:circular-J}
\end{equation}
The azimuthal frequency is
$\Omega_\phi=\partial\mathcal H/\partial J$, that is
$GM\Omega_\phi=ju^2(1-4hu^3)$. Hence
\begin{equation}
 (GM\Omega_\phi)^2=\mathcal Cu^3\left[1+2(h+g)u^3\right],
 \quad u=x\left[1-\tfrac23(h+g)x^3\right],
\label{eq:circular-Omega}
\end{equation}
with $x=[(GM\Omega_\phi)^2/\mathcal C]^{1/3}$. The energy on
the circular orbit is
\begin{equation}
 \frac{\mathcal W}{\mathcal C}
 =-\frac u2+\left(3h+\frac g2\right)u^4
 =-\frac x2+\left(\frac{10h}{3}+\frac{5g}{6}\right)x^4 .
\label{eq:circular-E}
\end{equation}
The radial frequency follows from
$(GM\Omega_r)^2=u^4\,d^2\mathcal W/du^2$,
\begin{equation}
 (GM\Omega_r)^2=\mathcal Cu^3\left[1-(30h+4g)u^3\right],
 \quad
 \frac{\Omega_\phi}{\Omega_r}=1+(16h+3g)x^3 .
\label{eq:circular-K}
\end{equation}
Thus $\Delta\widehat E_4=5g/6+10h/3$ and
$\Delta\widehat K_3=3g+16h$. The static coefficient drops out
of
\begin{equation}
 \Delta\!\left(\widehat K_3-\tfrac{18}{5}\widehat E_4\right)=4h .
 \label{eq:four-h}
\end{equation}
For the axion, Eq.~\eqref{eq:La} gives
$h=\laa^2\nu\eta^4$ along the family of nonextremal orbits.
For scattering at extremality, the slow limit of Eq.~\xref{(17)}
changes the coefficient of $z^3$ by $16\laa^2\nu/3$, so that
$4h=\tfrac34\eta^4\,\Delta\Theta^{\rm ext}_{3,\rm slow}$, as in Eq.~\xref{(21)}.

In pure EMD, Eq.~\xref{(11)} at $\alpha=1$ reads
$\delta L^{(2)}/\mu=-2\nu u^3v_\perp^2$. It is derived at
extremality. The terms of $O(v^2)$ in the Lagrangian are
continuous in the charges, so the same term is present for
$\eta\to1$. It corresponds to $h=-\nu$. By
Eq.~\eqref{eq:four-h} the EMD correction contributes $-4\nu$ to
$\widehat K_3-\tfrac{18}{5}\widehat E_4$ in this limit, relative
to the value implied by the pairwise Lagrangian~(13). The axion
adds $4\laa^2\nu$. For $\laa^2=1$ the two cancel.

\section{Moving boundaries and the fields of the centres}
\label{sec:boundaries}
The exterior of a moving binary changes with time. Consequently
a time derivative in the action contributes a flux through the
small spheres surrounding the centres. We retain this flux
before taking their radii to zero. In this section $r$ denotes
the separation and $R$ the radial coordinate of a single hole.

Using the fields in Eqs.~\xref{(4) and (5)}, let $U=\dot H-\vc s\cdot\nabla H$, $S_{ij}=\partial_{(i}s_{j)}$,
$\vartheta=S_{ii}$ and $\vc B=\nabla\times\vc A$. Before
including the axion the velocity-dependent density is
\begin{align}
 \mathcal L_2={}&n(1-2n)H^{2n-2}U^2+2nH^{2n-1}U\vartheta\nonumber\\
 &+H^{2n}(S_{ij}S_{ij}-\vartheta^2)-H^{2-2n}B^2\nonumber\\
 &+2\sqrt n\,\nabla H\cdot(\dot{\vc A}-\mathcal L_{\vc s}\vc A).
\label{eq:kinetic}
\end{align}
Here $\mathcal L_{\vc s}$ acts on a one-form. Away from the centres
$\nabla\dot H=-\nabla\times\vc W$. For arbitrary $\vc s$ and
$\vc A$ one then obtains
$\mathcal V+n(1-2n)H^{2n-2}\dot H^2$ plus
$2\sqrt n\,\partial_t(\nabla H\cdot\vc A)+\nabla\cdot\vc{\mathcal J}$,
where the current in Eq.~\xref{(22)} of the Letter is
\begin{equation}
\begin{aligned}
 \vc{\mathcal J}={}&H^{2n}[(\vc s\cdot\nabla)\vc s-\vartheta\vc s]
 +nH^{2n-1}(2\dot H\vc s-s^2\nabla H)\\
 &+2\sqrt n\,[\vc W\times\vc\beta-(\vc s\cdot\vc A)\nabla H].
\end{aligned}
 \label{eq:adm-current}
\end{equation}
At $n=1$ the axion adds $-\laa a(2\vc K/H-\vc Y/H^2)$ to the
current and completes Eq.~\xref{(14)}.

The spheres move with the centres. To determine the surface term,
let $D(t)$ be the exterior, $\vc n$ its outward normal and
$f=\nabla H\cdot\vc A$. For spheres $S_A$ of fixed coordinate radius,
\begin{equation}
 \int_{D(t)}\partial_t f\,d^3x
 =\frac{d}{dt}\int_{D(t)}f\,d^3x
 -\sum_A\int_{S_A}f\,\vc v_A\cdot\vc n\,dS .
 \label{eq:transport}
\end{equation}
Only the first term is a total time derivative. The second adds
$-2\sqrt n\,\vc v_A f$ to the current on each sphere, with the
normal pointing into the ball.

Subtract $nH^{2n-1}\nabla E_v$, $E_v=\sum_A h_A v_A^2$,
from this current and add its divergence to the bulk. With
$\vc t=\vc s+\vc v_A$ the singular boost terms linear in $\vc t$
form $\nabla\times(H^{2n}\vc v_A\times\vc t)$. The terms left
at $\vc t=0$ are $H^{2n-1}$ times regular curls and harmonic
gradients. Their flux vanishes since the angular dependence
of $H$ starts at relative order $r_A^2$. At $n=1$ the
bounds below remove the remaining flux. The subtraction
at infinity provides the free term, giving the algebraic
action on spheres of vanishing radius
\begin{equation}
 L_0=\frac12\sum_A M_Av_A^2+
 \frac{n(2n-1)}{16\pi G}\operatorname{FP}\!\int d^3x\,H^{2n-2}
 \big(\nabla H\cdot\nabla E_v-\dot H^2-W^2\big).
\label{eq:baseline}
\end{equation}
This is Eq.~\xref{(23)} of the Letter, with FP denoting the finite
part. At $n=1$ integration by parts gives Eq.~\xref{(13)}. For a binary with $B$ at rest the
bracket is $v_A^2\nabla h_A\cdot\nabla h_B$. The spatial integral
is $4\pi d_A d_B v_A^2/R_{AB}$, giving precisely the coefficient
$GM_AM_B/R_{AB}$ at unit coupling.

\topic{The axion and the shift}
A divergence-free field with zero flux through each small
sphere is a global curl. These conditions suffice since
the spheres generate the second homology of the punctured
space and the dual two-form is then exact.
To exhibit the solution at all
centres, put $\vc R_{AB}=\vc x_A-\vc x_B$, $s_{AB}=r_A+r_B$,
$\vc T_{AB}=\vc R_{AB}\times(\vc v_A-\vc v_B)$ and
$\Phi_{AB}=-R_{AB}^{-2}\log(1+R_{AB}/s_{AB})$. With
$\vc\Psi=\sum_{A<B}d_A d_B\vc T_{AB}\Phi_{AB}$, the identity
$\nabla^2\Phi_{AB}=1/(r_A r_B s_{AB}^2)$ gives
$\chi=\nabla\cdot\vc\Psi$. At $\laa=1$, $\vc\beta=-\vc D$ and
\begin{equation}
\begin{aligned}
 a&=-2\nabla\cdot\vc\Psi,\\
 \vc\omega&=2\nabla\times\vc\Psi-2\vc D-\sum_A h_A^2\vc v_A\\
 &\quad-2\sum_{A<B}\frac{d_A d_B}{s_{AB}}
 \left(\frac{\vc v_A}{r_A}+\frac{\vc v_B}{r_B}\right).
\end{aligned}
\label{eq:pair-fields}
\end{equation}
At distances large compared with the separation and small compared
with a radiation wavelength, the instantaneous dipole field is
\[
 a\simeq-\frac{4G^2M}{R_{HL}}\,
          \frac{\vc L\cdot\hat{\vc x}}{r^2},
 \qquad \vc L=\mu\,\vc T_{HL},\qquad r=|\vc x| .
\]
Here $\vc L$ is the mechanical angular momentum. The conserved
angular momentum of Eq.~\xref{(13)} is $(1+2GM/R_{HL})\vc L$.
Even on a straight orbit the dipole changes as $R_{HL}$ varies.
The outgoing field can therefore contain a radiative $1/r$ term.
For a circular orbit this leading dipole is constant.

Near each centre we require $\vc s+\vc v_A=O(r_A^2)$,
$\vc A=\vc A_A+O(r_A)$, $a=O(1)$ and the corresponding
derivative bounds. Equation~\eqref{eq:pair-fields} satisfies these bounds. Indeed at $n=1$,
\[
\begin{aligned}
 \vc k&=\vc B+\nabla\times(H\vc t)+
 \sum_{B\ne A}\nabla h_B\times(\vc v_B-\vc v_A),\\
 \vc T&=\nabla\times\vc t+2\vc B/H-\nabla a/H^2
 \qquad(\laa=1).
\end{aligned}
\]
Hence $\vc k=O(1)$ and $\vc T=O(r_A)$. The singularities of
$\vc T$ and, once $\vc T=0$, of $\vc k$ are removable.
In the surface current the curl linear in $\vc t$ has zero flux.
The terms $H^2t\,\partial t$, $Ht^2\partial H$ and
$a(\vc T+\nabla a/H^2)$ are all $O(r_A)$. The comoving potential
and tube area are $O(r_A)$, while the lapse times the spatial
mean curvature stays bounded on an orthogonal tube~\cite{Hawking:1996}.
We keep the extremal
masses and charges fixed.

{\color{blue}\topic{Dependence on the excised region}
Is the correction an artefact of excising spheres which move with the
centres? It is not, for four reasons. First, Eq.~\xref{(10)} is a convergent
integral over all space. Since $|\nabla\chi|=O(1/r_A)$, any region within a
distance $\varrho$ of a centre contributes $O(\varrho)$
[Eq.~\eqref{eq:smallball}], and the flux of $\chi\nabla\chi$ through its
boundary is also $O(\varrho)$. The 3PM coefficient is therefore the same for
every excised region which shrinks to the centre, whatever its shape and
whether or not it moves. Second, the moving boundary enters only through
the transport identity~\eqref{eq:transport}. The centres must be excluded
at all times, so the domain necessarily follows them. Third, the axion term
at 3PM is also obtained from the fields of two point charges in flat space,
where there is no boundary [Eq.~\eqref{eq:La}]. It is equal and opposite to
Eq.~\xref{(11)} at $\alpha=1$, and both are governed by the same potential
$\chi$. Fourth, at 4PM, where the region near a centre first matters, the
matching radius drops out [Eqs.~\eqref{eq:four-outer}
and~\eqref{eq:four-inner}], and the mode at the centre is the limit of the
regular solution at a nonextremal horizon (Sec.~\ref{sec:four-match}).
The statement to all orders in $G$ uses the bounds stated above.}

\topic{Overlap of two pairs}
For Eq.~\xref{(12)} put $s=r_A$, $x=p/q$ and
$u_\ell=s_<^\ell/s_>^{\ell+1}$ with $s_<,s_>$ the lesser
and greater of $s,p$. About the ray the coefficients of
$\sin\varphi\,P_\ell^1(\cos\theta)$ in $-S_{AB}$ and
$\chi_{AB}$, up to a common factor $\pm d_A d_B v_A$, are
\[
 \frac{u_\ell}{s^3},\qquad
 \left(\frac{1}{2\ell s_<}-\frac{1}{2(\ell+1)s_>}\right)u_\ell .
\]
The second solves the radial Poisson equation with continuous
first derivative at $p$. For $I_{pq}=-\int\chi_{AB}S_{AC}\,d^3x$,
orthogonality and radial integration split at $p,q$ give
\begin{equation}
\begin{aligned}
 \frac{q^3 I_{pq}}{\pi d_A^2d_Bd_Cv_A^2}
 &=\sum_{\ell=1}^\infty\frac{x^{\ell-2}}2
 \left(\frac{\ell+1}{2\ell-1}-x+\frac{\ell x^2}{2\ell+3}\right)\\
 &=1/x .
\end{aligned}
\label{eq:series}
\end{equation}
Shifting the summation indices cancels every power except
$x^{-1}$. The diagonal $p=q$ gives the binary norm.
Since $|\nabla\chi|=O(1/r_A)$, excising a region of size
$d_A$ changes the action by $O(d_A^3d_B^2v^2/(G R_{AB}^4))$.
This is 4PM. For general $\alpha$ Eq.~\xref{(11)}
is an exterior result at fixed monopoles.

\topic{Dipole at a nonextremal horizon}\label{sec:dip}
For a nonextremal centre let $d=r_-$, $\Delta=r_+-r_->0$,
$R=r_{\rm GM}-d$, $Q^2=d(d+\Delta)$ and $C_R=R(R+d)$.
The static metric is $Fdt^2-dR^2/F-C_Rd\Omega^2$, where
$F=(R-\Delta)/(R+d)$, $H=1+d/R$, $\mathcal A_t=QF/(d+\Delta)$.
Thus $\Delta=R_{\rm h}$ in the Letter. With zero independent spin
and $\laa=1$, the ansatz of Eq.~\xref{(26)} gives
\begin{equation}
\begin{aligned}
 C_R^2\Omega'&=2Q\mathcal B,\\
 [(1-\Delta/R)\mathcal B']'&=
 \frac{2\mathcal B}{R^2}+Q\Omega'+\frac{Q\alpha_1}{(R+d)^2},\\
 [R(R-\Delta)H^{-2}\alpha_1']'&=
 \frac{2\alpha_1}{H^2}+\frac{4Q\mathcal B}{(R+d)^2}.
\end{aligned}
\label{eq:dipole}
\end{equation}
For an applied field $B_0$ the regular solution (27) is
$\mathcal B=B_0 R^2/2$, $\Omega=QB_0F/(d+\Delta)$ and
$\alpha_1=-QB_0$. As $\Delta\to0^+$ we recover the dipole
$-d\vc n_A\cdot\vc W_{\rm reg}$ of Eq.~\eqref{eq:pair-fields}
in the rest frame of $A$, where $\vc n_A=\nabla r_A$.
For differences $b_1,a_1$ at fixed applied field and no
axion gradient at infinity, multiply the last two equations
by $4b_1,a_1$ and integrate by parts. This gives
\begin{equation}
\begin{aligned}
0=\int_\Delta^\infty dR\,\bigg[&
4(1-\Delta/R)b_1'^2+\frac{R(R-\Delta)}{H^2}a_1'^2\\
&+\frac{8b_1^2}{R^2}
+\frac{2}{H^2}\left(a_1+\frac{2Qb_1}{R^2}\right)^2\bigg].
\end{aligned}
 \label{eq:regular}
\end{equation}
Regularity at the horizon and decay of the difference at
infinity remove the surface terms. Hence $b_1=a_1=0$.
The first equation then fixes $\Omega$ up to a rigid rotation.
We choose the frame in which $\Omega(\Delta)=0$.
This argument concerns the stationary dipole only.

\topic{Supersymmetric embedding}
The embedding of dilatonic black holes in extended supergravity is
discussed in Refs.~\cite{KhuriOrtin,HKT,SenTorus}.
In Sen's $\mathcal N=4$
theory~\cite{Sen1994duality} take equal momentum and winding
charges~\cite{Khuri:1995xq,Rahmfeld}. Set $\mathsf M=1$,
$F^I=e^I\mathcal F/\sqrt2$, where $e=(e_1+e_7)/\sqrt2$ is a
unit eigenvector of the $O(6,22)$ metric $\mathsf L$ with
$\mathsf L e=e$. Since $\{\delta\mathsf M,\mathsf L\}=0$,
$e^T\delta\mathsf M e=0$. The remaining moduli are unsourced
whereas $e^T\mathsf L e=1$ retains the axion coupling.
In the Bogomol'nyi--Prasad--Sommerfield (BPS) moduli
potential of Gutowski and Papadopoulos~\cite{Gutowski:2000},
we set two of the four harmonic functions in Eq.~(8.31) to unity and the other two to $H$. The potential reduces to $\int d^3x\,H^2$ up to normalisation.
A quadratic potential can couple at most two centres. In Eq.~(3.1) of Michelson~\cite{Michelson}
putting $Q_{1A}=Q_{RA}=d_A$, $Q_{5A}=Q_{EA}=0$ gives
$d_Ad_B/(4G)=GM_AM_B$ for each pair.

\section{Slow scattering in pure EMD at 4PM}
\label{sec:four-emd}
At 4PM the dipole field gives a logarithm of the separation.
Its coefficient can be found far from the horizon, whereas the
constant accompanying it depends on the solution near the hole.
We calculate the two terms separately in pure EMD and for
axion exchange. Both calculations use $\alpha=1$, fixed monopoles
and the same regular dipole prescription at zero independent spin.
This choice matters because the extremal horizon has zero
area~\cite{Herdeiro:2021}. Here $r$ is the separation, $z=GM/b\ll1$ and $\vc T$ denotes
the constraint field of the Letter.

Let $A$ be at rest and $B$ its companion. Write $s=r_A$,
$d=d_A=2GM_A$ and $B_0=|\vc W(\vc x_A)|=d_Bv_\perp/r^2$.
Axion exchange requires two photons from each body. The slow
probe deflection has no quartic term. The remaining mass factors are
$M_A^3M_B^2$ and $M_B^3M_A^2$, with logarithms of the individual
radii. We retain the term quadratic in $M_B$ and add its image
under $A\leftrightarrow B$.
We put $\mathcal N_A=d^3B_0^2/(6G)$ and define
\begin{equation}
 p_*=\frac{1+\sqrt{17}}2,\qquad
 C_*=\gamma_E+\psi(p_*),
 \label{eq:four-norm}
\end{equation}
where $\psi$ is the digamma function. Each contribution includes
its power of $G$.

\topic{Radial Green functions}
With $\laa=0$ put $\vc T=\nabla\tau$. Both $\vc k$ and $\vc Y$
are curls. Hence
\begin{equation}
 \begin{aligned}
 \nabla\cdot(2H\vc k-H^2\nabla\tau)&=2S_W,\\
 \nabla\times(\vc k-H\nabla\tau)&=0 .
 \end{aligned}
 \label{eq:four-constraints}
\end{equation}
The second constraint gives $\int k^2=\int H\vc k\cdot\nabla\tau$.
Using the first constraint in the action (14), we obtain
$16\pi G\Delta L=-\int \tau S_W\,d^3x$. In the EMD dipole
$\vc k$ can be $O(1/s)$, whereas $\tau=O(s)$ up to a constant.
The surface terms vanish with the radius of the sphere. We have
not imposed the stronger bound on $\vc k$ used in deriving
Eq.~\xref{(15)} with the axion.

In the operator in Eq.~\eqref{eq:four-constraints} retain
$H=1+d/s$. The source $S_W=\nabla h_A\cdot\vc W$ already
contains one power of $M_B$. Put $\xi_A=d/r$ and $y=s/r$,
$L_\ell=\ell(\ell+1)$ and $q_\ell=\sqrt{2L_\ell}$.
For a harmonic $Y_\ell=P_\ell^1(\cos\theta)\sin\varphi$ as in
Eq.~\eqref{eq:series}, suppress the factor $d_Bv_\perp/r$ and write
\[
 \tau=\tau_\ell Y_\ell,\quad
 r\vc k=\frac{L_\ell g_\ell}{y^2}Y_\ell\vc n_A
       +\frac{g_\ell'}{y}\nabla_\Omega Y_\ell .
\]
Here a prime denotes $d/dy$. With $u_\ell=y_<^\ell/y_>^{\ell+1}$,
where $y_<,y_>$ are the lesser and greater of $y,1$, choose
the azimuth so that $r^2S_W=-\xi_A u_\ell Y_\ell/y^3$.
The two combinations $w_\pm=(y+\xi_A)\tau_\ell\pm q_\ell g_\ell$
obey
\begin{equation}
 \begin{aligned}
 {\cal D}_\pm w_\pm&=\frac{2\xi_A u_\ell}{y(y+\xi_A)},\\
 {\cal D}_\pm&=\frac{d^2}{dy^2}-\frac{L_\ell}{y^2}
 \pm\frac{q_\ell\xi_A}{y^2(y+\xi_A)} .
 \end{aligned}
 \label{eq:four-radial}
\end{equation}
Let $U_\pm$ be regular at the centre and $V_\pm$ decay at infinity.
Normalise them at large $y$ to $y^{\ell+1}$ and $y^{-\ell}$,
respectively. Their Wronskian is $-(2\ell+1)$. Writing
$f_\ell(y)=2\xi_A u_\ell(y)/[y(y+\xi_A)]$, the radial
integrals with these boundary conditions are
\begin{equation}
 w_\pm(y)=-\frac{1}{2\ell+1}\left[
 V_\pm(y)\int_0^y U_\pm(t)f_\ell(t)\,dt
 +U_\pm(y)\int_y^\infty V_\pm(t)f_\ell(t)\,dt\right].
 \label{eq:radial-green}
\end{equation}
The derivative of $yu_\ell$ jumps by $-(2\ell+1)$ at $y=1$.
In fact $\mathcal D_\pm(yu_\ell)=\pm q_\ell f_\ell/2
-(2\ell+1)\delta(y-1)$. This gives
\begin{equation}
 w_\pm(y)=\frac{\pm2}{q_\ell}
 \big[yu_\ell(y)-U_\pm(y_<)V_\pm(y_>)\big].
 \label{eq:radial-solution}
\end{equation}
Using $\int Y_\ell^2d\Omega=2\pi L_\ell/(2\ell+1)$ and
$\tau_\ell=(w_++w_-)/[2(y+\xi_A)]$ in the action, we obtain
\begin{equation}
 16\pi G\left.\Delta L\right|_{M_B^2}
 =\frac{d_B^2v_\perp^2}{r}
 \sum_{\ell\ge1}\frac{\pi L_\ell}{2(2\ell+1)}
 \int_0^\infty f_\ell(y)\big[w_+(y)+w_-(y)\big]\,dy .
 \label{eq:emd-partial-integral}
\end{equation}
To evaluate this integral, apply $\mathcal D_\pm$ to $yu_\ell$
and integrate by parts. The regular and decaying solutions remove
the surface terms at zero and infinity, respectively. We obtain
\[
 \int_0^\infty f_\ell w_\pm\,dy
 =\frac{\pm2}{q_\ell}\left[
 \int_0^\infty f_\ell\,y u_\ell\,dy+(2\ell+1)w_\pm(1)\right].
\]
The first integral is common to the two modes and cancels in the sum. Substituting
Eq.~\eqref{eq:radial-solution} in the remaining term gives
\begin{equation}
 16\pi G\left.\Delta L\right|_{M_B^2}
 =-\frac{\pi d_B^2v_\perp^2}{r}\sum_{\ell\ge1}{\cal P}_\ell,\qquad
 {\cal P}_\ell=\sum_{\pm} U_\pm(1)V_\pm(1)-2 .
 \label{eq:four-modes}
\end{equation}

We expand the two homogeneous solutions of Eq.~\eqref{eq:four-radial}
as $y^\beta\sum_{j\ge0}a_j(\xi_A/y)^j$. For $\beta=\ell+1,-\ell$ and $a_0=1$, the recursion is
\[
 j(j+1-2\beta)a_j=\mp q_\ell\sum_{k=1}^j(-1)^{k-1}a_{j-k}.
\]
For $\ell\ge2$ the two exponents differ by at least five.
Through the required order this gives
\begin{equation}
 {\cal P}_\ell=\frac{6\xi_A^2}{(2\ell-1)(2\ell+3)}
 -\frac{4(3L_\ell-1)\xi_A^3}
 {(\ell-1)(\ell+2)(2\ell-1)(2\ell+3)}
 +O(\xi_A^4).
 \label{eq:four-higher}
\end{equation}
For the dipole the recursion degenerates at $j=3$. The two
asymptotic powers differ by three, so that the cubic correction
to the growing mode can mix with the decaying solution. We must
therefore fix the dipole at the centre before expanding it.
Here $U_+=y(y+\xi_A)$. For the
other sign, with $x=y/\xi_A$, the regular solution is
\[
 \frac{U_-}{\xi_A^2}
 =\frac{\Gamma(p_*+1)\Gamma(p_*+2)}{2\Gamma(2p_*)}\,
 x^{p_*}\,{}_2F_1(p_*-2,p_*+1;2p_*;-x).
\]
The large-$x$ expansion starts with $x^2-x+2$. The next term
is $8[-\log x-25/12+2C_*]/(3x)$. Combining it with the
decaying solution, we find
\begin{equation}
 {\cal P}_1=\frac65\xi_A^2+
 \frac83\xi_A^3
 \left(\log\xi_A-\frac{97}{60}+2C_*\right)
 +o(\xi_A^3).
 \label{eq:four-lone}
\end{equation}
The quadratic coefficients sum to 2, reproducing
Eq.~\xref{(11)}. The cubic coefficients for $\ell\ge2$
sum to $-86/45$ by partial fractions. Restoring the second
centre only in the fourth-order term gives
\begin{equation}
 \delta L_{\rm EMD}^{(4)}
 =\sum_{A=H,L}{\cal N}_A
 \left(\log\frac{r}{d_A}+\frac73-2C_*\right).
 \label{eq:four-emd-result}
\end{equation}
This establishes Eq.~\xref{(31)} of the Letter. Only the dipole
contributes to the logarithm. Integrating
Eq.~\eqref{eq:four-emd-result} on a straight line and
Eq.~\xref{(11)} on the orbit corrected to first order
in $G$ gives, respectively, the two terms in
\begin{equation}
 \Theta_{\rm EMD}^{(4)}
 =6\pi\nu z^4\left(\ell_b+\tfrac{17}{12}-2C_*\right)
 -\tfrac{9\pi}{2}\nu z^4 .
 \label{eq:four-theta-emd}
\end{equation}
Here $\ell_b=\sum_A(M_A/M)\log[b/(GM_A)]$.
We evaluate both orbit integrals in Sec.~\ref{sec:angle}.

\section{Axion exchange at 4PM in the slow limit}
\label{sec:four-graphs}
One additional insertion in the 3PM graph gives the four
contributions shown in Fig.~\ref{fig:four}. Denote the photon--axion part of $B_1$ by $M_1$ and the free EMD
and axion propagators by $D_0$ and $D_a$. Expanding the quadratic
kernel and the source gives
\[
 {\cal K}=
 \begin{pmatrix}
 D_0^{-1}+V_1 & M_1+M_2\\
 (M_1+M_2)^T & D_a^{-1}+U_1
 \end{pmatrix},\qquad
 j=\begin{pmatrix} j_0+j_1 \\ 0 \end{pmatrix}.
\]
The lower entry of $j$ vanishes since neither body carries an
axion charge. With $X=M_1^TD_0j_0$ the exchange at 3PM is
$-X^TD_aX/2$. Expanding $-j^T{\cal K}^{-1}j/2$ one order further gives
\begin{equation}
 \begin{aligned}
 I_{(a)}&=-X^T D_a M_1^T D_0j_1,\\
 I_{(b)}&=-X^T D_a M_2^T D_0j_0,\\
 I_{(c)}&= X^T D_a M_1^T D_0 V_1D_0j_0,\\
 I_{(d)}&=\tfrac12 X^T D_a U_1D_a X .
 \end{aligned}
 \label{eq:four-graphs}
\end{equation}
Here $j_1$ is the variation of the current on the first-order orbit,
$M_2$ comes from the second-order electric field, $V_1$ mixes the
shift and the photon, and $U_1$ acts on the axion line. The reflected
graphs give the same contribution in (a)--(c). Only (d) retains
the factor $1/2$. We display both representations in
Fig.~\ref{fig:four}, with the same lettering as in Fig.~\xref{3} of the
Letter. In (b)--(d) the positions are held fixed. A second pair
of photon--axion conversions would first enter at 5PM.

Put $h=d/s$, $\vc D=h_B(\vc v_B-\vc v_A)$ and $S_W=\nabla h\cdot\vc W$.
At the order required the spatial Green function is
$(-\nabla^2)^{-1}$ and $a_0=-2\chi$. In units of $1/(16\pi G)$
the relevant terms in the density are
\[
 -\frac{|\nabla a|^2}{2H^2}-2a\,\nabla H^{-1}\cdot\vc B .
\]
Expanding $H^{-1}=1-h+h^2+\cdots$ gives $M_2$, while the term
$h|\nabla a|^2$ gives $U_1$. For (c), the coefficient of
$B^2$ in the magnetic action is independent of $H$ at $n=1$.
There is, however, a term $2\vc B\cdot(\nabla h\times\vc s)$
from the Lie derivative in the action for the moving centres.
The shift of the moving charge is $-2\vc D$ to lowest order.
The transverse photon propagator therefore gives
\begin{equation}
 \delta\vc B=-2\bigl(\nabla h\times\vc D+\nabla\chi\bigr).
 \label{eq:four-B}
\end{equation}
Indeed $\nabla\cdot(\nabla h\times\vc D)=-S_W$. Only
$-2\nabla\chi$ survives contraction with $\nabla h$. Neither
a longitudinal photon nor the translation of the central
electric monopole produces a radial magnetic field. Terms
involving retardation are of higher order in velocity.

To separate the two regions choose a sphere of radius
$\varrho$ about $A$, with $d\ll\varrho\ll\sqrt{dr}$.
We project the photon in all of space before restricting the
vertex integral to $s>\varrho$.

\topic{Momentum integrals}
At this order the potential propagators are instantaneous. Let
$\vc x_A=0$, $\vc R_{BA}=\vc x_B-\vc x_A$ and
$\vc v_{BA}=\vc v_B-\vc v_A$. We use
$g(\vc x)=\int_{\vc k}e^{i\vc k\cdot\vc x}\widetilde g(\vc k)$,
where $\int_{\vc k}=\int d^3\vc k/(2\pi)^3$. The two Coulomb factors, with $k=|\vc k|$, are
\begin{equation}
 \widetilde h(\vc k)=\frac{4\pi d}{k^2},\qquad
 \widetilde{\vc D}(\vc k)=\frac{4\pi d_B}{k^2}
 \vc v_{BA}e^{-i\vc k\cdot\vc R_{BA}} .
 \label{eq:four-coulomb}
\end{equation}
The source and its Poisson solution are
\begin{equation}
 \begin{aligned}
 \widetilde S_W(\vc k)
 &=-\int_{\vc p}\widetilde h(\vc p)\,
 \vc p\cdot\big[(\vc k-\vc p)\times\widetilde{\vc D}(\vc k-\vc p)\big],\\
 \widetilde\chi(\vc k)&=-\widetilde S_W(\vc k)/k^2 .
 \end{aligned}
 \label{eq:four-source}
\end{equation}

For Fig.~\ref{fig:four}(a) we vary the velocity and phase of the moving source,
\[
 \delta\widetilde{\vc D}(\vc k)
 =\frac{4\pi d_B}{k^2} e^{-i\vc k\cdot\vc R_{BA}}
 \big[\delta\vc v_{BA}-i(\vc k\cdot\delta\vc R_{BA})\vc v_{BA}\big].
\]
Let $\delta\widetilde S_W$ be Eq.~\eqref{eq:four-source} with
$\widetilde{\vc D}$ replaced by this variation. The variation of the
3PM exchange gives
\begin{equation}
 16\pi G I_{(a)}
 =4\operatorname{Re}\int_{-\infty}^\infty\!dt
 \int_{\vc k}\frac{\widetilde S_W(-\vc k)\,\delta\widetilde S_W(\vc k)}{k^2}.
 \label{eq:four-j-integral}
\end{equation}
The two terms vary the velocity and position, respectively. The
3PM integral is finite, so the integration in Eq.~\eqref{eq:four-j-integral}
extends over all space. Its value is given in Eq.~\eqref{eq:four-current}.

For the three insertions at fixed positions the Fourier transform
of the exterior integration domain is
\begin{equation}
 W_\varrho(\vc k)=\int_{s>\varrho} d^3x\,e^{i\vc k\cdot\vc x}
 =(2\pi)^3\delta^{(3)}(\vc k)
 -4\pi\,\frac{\sin(k\varrho)-k\varrho\cos(k\varrho)}{k^3}.
 \label{eq:four-window}
\end{equation}
In particular, the restriction acts at the insertion and leaves the
propagators in Eq.~\eqref{eq:four-source} unchanged.
\newpage
\topic{The four insertions}
Only (a) changes the orbit. We evaluate (b)--(d) at fixed
separation before integrating over time. In the figure
$L_\varrho=\log(r/\varrho)$ and
$\mathcal I_4=G^4MM_H^2M_L^2v_\infty/b^3$.

\begin{figure}[!htbp]
\centering\small
\begin{tikzpicture}[x=1pt,y=1pt,font=\small]
 \worldpair{a}
 \plainleft
 \node[dotmix] at (88,0) {};
 \node[dotins] at (88,-33) {};
 \node[above right=2pt,text=umber] at (88,-33) {$j_1$};
 \draw[flow] (107,7)--node[above=1pt] {$\vc k$} (143,7);
 \node[below=1pt,text=umber] at (125,0) {$a$};
 \node[ins] (jl) at (247,0) {$j_1$};
 \node[mix] (ml) at (296,0) {$M_1$};
 \draw[photon] (jl)--(ml);
 \draw[axion] (ml)--(mr);
 \node[above=2pt] at (271.5,0) {$\gamma$};
 \node[above=2pt,text=umber] at (339,0) {$a$};
\end{tikzpicture}
\par\smallskip
\(\displaystyle 16\pi G I_{(a)}=
 4\,\operatorname{Re}\!\int dt\int_{\vc k}
 \frac{\widetilde S_W(-\vc k)\,\delta\widetilde S_W(\vc k)}{k^2},
 \qquad \frac{I_{(a)}}{\mathcal I_4}=\frac{3\pi}{2} .\)
\fourrule
\begin{tikzpicture}[x=1pt,y=1pt,font=\small]
 \worldpair{b}
 \plainleft
 \draw[bgfield] (57,33)--(88,0);
 \fill[umber] (57,33) circle(2.2pt);
 \node[right=0pt,text=iron] at (64,25) {$h$};
 \node[dotins] at (88,0) {};
 \draw[flow] (55,25)--node[below left=-.2pt] {$\vc k$} (75,4);
 \draw[flow] (143,7)--node[above=1pt] {$\vc p$} (107,7);
 \node[below=1pt,text=umber] at (125,0) {$a$};
 \node[source] (jl) at (247,0) {$j_0$};
 \node[ins] (ml) at (296,0) {$M_2$};
 \draw[photon] (jl)--(ml);
 \draw[axion] (ml)--(mr);
 \node[above=2pt] at (271.5,0) {$\gamma$};
 \node[above=2pt,text=umber] at (339,0) {$a$};
\end{tikzpicture}
\par\smallskip
\(\displaystyle 16\pi G L_{(b)}=
 8\int_{s>\varrho}\!d^3x\,h\chi S_W,\qquad
 \frac{L_{(b)}}{\mathcal N_H}=-2L_\varrho-\frac23 .\)
\fourrule
\begin{tikzpicture}[x=1pt,y=1pt,font=\small]
 \worldpair{c}
 \draw[photon] (58,33)--(58,-9);
 \fill[umber] (58,33) circle(2.2pt);
 \draw[shiftfield] (58,-33)--(58,-9);
 \fill (58,-33) circle(2.2pt);
 \draw[photon] (58,-9)--(88,0);
 \node[dotins] at (58,-9) {};
 \node[dotmix] at (88,0) {};
 \draw[flow] (98,27)--node[right=1pt] {$\vc k$} (98,7);
 \draw[flow] (147,7)--node[above=1pt] {$\vc p$} (115,7);
 \draw[flow] (66,-15)--node[below=1pt] {$\vc q$} (86,-9);
 \node[below=1pt,text=umber] at (125,0) {$a$};
 \node[source] (jl) at (247,0) {$j_0$};
 \node[ins] (vl) at (291,0) {$V_1$};
 \node[mix] (ml) at (335,0) {$M_1$};
 \draw[shiftfield] (jl)--(vl);
 \draw[photon] (vl)--(ml);
 \draw[axion] (ml)--(mr);
 \node[above=2pt,text=iron] at (269,0) {$\vc s$};
 \node[above=2pt] at (313,0) {$\gamma$};
 \node[above=2pt,text=umber] at (358.5,0) {$a$};
\end{tikzpicture}
\par\smallskip
\(\displaystyle 16\pi G L_{(c)}=
 8\int_{s>\varrho}\!d^3x\,\chi\,\nabla h\cdot\nabla\chi,\qquad
 \frac{L_{(c)}}{\mathcal N_H}=\frac12 .\)
\fourrule
\begin{tikzpicture}[x=1pt,y=1pt,font=\small]
 \worldpair{d}
 \plainleft
 \draw[bgfield] (125,33)--(125,0);
 \fill[umber] (125,33) circle(2.2pt);
 \node[right=2pt,text=iron] at (125,19) {$h$};
 \node[dotmix] at (88,0) {};
 \node[dotins] at (125,0) {};
 \draw[flow] (114,28)--node[left=1pt] {$\vc k$} (114,9);
 \draw[flow] (94,-7)--node[below=1pt] {$\vc q$} (119,-7);
 \draw[flow] (156,-7)--node[below=1pt] {$\vc p$} (131,-7);
 \node[source] (jl) at (247,0) {$j_0$};
 \node[mix] (ml) at (291,0) {$M_1$};
 \node[ins] (um) at (336.5,0) {$U_1$};
 \draw[photon] (jl)--(ml);
 \draw[axion] (ml)--(um);
 \draw[axion] (um)--(mr);
 \node[above=2pt] at (269,0) {$\gamma$};
 \node[above=2pt,text=umber] at (313.75,0) {$a$};
 \node[above=2pt,text=umber] at (359.25,0) {$a$};
\end{tikzpicture}
\par\smallskip
\(\displaystyle 16\pi G L_{(d)}=
 4\int_{s>\varrho}\!d^3x\,h|\nabla\chi|^2,\qquad
 \frac{L_{(d)}}{\mathcal N_H}=L_\varrho+\frac1{12} .\)
\par\medskip
\caption{Axion exchange at 4PM to quadratic order in the velocities.
The brown vertex marks (a) the change in the current, (b) the correction
to the electric background at the mixing vertex, (c) the conversion of the
gravitational shift into a photon and (d) the correction to the axion
propagator. A thin straight line denotes a factor $h$ of the background.
In (b)--(d) the momenta are those of Eq.~\eqref{eq:four-mom}.
In (b) $\vc q$ is the sum of the two photon momenta entering $M_2$.
Reflections of (a)--(c) are included. In (a) we vary the relative
orbit. For (b)--(d) the ordering shown is $A=H$, $B=L$ and the
term with $H$ and $L$ interchanged is to be added.}
\label{fig:four}
\end{figure}
\clearpage
Using Eq.~\eqref{eq:four-window} in the last three graphs of
Fig.~\ref{fig:four}, we find for the ordering $d_A^3d_B^2$
\begin{equation}
 \begin{pmatrix}
 16\pi G L_{(b)}\\ 16\pi G L_{(c)}\\ 16\pi G L_{(d)}
 \end{pmatrix}
 =\int_{\vc k}\int_{\vc p}\int_{\vc q}
 W_\varrho(\vc k+\vc p+\vc q)\,
 \widetilde h(\vc k)\widetilde\chi(\vc p)\widetilde\chi(\vc q)
 \begin{pmatrix}
 -8q^2\\ -8\vc k\cdot\vc q\\ -4\vc p\cdot\vc q
 \end{pmatrix}.
 \label{eq:four-mom}
\end{equation}
In the first line $-q^2\widetilde\chi(\vc q)=\widetilde S_W(\vc q)$.
The second line follows after transverse projection of the photon in
Eq.~\eqref{eq:four-B}. The derivatives on the two scalar lines give
the last line. One may symmetrise the first two integrands in
$\vc p,\vc q$ without an additional factor of two. The integrals are
understood as Fourier transforms of the spatial integrals below,
with a common smooth regulator on the Coulomb fields removed at fixed
$\varrho$. For each of these insertions, $I_{(i)}=\int dt\,L_{(i)}$.

\topic{Exterior integrals in position space}
The last three rows of Fig.~\ref{fig:four} follow by Fourier
transforming Eq.~\eqref{eq:four-mom}. In units of $1/(16\pi G)$
they give $-8A_1$, $8A_2$ and $4A_3$, respectively. We put
$P=\pi d^3 B_0^2$ and evaluate
\begin{equation}
 \begin{aligned}
 A_1&=-\int_{s>\varrho}\!d^3x\,h\chi S_W,&
 A_2&=\int_{s>\varrho}\!d^3x\,\chi\,\nabla h\cdot\nabla\chi,&
 A_3&=\int_{s>\varrho}\!d^3x\,h|\nabla\chi|^2 .
 \end{aligned}
 \label{eq:four-A}
\end{equation}
To display the integrals explicitly put $u=r_A/r$, $w=r_B/r$ and
$\delta=\varrho/r$. The triangle inequality implies
$|1-u|\leq w\leq1+u$. In units of $r$, the squared distance
from the line of centres is $Z$ and the cosine of the angle between
$\nabla r_A$ and $\nabla r_B$ is $c$,
\[
 Z=\frac{[(u+w)^2-1][1-(u-w)^2]}{4},\qquad
 c=\frac{u^2+w^2-1}{2uw},\qquad Q(u,w)=\frac{1}{uw(1+u+w)} .
\]
Choose the azimuth so that the dimensionless height above the
orbital plane is $\sqrt Z\sin\varphi$. Equation~\eqref{eq:chi} gives
$\chi=(d_A d_B v_\perp/r^2)\sqrt Z\sin\varphi\,Q$ and
$d^3x=r^3uw\,du\,dw\,d\varphi$. With $Q_u=\partial_u Q$ and
$Q_w=\partial_w Q$, the azimuthal integration gives
\begin{equation}
 \begin{aligned}
 \frac{A_1}{P}
 &=\int_\delta^\infty\!du\int_{|1-u|}^{1+u}\!dw\,
 \frac{(u+w-1)[1-(u-w)^2]}{4u^4 w^3},\\
 \frac{A_2}{P}
 &=-\int_\delta^\infty\!du\int_{|1-u|}^{1+u}\!dw\,
 \frac{wZQ}{u}\left(\frac{Q}{u}+Q_u+c Q_w\right),\\
 \frac{A_3}{P}
 &=\int_\delta^\infty\!du\int_{|1-u|}^{1+u}\!dw\,w
 \left\{2Q^2+Z\left[2Q\left(\frac{Q_u}{u}+\frac{Q_w}{w}\right)
       +Q_u^2+Q_w^2+2c Q_u Q_w\right]\right\}.
 \end{aligned}
 \label{eq:four-uw}
\end{equation}
The lower limit of the $w$ integral changes at $u=1$.
Keeping the two ranges separate, we find
\begin{equation}
 \left.\frac{A_1}{P}\right|_{\delta<u<1}
 =\frac23 L_\varrho+\frac{17}{36}-\frac23\log2+o(1),
 \qquad
 \left.\frac{A_1}{P}\right|_{u>1}
 =-\frac14+\frac23\log2 .
 \label{eq:four-split}
\end{equation}
For $A_2$, since $\nabla h=-d\vc n_A/s^2$, the entire answer comes
from the lower endpoint. Take the polar axis along $\vc W(\vc x_A)$.
There $\chi\to d B_0\cos\theta/2$, giving
\begin{equation}
 A_2=-\frac d2\int d\Omega\int_\varrho^\infty ds\,\partial_s\chi^2
 =\frac{d^3B_0^2}{8}\int d\Omega\,\cos^2\theta+o(P)
 =\frac P6+o(P).
 \label{eq:four-A2}
\end{equation}
The surface term in the integral of $\nabla\cdot(h\chi\nabla\chi)$
vanishes as $\delta\to0$, since the leading dipole has no radial
derivative. Thus $A_3=A_1-A_2+o(P)$ and
\begin{equation}
 \frac{A_1}{P}=\frac23 L_\varrho+\frac29,\qquad
 \frac{A_2}{P}=\frac16,\qquad
 \frac{A_3}{P}=\frac23 L_\varrho+\frac1{18},
 \label{eq:four-values}
\end{equation}
up to terms vanishing in the overlap. Using $16\pi G{\cal N}_A=8P/3$
we find
\begin{equation}
 \begin{aligned}
 \frac{L_{(b)}}{{\cal N}_A}&=-2L_\varrho-\tfrac23,\quad
 \frac{L_{(c)}}{{\cal N}_A}=\tfrac12,\quad
 \frac{L_{(d)}}{{\cal N}_A}=L_\varrho+\tfrac1{12},\\
 L_{\rm out}^{(4)}&=-{\cal N}_A\left(L_\varrho+\tfrac1{12}\right).
 \end{aligned}
 \label{eq:four-outer}
\end{equation}
The first line gives Eq.~\xref{(32)} of the Letter in the spherical
cutoff prescription. In Sec.~\ref{sec:four-families} we show
how the same sum follows in dimensional regularisation after matching. Since
$|\nabla\chi|\sim1/s$ near $A$, the extra factor $d/s$ at 4PM
changes the radial measure from $ds$ to $ds/s$. This is the origin
of the logarithm.

\section{Matching the magnetic dipole}
\label{sec:four-match}
\begin{figure}[!htb]
\centering
\raisebox{7pt}{%
\begin{tikzpicture}[x=1pt,y=1pt,font=\small,>=latex,
  every node/.style={inner sep=1.2pt},line cap=round,line join=round]
 \node[anchor=west,font=\small\bfseries] at (0,54) {(a)};
 \begin{scope}[shift={(52,2)}]
  \fill[umber!5] (0,0) circle (36pt);
  \fill[umber!17,even odd rule] (0,0) circle (46pt) (0,0) circle (26pt);
  \draw[umber!45,line width=.4pt] (0,0) circle (26pt) (0,0) circle (46pt);
  \draw[umber,dash pattern=on 2.8pt off 2pt,line width=.85pt] (0,0) circle (36pt);
  \draw[iron!60,line width=.45pt] (0,0)--(139,0);
  \draw[iron!60,line width=.45pt] (0,-6)--(0,-59) (139,-6)--(139,-59);
  \draw[iron,<->,line width=.6pt] (0,-55)--(139,-55)
    node[midway,fill=white,text=black,inner sep=2.5pt] {$r$};
  \draw[umber,->,line width=.68pt] (0,0)--(113:36)
    node[pos=.45,left=2pt,text=black] {$\varrho$};
  \fill[umber] (0,0) circle (3.45pt);
  \node[below right=2.2pt] at (0,0) {$A$};
  \fill (139,0) circle (3pt);
  \node[above=3pt] at (139,0) {$B$};
  \draw[umber,line width=.65pt] (14,12)--(50,38)--(63,38);
  \fill[umber] (14,12) circle (1.65pt);
  \node[anchor=west,text=umber] at (65,38) {\textbf{Inner dipole}};
  \node[anchor=west] at (65,23) {$s<\varrho$};
  \draw[iron,line width=.65pt] (48,-12)--(58,-21)--(63,-21);
  \fill[iron] (48,-12) circle (1.65pt);
  \node[anchor=west,text=iron] at (65,-21) {\textbf{Exterior field}};
  \node[anchor=west] at (65,-36) {$s>\varrho$};
 \end{scope}
\end{tikzpicture}}%
\hspace{11pt}%
\includegraphics[height=127.09836pt]{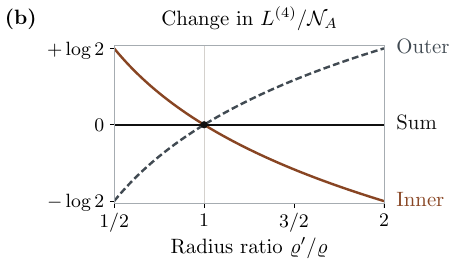}
\caption{(a) Section through the matching sphere, $d_A\ll\varrho\ll\sqrt{d_A r}$.
(b) Moving the sphere within the overlap changes the inner and outer terms
by $-\mathcal N_A\log(\varrho'/\varrho)$ and $+\mathcal N_A\log(\varrho'/\varrho)$,
respectively. The sum of the contributions in Eqs.~\xref{(32) and (33)} of the
Letter is independent of $\varrho$.}
\label{fig:matching}
\end{figure}

The matching radius $\varrho$ ($s_0$ in Fig.~\xref{4} of the Letter)
lies in the shaded annulus of Fig.~\ref{fig:matching}. Outside we expand
in $d/s$. Inside we retain the full $d/s$ dependence and treat the companion's
field as uniform. Matching in the overlap fixes the dipole response
in the worldline action~\cite{GoldbergerRothstein,PMEFT}.

With $s=r_A$ and $H=1+d/s$, let $m=\mathcal B_\lambda$ be the radial
potential in Eq.~\eqref{eq:dipole} at $\laa=\lambda$. Integrating the
extremal action over the angles gives
\begin{equation}
 \begin{aligned}
 16\pi G L_{s<\varrho}=\frac{4\pi}{3}\int_0^\varrho ds\,\bigg[
 &s^2(s+d)^2\Omega'^2-4d m\Omega'
 -2m'^2-\frac{4m^2}{s^2}\\
 &-\frac{4\lambda d\,m\alpha_1}{(s+d)^2}
 -\frac{s^2\alpha_1'^2+2\alpha_1^2}{2H^2}\bigg].
 \end{aligned}
 \label{eq:four-radial-action}
\end{equation}
Here the primes denote $s$ derivatives. The independent spin is
the integration constant in the equation for $\Omega$. At zero spin,
$s^2(s+d)^2\Omega'=2d m$. Eliminating $\Omega'$ in the magnetic
equation gives
\begin{equation}
 \mathcal B_\lambda''-
 \left[\frac2{s^2}+\frac{2d^2}{s^2(s+d)^2}\right]\mathcal B_\lambda
 =\frac{\lambda d\,\alpha_1}{(s+d)^2}.
 \label{eq:four-mag}
\end{equation}
We impose $\mathcal B_\lambda(\varrho)=B_0\varrho^2/2$ with no applied
axion gradient. For $\lambda=1$, Eq.~\eqref{eq:dipole} gives
$\mathcal B_1=B_0s^2/2$ and $\alpha_1=-dB_0$. For $\lambda=0$, set
$x=s/d$ and $X_\varrho=\varrho/d$. The regular solution is
$\mathcal B_0(s)=\mathcal B_0(\varrho)F(x)/F(X_\varrho)$, with
\begin{equation}
 F(x)=\frac{\Gamma(p_*)\Gamma(p_*+3)}{2\Gamma(2p_*)}
 \frac{x^{p_*}}{1+x}\,{}_2F_1(p_*-3,p_*;2p_*;-x).
 \label{eq:four-F}
\end{equation}
The other solution behaves as $x^{1-p_*}$ at the centre. The
normalisation in Eq.~\eqref{eq:four-F} gives $F(x)\sim x^2$ at
large $x$.

\topic{The static limit in pure EMD}
To see which mode a regular horizon selects, first set the
frequency to zero at $\Delta>0$. Put $x=R/d$, $\delta=\Delta/d$
and let $m$ be the magnetic potential. Eliminating $\Omega'$ at zero
independent spin in pure EMD gives
\[
 \big[(1-\delta/x)m'\big]'=
 \frac{2m}{x^2}\left[1+\frac{1+\delta}{(1+x)^2}\right],
 \qquad \left.\frac{xm'}{m}\right|_{x=\delta}
 =2+\frac{2}{1+\delta}.
\]
A positive horizon value gives a positive increasing solution, as
follows by integrating once. Put $h=xm'/m-2$ locally.
Then
\[
 xh'=\frac{2(1+\delta)}{(1+x)^2(1-\delta/x)}
       -\left(3+\frac{\delta}{x-\delta}\right)h-h^2 .
\]
For $x>\delta$ the right hand side is positive at $h=0$ and negative
at $h=2$. Thus $2\le xm'/m\le4$ throughout the exterior. On compact
intervals of $x>0$ the equation also bounds the derivative of $h$
uniformly as $\delta\to0^+$. Every limiting solution obeys the same
bounds. An admixture of $x^{1-p_*}$ would give $xm'/m\to1-p_*<0$
at the origin. The limiting logarithmic derivative is therefore
that of Eq.~\eqref{eq:four-F}.

The finite surface term converges as well. With $Z=x^3h/4$ and
$A=(1+\delta)/2$ the exact equation is
\[
 xZ'=\frac{Ax^3}{(1+x)^2(1-\delta/x)}
        -\frac{\delta Z}{x-\delta}-\frac{4Z^2}{x^3}.
\]
For $x\ge1$ and $0<\delta<1/2$, positivity first gives $Z=O(x)$
uniformly. Substitution gives $Z=Ax+O(1+\log x)$ and then
$[Z-A(x-2\log x)]'=O((1+\log x)/x^2)$. The latter bound is
integrable uniformly at infinity. Hence the subtracted constant tends
to $K_*$ below. This establishes the static limit in the specified
radial coordinate. It does not interchange the frequency and
extremality limits.

\topic{The surface action}
Integrating the quadratic action by parts leaves the magnetic
surface term $-8\pi\mathcal B_\lambda\mathcal B_\lambda'/3$
in $16\pi G L$. The factor $8\pi/3$ comes from the angular
integral of $\sin^2\theta$. The scalar surface term vanishes
since $\alpha_1'=0$, and the momentum conjugate to $\Omega$
vanishes at zero spin. At the common boundary value the change
on switching on the axion is therefore
\begin{equation}
 \frac{\Delta L_{s<\varrho}}{{\cal N}_A}
 =\frac{X_\varrho^4}{4}\left[
 \frac{F'(X_\varrho)}{F(X_\varrho)}-\frac{2}{X_\varrho}\right],
 \label{eq:four-surface}
\end{equation}
where $F'$ denotes $dF/dx$. To exhibit the contribution of
the axion source, take the Wronskian of the two solutions of
Eq.~\eqref{eq:four-mag},
\[
 (\mathcal B_1\mathcal B_0'-\mathcal B_0\mathcal B_1')'
 =-\frac{d\,\mathcal B_0\alpha_1}{(s+d)^2}.
\]
The Wronskian vanishes at the centre. Its value on the
sphere gives an equivalent expression for the change in the
action,
\begin{equation}
 \frac{\Delta L_{s<\varrho}}{{\cal N}_A}
 =\frac{X_\varrho^2}{2F(X_\varrho)}
 \int_0^{X_\varrho}\frac{F(x)}{(1+x)^2}\,dx .
 \label{eq:four-wronskian}
\end{equation}
The leading term $X_\varrho/2$ is already included in the
3PM exchange. Indeed it is the integral of $2|\nabla\chi|^2$
inside the sphere divided by $16\pi G{\cal N}_A$
[Eq.~\eqref{eq:smallball}]. Subtracting it once gives
\begin{equation}
 \begin{aligned}
 \frac{L_{\rm in}^{(4)}}{{\cal N}_A}&=-\log X_\varrho+K_*,\\
 K_*&=\frac12\int_0^\infty\!
 \frac{F(x)-x^2+1}{(1+x)^2}\,dx .
 \end{aligned}
 \label{eq:four-inner}
\end{equation}
Corrections due to the common boundary value and spatial
variation of the applied field are suppressed by $d/\varrho$
and $\varrho^2/(dr)$, respectively. For instance, taking
$\varrho=d^{2/3}r^{1/3}$ makes both of order $(d/r)^{1/3}$.

Using $x^2F''-2F=2F/(1+x)^2$, we find a primitive for the integrand of $K_*$,
\begin{equation}
 \frac{x^2F'-2xF}{4}-\frac x2+\log(1+x).
 \label{eq:four-primitive}
\end{equation}
At the upper endpoint we need
\begin{equation}
 F(x)=x^2-1+\frac{\tfrac43\log x+c_F}{x}+o(x^{-1}),\qquad
 c_F=1+\tfrac43\bigl(\tfrac{11}{6}-2C_*\bigr).
 \label{eq:four-Fasym}
\end{equation}
Writing $F=x^2 I(1/x)/(1+1/x)$, the Euler
integral for Eq.~\eqref{eq:four-F} gives
\begin{equation}
 \frac{I'''(u)}8=\int_0^1
 \frac{t^{p_*-1}(1-t)^{p_*-1}}{(t+u)^{p_*}}\,dt
 =-\log u-2C_*+o(1).
 \label{eq:four-euler}
\end{equation}
Write $(1-t)^{p_*-1}=[(1-t)^{p_*-1}-1]+1$.
The difference gives $-C_*$ as $u\to0$. For the remaining
integral the substitution $w=t/(t+u)$ gives $-\log u-C_*$
to the same accuracy. Integrating three times with
$I(0)=I'(0)=1$, $I''(0)=-2$ gives
Eq.~\eqref{eq:four-Fasym}. Hence
$K_*=1/3-3c_F/4=2C_*-9/4$, as in Eq.~\xref{(33)} of the Letter.
The two logarithms in Eqs.~\eqref{eq:four-outer}
and~\eqref{eq:four-inner} now combine into $-\log(r/d_A)$.
Adding the contribution from the other centre, we obtain
\begin{equation}
 \Delta L_a^{(4)}
 =-\sum_{A=H,L}{\cal N}_A
 \left(\log\frac r{d_A}+\frac73-2C_*\right).
 \label{eq:four-direct}
\end{equation}
Together with Eq.~\eqref{eq:four-emd-result} this gives
Eq.~\xref{(34)} of the Letter. The cancellation of the finite
term can be seen even before inserting the value of $c_F$.
Indeed the regular dipoles in the two calculations are related by
\[
 \frac{U_-(\xi_A x)}{\xi_A^2}
 =xF'(x)-\left(1+\frac{1}{1+x}\right)F(x).
\]
The right hand side satisfies Eq.~\eqref{eq:four-radial} by
virtue of the equation for $F$. It is regular at the centre and
has leading term $x^2$ at infinity. Inserting
Eq.~\eqref{eq:four-Fasym} into this identity and summing the
higher multipoles in Eq.~\eqref{eq:four-higher} gives
$-1/4+3c_F/4$ for the finite EMD term in units of $\mathcal N_A$.
The axion gives $K_*-1/12=1/4-3c_F/4$. This comparison assumes
the same regular dipole and zero independent spin in both actions.

\section{The orbit correction and the 4PM scattering angle}
\label{sec:angle}
The terms evaluated at fixed separation cancel between
pure EMD and the axion correction. It remains to include the
change of the orbit in the 3PM interaction. In
Fig.~\ref{fig:four}(a) the charge is fixed, so only the position
and velocity in the current vary. With
$T=v_\infty t/b$ and $f=\sqrt{1+T^2}$ the straight trajectory
in the orbital plane is $b(1,T)$. The first-order correction
from Eq.~\xref{(13)} is
\[
 \delta\vc r=-GM\bigl(f+T,\operatorname{arsinh}T\bigr)
\]
up to a time translation. Along this orbit we vary
$\Delta L_a^{(3)}=2G^3M_H^2M_L^2|\vc r\times\vc v|^2/r^5$.
The two insertions in units of $2{\cal I}_4$ give
\begin{equation}
 \begin{aligned}
 \frac{I_{\delta v}}{2{\cal I}_4}
 &=2\int_{-\infty}^\infty\frac{dT}{f^5}
 \left(\frac{T^2-1}{f}+T\right)=-\frac{\pi}{2},\\
 \frac{I_{\delta r}}{2{\cal I}_4}
 &=\int_{-\infty}^\infty\frac{dT}{f^5}
 \left[-2f+5\frac{f+T\operatorname{arsinh}T}{f^2}\right]
 =\frac{5\pi}{4}.
 \end{aligned}
 \label{eq:four-current}
\end{equation}
We omitted terms odd in $T$ in the second integral. For the term
with the inverse hyperbolic sine one integration by parts gives
\[
 \int_{-\infty}^\infty \frac{T\operatorname{arsinh}T}{f^7}\,dT
 =\frac15\int_{-\infty}^\infty\frac{dT}{f^6}
 =\frac{3\pi}{40}.
\]
Thus $I_{(a)}=3\pi{\cal I}_4/2$. This term accounts for the iteration of the 3PM
exchange on the 1PM orbit. A further iteration would count it twice.

For the direct interaction in Eq.~\eqref{eq:four-direct} we use the
straight orbit, $r=bf$ and $v_\perp=v_\infty/f$. Put $X_A=M_A/M$.
The result for the axion is
\begin{equation}
 I_{a,\mathrm{dir}}^{(4)}
 =-\frac{16}{3}\mathcal I_4\sum_A X_A
 \int_{-\infty}^{\infty}\frac{dT}{(1+T^2)^3}
 \left[\log\frac{b}{d_A}+\frac12\log(1+T^2)
       +\frac73-2C_*\right].
 \label{eq:four-direct-orbit}
\end{equation}
The two integrals follow by differentiating
$J(n)=\int_{-\infty}^\infty dT\,(1+T^2)^{-n}
=\sqrt\pi\,\Gamma(n-1/2)/\Gamma(n)$ for $n>1/2$,
\begin{equation}
 \int_{-\infty}^\infty\frac{dT}{f^6}=J(3)=\frac{3\pi}{8},\qquad
 \int_{-\infty}^\infty\frac{\log f}{f^6}\,dT
 =-\frac12 J'(3)=\frac{3\pi}{8}\left(\log2-\frac7{12}\right).
 \label{eq:four-moments}
\end{equation}
Since $d_A=2GM_A$, the $\log2$ in the second integral cancels
that in $\log(b/d_A)$. Thus
$I_{a,\mathrm{dir}}^{(4)}=-2\pi\mathcal I_4(\ell_b+7/4-2C_*)$.
The EMD term in Eq.~\eqref{eq:four-emd-result} gives its negative.

\topic{Iteration in EMD}
For the EMD radial action put $y=b/r$ and $D=1+2zy$. The correction in
Eq.~\xref{(11)} of the Letter changes the angular part of the kinetic
term from $\mu Dv_\perp^2/2$ to
$\mu(D-4\nu z^3y^3)v_\perp^2/2$. At fixed $J=\mu b v_\infty$ we omit the direct 4PM term and obtain
\[
 \frac{p_r^2}{\mu^2v_\infty^2}
 =D-\frac{y^2D}{D-4\nu z^3y^3}.
\]
Varying $2\int_{r_{\min}}^\infty p_r\,dr$ to first order in the cubic interaction gives
\begin{equation}
 \frac{\delta I_{\rm EMD}}{\mu b v_\infty}
 =-4\nu z^3\int_0^{z+\sqrt{1+z^2}}
 \frac{y^3\,dy}{(1+2zy)\sqrt{1+2zy-y^2}} .
 \label{eq:four-emd-radial}
\end{equation}
The turning point depends on $z$. We thus set
$y=z+\sqrt{1+z^2}\sin\theta$ before expanding. At the new lower
limit $-\tan^{-1}z$ the integrand vanishes. Using
$\nu z^4\mu b v_\infty=\mathcal I_4$ we obtain
\begin{equation}
 I_{\rm EMD,it}^{(4)}
 =-4\mathcal I_4\int_0^{\pi/2}
 (3\sin^2\theta-2\sin^4\theta)\,d\theta
 =-\frac{3\pi}{2}\mathcal I_4 .
 \label{eq:four-emd-it}
\end{equation}
This gives the second term in Eq.~\eqref{eq:four-theta-emd}.
It cancels Fig.~\ref{fig:four}(a) independently of the matching calculation.

\topic{Scattering angle}
In units of $2\pi\mathcal I_4$ the two
contributions to the radial action are
\[
\begin{array}{l@{\qquad}c@{\qquad}c}
 \text{4PM action} & \text{Pure EMD}
                  & \text{Change on including the axion}\\[2pt]\hline
 \rule{0pt}{2.7ex}\text{Direct} & \ell_b+7/4-2C_* & -\ell_b-7/4+2C_*\\
 \text{Iteration} & -3/4 & 3/4\\[2pt]\hline
 \rule{0pt}{2.7ex}\text{Total} & \ell_b+1-2C_* & -\ell_b-1+2C_*
\end{array}
\]
The direct terms cancel before the correction to the trajectory is
included. At fixed energy $-\partial_J=-(\mu v_\infty)^{-1}\partial_b$.
Using $\mathcal I_4\propto b^{-3}$ and $b\,\partial_b\ell_b=1$, we find
\begin{equation}
 \begin{aligned}
 \Delta I_a^{(4)}&=-2\pi{\cal I}_4(\ell_b+1-2C_*),\\
 \Delta\Theta_a^{(4)}&=-6\pi\nu z^4(\ell_b+c_4),\\
 c_4&=\tfrac23-2\gamma_E-2\psi(p_*).
 \end{aligned}
 \label{eq:four-angle}
\end{equation}
The first line is Eq.~\xref{(35)} of the Letter. Differentiating $\ell_b$
changes $1$ in the action to $2/3$ in the angle. Adding the pure
EMD result~\eqref{eq:four-theta-emd} gives Eq.~\xref{(36)}. The logarithm
and the constant cancel separately at any mass ratio in the slow
limit. Neither calculation uses Eq.~\xref{(1)}.

\section{Axion exchange at 4PM for arbitrary velocities}
\label{sec:four-families}
We derive the fourth-order term in Eq.~\xref{(19)} of the Letter for $\eta_H=\eta_L=\laa=1$.
The four graphs in Fig.~\xref{3} of the Letter have the same ordering as in Fig.~\ref{fig:four}.
We divide each contribution by the integrated dipole strength
in Eq.~\eqref{eq:four-boost-norm} and subtract its value at threshold.
The four differences $\delta_i$ give the velocity dependence of $\mathcal F(\rho)$.
The comparison with pure EMD in Eq.~\xref{(36)} is restricted to the slow limit.

For the ordering $d_A^3d_B^2$ write
$u=u_A$, $v=u_B$ and $Q^2=-q^2>0$, with $q\cdot u=q\cdot v=0$.
Here $n=D-1=3-2\varepsilon$ denotes the spatial dimension
and $\hat\delta(x)=2\pi\delta(x)$.
The momenta $(\ell_1,\ell_2,\ell_3)=(k,\ell,w)$ are
constrained by $(u_1,u_2,u_3)=(u,v,u)$, respectively. We use
\begin{equation}
 {\cal J}_{m,\bm a}[N]=
 \mu_{\rm R}^{6\varepsilon}
 \int\!\prod_{i=1}^3
 \left[\frac{d^D\ell_i}{(2\pi)^D}\,
       \hat\delta(\ell_i\cdot u_i)\right]
 \frac{N(\ell_i,q)}
      {(v\cdot w)^m\prod_{j=1}^7 D_j^{a_j}}.
 \label{eq:cut-family}
\end{equation}
Here $\mu_{\rm R}$ is the regularisation scale. We use $\varepsilon$
for the dimensional regulator, distinct from the horizon separation
$\Delta=R_{\rm h}$ above Eq.~\xref{(26)} of the Letter. A zero index removes a line.
The double pole for $m=2$ is the finite part
$-\partial_x{\rm PV}(1/x)$ at $x=v\cdot w$. It comes from solving
the equation for the first variation of the orbit. Put $W=\ell+w$,
$P=k+W$ and $D_j=-p_j^2-i0$, with
\begin{equation}
 (p_1,\ldots,p_7)=(w,k,\ell,k+w-q,\ell+q,W,P).
 \label{eq:cut-lines}
\end{equation}
Only $W$ and $P$ can carry radiation. Since $u\cdot k=0$, they have
the same energy in the rest frame of $A$. For the conservative angle
we use the Feynman prescription and take the real part after multiplying
the propagators~\cite{Dlapa4PM,Bern4PMTail,DlapaTail}.
With $X=-W^2$ and $Y=-P^2$ we have
\[
 \operatorname{Re}\frac1{(X-i0)(Y-i0)}
 ={\rm PV}\frac1X\,{\rm PV}\frac1Y-\pi^2\delta(X)\delta(Y).
\]
At fixed nonzero common energy the product of the two retarded
kernels is the Feynman product or its complex conjugate, according
to the sign of that energy. Averaging with the advanced product
thus keeps the double cut. Taking a principal value on each line
would omit it. It is present in (a), (c) and (d), whereas (b) has only one wave
propagator. In (a) we use the symmetric Green function for the orbit,
as specified below Eq.~\eqref{eq:cut-family}. The full retarded impulse
also requires radiation reaction~\cite{DlapaRR,Dlapa4PM}.

Write $E(U,V,p,l)=\varepsilon_{\mu\nu\alpha\beta}
U^\mu V^\nu p^\alpha l^\beta$. All four numerators contain the
second conversion vertex $E'=E(u,v,k+w-q,\ell+q)$. Before continuing
the integral we contract the pair by the rule
\[
 E(X_1,X_2,X_3,X_4)\,E(Y_1,Y_2,Y_3,Y_4)
 =-\det\!\big[X_i\cdot Y_j\big]_{i,j=1}^{4}.
\]
The minus sign follows from the signature. We use this determinant
as the definition in $D=4-2\varepsilon$. All scalar products of
$k,\ell,w,u,v,q$ are taken in $D$ dimensions with the stated cuts
and fixed external invariants. No four-dimensional Gram relation
is imposed on the loop momenta. Terms proportional to $D-4$ are
retained through the pole subtraction.
The first vertex
depends on where the extra field is inserted,
\begin{equation}
\renewcommand{\arraystretch}{1.18}
\begin{array}{c@{\quad}c@{\quad}c@{\qquad}l}
 \text{Graph} &m& (a_1,\ldots,a_7)& N/E'\\ \hline
 (a)&2&(1,1,0,1,1,1,1)&E(u,V_a,k,W)\\
 (b)&0&(1,1,1,1,1,0,1)&-E(u,v,k+w,\ell)\\
 (c)&0&(1,1,1,1,1,1,1)&E(u,V_c,k,W)\\
 (d)&0&(1,1,1,1,1,1,1)&
 [(u\cdot W)(u\cdot P)-W\cdot P]\,E(u,v,w,\ell)
\end{array}
\label{eq:cut-graphs}
\end{equation}
For the current and the mixed photon insertion, respectively, we have
\begin{equation}
 \begin{aligned}
 f&=\sigma(\sigma-1)w-(v\cdot w)[(2\sigma-1)u-\sigma^2v],\\
 V_a&=(W\cdot f)v-(v\cdot w)f,\qquad
 T(U,V,p)=(U\cdot p)V-(U\cdot V)p,\\
 V_c&=2\!\!\sum_{(U,V,p)}\![(W\cdot U)T(U,V,p)-U(W\cdot T(U,V,p))].
 \end{aligned}
 \label{eq:cut-currents}
\end{equation}
The sum runs over $(u,v,\ell)$ and $(v,u,w)$. Both currents are
transverse to $W$. The other routing of (a) contracts the magnetic
field of a perturbed charge with its own radial electric field.
In its rest frame the magnetic field has no radial component to
first order in the displacement. This routing therefore vanishes.

Denote the four rows of Eq.~\eqref{eq:cut-graphs} by $\mathcal J_i$.
In four dimensions the exterior action, with the short-distance
subtraction understood, is normalised as
\begin{equation}
 I_{(i),A}=\frac{4(4\pi)^5d_A^3d_B^2}{16\pi G\,\rho}
 \int\!\frac{d^2\vc q}{(2\pi)^2}\,
 e^{i\vc q\cdot\vc b}\operatorname{Re}{\cal J}_i .
 \label{eq:cut-normalisation}
\end{equation}
The factor $1/\rho$ is the transfer Jacobian of Sec.~\ref{sec:loop}.
The reflected insertions and the factor $1/2$ in (d) are included.
Interchanging $A$ and $B$ gives the other mass ordering.

For (a) let $x=w_z$ in the rest frame of $A$, with the $z$ axis along
the motion of $B$. Write $G_a$ for the product of the six inverse
quadratic denominators in this row and $N_a$ for its numerator.
Since $v\cdot w=-\rho x$, an integration by parts on the cut gives
\begin{equation}
 \begin{aligned}
 \int dx\,{\rm Pf}\frac{1}{(v\cdot w)^2}\,G_a N_a
 &=\frac{1}{\rho^2}\int dx\,{\rm PV}\frac1x\,G_a
 \left[\partial_x N_a-2N_a\!
 \sum_{j=1,4,6,7}\frac{p_{j,z}}{D_j}\right].
 \end{aligned}
 \label{eq:recoil-cut-ibp}
\end{equation}
The derivative is at fixed $k,\ell$ and $\vc w_\perp$.
No derivative of a worldline delta function occurs. The double pole
has been traded for a simple pole and squared quadratic propagators.

For (c) and (d) we can read off several lower topologies directly.
Put $s=u\cdot\ell$ and $r=v\cdot w$ only in the following identities.
Antisymmetry allows us to drop any component of $V_c$ parallel to
$u$ or $W$ in the first vertex. Using $2W\cdot w=D_3-D_1-D_6$
and $P-W=k$, we obtain
\begin{equation}
 \begin{aligned}
 \tfrac12 E(u,V_c,k,W)
 &=\left[s(s-r)+\tfrac{\sigma}{2}(D_3-D_1-D_6)\right]E(u,v,k,W)\\
 &\quad+\sigma(r-s)E(u,\ell,k,W),\\
 (u\cdot W)(u\cdot P)-W\cdot P
 &=s^2+\tfrac12(D_6+D_7-D_2).
 \end{aligned}
 \label{eq:cd-pinches}
\end{equation}
Each $D_j$ on the right cancels one line of the seven-propagator
graph. In particular the $s^2$ term in (d) retains both propagating
lines. It measures the time dependence of the axion field.

\topic{Cancellation of the matching poles}
The inner and exterior poles arise from the same dipole field in the overlap
region. The exterior integral approaches this region from large
distances and the inner integral from the horizon.
In the rest frame of $A$ the magnetic field due to $B$ on the undeflected orbit is
\begin{equation}
 B_0(\tau)=\frac{d_B\rho b}{(b^2+\rho^2\tau^2)^{3/2}},
 \qquad
 {\cal S}_A\equiv\int d\tau\,{\cal N}_A(\tau)
 =\frac{\pi d_A^3d_B^2\rho}{16G b^3}.
 \label{eq:four-boost-norm}
\end{equation}
The local field is uniform to leading order in $s/b$ at fixed boost.
The applied frequencies are of order $\rho/b$. Our matching
uses the zero-frequency response at $\Delta>0$, followed by
$\Delta\to0^+$ (Secs.~\ref{sec:boundaries} and~\ref{sec:four-match}).
We assume that for $d_A\rho/b\ll1$ the real response approaches this
value, with no zero-frequency pole or unsuppressed nonanalytic term.
Scale separation alone does not prove this for a singular horizon.
As $\rho\to0$, $\rho\tau/b\to T$ on the rescaled orbit and
$\sum_A{\cal S}_A\to2\pi{\cal I}_4$ at leading order. The two wave
propagators then reduce to the spatial Green functions of
Eq.~\eqref{eq:four-mom} at the order quadratic in velocities.

We give the Laurent expansion of the spatial integrals in
Eq.~\eqref{eq:four-A}. It is useful to specify the continuation,
since a finite term can move between the graphs. We continue the
radial dipole in $n=3-2\varepsilon$ spatial dimensions, with measure
$\mu_{\rm R}^{-2\varepsilon}d^n x$. We keep the applied field fixed
and normalise the Coulomb potential as $h_n=d_A\mu_{\rm R}^{2\varepsilon}s^{2-n}$.
Writing $\theta$ for the angle with the magnetic field, we have near $A$
\begin{equation}
 \nabla_n^2\chi_n=B_0\,\partial_s h_n\cos\theta,\qquad
 \chi_n=\tfrac12 d_A B_0(\mu_{\rm R}s)^{2\varepsilon}\cos\theta
 +\text{terms regular and vanishing at the centre}.
 \label{eq:four-continued-dipole}
\end{equation}
Indeed the angular eigenvalue of $\cos\theta$ is $-(n-1)$.
Put $P_n=3\Omega_{n-1}d_A^3B_0^2/(4n)$, where
$\Omega_{n-1}=2\pi^{n/2}/\Gamma(n/2)$, so that $P_3=P$.
The singular shells of the three integrals, in their original order, are
\begin{equation}
 \frac{1}{P_n}\begin{pmatrix}dA_1\\dA_2\\dA_3\end{pmatrix}_{\!\rm sing}
 =\frac{(\mu_{\rm R}s)^{4\varepsilon}}{3}\frac{ds}{s}
 \begin{pmatrix}
 2(n-2)\\ -(n-2)(3-n)\\ n-1+(3-n)^2
 \end{pmatrix}.
 \label{eq:four-shell-eps}
\end{equation}
The radial measure is $s^{n-1}s^{3(2-n)}ds=s^{-1+4\varepsilon}ds$.
We subtract these terms up to $s=r$. The finite remainders are
those of Eq.~\eqref{eq:four-values}. The common radial integral is
\[
 {\cal L}_\varepsilon(R)=
 \mu_{\rm R}^{4\varepsilon}\int_0^R ds\,s^{-1+4\varepsilon}
 =\frac{1}{4\varepsilon}+\log(\mu_{\rm R}R)+O(\varepsilon).
\]
Adding back the integrated subtraction terms gives
\begin{equation}
 \frac{A_1}{P_n}=\frac23{\cal L}_\varepsilon(r)-\frac19,\qquad
 \frac{A_2}{P_n}=0,\qquad
 \frac{A_3}{P_n}=\frac23{\cal L}_\varepsilon(r)-\frac19
 \qquad\text{through }O(\varepsilon^0).
 \label{eq:four-continued-A}
\end{equation}
The second shell contributes $-(2\varepsilon/3)/(4\varepsilon)
=-1/6$, which cancels the surface term in Eq.~\eqref{eq:four-A2}.
This accounts for the different finite part of (c) with a spherical
cutoff. The total shell in units of $8P_n/(3\cdot16\pi G)$ has
coefficient $-1+\varepsilon+O(\varepsilon^2)$. It also occurs at
large radius in the inner solution, where the radial integral from
$d_A$ to infinity is $-{\cal L}_\varepsilon(d_A)$ by analytic
continuation. The $O(\varepsilon)$ term gives $-1/4$ there. Adding
the convergent remainder $K_*$ of Eq.~\eqref{eq:four-inner}, we find
\begin{equation}
 \begin{aligned}
 \text{Outside the sphere}\quad&-\frac{1}{4\varepsilon}
 -\log(\mu_{\rm R}r)+\frac16+O(\varepsilon),\\
 \text{Inside the sphere}\quad&\phantom{-}\frac{1}{4\varepsilon}
 +\log(\mu_{\rm R}d_A)+K_*-\frac14+O(\varepsilon).
 \end{aligned}
 \label{eq:four-poles}
\end{equation}
The ultraviolet pole of the exterior integral cancels the infrared
pole of the inner solution at each centre. The sum is
$-\log(r/d_A)+K_*-1/12$, as with a spherical cutoff. The infrared
endpoint here is the large-radius limit of the dipole solution.

\topic{From the cut integrals to the masters}
Dividing by $\mathcal S_A$ removes the boost dependence of the local
logarithm. Denoting the finite part by $[\,\cdot\,]_0$, we put
\begin{equation}
 \delta_i(\rho)=\left[\frac{I_{(i),A}}{\mathcal S_A}\right]_0(\rho)
 -\lim_{\rho'\to0}\left[\frac{I_{(i),A}}{\mathcal S_A}\right]_0(\rho').
 \label{eq:sub-graph}
\end{equation}
We take the limit of the ratio since $\mathcal S_A$
vanishes at threshold.

\topic{The surface term in the axion insertion}
Use a spherical cutoff first. Integrating $h|\nabla a_2|^2$ by
parts outside the sphere and using the leading axion equation gives
\begin{equation}
 \left.\frac{I_{(d),A}+I_{(b),A}/2}{\mathcal S_A}\right|_{\rm sphere}
 =-\frac14+
 \frac{1}{16\pi G\mathcal S_A}\operatorname{Re}
 \int_{s>\varrho}d^4x\,h(\partial_t a_2)^2 .
 \label{eq:frequency-identity}
\end{equation}
The constant is the surface contribution
$-4A_2/(16\pi G\mathcal N_A)=-1/4$ in
Eq.~\eqref{eq:four-values}, integrated along the orbit and divided
by $\mathcal S_A$. In the radial continuation of
Eq.~\eqref{eq:four-continued-A} it is zero. Indeed at threshold
Eq.~\eqref{eq:four-outer} gives $1/12-(2/3)/2=-1/4$, whereas the
finite parts in Eq.~\eqref{eq:ibp-action-laurent} give
$-1/6+(1/3)/2=0$. The logarithms cancel in both cases. In dimensional
regularisation the residues also cancel, $1/4+(-1/2)/2=0$.

The frequency integral is locally convergent since the leading
dipole is bounded at the centre. Its normalised value vanishes at
threshold. Thus in either prescription Eq.~\eqref{eq:sub-graph} gives
\[
 \delta_d+\tfrac12\delta_b
 =\frac{1}{16\pi G\mathcal S_A}
  \operatorname{Re}\!\int d^4x\,h(\partial_t a_2)^2 .
\]
We take the real part of the product at fixed frequency, as below Eq.~\eqref{eq:cut-lines}.

\topic{The mixed photon}
The subtraction in (c) is easiest to see in the rest frame of $A$.
Set $v=(\sigma,\rho\hat{\vc z})$ and
$\ell=(\rho\ell_z,\vc\ell_\perp,\sigma\ell_z)$.
Scale $\vc k,\vc w$ by a common factor $\Lambda$ at fixed $\ell,q$.
Dropping terms parallel to $u$ and $W$ in the first vertex of
Eq.~\eqref{eq:cd-pinches}, its spatial vector can be taken to be
\[
 \frac{\vc V_c}{2\rho}= -\sigma\Lambda^2\vc w^2\hat{\vc z}
 -\Lambda\left\{\sigma\big[(\vc w_\perp\cdot\vc\ell_\perp)
 \hat{\vc z}+w_z\vc\ell_\perp\big]
 +(1+\sigma^2)w_z\ell_z\hat{\vc z}\right\}+O(1).
\]
The second vertex divided by $\rho$ contains only transverse
momenta. The leading power is odd under simultaneous reversal of
$\vc k,\vc w$. At the next power the only extra boost factors
multiply $\ell_z$, including those from expanding $D_6,D_7$.
They integrate to zero since $D_3,D_5$ are even in $\ell_z$.
This argument uses scalar products and holds before expanding in
$\varepsilon$.

For the normalised integrand $C(\sigma)$, including the measure,
the large-momentum projection is thus $\sigma$ times its static
value. Subtracting this projection gives a convergent integral,
\[
 \delta_c=\operatorname{Re}\!\int [C(\sigma)-\sigma C(1)]
                 +\frac{\sigma-1}{2}.
\]
Indeed the static projection integrates to $1/2$ both in the
spherical prescription, by Eq.~\eqref{eq:four-outer}, and in the
unmatched momentum integral, by Eq.~\eqref{eq:matched-rows}.
Adding back $\sigma/2$ and subtracting $1/2$ accounts for the last
term. Replacing that projection by zero would alter the velocity
dependence. The zero in the radial prescription refers only to the
matched threshold entry in Eq.~\eqref{eq:ibp-action-laurent}.

\topic{Conversion between prescriptions}
For (b) and (d) the logarithmic shell samples the uniform magnetic
field twice. In the rest frame of $A$ the leading source is
proportional to $\vc n_A\cdot\vc B_0$. The angular average
$\langle n_A^i n_A^j\rangle=\delta^{ij}/n$ leaves only $B_0^2$.
Equivalently, in the Gram prescription the spatial magnetic
two-form enters through $F_{ij}F_{ij}/2$, equal to $B_0^2$ in
three dimensions. The angular factors, including their
$O(\varepsilon)$ parts, depend only on $n$. Terms containing a
derivative of the applied field are integrable at the centre.
The recoil variation of the 3PM integral is also finite.
Thus the local conversion after restoring the mixed projection is
proportional to $d_A^3\int d\tau\, B_0^2/G$. Division by
$\mathcal S_A$ makes it boost independent. We use the momentum
integrals for the differences and the radial prescription for the
threshold constants.

With the same orbital logarithm, the finite parts at threshold change
from Eq.~\eqref{eq:four-outer} to Eq.~\eqref{eq:ibp-action-laurent}
by the following amounts in units of $\mathcal S_A$,
\[
  \underbrace{1}_{\text{(b)}}-
  \underbrace{\tfrac12}_{\text{(c)}}-
  \underbrace{\tfrac14}_{\text{(d)}}-
  \underbrace{\tfrac14}_{\text{inner dipole}}=0 .
\]
The matched sum is unchanged.

\topic{Normalisation of the masters}
We measure momenta in units of $Q$. With $Q=1$, the common
normalisation of the three cut integrations is
\begin{equation}
 \frac{e^{(3\gamma_E-\log4)\varepsilon}}{\pi^{5/2}}
 \prod_{i=1}^3\frac{d^n\vc\ell_i}{\pi^{n/2}} .
 \label{eq:unit-measure}
\end{equation}
Each momentum is integrated in its worldline rest frame. For (b) we
perform the Coulomb bubble integral at fixed $K=k+w$. Putting $p=-\ell$,
the indices of $M_{abcd}$ are the powers of the lines $p,K-q,p-q,K-p$.
Restoring $Q$ gives
\begin{equation}
 M_{abcd}=
 \frac{512\pi^2 Q^{2(a+b+c+d)-5}}
 {[4(4\pi e^{-\gamma_E})^3(\mu_{\rm R}/Q)^6]^\varepsilon}
 \operatorname{Re}{\cal J}_{0,(1,1,a,b,c,0,d)}[1].
 \label{eq:electric-masters}
\end{equation}
For (a), (c) and (d) we specify the numerator and the lines omitted
from $\prod_j D_j$ in Table~\ref{tab:acd}. In both systems we differentiate
the column $\vc M$ of master integrals with respect to $x=\rho^2$
and reduce the derivatives by integration by parts~\cite{Tkachov,ChetyrkinTkachov,Laporta}, using operators generated
with \textsc{LiteRed}~\cite{LiteRed}. We seek an $\varepsilon$-factorised
basis~\cite{HennCanonical,LeeCanonical}. We find
\begin{equation}
 x\frac{d\vc Z}{dx}=\varepsilon\,\mathsf A(x)\vc Z,\qquad
 \vc Z=\mathcal T(x,\varepsilon)\vc M,\qquad
 \partial_\varepsilon\mathsf A=0 .
 \label{eq:canonical-full}
\end{equation}
Placing the lower sectors first makes both matrices block lower triangular.
For (b) we have eleven masters. For (a), (c) and (d), 35 components
suffice to reconstruct the original 48 integrals. Several masters
are common to both systems. For example, the reflection
\begin{equation}
 (k,\ell,w)\longmapsto(k,-q-\ell,q-k-w)
 \label{eq:cut-reflection}
\end{equation}
interchanges $D_1$ with $D_4$, $D_3$ with $D_5$ and $D_6$ with $D_7$.
The scalar integral with $D_3,D_7$ omitted is therefore $M_{1101}$.
We discuss the common elliptic sector in Sec.~\ref{sec:de}.

\clearpage
\begin{figure}[!htb]
\centering
\begin{tikzpicture}[x=1cm,y=1cm,line width=.72pt]
\foreach \xx/\i/\name in {0/a/recoil,5.05/c/mixed photon,10.1/d/axion kinetic term}{
\begin{scope}[shift={(\xx,0)}]
 \coordinate (lo) at (-1.58,0);
 \coordinate (wo) at (-.57,.57);
 \coordinate (po) at (.57,.57);
 \coordinate (ro) at (1.58,0);
 \coordinate (oo) at (0,-.76);
 \draw[umber] (lo)--node[above=6pt,xshift=-3pt,inner sep=1pt] {\scriptsize $w$}
 (wo)--node[above] {\scriptsize $k$}
 (po)--node[above right,inner sep=1pt] {\scriptsize $q-k-w$} (ro);
 \draw (oo)--(ro);
 \draw[iron,dashed] (oo)--(po);
 \if\i a
   \draw (oo)--(wo);
   \draw[iron,line width=.55pt] (-1.12,.14)--(-1.22,.32)
     (-1.03,.19)--(-1.13,.37);
 \else
   \draw (oo)--(lo);
   \if\i d \draw[iron,dashed] (oo)--(wo);
   \else \draw (oo)--(wo); \fi
 \fi
 \foreach \p in {lo,wo,po,ro,oo}{\fill (\p) circle (1.55pt);}
 \node[below=1pt] at (lo) {\scriptsize $\ell$};
 \node[below=1pt] at (ro) {\scriptsize $\ell+q$};
 \node[below left=0pt] at (wo) {\scriptsize $W$};
 \node[below right=0pt] at (po) {\scriptsize $P$};
 \node[below=0pt] at (oo) {\scriptsize $0$};
 \node at (0,-1.5) {\small (\i) \name};
\end{scope}}
\end{tikzpicture}
\par\medskip
\begin{tikzpicture}[x=1pt,y=-1pt,inner sep=0pt,
 axbnum/.style={font=\scriptsize,text=iron},axbline/.style={line width=.68pt,draw=black}]
  \foreach \xx/\yy/\pa/\kb/\pc/\ax/\labs in {
     34/0/0/0/1/1/{0011,0012,0021},110/0/1/0/1/1/{1011},
     186/0/0/1/0/1/{0101},262/0/1/1/0/1/{1101,1102,1201},
     338/0/1/1/1/0/{1110},414/0/1/1/1/1/{1111,1112}}{
    \begin{scope}[shift={(\xx,\yy)}]
      \coordinate (O) at (-27,0); \coordinate (Q) at (27,0);
      \coordinate (K) at (0,-14); \coordinate (P) at (0,14);
      \draw[umber,line width=1.25pt] (O)--(K);
      \ifnum\pa=1 \draw[axbline] (O)--(P);\fi
      \ifnum\kb=1 \draw[axbline] (K)--(Q);\fi
      \ifnum\pc=1 \draw[axbline] (P)--(Q);\fi
      \ifnum\ax=1 \draw[iron,line width=.86pt,dash pattern=on 2.6pt off 1.8pt] (K)--(P);\fi
      \foreach \n in {O,K,P,Q}{\fill (\n) circle[radius=1.5pt];}
      \node[axbnum] at (-34,0) {$0$}; \node[axbnum] at (34,0) {$q$};
      \node[axbnum] at (0,-21) {$K$}; \node[axbnum] at (0,21) {$p$};
      \node[font=\scriptsize] at (0,35) {$\labs$};
    \end{scope}}
\end{tikzpicture}
\caption{Momentum topologies of the four diagrams. In the upper row static lines are brown, photons black and axions dashed.
The double stroke denotes the extra factor $\mathrm{Pf}(v\cdot w)^{-2}$
in (a). Graphs (c) and (d) share the same quadratic denominators.
The lower row shows (b) after the Coulomb bubble (brown) has been integrated.
The indices refer to Eq.~\eqref{eq:electric-masters}.}
\label{fig:ibp-chain}
\end{figure}

\topic{The electric insertion}
Let $\mathcal C_b$ denote the contribution of (b) in units of
$\mathcal S_A$ after removing the scale factor in Eq.~\eqref{eq:electric-masters}.
The double pole cancels and the residue is $-1/2$.
With $M^{(j)}=[\varepsilon^j]M$, the finite part is
\begin{equation}
\begin{aligned}
 {}[\mathcal C_b]_0={}&
 \left(\frac1x-1\right)M_{0011}^{(0)}
 +\left(\frac{1}{4x}-\frac12\right)M_{0012}^{(0)}
 +\left(-\frac23+\frac{5}{6x}\right)M_{0012}^{(-1)}\\
 &+\frac{M_{0021}^{(1)}}{2x}+\frac{77M_{0021}^{(0)}}{12x}
 +\left(\frac{3}{64x}+\frac{1}{8x^2}\right)M_{0101}^{(3)}\\
 &+\left(\frac{11}{32x}+\frac{73}{192x^2}\right)M_{0101}^{(2)}
 -\left(\frac{35}{48x}+\frac{177}{16x^2}\right)M_{0101}^{(1)}\\
 &-\left(\frac1x+\frac12\right)M_{1011}^{(0)}
 +\left(-\frac16+\frac{26}{3x}\right)M_{1011}^{(-1)}
 -\frac12M_{1101}^{(0)}\\
 &+\left(\frac14+\frac{2}{3x}\right)M_{1102}^{(1)}
 +\left(\frac23+\frac{20}{3x}\right)M_{1102}^{(0)}
 +\left(34+\frac{136}{3x}\right)M_{1102}^{(-1)}\\
 &+\frac{M_{1110}^{(0)}}{x}-\frac{2M_{1110}^{(-1)}}{3x}
 -\frac{M_{1111}^{(0)}}{x}
 -\left(2+\frac{22}{3x}\right)M_{1111}^{(-1)}\\
 &+2M_{1112}^{(0)}-\frac{10}{3}M_{1112}^{(-1)}
 -\frac{10}{3x}M_{1201}^{(0)} .
\end{aligned}
\label{eq:electric-finite-ibp}
\end{equation}
Using Table~\ref{tab:master-results}, including $M_{0101}^{(3)}$
below the table, the dilogarithms and the terms in
$\operatorname{arsinh}\rho$ and $\log(32\rho)$ cancel. Subtracting
the threshold value $-8/3$ gives
\begin{equation}
\begin{aligned}
 \delta_b(\rho)={}&\frac{4}{3\rho^4}
 \big[16\sigma^2\mathbf E^2
 -2\sigma(3\sigma+5)(1+\sigma)\mathbf E\mathbf K+(3\sigma+1)(1+\sigma)^2\mathbf K^2\big]\\
 &+\frac{2(\sigma^2+1)}{\rho^2}\log\frac{1+\sigma}{2}
 -\frac{\sigma^2+6\sigma+1}{2(1+\sigma)^2},
 \qquad
 (\mathbf K,\mathbf E)=
 (K,E)\left(\frac{1-\sigma}{2}\right).
\end{aligned}
\label{eq:delta-b-closed}
\end{equation}
Here $K$ and $E$ are complete elliptic integrals in the
parameter convention. Expanding them about $\sigma=1$ gives
\begin{equation}
 \delta_b=\left(\frac18-\frac{9\pi^2}{128}\right)\rho^2
 +\left(\frac5{96}+\frac{195\pi^2}{4096}\right)\rho^4
 +O(\rho^6).
 \label{eq:delta-b-slow}
\end{equation}

\newpage
\topic{From the poles to the deflection}
With $\Lambda_b=\log(2\mu_{\rm R}b)-7/12$ from
Eq.~\eqref{eq:four-moments}, we find for each mass ordering
\begin{equation}
 \renewcommand{\arraystretch}{1.2}
 \begin{array}{l@{\qquad}c@{\qquad}l}
 \text{Contribution in units of }\mathcal S_A&
 \text{Residue}&\text{Finite part}\\ \hline
 \text{(a) Recoil} &0& 3/4+\delta_a\\
 \text{(b) Electric field}&-1/2& -2\Lambda_b+1/3+\delta_b\\
 \text{(c) Mixed photon}&0&\delta_c\\
 \text{(d) Axion kinetic term}&1/4&\Lambda_b-1/6+\delta_d\\
 \text{Inner dipole}&1/4&\log(\mu_{\rm R}d_A)+K_*-1/4\\ \hline
 \text{Sum}&0&-\log(2b/d_A)-1+2C_*+\mathcal F(\rho)
 \end{array}
 \label{eq:ibp-action-laurent}
\end{equation}
The table uses radial dimensional continuation at threshold. Before
this matching, the scale-stripped finite parts of the momentum
integrals at threshold are $(3/4,-8/3,1/2,4/3)$ in graph order.
In particular the constants $4/3$ and $-8/3$ obey the
surface-free identity for (d) and (b). The poles and the scale
$\mu_{\rm R}$ cancel at each centre. Adding both
mass orderings, we have
\begin{equation}
 \mathcal F(\rho)=\delta_a+\delta_b+\delta_c+\delta_d,\qquad
 \sum_A\mathcal S_A=\frac{2\pi G^4M_H^2M_L^2M\rho}{b^3}.
 \label{eq:four-F-analytic}
\end{equation}
With $p_{\rm cm}=\mu\rho/\Gamma$ and $\Gamma=\sqrt{1+2\nu(\sigma-1)}$,
differentiating at fixed energy gives
\begin{align}
 \Delta I_a^{(4)}
 &=\frac{2\pi G^4 M_H^2M_L^2 M\rho}{b^3}
 \left[-\ell_b-1+2C_*+\mathcal F(\rho)\right],\label{eq:fixed-action}\\
 \Delta\Theta_a^{(4)}
 &=-6\pi\nu\Gamma z^4
 \left[\ell_b+\frac23-2C_*-\mathcal F(\rho)\right].
 \label{eq:four-fixed-boost}
\end{align}
Equation~\eqref{eq:four-fixed-boost} gives the $z^4$ term of Eq.~\xref{(19)} of the Letter with
$c_4=2/3-2C_*$. The result for (b) follows from Eq.~\eqref{eq:delta-b-closed}.
For (a), (c) and (d) we contract the numerators in Eq.~\eqref{eq:cut-graphs}
with the masters of Sec.~\xref{S11}. The rational coefficients contain poles
through $\varepsilon^{-3}$ for (a) and $\varepsilon^{-4}$ for (c) and
(d). The tables through $\varepsilon^2$ alone do not suffice for
these contractions. We keep the higher orders required by each
pole before taking the finite part, as detailed in Sec.~\ref{sec:de}. Terms with one radiation momentum
give no real finite contribution to these contractions. Two radiation
momenta in (d) give the velocity logarithm. The closed form is given in
Eqs.~\eqref{eq:ordered-word}--\eqref{eq:Fclosed}. Expanding it for small $\rho$ gives
\[
 \mathcal F(\rho)=\left(\frac{41\pi^2}{256}-\frac78\right)\rho^2+
 \left[-\frac{2165}{1536}+\frac{1143\pi^2}{16384}
 -\frac{9}{64}\log\frac{\rho^2}{4}\right]\rho^4+O(\rho^6\log\rho).
\]

\topic{Slow limit}
The threshold terms come from the matched dipole and the change
of orbit. The velocity and position variations in Eq.~\eqref{eq:four-current} give
\begin{equation}
 \lim_{\rho\to0}\frac{I_{\delta v}+I_{\delta r}}{\sum_A\mathcal S_A}
 =-\tfrac12+\tfrac54=\tfrac34 .
 \label{eq:four-recoil-limit}
\end{equation}
Thus the first row of Eq.~\eqref{eq:ibp-action-laurent} includes the
orbit correction. Since $\mathcal F(0)=0$ and $\Gamma\to1$, we find
\begin{equation}
 \lim_{\rho\to0}\frac{\Delta\Theta_a^{(4)}}{z^4}
 =-6\pi\nu\left[\sum_{A=H,L}\frac{M_A}{M}
             \log\frac{b}{GM_A}+\frac23-2C_*\right]
 =-\lim_{\rho\to0}\frac{\Theta_{\rm EMD}^{(4)}}{z^4}.
 \label{eq:four-fixed-boost-slow}
\end{equation}
The logarithm and the constant cancel separately, as in Eq.~\xref{(36)}
of the Letter. At finite velocity the pure EMD angle at the same
boost is still needed.

\newpage
\topic{Closed form at arbitrary relative velocity}
The four graphs involve the same elliptic curve. We use
\[
 u=-t=\frac{\sigma-1}{\sigma+1},\qquad
 L_\pm=\log(1\pm u),\qquad 0<u<1 .
\]
Here $u$ is a scalar. It is the square of the hyperbolic tangent of half the relative
rapidity. The complete integrals in Eq.~\eqref{eq:delta-b-closed} have parameter
$-u/(1-u)$. Transforming them to $u$ multiplies $K(u)$ by $\sqrt{1-u}$
and $E(u)$ by $1/\sqrt{1-u}$.

The symmetric square in Sec.~\xref{S10} suggests using a single elliptic multiple
polylogarithm. On the curve $Y^2=X(1-X)(1-uX)$ take the positive branch between
$0$ and $1$. In the notation of Ref.~\cite{BDDT} the holomorphic differential is
$\omega=dX/(2Y)$. We need the length-two integral
\begin{equation}
 \Phi(u)=2\,{\rm E}_3\!\left(\begin{smallmatrix}0&0\\0&0\end{smallmatrix}
          \,;1\right)
 =2\int_0^1\omega(X)\int_0^X\omega(X')=K^2(u).
 \label{eq:ordered-word}
\end{equation}
The last equality is the shuffle identity for two equal one-fold integrals.
With $D=u\,d/du$, differentiation of the period gives
\begin{equation}
 K E=(1-u)(\Phi+D\Phi),\qquad
 E^2=(1-u)\big[\Phi+2D\big((1-u)(\Phi+D\Phi)\big)\big].
 \label{eq:word-derivatives}
\end{equation}
Thus $\Phi,D\Phi,D^2\Phi$ span the elliptic part. In particular, no
irreducible elliptic multiple polylogarithm of higher length is needed in
the finite angle.

Write $\delta_i=R_i+P_i\Phi+Q_iD\Phi+T_iD^2\Phi$. The derivatives act on
$\Phi$ alone. We display the three coefficients together to make the
cancellation between the two insertions manifest.
\begin{equation}
\renewcommand{\arraystretch}{1.45}
\begin{array}{c|ccc}
 i & \dfrac{uP_i}{1-u}&\dfrac{uQ_i}{(1-u)^2}
    &\dfrac{u^2 T_i}{(1-u)^3}\\ \hline
 (a)&1-2u^2-2u^3& (7u^2+13u+8)/2 & -(u+1)(3u+4)/2\\
 (b)&-2(1-u)(4u^2+5u+2)/3 & -2(u+1)(8u+3)/3 &8(u+1)^2/3\\
 (c)&(8u^3-10u^2+15u-4)/3 &-(16u^2-17u+21)/3& (8u^2-11u+8)/3\\
 (d)&-uP_b/(1-u)&-uQ_b/(1-u)^2&-u^2T_b/(1-u)^3
\end{array}
\label{eq:emplitable}
\end{equation}
Only (a) and (c) contribute to the elliptic part of the sum. The other
terms in the recoil and electric graphs are
\begin{align}
 R_a={}&\frac{6u^3-2u^2-7u-1}{8}
 -\frac{(1+u)(5u^2-8u+1)}{8u}L_- \notag\\
 &+\frac{3(u^2-4u-1)}{8}
 \bigg[\bigg(\frac{1+u^2}{u}L_- -2u^2+2u+1\bigg)
       \frac{\operatorname{arctanh}\sqrt u}{\sqrt u}\notag\\
 &\hspace{39mm}+\sqrt u\big(\operatorname{Li}_2(\sqrt u)
                     -\operatorname{Li}_2(-\sqrt u)\big)\bigg],
 \label{eq:ra}\\
 R_b={}&\frac{u^2-2}{2}-\frac{1+u^2}{u}L_- .
 \label{eq:rb}
\end{align}
The dependence on $\sqrt u$ in the recoil graph is even. The apparent
poles at $u=0$ cancel in each graph.

\newpage
The mixed photon graph contains dilogarithms of both $u$ and $-u$. In
the normalisation of Eq.~\eqref{eq:four-F-analytic} we obtain
\begin{align}
 R_c={}&\frac{2u^7+27u^6-13u^5-652u^3-33u^2+183u-90}{24u(1-u^2)^2}
       +\frac{\pi^2 u(5-u)(1+u)^2}{8(1-u)^3}\notag\\
 &+\frac{7u^5-19u^4+8u^3+49u^2-27u+6}{4u(1-u)^2}L_-
      -\frac{9(1+u^2)}{8u}L_-^2\notag\\
 &-\frac{7u^6-25u^5+35u^4+60u^3-67u^2+53u-15}{4u^2(1-u)^2}L_+\notag\\
 &+\frac{3u(u^3-3u^2-3u-3)}{4(1-u)^3}\operatorname{Li}_2(u)
 +\frac{3(u^5-3u^4+10u^3-2u^2+3u-1)}{2u(1-u)^3}
   \operatorname{Li}_2(-u).
 \label{eq:rc}
\end{align}
For the insertion on the axion line we find
\begin{align}
 R_d={}&\frac{79u^4-62u^3-50u^2+3u+66}{48u(1-u)}
    +\frac{\pi^2u(u^2-2u-1)}{8(1-u)^2}\notag\\
 &-\frac{1+u}{8u^2(1-u)}
 \big[(u^4+3u^3-5u^2+10u-6)L_-+(1+u^2)(5u^2-13u+5)L_+\big]\notag\\
 &+\frac{3}{4u(1-u)^2}
 \big[(u^4-2u^3+u^2+2u-1)\operatorname{Li}_2(u)
       +(u^4-2u^3-2u+1)\operatorname{Li}_2(-u)\big]\notag\\
 &+\frac{3u}{4}\left[L_--\frac{u(2-u)}{1-u}\right]\log u .
 \label{eq:rd}
\end{align}
The last line comes from the region with two radiation momenta.
It starts as $-9u^2\log u/4$. This logarithm of the velocity is distinct
from $\ell_b$, which survives at threshold and is fixed by matching to the dipole.

Adding the four graphs gives the function in Eq.~\xref{(19)} of the Letter,
\begin{equation}
\begin{aligned}
 \mathcal F(\rho)={}&R_a+R_b+R_c+R_d
 -\frac{(1-u)^2(2u^2-14u+1)}{3u}\,\Phi\\
 &-\frac{(1-u)^2(11u^2-73u+18)}{6u}\,D\Phi
 +\frac{(1-u)^3(7u^2-43u+4)}{6u^2}\,D^2\Phi .
\end{aligned}
\label{eq:Fclosed}
\end{equation}
Equations~\eqref{eq:ordered-word} and~\eqref{eq:word-derivatives} allow
one to evaluate this expression with ordinary dilogarithms and complete
elliptic integrals. Each $\delta_i$ already has its threshold value subtracted.
In particular, the constant $c_4$ must be included only once, as in
Eq.~\eqref{eq:four-fixed-boost}. The result applies at fixed finite $\sigma$
in the post-Minkowskian expansion, for $d_A\rho/b\ll1$.

\topic{Dependence on the dipole response}
To isolate what the matching fixes, suppose a different inner
response changes the local difference of the two actions by
$\delta L=\sum_A\Delta c_A\mathcal N_A$, with frequency-independent
coefficients $\Delta c_A$. Since $\mathcal S_A\propto b^{-3}$,
\[
 \delta I=\sum_A\Delta c_A\mathcal S_A,\qquad
 \delta\Delta\Theta_a^{(4)}
 =\frac{3\,\delta I}{b\,p_{\rm cm}}
 =6\pi\nu\Gamma z^4\sum_A\frac{M_A}{M}\Delta c_A .
\]
Such a change shifts the finite part, leaving the logarithm and
the position of the conservative lab maximum unchanged. If the
change is confined to the EMD reference, its shifts in
$\Theta_{\rm EMD}$ and $\Delta\Theta_a$ are opposite.
The coefficients here compare different boundary problems.
The specified regular solution leaves no free dipole coefficient.

\newpage
\section{The \texorpdfstring{$\varepsilon$}{epsilon}-factorised differential equations}
\label{sec:de}\label{sec:axb-canonical}
\begin{figure}[!htb]
\centering
\includegraphics[height=231.265pt]{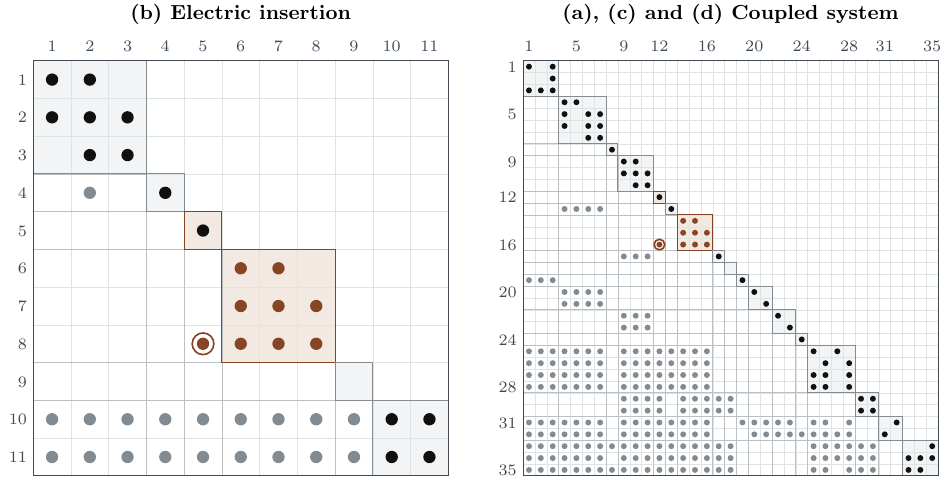}
\caption{Nonzero entries of $\mathsf A$ in Eq.~\eqref{eq:canonical-full}.
Rows label equations and columns label the components on the right.
Black dots lie within diagonal blocks and grey dots couple different
blocks. The elliptic triple is shown in brown. The circles mark its
radiation source in positions $(8,5)$ and $(16,12)$. The two matrices
have 41 and 283 nonzero entries, respectively.}
\label{fig:electric-masters}
\end{figure}

The electric insertion and the other three graphs share an elliptic
sector. Its three equations are driven by a fourth integral in which
the axion can go on shell. Ordering the integrals and their equations
together places the coupling below the diagonal in both matrices
of Fig.~\ref{fig:electric-masters}.

\topic{The elliptic sector}
The homogeneous equation for $M_{1101}$ at $\varepsilon=0$ is the
symmetric square of the equation for the regular elliptic
period~\cite{AdamsWeinzierl,EllipticEpsilon,BroedelDuhrMatthes,PoegelWangWeinzierl2022}.
Elliptic periods already occur in the three-loop integrals for
4PM gravitational scattering~\cite{Bern4PM,DlapaPotential}. At
higher orders still more general periods may enter~\cite{CYPeriods,CYScattering}.
Writing the complete elliptic integrals in the parameter convention,
we choose
\begin{equation}
 m=\frac{1-\sigma}{2},\qquad k=\frac2\pi\mathbf K(m),\qquad
 Z_6^{\rm (b)}=\varepsilon^2\frac{M_{1101}}{k^2},\qquad
 M_{1101}^{(0)}=4\mathbf K^2(m).
 \label{eq:canonical-period-basis}
\end{equation}
In (b) the source is proportional to $M_{0101}/\rho$. In the other
system it comes from row 12 of Table~\ref{tab:acd}. Matching the
scalar integral and its first two derivatives by
Eq.~\eqref{eq:cut-reflection} gives the same coupling $\rho k^2$
in the two circled entries. One consequence is the term linear in
$\rho$ in $M_{1101}^{(1)}=4\pi^2\log 2-8\rho+O(\rho^2)$.

\topic{Couplings between sectors}
Having factorised the diagonal blocks, we rescale them by functions of
$\varepsilon$ and add multiples of the preceding rows. We determine
these additions successively, beginning with adjacent blocks. For
example, if two successive equations have diagonal blocks
$\varepsilon A_1,\varepsilon A_2$ and the lower left block is $C$,
adding $X$ times the first row to the second changes this block to
\begin{equation}
 C+x\frac{dX}{dx}+\varepsilon(XA_1-A_2X).
 \label{eq:lower-shift}
\end{equation}
We choose $X$ so that the result is linear in $\varepsilon$ with
vanishing constant term. For more widely separated blocks we retain
the terms induced by the intervening rows. This gives the full
matrices in Fig.~\ref{fig:electric-masters}.

\newpage
\topic{Boundary conditions}
At $\sigma=1$ the two velocities coincide. Putting them equal in every propagator
would miss the contribution of radiation. We determine the
boundary data by expansion in the potential and radiation
regions~\cite{BenekeSmirnov,DlapaTail,Dlapa4PM}. To see this, work in the rest frame of $u$,
choose the $z$ axis along the relative velocity and put
$p=-\ell=(\rho p_z,\vc p_\perp,\sigma p_z)$. For $K=w$ or $k+w$ the wave denominator is
\begin{equation}
 |\vc K_\perp-\vc p_\perp|^2+(K_z-\sigma p_z)^2-\rho^2p_z^2-i0 .
 \label{eq:wave-scale}
\end{equation}
The potential contribution follows by keeping the spatial momenta fixed.
In the radiation region the momentum difference is of order $\rho|p_z|$.
For a wave propagator of power $d$ the spatial integral in $n=3-2\varepsilon$
dimensions then gives
\begin{equation}
 \operatorname{Re}\int\frac{d^n l}{(2\pi)^n}
 \frac{1}{(l^2-xp_z^2-i0)^d}
 =\frac{\Gamma(d-n/2)}{(4\pi)^{n/2}\Gamma(d)}
 (xp_z^2)^{n/2-d}\cos[\pi(n/2-d)] .
 \label{eq:canonical-regions}
\end{equation}
Thus $M_{0101}$ comes entirely from radiation, whereas $M_{1110}$ is static.
For the remaining electric integrals the two contributions are fixed by ordinary
massless bubbles and their angular moments. We give the resulting gamma functions
in \texttt{S11.m}.

In (a), (c) and (d) the two differences in Eq.~\eqref{eq:wave-scale} can
be small simultaneously. Their difference is $\vc k$. If $D_2$ is present,
its inverse supplies a further $1/x$. The two measures and three
propagators then give $x^{n-3}=x^{-2\varepsilon}$. With $D_2$ omitted the power
increases by one. The two radiation phases must be combined before taking
the real part. For instance, the leading terms of $M_{25}$ at threshold are
$-8$ from the potential region and $6$ from two radiation momenta.

\topic{Solution}
We evaluate the boundary integrals at $\sigma=1$ after rescaling the radiation
momenta. We keep the powers of $x$ unexpanded in this step. In particular,
\begin{equation}
 \operatorname{Re}(-x-i0)^{1/2-\varepsilon}
    =x^{1/2-\varepsilon}\sin(\pi\varepsilon),\qquad
 \operatorname{Re}(-x-i0)^{-2\varepsilon}
    =x^{-2\varepsilon}\cos(2\pi\varepsilon).
 \label{eq:three-regions}
\end{equation}
A simple pole in the one-radiation contribution can therefore contribute to the finite part.
After removing the region power, the constant term of $x\,df/dx$
vanishes for meromorphic $f$. This projects the original equations
onto the required boundary data. The full $\varepsilon$-factorised
kernel has apparent endpoint poles. We evaluate the boundary
data in a separate basis regular at threshold.

Away from threshold the same integration determines both columns,
\begin{equation}
 \vc Z^{(j)}(x)=\vc Z^{(j)}(x_0)+
 \int_{x_0}^x\frac{ds}{s}\,\mathsf A(s)\vc Z^{(j-1)}(s),
 \qquad \vc Z^{(j)}=[\varepsilon^j]\vc Z .
 \label{eq:canonical-iterated}
\end{equation}
At the lower endpoint the integration constant is the regularised boundary value.
We can also work block by block, integrating exact differentials by parts
before proceeding to the next block. We retain the boundary terms in these integrations.
The inverse transformation for (b) has at most a third-order pole, so that six
orders of the regular column suffice through $\varepsilon^2$.

Only the two-radiation contribution survives in row 8.
The equation $x\,dM_8/dx=(1-2\varepsilon)M_8$ and the two radiation
integrals give
\begin{equation}
 M_8=\frac{x}{2}\left[1+\left(3-2\log\frac{x}{4}\right)\varepsilon+
 \left(5+\frac{13\pi^2}{4}-6\log\frac{x}{4}
       +2\log^2\frac{x}{4}\right)\varepsilon^2\right]+O(\varepsilon^3).
 \label{eq:two-wave-example}
\end{equation}

\newpage
\topic{From the ordered exponential to the angle}
At an ordinary point $x_0$ the solution of Eq.~\eqref{eq:canonical-full}
can be written as
\begin{equation}
 \vc M(x)=\mathcal T^{-1}(x,\varepsilon)\,
 \mathcal P\exp\!\left[\varepsilon\int_{x_0}^x
          \mathsf A(s)\,\frac{ds}{s}\right]\vc Z(x_0).
 \label{eq:ordered-solution}
\end{equation}
Larger integration arguments stand to the left for $x>x_0$.
Equation~\eqref{eq:canonical-iterated} is the coefficient of a given
order in this expression. For the finite part only finitely many
iterations are required. Setting $\varepsilon$ to zero before contracting
the masters would, however, discard terms multiplying the poles of the
reduction.

Let $W_i$ be the contraction row for graph $i$ on the 35 retained
components. We give the rows in \texttt{contract35.json} and the
signs and permutation for Table~\ref{tab:acd} in \texttt{order.csv}.
The rows for (a), (c) and (d) include the factors
$-4/\rho^2$, $4/\rho^2$ and $2/\rho^2$, respectively. The last
numerator contains twice the insertion. In this convention
\begin{equation}
 \delta_i=[\varepsilon^0]\operatorname{Re}(W_i\vc M)
       -\begin{cases}
       3/4,&i=a,\\
       1/2,&i=c,\\
       4/3,&i=d .
       \end{cases}
 \label{eq:matched-rows}
\end{equation}
These constants subtract the momentum integrals at threshold.
Equation~\eqref{eq:ibp-action-laurent} supplies the matched values.
The ancillary files give the full change of basis and a separate
regular system for evaluation near threshold. Both the map from
this system back to the original integrals and the contraction
rows can have fourth-order poles in $\varepsilon$. We therefore
keep the regular column multiplied by $\varepsilon^2$ through
$\varepsilon^{10}$ in the check below.

\topic{Determining the functions}
Integrating $L_\pm$ against $du/u$ gives
$-\operatorname{Li}_2(\mp u)$. Integrating
$\operatorname{arctanh}\sqrt u$ in the same way gives
$\operatorname{Li}_2(\sqrt u)-\operatorname{Li}_2(-\sqrt u)$.
The elliptic part requires Eq.~\eqref{eq:ordered-word} and its
first two derivatives. The phases in Eq.~\eqref{eq:three-regions}
must be kept until after contraction.

To check the result, append these functions, their required products
and the constant function to the Laurent coefficients of the regular
system. The enlarged column obeys $DX=B(u)X$, with $B$ rational and
regular at zero. After clearing denominators the difference between
Eq.~\eqref{eq:matched-rows} and the closed form in Sec.~\ref{sec:four-families}
is a row $rX$. Repeated differentiation, $r\mapsto Dr+rB$,
and elimination of the preceding rows give a closed system.

Choose a basis of this row space regular and independent at $u=0$.
Its residue is the restriction of $B(0)$ to the limiting row space.
The largest nonnegative exponent is at most four, so a nonzero
solution must start by fourth order, allowing for logarithms.
Dividing out powers of $u$ in elimination lowers the order of a
zero. The pivot minor bounds the additional loss on passing to a
basis independent at zero, by Cramer's rule. We find
\[
\begin{array}{l@{\qquad}rrr}
 &\text{(a)}&\text{(c)}&\text{(d)}\\ \hline
 \text{Rank of the closed system}&36&57&57\\
 \text{Powers removed from the rows}&14&10&11\\
 \text{Order of the pivot minor at }u=0&81&247&237
\end{array}
\]
The series agree through power 377. Even allowing four further
powers for the map back to the integrals, $377-10-247-4>4$ in
the least favourable case. Uniqueness and continuation along the
real branch then give the identities for $0<u<1$. The ancillary
scripts \texttt{check\_weights.py}, \texttt{exact\_check.py} and
\texttt{verify.py} check the weights, series and pivot bounds.

\newpage
\section{Laurent expansions of the master integrals}
\label{sec:masters}
Six of the eleven electric integrals occur unchanged among the 35
retained components for (a), (c) and (d). The 46 labels thus give
40 distinct expressions, each printed once. This count does not
establish minimality of a joint basis.
The last column of Tables~\ref{tab:master-results} and~\ref{tab:acd}
links to the corresponding expansion after the references,
\begin{equation}
 M=\frac{M^{(-1)}}{\varepsilon}+M^{(0)}
        +\varepsilon M^{(1)}+\varepsilon^2 M^{(2)}+O(\varepsilon^3).
 \label{eq:master-sum}
\end{equation}
The coefficients hold for $1<\sigma<\infty$. The
\hyperlink{index}{index on p.~\pageref*{masterindex}} uses the ordering
of Fig.~\ref{fig:electric-masters}.
In the coefficients we use
\[
 w=\sqrt u=\frac{\rho}{1+\sigma},\qquad y=\operatorname{arsinh}\rho,\qquad
 H=-\log(1-u),\qquad L=\log(32\rho).
\]
The momenta $w$ and $q$ in the numerator column of Table~\ref{tab:acd}
retain the meaning of Eq.~\eqref{eq:cut-lines}. In the expressions for
the elliptic integrals $q$ denotes the derivative of the period,
\begin{equation}
 m=\frac{1-\sigma}{2},\qquad k=\frac{2}{\pi}\mathbf K(m),\qquad
 q=x\frac{dk}{dx}=\frac{\mathbf E(m)-(1-m)\mathbf K(m)}{\pi\sigma}.
 \label{eq:master-period}
\end{equation}

\topic{Logarithms and polylogarithms}
The iterated-integral convention follows Ref.~\cite{Goncharov}.
We use the convention $G(a,\ldots;w)=\int_0^w ds\,G(\ldots;s)/(s-a)$,
with letters $0,\pm1,\pm i$. {\color{blue}In the full expansions after the references
we combine these letters as explained there.} For example, the finite part of row 13 is
\[
 M_{13}^{(0)}=\frac4\rho\left[\operatorname{Li}_2(w)-
 \operatorname{Li}_2(-w)-y\log w\right].
\]
The apparent pole at $w=0$ leaves a logarithm. For row 24 the angular
average in the recoil integral gives a particularly simple result,
\begin{equation}
 M_{24}=\left[\frac{3\pi^2}{32}-1+
 \frac{\varepsilon}{8}\big\{(6\log2-7)\pi^2+42\zeta(3)-28\big\}\right]
 M_{0101}+O(\varepsilon^3).
 \label{eq:recoil-boundary}
\end{equation}
Here $M_{0101}$ starts at order $\varepsilon$, so the term linear in
$\varepsilon$ in the bracket suffices.

\topic{Elliptic multiple polylogarithms}
For the individual masters through $\varepsilon^2$ we need elliptic
polylogarithms of depth at most two. We use the $\operatorname{ELi}$ functions of
Ref.~\cite{ABSW}, with
\[
 \mathfrak q=\exp\!\left[-\frac{\pi\mathbf K(1-u)}{2\mathbf K(u)}\right],
 \qquad d\log\mathfrak q=\frac{dw}{w k^2},\qquad
 \mathfrak q=\frac w4+O(w^3).
\]
The factor of four matters when fixing the integration constant.
The primitive of $dw/(w k^2)$ with vanishing constant term in $\log w$
is $\log(4\mathfrak q)$. The period itself satisfies
$k^2=4(1-u)\Phi(u)/\pi^2$ by Eq.~\eqref{eq:ordered-word}.

In changing variables we find that the kernels $k^2\,dw/(w-1)$ and
$k^2\,dw/(w+1)$ occur with equal coefficients. Their sum is
$-2w^2 k^4\,d\log\mathfrak q/(1-w^2)$. Jacobi's identities then reduce
the nonconstant parts of the kernels to sums of divisors and their cubes.
One integration gives a depth-one $\operatorname{ELi}$. When two nonconstant
kernels occur in succession the outer integration divides by the sum of
the two Fourier frequencies. This gives precisely the additional denominator
in the depth-two function of Ref.~\cite{ABSW}. The full expressions involve
only powers of $\mathfrak q$ and eighth roots of unity as arguments of these
functions. In the finite scattering angle the elliptic terms simplify further
to the products of periods in Eqs.~\eqref{eq:ordered-word} and~\eqref{eq:word-derivatives}.

\newgeometry{left=.53in,right=.53in,top=.44in,bottom=.45in,includehead,headheight=12pt,headsep=9pt}
\begin{table}[!p]
\caption{Electric insertion (b). The last column links to the full expansion through $\varepsilon^2$.
The indices are the propagator powers in Eq.~\eqref{eq:electric-masters}.}
\label{tab:master-results}
\centering
\smallskip
\setlength{\tabcolsep}{5pt}
\renewcommand{\arraystretch}{1.62}
\newcommand{\brule}{\noalign{\vskip3pt{\color{rulegrey}\hrule height .45pt}\vskip3pt}}
\newcommand{\bmr}[3]{$M_{#1}$&$#2$&$#3$&\pageref{first#1}\\}
\begin{tabular*}{\linewidth}{@{\extracolsep{\fill}}rclc@{}}
\hline
Master&$M^{(-1)}$&$M^{(0)}$&Page\\
\brule
\bmr{0011}{0}{-4/(1+\sigma)}
\bmr{0012}{-\dfrac{1}{2\rho}}{(L-2y)/\rho}
\bmr{0021}{0}{\rho-2\sigma}
\bmr{1011}{1}{6-4H}
\brule
\bmr{0101}{0}{0}
\bmr{1101}{0}{4\mathbf K^2}
\bmr{1102}{-\dfrac{1}{2\rho}}{(L-4)/\rho}
\bmr{1201}{0}{\rho+4\mathbf E(\mathbf K-\mathbf E)}
\bmr{1110}{1}{6}
\brule
\bmr{1111}{-\dfrac y\rho}{\dfrac{\operatorname{Li}_2(1-e^{-2y})-8\operatorname{Li}_2(-e^{-y})
 +8y\log2-2\pi^2/3}{\rho}}
\noalign{\vskip 6pt}
\bmr{1112}{\dfrac{\sigma-y/\rho}{2x}-\dfrac{9}{8\rho}}{\begin{aligned}
 \frac{1}{4\rho^3}\big[&2\rho M_{1111}^{(0)}+(21\sigma-8)\rho+(9L-49)x\\
 &-(17+10x+4\sigma\rho)y+8\sigma\rho H\big]
 \end{aligned}}
\noalign{\vskip 5pt}
\hline
\end{tabular*}
\par\medskip
\begin{minipage}{\linewidth}\raggedright
The higher coefficients entering the finite part of the electric graph
in Eq.~\eqref{eq:electric-finite-ibp} are
\begin{align*}
 M_{0021}^{(1)}&=8+4\sigma(y-1-2H)+2\rho(1+2y-L),\\[3pt]
 M_{1102}^{(1)}&=\frac{48+13\pi^2/12-2(4-L)^2}{2\rho}
 +\frac8x\big[2\mathbf E-(1+\sigma)\mathbf K\big]^2 .
\end{align*}
The reduction coefficient of $M_{0101}$ has a third-order pole.
For this integral we give one additional order,
\[
 M_{0101}=\frac{8\rho}{3}\left\{\varepsilon+
 \left(\frac{46}{3}-2L\right)\varepsilon^2+
 \left[\frac12\left(\frac{46}{3}-2L\right)^2+
 \frac{518}{9}-\frac{13\pi^2}{12}\right]\varepsilon^3\right\}
 +O(\varepsilon^4).
\]
For comparison, the purely static integral has the expansion
\[
 M_{1110}=\frac1\varepsilon+6+
 \left(36-\frac{3\pi^2}4\right)\varepsilon+
 \left(216-\frac{9\pi^2}2-59\zeta(3)\right)\varepsilon^2+O(\varepsilon^3).
\]
For the shared elliptic master $M_{14}=M_{1101}$ the first correction takes
the simple form
\begin{align*}
 \frac{M_{1101}^{(1)}}{k^2}
 &=\frac{4\pi^2}{3}\log\frac{\rho}{\mathfrak q}
       -64\operatorname{ELi}_{0;3}(1;1;\mathfrak q)\\
 &\quad+72\operatorname{ELi}_{0;3}(1;1;\mathfrak q^2)
       -8\operatorname{ELi}_{0;3}(1;1;\mathfrak q^4).
\end{align*}
Since $\mathfrak q=\rho/8+O(\rho^3)$ and
$\operatorname{ELi}_{0;3}(1;1;z)=z+O(z^2)$, the term linear in $\rho$
comes entirely from the first elliptic polylogarithm. This gives the
radiation contribution $-8\rho$ discussed in Sec.~\xref{S10}.
\end{minipage}
\end{table}
\clearpage
\restoregeometry

\newgeometry{left=.37in,right=.37in,top=.37in,bottom=.36in,includehead,headheight=12pt,headsep=7pt}
\begin{table}[!p]
\caption{Coupled basis for (a), (c) and (d). Each digit in the second column removes one denominator
of Eq.~\eqref{eq:cut-lines}. The last column links to the full expansions through $\varepsilon^2$. Identifications with Table~\ref{tab:master-results} hold at every order.}
\label{tab:acd}
\centering
\fontsize{10.25}{12}\selectfont
\setlength{\tabcolsep}{2.8pt}\renewcommand{\arraystretch}{1.15}
\newcommand{\sepblock}{\noalign{\vskip2pt{\color{rulegrey}\hrule height .45pt}\vskip2pt}}
\newcommand{\mmrow}[6]{$#1$&$#2$&$#3$&$#4$&$#5$&\pageref{first#6}\\}
\begin{tabular*}{\linewidth}{@{\extracolsep{\fill}}rccclc@{}}
\hline
\noalign{\vskip3pt}
$i$ & Omit & Numerator & $M_i^{(-1)}$ & $M_i^{(0)}$ & Page\\
\sepblock
\mmrow{1}{234}{1}{0}{2u}{1}
\mmrow{2}{234}{D_2}{0}{-u^2(5u^2-12u+9)/[3(1-u)^2]}{2}
\mmrow{3}{234}{D_3}{0}{u^2}{3}
\mmrow{4}{235}{1}{0}{-2(1-u)^2/(1+u)}{4}
\mmrow{5}{235}{D_2}{0}{-\frac{(1-u)^2}{9(1+u)^5}(5u^5+33u^4+92u^3+132u^2+23u+3)}{5}
\mmrow{6}{235}{D_3}{0}{-\frac{(1-u)^2}{9(1+u)^3}(u+3)(u^2+4u+1)}{6}
\mmrow{7}{235}{D_2^2}{0}{\begin{aligned}-\frac{(1-u)^2}{225(1+u)^9}\big[&63u^{10}+665u^9+3278u^8+10040u^7\\&+21388u^6+33340u^5+41128u^4\\&+3140u^3+1793u^2+335u+30\big]\end{aligned}}{7}
\mmrow{8}{124}{1}{0}{x/2}{8}
\mmrow{9}{346}{1}{0}{M_{0011}^{(0)}}{0011}
\mmrow{10}{346}{D_3}{0}{u^2-1}{10}
\mmrow{11}{346}{D_3^2}{0}{2(u^3-1)/3}{11}
\mmrow{12}{356}{1}{0}{M_{0101}^{(0)}=0}{0101}
\sepblock
\mmrow{13}{35}{1}{0}{4[\operatorname{Li}_2(w)-\operatorname{Li}_2(-w)-y\log w]/\rho}{13}
\mmrow{14}{37}{1}{0}{M_{1101}^{(0)}=\pi^2 k^2}{1101}
\mmrow{15}{37}{D_3}{0}{\frac{\pi^2}{2}[k^2+4q^2(1+u)^2/u]}{15}
\mmrow{16}{37}{D_3^2}{0}{\frac{\pi^2}{12}[5k^2+4kq(1+u)^2/u+4q^2(1+u)^2(2u^2+7u+2)/u^2]}{16}
\mmrow{17}{17}{1}{1}{M_{1011}^{(0)}}{1011}
\mmrow{18}{67}{1}{1}{M_{1110}^{(0)}}{1110}
\sepblock
\mmrow{19}{234}{\frac{k\cdot v}{w\cdot v}}{0}{w(1+u)y/(1-u)^2-2u}{19}
\mmrow{20}{235}{\frac{k\cdot v}{w\cdot v}}{0}{(u-1)(3u^2+1)[1/(1+u)-y/(2w)]/u}{20}
\mmrow{21}{235}{\frac{\ell\cdot u}{w\cdot v}}{0}{[(3u^2-1)y/\rho+(1-u)^2]/u}{21}
\mmrow{22}{346}{\frac{k\cdot v}{w\cdot v}}{0}{(1-u^2)/u-(1-u)^2(1+u)y/(2w^3)}{22}
\mmrow{23}{346}{\frac{\ell\cdot u}{w\cdot v}}{0}{[(u^2+1)y/\rho+u^2-1]/u}{23}
\mmrow{24}{356}{\frac{k\cdot v}{w\cdot v}}{0}{0}{24}
\sepblock
\mmrow{25}{3}{1}{0}{-2y/\rho}{25}
\mmrow{26}{3}{D_3}{0}{M_{13}^{(0)}-8H/x-2y/\rho+4(1-u)\log w}{26}
\mmrow{27}{3}{D_3^2}{0}{\frac94 M_{13}^{(0)}-16H/x-2y/\rho+1+\frac{8u^2-15u+9}{1-u}\log w}{27}
\mmrow{28}{3}{(k\cdot v)^2}{-\rho y/4}{\frac{x}{2}M_{34}^{(0)}+\frac72\rho y-4\sigma(H+2L_+)+8u/(1-u)}{28}
\mmrow{29}{6}{1}{-y/\rho}{M_{1111}^{(0)}}{1111}
\mmrow{30}{6}{D_6^2}{0}{\begin{aligned}&2y/\rho-2H+\frac{2(3u^3-9u^2+10u-3)}{3(1-u)^2}\\&\quad+\frac{\pi^2q(1+u)^2}{2u(1-u)^2}[ku+4q(u^2-u+1)]\end{aligned}}{30}
\mmrow{31}{3}{\frac{k\cdot v}{w\cdot v}}{0}{\begin{aligned}&2(u-1)-\tfrac2\rho[2Hy+4G(-1,1;w)-4G(1,-1;w)\\&\qquad +2\operatorname{Li}_2(w)-2\operatorname{Li}_2(-w)-5y]\end{aligned}}{31}
\mmrow{32}{3}{\frac{\ell\cdot u}{w\cdot v}}{0}{2(1-u^2)H/u-4y(H+\log w)/\rho+4(1-u)\log w}{32}
\mmrow{33}{\text{--}}{1}{0}{-4y/\rho}{33}
\mmrow{34}{\text{--}}{k\cdot\ell}{-\frac{y}{2\rho}}{\begin{aligned}&1-u-\tfrac1\rho[2G(-1,1;w)+2\log^2(1-w)-3\log^2(1+w)\\&\quad+3\operatorname{Li}_2(w)-3\operatorname{Li}_2(-w)+y]\end{aligned}}{34}
\mmrow{35}{\text{--}}{(k\cdot\ell)^2}{-\frac{y}{2\rho}}{\begin{aligned}&2-\tfrac{7y}{2\rho}-3H+\tfrac1\rho[2G(-1,1;w)-4G(1,-1;w)\\&\quad+\operatorname{Li}_2(w)-\operatorname{Li}_2(-w)+\log^2(1+w)]\end{aligned}}{35}
\noalign{\vskip3pt}
\hline
\end{tabular*}
\end{table}
\clearpage
\restoregeometry

\section{At what speed is the change in the deflection largest?}
\label{sec:lab}
\begin{figure}[!ht]
\centering
\includegraphics[height=132.19048pt]{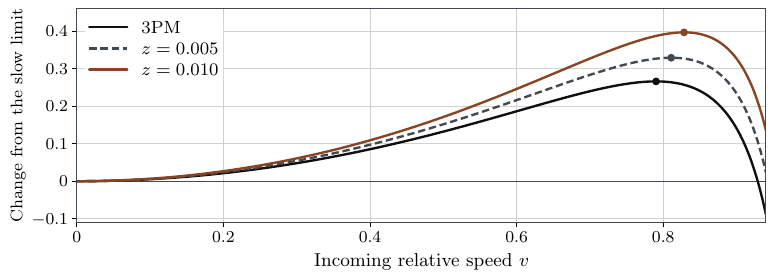}
\caption{The left hand side of Eq.~\eqref{eq:peak-profile} at 3PM and including
the 4PM correction for two values of $z=GM/b$. Dots mark the maxima of the
truncated curves. Equation~\eqref{eq:peak-shift} gives their locations
through first order in $z$. The curves apply to all $0<\nu\leq1/4$.}
\label{fig:peak}
\end{figure}

Consider the conservative deflection $\theta_L$ of $L$ in the initial rest frame of $H$.
We compare the two theories at the same incident relative speed $v=\rho/\sigma$,
impact parameter $b$ and masses. A boost along the incident direction leaves
the transverse momentum unchanged. If $\Theta$ denotes the centre of mass
angle, elastic scattering gives $M_L\rho\sin\theta_L=p_{\rm cm}\sin\Theta$
to linear order in the deflection. More precisely, the outgoing longitudinal
momentum differs from $M_L\rho$ by $O(\Theta^2)$, so
\[
 \theta_L=\frac{M_H}{M\Gamma}\Theta+O(\Theta^3),\qquad
 \Delta\theta_L=\frac{M_H}{M\Gamma}\Delta\Theta_a
 \quad\text{through 4PM}.
\]
The cubic term changes only at 5PM since $\Theta=O(G)$ and
$\Delta\Theta_a$ starts at $O(G^3)$. For a given $M$ and $b$, subtracting
the slow limit after boosting Eq.~\xref{(19)} of the Letter removes the entire
matched dipole term. Through 4PM we obtain
\begin{equation}
 \frac{M[\Delta\theta_L(v)-\Delta\theta_L(0)]}{M_H\nu z^3}
 =P(v)-\frac{16}{3}+6\pi z\,\mathcal F(\rho),\qquad
 P(v)=16\sqrt{1-v^2}\,\frac{\operatorname{arctanh}v-v}{v^3}.
 \label{eq:peak-profile}
\end{equation}
Here $\Delta\theta_L(0)$ denotes a limit. At small speeds $P(v)=16/3+8v^2/15+O(v^4)$,
whereas $P(v)$ tends to zero as $v\to1$. The sign of $P'(v)$ for $0<v<1$
is the sign of $v^3/(3-2v^2)-\operatorname{arctanh}v+v$. The derivative of this
last expression is $v^4(1-2v^2)/[(1-v^2)(3-2v^2)^2]$. Hence there is a
unique interior maximum at $v_0=0.790183317\ldots$. At fourth order its displacement is
\begin{equation}
 v_{\rm peak}=v_0-\frac{6\pi z}{P''(v_0)}
       \left.\frac{\mathrm{d}\mathcal F(\rho(v))}{\mathrm{d} v}\right|_{v_0}+\cdots
       =v_0+4.50200\,z+\cdots .
 \label{eq:peak-shift}
\end{equation}
We differentiate Eq.~\eqref{eq:Fclosed} and use $P''(v_0)=-9.8738643\ldots$ and $\mathrm{d}\mathcal F/\mathrm{d} v|_{v_0}=2.3582605\ldots$.
This is the displacement of the conservative maximum connected
to $v_0$ at weak coupling. Locating the maximum of the truncated
curve in Fig.~\ref{fig:peak} without expanding its position includes
higher powers of $z$. A dissipative deflection would require the
radiation reaction impulse. The expansion at fixed boost need
not be uniform as $v\to1$.

\clearpage

\renewcommand{\bibsection}{\section*{References (shared with the Letter)}}
\renewcommand{\bibfont}{\small\raggedright}
\setlength{\bibsep}{1.65pt}
\makeatletter\immediate\write\@auxout{\string\citation{ReferenceStyle}}\makeatother
\bibliographystyle{apsrev4-2}
\bibliography{References}

\clearpage
\newgeometry{left=.74in,right=.74in,top=.82in,bottom=.77in,headheight=14pt,headsep=14pt,footskip=25pt}
\pagestyle{mastertab}
\linespread{1}\normalsize
\raggedbottom
\setlength{\parindent}{0pt}\setlength{\parskip}{3pt}

\phantomsection\label{masterindex}\hypertarget{index}{}\pdfbookmark[0]{Master index}{idx}
\begin{center}
{\Large\bfseries Master integrals for axion exchange at 4PM}\\[6pt]
\hyperref[tab:master-results]{Table S1} and \hyperref[tab:acd]{Table S2}
\quad $\sigma>1$
\end{center}
The numbers in the index link to the individual expansions. The four-digit subscripts refer
to the electric insertion (b). The recoil (a), mixed photon (c) and axion insertion (d)
share 35 retained integrals. We print a common integral only once. For instance,
$M_{14}=M_{1101}$ at every order. The momenta in the headings follow the cut denominators
of Sec.~\xref{S9}. In the coefficients $w=\rho/(1+\sigma)$. {\color{blue}The combined letters and the
shorthand for the elliptic functions are defined below.}
\begin{gather*}
 M=\frac{M^{(-1)}}{\varepsilon}+M^{(0)}+\varepsilon M^{(1)}
       +\varepsilon^2 M^{(2)}+O(\varepsilon^3),\qquad
 \rho=\sqrt{\sigma^2-1},\qquad x=\rho^2,\\
 m=(1-\sigma)/2,\qquad k=\frac{2}{\pi}\mathbf K(m),\qquad
 q=x\,\frac{dk}{dx}=\frac{\mathbf E(m)-(1-m)\mathbf K(m)}{\pi\sigma}.
\end{gather*}
\noindent\textbf{Index}\par\smallskip
\noindent Electric insertion\quad\hfill \hyperlink{M0011}{\strut$M_{0011}$}\enspace \hyperlink{M0012}{\strut$M_{0012}$}\enspace \hyperlink{M0021}{\strut$M_{0021}$}\enspace \hyperlink{M0101}{\strut$M_{0101}$}\enspace \hyperlink{M1011}{\strut$M_{1011}$}\enspace \hyperlink{M1101}{\strut$M_{1101}$}\enspace \hyperlink{M1102}{\strut$M_{1102}$}\enspace \hyperlink{M1201}{\strut$M_{1201}$}\enspace \hyperlink{M1110}{\strut$M_{1110}$}\enspace \hyperlink{M1111}{\strut$M_{1111}$}\enspace \hyperlink{M1112}{\strut$M_{1112}$}\par\smallskip
\noindent Coupled system\quad\hfill \hyperlink{M1}{\strut$M_{1}$}\enspace \hyperlink{M2}{\strut$M_{2}$}\enspace \hyperlink{M3}{\strut$M_{3}$}\enspace \hyperlink{M4}{\strut$M_{4}$}\enspace \hyperlink{M5}{\strut$M_{5}$}\enspace \hyperlink{M6}{\strut$M_{6}$}\enspace \hyperlink{M7}{\strut$M_{7}$}\enspace \hyperlink{M8}{\strut$M_{8}$}\enspace \hyperlink{M0011}{\strut$M_{9}$}\enspace \hyperlink{M10}{\strut$M_{10}$}\enspace \hyperlink{M11}{\strut$M_{11}$}\enspace \hyperlink{M0101}{\strut$M_{12}$}\par\smallskip
\noindent Coupled system\quad\hfill \hyperlink{M13}{\strut$M_{13}$}\enspace \hyperlink{M1101}{\strut$M_{14}$}\enspace \hyperlink{M15}{\strut$M_{15}$}\enspace \hyperlink{M16}{\strut$M_{16}$}\enspace \hyperlink{M1011}{\strut$M_{17}$}\enspace \hyperlink{M1110}{\strut$M_{18}$}\enspace \hyperlink{M19}{\strut$M_{19}$}\enspace \hyperlink{M20}{\strut$M_{20}$}\enspace \hyperlink{M21}{\strut$M_{21}$}\enspace \hyperlink{M22}{\strut$M_{22}$}\enspace \hyperlink{M23}{\strut$M_{23}$}\enspace \hyperlink{M24}{\strut$M_{24}$}\par\smallskip
\noindent Coupled system\quad\hfill \hyperlink{M25}{\strut$M_{25}$}\enspace \hyperlink{M26}{\strut$M_{26}$}\enspace \hyperlink{M27}{\strut$M_{27}$}\enspace \hyperlink{M28}{\strut$M_{28}$}\enspace \hyperlink{M1111}{\strut$M_{29}$}\enspace \hyperlink{M30}{\strut$M_{30}$}\enspace \hyperlink{M31}{\strut$M_{31}$}\enspace \hyperlink{M32}{\strut$M_{32}$}\enspace \hyperlink{M33}{\strut$M_{33}$}\enspace \hyperlink{M34}{\strut$M_{34}$}\enspace \hyperlink{M35}{\strut$M_{35}$}\par\smallskip

\medskip
\textbf{Reading the coefficients}\par
{\color{blue}%
We use $G$ for multiple polylogarithms in the convention
$G(a,\ldots;w)=\int_0^w ds\,G(\ldots;s)/(s-a)$, with $G(0;w)=\log w$.
We write $G_{ab\cdots}=G(a,b,\ldots;w)$ and $\bar1=-1$. The function $G$ is
linear in each letter. To shorten the expressions we use the combined letters
\[
 r=0-1-\bar1,\qquad y=\bar1-1,\qquad h=1+\bar1,\qquad c=i+(-i).
\]
For example $G_{yh}=G_{\bar11}+G_{\bar1\bar1}-G_{11}-G_{1\bar1}$ and
$G_{y0}=G_{\bar10}-G_{10}$. The letters $r$, $y$ and $h$ are the forms
$d\log(\rho/2)$, $dy$ and $-dH$ in the variables of Sec.~\ref{sec:masters}.
A word with one repeated letter is a power of a logarithm,
\[
 G_{r\cdots r}=\frac{\Lambda^n}{n!},\qquad
 G_{y\cdots y}=\frac{y^n}{n!},\qquad
 G_{h\cdots h}=\frac{(-H)^n}{n!},\qquad
 G_{c\cdots c}=\frac{\log^n(1+w^2)}{n!},
\]
with $n$ letters, where
\[
 \Lambda=\log\frac{\rho}{2}=\log\frac{w}{1-w^2},\qquad
 y=\operatorname{arsinh}\rho=\log\frac{1+w}{1-w},\qquad
 H=-\log(1-w^2).
\]
The letters $\pm i$ enter only through $c$, so every term is real.
In this form the 3085 logarithms and polylogarithms of the original
expansions reduce to 1527. We checked each coefficient against its
original form numerically to 30 digits at two values of $w$.
}

We use the elliptic polylogarithms of
Adams, Bogner, Schweitzer and Weinzierl~\cite{ABSW},
Eqs.~\xref{(28) and (29)}. Only depths one and two enter. In our formulas the
first group of arguments consists entirely of ones. In particular,
\begin{align*}
 \operatorname{ELi}_{a;b}(1;1;z)
 &=\sum_{j,l\ge1}\frac{z^{jl}}{j^a l^b},\\
 \operatorname{ELi}_{a,b;0,c;2h}(1,1;\xi,\eta;z)
 &=\sum_{j,l,r,t\ge1}
 \frac{\xi^l\eta^t z^{jl+rt}}{j^a r^b t^c(jl+rt)^h}.
\end{align*}
The arguments $z$ are powers of $\mathfrak q$ and $\xi,\eta$ are eighth roots of unity.
A negative index puts the corresponding power in the numerator. The last
index $2h$ gives a denominator of power $h$.
The tables give finite combinations of these functions for all physical boosts.
For a shared master the index links both labels to the same expansion.

{\color{blue}%
We abbreviate $\ell_{\mathfrak q}=\log(4\mathfrak q)$,
\[
 \mathrm E_{a;b}(z)=\operatorname{ELi}_{a;b}(1;1;z),\qquad
 \mathrm E_{a,b;c;2h}^{\xi,\eta}(z)=\operatorname{ELi}_{a,b;0,c;2h}(1,1;\xi,\eta;z),
\]
and omit the superscript when $\xi=\eta=1$. The following combinations recur,
\begin{align*}
 \mathcal E_{0;1}&=2\,\mathrm E_{0;1}(\mathfrak q)-3\,\mathrm E_{0;1}(\mathfrak q^2)+\mathrm E_{0;1}(\mathfrak q^4),\\
 \mathcal E_{-2;1}&=2\,\mathrm E_{-2;1}(\mathfrak q)-9\,\mathrm E_{-2;1}(\mathfrak q^2)+4\,\mathrm E_{-2;1}(\mathfrak q^4),\\
 \mathcal E_{-1;2}&=4\,\mathrm E_{-1;2}(\mathfrak q)-9\,\mathrm E_{-1;2}(\mathfrak q^2)+2\,\mathrm E_{-1;2}(\mathfrak q^4),\\
 \mathcal E_{1;2}&=8\,\mathrm E_{1;2}(\mathfrak q)-6\,\mathrm E_{1;2}(\mathfrak q^2)+\mathrm E_{1;2}(\mathfrak q^4),\\
 \mathcal E_{0;3}&=8\,\mathrm E_{0;3}(\mathfrak q)-9\,\mathrm E_{0;3}(\mathfrak q^2)+\mathrm E_{0;3}(\mathfrak q^4),\\
 \mathcal E_{1;4}&=32\,\mathrm E_{1;4}(\mathfrak q)-18\,\mathrm E_{1;4}(\mathfrak q^2)+\mathrm E_{1;4}(\mathfrak q^4),\\
 \mathcal E_{-1,-1;2;2}&=4\,\mathrm E_{-1,-1;2;2}(\mathfrak q^2)-2\,\mathrm E_{-1,-1;2;2}(\mathfrak q^4)+9\,\mathrm E_{-1,-1;2;2}^{-1,1}(\mathfrak q^2)+4\,\mathrm E_{-1,-1;2;2}^{1,-1}(\mathfrak q^2)-8\,\operatorname{Re}\mathrm E_{-1,-1;2;2}^{i,1}(\mathfrak q),\\
 \mathcal E_{-1,-1;2;4}&=4\,\mathrm E_{-1,-1;2;4}(\mathfrak q^2)-\mathrm E_{-1,-1;2;4}(\mathfrak q^4)+9\,\mathrm E_{-1,-1;2;4}^{-1,1}(\mathfrak q^2)+4\,\mathrm E_{-1,-1;2;4}^{1,-1}(\mathfrak q^2)-16\,\operatorname{Re}\mathrm E_{-1,-1;2;4}^{i,1}(\mathfrak q),\\
 \mathcal E_{-1,-2;1;2}&=4\,\mathrm E_{-1,-2;1;2}(\mathfrak q^2)-4\,\mathrm E_{-1,-2;1;2}(\mathfrak q^4)+9\,\mathrm E_{-1,-2;1;2}^{-1,1}(\mathfrak q^2)+4\,\mathrm E_{-1,-2;1;2}^{1,-1}(\mathfrak q^2)-4\,\operatorname{Re}\mathrm E_{-1,-2;1;2}^{i,1}(\mathfrak q),\\
 \mathcal E_{-1,-2;1;4}&=4\,\mathrm E_{-1,-2;1;4}(\mathfrak q^2)-2\,\mathrm E_{-1,-2;1;4}(\mathfrak q^4)+9\,\mathrm E_{-1,-2;1;4}^{-1,1}(\mathfrak q^2)+4\,\mathrm E_{-1,-2;1;4}^{1,-1}(\mathfrak q^2)-8\,\operatorname{Re}\mathrm E_{-1,-2;1;4}^{i,1}(\mathfrak q),\\
 \mathcal E_{-1,-2;1;6}&=4\,\mathrm E_{-1,-2;1;6}(\mathfrak q^2)-\mathrm E_{-1,-2;1;6}(\mathfrak q^4)+9\,\mathrm E_{-1,-2;1;6}^{-1,1}(\mathfrak q^2)+4\,\mathrm E_{-1,-2;1;6}^{1,-1}(\mathfrak q^2)-16\,\operatorname{Re}\mathrm E_{-1,-2;1;6}^{i,1}(\mathfrak q),\\
 \mathcal E_{-1,0;3;2}&=4\,\mathrm E_{-1,0;3;2}(\mathfrak q^2)-\mathrm E_{-1,0;3;2}(\mathfrak q^4)+9\,\mathrm E_{-1,0;3;2}^{-1,1}(\mathfrak q^2)+4\,\mathrm E_{-1,0;3;2}^{1,-1}(\mathfrak q^2)-16\,\operatorname{Re}\mathrm E_{-1,0;3;2}^{i,1}(\mathfrak q),\\
 \mathcal E_{-3,0;1;2}&=4\,\mathrm E_{-3,0;1;2}(\mathfrak q^2)-4\,\mathrm E_{-3,0;1;2}(\mathfrak q^4)+4\,\mathrm E_{-3,0;1;2}^{-1,1}(\mathfrak q^2)+9\,\mathrm E_{-3,0;1;2}^{1,-1}(\mathfrak q^2)-4\,\operatorname{Re}\mathrm E_{-3,0;1;2}^{1,i}(\mathfrak q),\\
 \mathcal E_{-3,0;1;4}&=4\,\mathrm E_{-3,0;1;4}(\mathfrak q^2)-2\,\mathrm E_{-3,0;1;4}(\mathfrak q^4)+4\,\mathrm E_{-3,0;1;4}^{-1,1}(\mathfrak q^2)+9\,\mathrm E_{-3,0;1;4}^{1,-1}(\mathfrak q^2)-8\,\operatorname{Re}\mathrm E_{-3,0;1;4}^{1,i}(\mathfrak q),\\
 \mathcal E_{-3,0;1;6}&=4\,\mathrm E_{-3,0;1;6}(\mathfrak q^2)-\mathrm E_{-3,0;1;6}(\mathfrak q^4)+4\,\mathrm E_{-3,0;1;6}^{-1,1}(\mathfrak q^2)+9\,\mathrm E_{-3,0;1;6}^{1,-1}(\mathfrak q^2)-16\,\operatorname{Re}\mathrm E_{-3,0;1;6}^{1,i}(\mathfrak q),\\
 \mathcal E_{-3,0;3;2}&=64\,\mathrm E_{-3,0;3;2}(\mathfrak q)+40\,\mathrm E_{-3,0;3;2}^{-1,1}(\mathfrak q)+40\,\mathrm E_{-3,0;3;2}^{1,-1}(\mathfrak q)-9\,\mathrm E_{-3,0;3;2}(\mathfrak q^2)-4\,\mathrm E_{-3,0;3;2}(\mathfrak q^4)\\
 &\quad+36\,\mathrm E_{-3,0;3;2}^{-1,1}(\mathfrak q^2)+36\,\mathrm E_{-3,0;3;2}^{1,-1}(\mathfrak q^2)-64\,\operatorname{Re}\mathrm E_{-3,0;3;2}^{1,i}(\mathfrak q)-64\,\operatorname{Re}\mathrm E_{-3,0;3;2}^{i,1}(\mathfrak q).
\end{align*}
A symbol $\mathcal E$ with the same indices as $\mathrm E$ denotes the
combination in this list.}
\clearpage

\newentry{0011}{\text{Electric insertion} \quad M_{9}=M_{0011}}
\coef{0011}{-1}{0}
\coef{0011}{0}{2(w^{2}-1)}
\coef{0011}{1}{\frac{4(w^{2}-1)(5w+1)}{w}\allowbreak{}-{}\frac{2(w^{2}-1)(w^{2}+1)}{w^{2}}\,y\allowbreak{}+{}8(w^{2}-1)\,H}
\coef{0011}{2}{\frac{8(w^{2}-1)(17w+10)}{w}\allowbreak{}-{}\frac{8(w^{2}-1)}{w}\bigl[6\log2 \allowbreak {}+{}\Lambda\bigr]\allowbreak{}+{}\frac{w^{2}-1}{6}\bigl[23\pi^{2} \allowbreak {}+{}480\,H \allowbreak {}+{}96\,H^{2}\bigr]\allowbreak{}-{}\frac{4(w^{2}-1)(5w^{2}-4w+5)}{w^{2}}\,y\allowbreak{}+{}\frac{4(w^{2}-1)(w^{2}+1)}{w^{2}}\bigl[6\log2\,y \allowbreak {}+{}G_{yr} \allowbreak {}-{}y^{2}\bigr]\allowbreak{}-{}\frac{16(w^{2}-1)}{w^{2}}\,G_{ry}\allowbreak{}+{}\frac{8(w^{2}-1)^{2}}{w^{2}}\,G_{hy}}

\newentry{0012}{\text{Electric insertion}}
\coef{0012}{-1}{\frac{w^{2}-1}{4w}}
\coef{0012}{0}{-\frac{w^{2}-1}{2w}\bigl[6\log2 \allowbreak {}+{}\Lambda \allowbreak {}-{}2\,y\bigr]}
\coef{0012}{1}{\frac{w^{2}-1}{48w}\bigl[864\log^{2}2 \allowbreak {}-{}13\pi^{2} \allowbreak {}+{}288\log2\,\Lambda \allowbreak {}+{}24\,\Lambda^{2} \allowbreak {}-{}96\,G_{ry} \allowbreak {}-{}48\,y^{2} \allowbreak {}-{}192\,G_{yh}\bigr]}
\coef{0012}{2}{-\frac{w^{2}-1}{24w}\bigl[1734\zeta(3) \allowbreak {}+{}1728\log^{3}2 \allowbreak {}-{}78\pi^{2}\log2 \allowbreak {}+{}864\log^{2}2\,\Lambda \allowbreak {}-{}13\pi^{2}\,\Lambda \allowbreak {}-{}46\pi^{2}\,y \allowbreak {}+{}144\log2\,\Lambda^{2} \allowbreak {}-{}288\log2\,y^{2} \allowbreak {}+{}8\,\Lambda^{3} \allowbreak {}-{}96\,G_{rry} \allowbreak {}-{}96\,G_{ryy} \allowbreak {}-{}192\,G_{ryh} \allowbreak {}+{}192\,G_{yry} \allowbreak {}-{}96\,G_{yyr} \allowbreak {}+{}32\,y^{3} \allowbreak {}-{}384\,G_{yhh}\bigr]}

\newentry{0021}{\text{Electric insertion}}
\coef{0021}{-1}{0}
\coef{0021}{0}{\frac{2(w^{2}-w+1)}{(w^{2}-1)}}
\coef{0021}{1}{\frac{4(3w^{2}-w-1)}{(w^{2}-1)}\allowbreak{}+{}\frac{4w}{(w^{2}-1)}\bigl[6\log2 \allowbreak {}+{}\Lambda\bigr]\allowbreak{}-{}\frac{4(w+1)}{(w-1)}\,y\allowbreak{}+{}\frac{8(w^{2}+1)}{(w^{2}-1)}\,H}
\coef{0021}{2}{\frac{8(9w^{2}-5w+1)}{(w^{2}-1)}\allowbreak{}+{}\frac{4w}{(w^{2}-1)}\bigl[12\log2 \allowbreak {}-{}36\log^{2}2 \allowbreak {}+{}2\,\Lambda \allowbreak {}-{}12\log2\,\Lambda \allowbreak {}-{}\Lambda^{2} \allowbreak {}+{}8\,G_{yh}\bigr]\allowbreak{}+{}\frac{23w^{2}+13w+23}{6(w^{2}-1)}\,\pi^{2}\allowbreak{}-{}\frac{8(w+1)}{(w-1)}\,y\allowbreak{}+{}\frac{8(w^{2}+1)}{(w^{2}-1)}\bigl[6\log2\,y \allowbreak {}+{}G_{yr} \allowbreak {}+{}2\,H^{2}\bigr]\allowbreak{}+{}\frac{16(3w^{2}-1)}{(w^{2}-1)}\,H\allowbreak{}-{}\frac{8(w^{2}-w+1)}{(w^{2}-1)}\bigl[2\,G_{ry} \allowbreak {}+{}y^{2}\bigr]}

\newentry{0101}{\text{Electric insertion} \quad M_{12}=M_{0101}}
\coef{0101}{-1}{0}
\coef{0101}{0}{0}
\coef{0101}{1}{-\frac{16w}{3(w^{2}-1)}}
\coef{0101}{2}{-\frac{32w}{9(w^{2}-1)}\bigl[23 \allowbreak {}-{}18\log2 \allowbreak {}-{}3\,\Lambda\bigr]}

\newentry{1011}{\text{Electric insertion} \quad M_{17}=M_{1011}}
\coef{1011}{-1}{1}
\coef{1011}{0}{6\allowbreak{}-{}4\,H}
\coef{1011}{1}{36\allowbreak{}+{}\frac{23\pi^{2}}{12}\allowbreak{}-{}24\,H\allowbreak{}-{}32\,G_{rh}\allowbreak{}-{}8\,H^{2}\allowbreak{}-{}8\,G_{0y}}
\coef{1011}{2}{216\allowbreak{}-{}75\zeta(3)\allowbreak{}+{}\frac{23\pi^{2}}{2}\allowbreak{}-{}144\,H\allowbreak{}-{}\frac{23\pi^{2}}{3}\,H\allowbreak{}-{}192\,G_{rh}\allowbreak{}-{}48\,H^{2}\allowbreak{}-{}48\,G_{0y}\allowbreak{}+{}96\log2\,G_{0y}\allowbreak{}+{}128\,G_{r0h}\allowbreak{}+{}64\,G_{r1y}\allowbreak{}-{}32\,G_{hry}\allowbreak{}-{}32\,G_{hyy}\allowbreak{}-{}\frac{32}{3}\,H^{3}\allowbreak{}+{}16\,G_{0yr}}

\newentry{1101}{\text{Electric insertion} \quad M_{14}=M_{1101}}
\coef{1101}{-1}{0}
\coef{1101}{0}{k^{2}\,\pi^{2}}
\coef{1101}{1}{\frac{4k^{2}}{3}\bigl[3\pi^{2}\log2 \allowbreak {}-{}\pi^{2}\,\ell_{\mathfrak q} \allowbreak {}+{}\pi^{2}\,\Lambda \allowbreak {}-{}6\,\mathcal E_{0;3}\bigr]}
\coef{1101}{2}{\frac{k^{2}}{36}\bigl[288\pi^{2}\log^{2}2 \allowbreak {}+{}141\pi^{4} \allowbreak {}-{}192\pi^{2}\log2\,\ell_{\mathfrak q} \allowbreak {}+{}192\pi^{2}\log2\,\Lambda \allowbreak {}-{}32\pi^{2}\,\ell_{\mathfrak q}^{2} \allowbreak {}+{}32\pi^{2}\,\Lambda^{2} \allowbreak {}-{}2304\pi^{2}\,\mathrm E_{-1;2}(\mathfrak q^2) \allowbreak {}+{}10656\pi^{2}\,\mathrm E_{-1;2}(\mathfrak q^4) \allowbreak {}-{}4608\,\mathcal E_{-1,-1;2;4} \allowbreak {}-{}4608\,\mathcal E_{-1,-2;1;6} \allowbreak {}-{}4608\,\mathcal E_{-1,0;3;2} \allowbreak {}+{}6912\,\mathcal E_{-3,0;1;6} \allowbreak {}+{}3456\log2\,\mathcal E_{0;3} \allowbreak {}-{}720\,\mathcal E_{1;4} \allowbreak {}-{}768\pi^{2}\,\ell_{\mathfrak q}\,\mathrm E_{0;1}(\mathfrak q^2) \allowbreak {}+{}768\pi^{2}\,\ell_{\mathfrak q}\,\mathrm E_{0;1}(\mathfrak q^4) \allowbreak {}+{}576\,\ell_{\mathfrak q}\,\mathcal E_{0;3}\bigr]}

\newentry{1102}{\text{Electric insertion}}
\coef{1102}{-1}{\frac{w^{2}-1}{4w}}
\coef{1102}{0}{\frac{w^{2}-1}{2w}\bigl[4 \allowbreak {}-{}6\log2 \allowbreak {}-{}\Lambda\bigr]}
\coef{1102}{1}{-\frac{w^{2}-1}{2w}\bigl[8 \allowbreak {}+{}48\log2 \allowbreak {}-{}36\log^{2}2 \allowbreak {}+{}8\,\Lambda \allowbreak {}-{}12\log2\,\Lambda \allowbreak {}-{}\Lambda^{2}\bigr]\allowbreak{}+{}\frac{1}{48w^{2}}\bigl(384q^{2}w^{4}+768q^{2}w^{2}+384q^{2}-13w^{3}+13w\bigr)\,\pi^{2}}
\coef{1102}{2}{-\frac{w^{2}-1}{12w}\bigl[96 \allowbreak {}+{}867\zeta(3) \allowbreak {}-{}576\log2 \allowbreak {}-{}1728\log^{2}2 \allowbreak {}+{}864\log^{3}2 \allowbreak {}-{}96\,\Lambda \allowbreak {}-{}576\log2\,\Lambda \allowbreak {}+{}432\log^{2}2\,\Lambda \allowbreak {}-{}48\,\Lambda^{2} \allowbreak {}+{}72\log2\,\Lambda^{2} \allowbreak {}+{}4\,\Lambda^{3}\bigr]\allowbreak{}+{}\frac{1}{6kw^{2}}\bigl(8k^{3}w^{2}-128k^{2}qw^{4}-256k^{2}qw^{2}-128k^{2}q-480kq^{2}w^{4}-960kq^{2}w^{2}-480kq^{2}-13kw^{3}+13kw+32qw^{4}-32q\bigr)\,\pi^{2}\allowbreak{}+{}\frac{1}{4w^{2}}\bigl(128q^{2}w^{4}+256q^{2}w^{2}+128q^{2}+13w^{3}-13w\bigr)\,\pi^{2}\log2\allowbreak{}-{}\frac{32q^{2}(w^{2}+1)^{2}}{3w^{2}}\bigl[\pi^{2}\,\ell_{\mathfrak q} \allowbreak {}+{}6\,\mathcal E_{0;3}\bigr]\allowbreak{}+{}\frac{1}{24w^{2}}\bigl(256q^{2}w^{4}+512q^{2}w^{2}+256q^{2}+13w^{3}-13w\bigr)\,\pi^{2}\,\Lambda\allowbreak{}+{}\frac{64q(w^{2}-1)(w^{2}+1)}{kw^{2}}\,\mathcal E_{-1;2}\allowbreak{}-{}\frac{32(w^{2}-1)^{2}}{k^{2}w^{2}}\,\mathcal E_{-2;1}}

\newentry{1201}{\text{Electric insertion}}
\coef{1201}{-1}{0}
\coef{1201}{0}{-\frac{2w}{(w^{2}-1)}\allowbreak{}-{}\frac{(k+2qw^{2}+2q)(kw^{2}+2qw^{2}+2q)}{(w^{2}-1)^{2}}\,\pi^{2}}
\coef{1201}{1}{\frac{4w}{(w^{2}-1)}\bigl[1 \allowbreak {}+{}6\log2 \allowbreak {}+{}\Lambda\bigr]\allowbreak{}+{}\frac{2}{3k(w^{2}-1)^{2}}\bigl(5k^{3}w^{4}-9k^{3}w^{2}+5k^{3}+4k^{2}qw^{4}+8k^{2}qw^{2}+4k^{2}q+12kq^{2}w^{4}+24kq^{2}w^{2}+12kq^{2}-kw^{4}+k-4qw^{4}+4q\bigr)\,\pi^{2}\allowbreak{}-{}\frac{4(k+2qw^{2}+2q)(kw^{2}+2qw^{2}+2q)}{3(w^{2}-1)^{2}}\bigl[3\pi^{2}\log2 \allowbreak {}-{}\pi^{2}\,\ell_{\mathfrak q} \allowbreak {}+{}\pi^{2}\,\Lambda \allowbreak {}-{}6\,\mathcal E_{0;3}\bigr]\allowbreak{}-{}\frac{8(k+4q)(w^{2}+1)}{k(w^{2}-1)}\,\mathcal E_{-1;2}\allowbreak{}+{}\frac{16}{k^{2}}\,\mathcal E_{-2;1}}
\coef{1201}{2}{-\frac{4w}{(w^{2}-1)}\bigl[2 \allowbreak {}+{}12\log2 \allowbreak {}+{}36\log^{2}2 \allowbreak {}+{}2\,\Lambda \allowbreak {}+{}12\log2\,\Lambda \allowbreak {}+{}\Lambda^{2}\bigr]\allowbreak{}+{}\frac{1}{18k^{2}(w^{2}-1)^{2}}\bigl(152k^{4}w^{4}-320k^{4}w^{2}+152k^{4}-96k^{3}qw^{4}-192k^{3}qw^{2}-96k^{3}q-288k^{2}q^{2}w^{4}-576k^{2}q^{2}w^{2}-288k^{2}q^{2}+16k^{2}w^{4}+39k^{2}w^{3}-39k^{2}w-16k^{2}+96kqw^{4}-96kq+152w^{4}-304w^{2}+152\bigr)\,\pi^{2}\allowbreak{}+{}\frac{8}{9k(w^{2}-1)^{2}}\bigl(5k^{3}w^{4}-9k^{3}w^{2}+5k^{3}+4k^{2}qw^{4}+8k^{2}qw^{2}+4k^{2}q+12kq^{2}w^{4}+24kq^{2}w^{2}+12kq^{2}-kw^{4}+k-4qw^{4}+4q\bigr)\bigl[3\pi^{2}\log2 \allowbreak {}-{}\pi^{2}\,\ell_{\mathfrak q} \allowbreak {}+{}\pi^{2}\,\Lambda\bigr]\allowbreak{}-{}\frac{(k+2qw^{2}+2q)(kw^{2}+2qw^{2}+2q)}{36(w^{2}-1)^{2}}\bigl[288\pi^{2}\log^{2}2 \allowbreak {}+{}141\pi^{4} \allowbreak {}-{}192\pi^{2}\log2\,\ell_{\mathfrak q} \allowbreak {}+{}192\pi^{2}\log2\,\Lambda \allowbreak {}-{}32\pi^{2}\,\ell_{\mathfrak q}^{2} \allowbreak {}+{}32\pi^{2}\,\Lambda^{2} \allowbreak {}-{}2304\pi^{2}\,\mathrm E_{-1;2}(\mathfrak q^2) \allowbreak {}+{}10656\pi^{2}\,\mathrm E_{-1;2}(\mathfrak q^4) \allowbreak {}-{}4608\,\mathcal E_{-1,-1;2;4} \allowbreak {}-{}4608\,\mathcal E_{-1,-2;1;6} \allowbreak {}-{}4608\,\mathcal E_{-1,0;3;2} \allowbreak {}+{}6912\,\mathcal E_{-3,0;1;6} \allowbreak {}+{}3456\log2\,\mathcal E_{0;3} \allowbreak {}-{}720\,\mathcal E_{1;4} \allowbreak {}-{}768\pi^{2}\,\ell_{\mathfrak q}\,\mathrm E_{0;1}(\mathfrak q^2) \allowbreak {}+{}768\pi^{2}\,\ell_{\mathfrak q}\,\mathrm E_{0;1}(\mathfrak q^4) \allowbreak {}+{}576\,\ell_{\mathfrak q}\,\mathcal E_{0;3}\bigr]\allowbreak{}-{}\frac{16(k+4q)(w^{2}+1)}{k(w^{2}-1)}\bigl[4\pi^{2}\,\mathrm E_{-2;1}(\mathfrak q^2) \allowbreak {}-{}37\pi^{2}\,\mathrm E_{-2;1}(\mathfrak q^4) \allowbreak {}+{}8\,\mathcal E_{-1,-1;2;2} \allowbreak {}+{}8\,\mathcal E_{-1,-2;1;4} \allowbreak {}-{}6\log2\,\mathcal E_{-1;2} \allowbreak {}-{}12\,\mathcal E_{-3,0;1;4} \allowbreak {}-{}\ell_{\mathfrak q}\,\mathcal E_{-1;2}\bigr]\allowbreak{}+{}\frac{32}{k^{2}}\bigl[8\,\mathcal E_{-1,-2;1;2} \allowbreak {}-{}\mathcal E_{-2;1} \allowbreak {}-{}6\log2\,\mathcal E_{-2;1} \allowbreak {}-{}12\,\mathcal E_{-3,0;1;2} \allowbreak {}-{}\ell_{\mathfrak q}\,\mathcal E_{-2;1}\bigr]\allowbreak{}+{}\frac{16\bigl(2k^{2}w^{2}+2k^{2}+12kqw^{2}+12kq+5w^{2}-5\bigr)}{3k^{2}(w^{2}-1)}\,\mathcal E_{-1;2}\allowbreak{}-{}\frac{16}{3k(w^{2}-1)^{2}}\bigl(5k^{3}w^{4}-9k^{3}w^{2}+5k^{3}+4k^{2}qw^{4}+8k^{2}qw^{2}+4k^{2}q+12kq^{2}w^{4}+24kq^{2}w^{2}+12kq^{2}+5kw^{4}-5k+20qw^{4}-20q\bigr)\,\mathcal E_{0;3}}

\newentry{1110}{\text{Electric insertion} \quad M_{18}=M_{1110}}
\coef{1110}{-1}{1}
\coef{1110}{0}{6}
\coef{1110}{1}{36\allowbreak{}-{}\frac{3\pi^{2}}{4}}
\coef{1110}{2}{216\allowbreak{}-{}59\zeta(3)\allowbreak{}-{}\frac{9\pi^{2}}{2}}

\newentry{1111}{\text{Electric insertion} \quad M_{29}=M_{1111}}
\coef{1111}{-1}{\frac{w^{2}-1}{2w}\,y}
\coef{1111}{0}{-\frac{w^{2}-1}{2w}\bigl[2\,G_{ry} \allowbreak {}+{}y^{2} \allowbreak {}+{}4\,G_{yh}\bigr]}
\coef{1111}{1}{-\frac{w^{2}-1}{24w}\bigl[17\pi^{2}\,y \allowbreak {}-{}144\log2\,y^{2} \allowbreak {}-{}48\,G_{rry} \allowbreak {}-{}48\,G_{ryy} \allowbreak {}-{}96\,G_{ryh} \allowbreak {}+{}96\,G_{yry} \allowbreak {}+{}480\,G_{yrh} \allowbreak {}-{}48\,G_{yyr} \allowbreak {}+{}16\,y^{3} \allowbreak {}+{}288\,G_{yhh} \allowbreak {}+{}96\pi^{2}\,\mathcal E_{-2;1}\bigr]}
\coef{1111}{2}{-\frac{w^{2}-1}{24w}\bigl[1092\zeta(3)\,y \allowbreak {}+{}288\pi^{2}\log2\,y \allowbreak {}-{}34\pi^{2}\,G_{ry} \allowbreak {}+{}144\pi^{2}\,G_{yr} \allowbreak {}+{}864\log^{2}2\,y^{2} \allowbreak {}-{}13\pi^{2}\,y^{2} \allowbreak {}+{}156\pi^{2}\,G_{yh} \allowbreak {}+{}576\log2\,G_{ryy} \allowbreak {}-{}1152\log2\,G_{yry} \allowbreak {}+{}576\log2\,G_{yyr} \allowbreak {}+{}96\,G_{rrry} \allowbreak {}+{}96\,G_{rryy} \allowbreak {}+{}192\,G_{rryh} \allowbreak {}-{}192\,G_{ryry} \allowbreak {}-{}960\,G_{ryrh} \allowbreak {}+{}96\,G_{ryyr} \allowbreak {}-{}192\,G_{ryyy} \allowbreak {}-{}576\,G_{ryhh} \allowbreak {}-{}192\,G_{yrry} \allowbreak {}-{}1344\,G_{yrrh} \allowbreak {}-{}192\,G_{yryr} \allowbreak {}+{}384\,G_{yryy} \allowbreak {}-{}576\,G_{yrhy} \allowbreak {}-{}960\,G_{yrhh} \allowbreak {}+{}96\,G_{yyrr} \allowbreak {}-{}192\,G_{yyry} \allowbreak {}-{}8\,y^{4} \allowbreak {}-{}384\,G_{yyyh} \allowbreak {}-{}2304\,G_{yhrh} \allowbreak {}-{}1152\,G_{yhhh} \allowbreak {}-{}576\,G_{yh0y} \allowbreak {}-{}9984\pi^{2}\,\mathrm E_{-1,-2;1;2}^{-1,1}(\mathfrak q^2) \allowbreak {}-{}58368\pi^{2}\,\mathrm E_{-1,-2;1;2}^{1,-1}(\mathfrak q) \allowbreak {}+{}110592\pi^{2}\,\mathrm E_{-1,-2;1;2}^{1,-1}(\mathfrak q^2) \allowbreak {}-{}58368\pi^{2}\,\mathrm E_{-1,-2;1;2}(\mathfrak q) \allowbreak {}+{}89088\pi^{2}\,\mathrm E_{-1,-2;1;2}(\mathfrak q^2) \allowbreak {}-{}30720\pi^{2}\,\mathrm E_{-1,-2;1;2}(\mathfrak q^4) \allowbreak {}-{}159744\pi^{2}\,\operatorname{Re}\mathrm E_{-1,-2;1;2}^{1,i}(\mathfrak q) \allowbreak {}+{}9216\pi^{2}\,\operatorname{Re}\mathrm E_{-1,-2;1;2}^{i,1}(\mathfrak q) \allowbreak {}-{}96\pi^{2}\,\mathcal E_{-1;2} \allowbreak {}+{}384\pi^{2}\log2\,\mathcal E_{-2;1} \allowbreak {}+{}1536\pi^{2}\,\mathcal E_{-3,0;1;2} \allowbreak {}+{}768\,\mathcal E_{-3,0;3;2} \allowbreak {}+{}144\pi^{2}\,\mathcal E_{1;2} \allowbreak {}-{}576\pi^{2}\,\ell_{\mathfrak q}\,\mathcal E_{0;1}\bigr]}

\newentry{1112}{\text{Electric insertion}}
\coef{1112}{-1}{-\frac{(w^{2}-1)(2w^{2}-9w+2)}{16w^{2}}\allowbreak{}+{}\frac{(w^{2}-1)^{3}}{16w^{3}}\,y}
\coef{1112}{0}{-\frac{(w^{2}-1)(29w^{2}-98w+13)}{16w^{2}}\allowbreak{}-{}\frac{9(w^{2}-1)}{8w}\bigl[6\log2 \allowbreak {}+{}\Lambda\bigr]\allowbreak{}+{}\frac{(w^{2}-1)\bigl(17w^{4}+8w^{3}+6w^{2}+8w+17\bigr)}{32w^{3}}\,y\allowbreak{}-{}\frac{(w^{2}-1)(w^{2}+1)}{2w^{2}}\,H\allowbreak{}-{}\frac{(w^{2}-1)^{3}}{16w^{3}}\bigl[2\,G_{ry} \allowbreak {}+{}y^{2} \allowbreak {}+{}4\,G_{yh}\bigr]}
\coef{1112}{1}{-\frac{(w^{2}-1)(w-1)(23w+1)}{16w^{2}}\allowbreak{}-{}\frac{w^{2}-1}{8w}\bigl[588\log2 \allowbreak {}-{}324\log^{2}2 \allowbreak {}+{}98\,\Lambda \allowbreak {}-{}108\log2\,\Lambda \allowbreak {}-{}9\,\Lambda^{2}\bigr]\allowbreak{}-{}\frac{1}{192w^{2}}\bigl(48k^{2}w^{4}+48k^{2}-192kqw^{4}-384kqw^{2}-192kq-2688q^{2}w^{4}-5376q^{2}w^{2}-2688q^{2}-34w^{4}+117w^{3}-117w+34\bigr)\,\pi^{2}\allowbreak{}+{}\frac{(w^{2}-1)\bigl(25w^{4}+84w^{3}+350w^{2}+84w+25\bigr)}{32w^{3}}\,y\allowbreak{}-{}\frac{(w^{2}-1)(w^{2}+1)}{2w^{2}}\bigl[6\log2\,y \allowbreak {}-{}10\,G_{rh} \allowbreak {}+{}G_{yr} \allowbreak {}-{}3\,H^{2}\bigr]\allowbreak{}-{}\frac{(w^{2}-1)^{3}}{192w^{3}}\bigl[17\pi^{2}\,y \allowbreak {}-{}144\log2\,y^{2} \allowbreak {}-{}48\,G_{rry} \allowbreak {}-{}48\,G_{ryy} \allowbreak {}-{}96\,G_{ryh} \allowbreak {}+{}96\,G_{yry} \allowbreak {}+{}480\,G_{yrh} \allowbreak {}-{}48\,G_{yyr} \allowbreak {}+{}16\,y^{3} \allowbreak {}+{}288\,G_{yhh} \allowbreak {}+{}96\pi^{2}\,\mathcal E_{-2;1}\bigr]\allowbreak{}-{}\frac{(w^{2}-1)(w^{2}+41)}{4w^{2}}\,H\allowbreak{}-{}\frac{(w^{2}-1)\bigl(17w^{4}-16w^{3}+6w^{2}-16w+17\bigr)}{32w^{3}}\bigl[2\,G_{ry} \allowbreak {}+{}y^{2}\bigr]\allowbreak{}-{}\frac{(w^{2}-1)(17w^{4}+6w^{2}+17)}{8w^{3}}\,G_{yh}}
\coef{1112}{2}{\frac{(w^{2}-1)(191w^{2}-694w-9)}{16w^{2}}\allowbreak{}+{}\frac{(w^{2}-1)(182w^{2}-2601w+182)}{16w^{2}}\,\zeta(3)\allowbreak{}-{}\frac{w^{2}-1}{4w}\bigl[66\log2 \allowbreak {}-{}1764\log^{2}2 \allowbreak {}+{}648\log^{3}2 \allowbreak {}+{}11\,\Lambda \allowbreak {}-{}588\log2\,\Lambda \allowbreak {}+{}324\log^{2}2\,\Lambda \allowbreak {}-{}49\,\Lambda^{2} \allowbreak {}+{}54\log2\,\Lambda^{2} \allowbreak {}+{}3\,\Lambda^{3}\bigr]\allowbreak{}-{}\frac{1}{192kw^{2}}\bigl(560k^{3}w^{4}-384k^{3}w^{2}+560k^{3}+6592k^{2}qw^{4}+13184k^{2}qw^{2}+6592k^{2}q+20352kq^{2}w^{4}+40704kq^{2}w^{2}+20352kq^{2}+75kw^{4}+1274kw^{3}-112kw^{2}-1274kw+37k-1792qw^{4}+1792q\bigr)\,\pi^{2}\allowbreak{}-{}\frac{1}{16w^{2}}\bigl(16k^{2}w^{4}+16k^{2}-64kqw^{4}-128kqw^{2}-64kq-896q^{2}w^{4}-1792q^{2}w^{2}-896q^{2}-48w^{4}-117w^{3}+117w+48\bigr)\,\pi^{2}\log2\allowbreak{}+{}\frac{1}{6w^{2}}\bigl(2k^{2}w^{4}+2k^{2}-8kqw^{4}-16kqw^{2}-8kq-112q^{2}w^{4}-224q^{2}w^{2}-112q^{2}-9w^{4}+9\bigr)\,\pi^{2}\,\ell_{\mathfrak q}\allowbreak{}-{}\frac{1}{96w^{2}}\bigl(32k^{2}w^{4}+32k^{2}-128kqw^{4}-256kqw^{2}-128kq-1792q^{2}w^{4}-3584q^{2}w^{2}-1792q^{2}-144w^{4}-117w^{3}+117w+144\bigr)\,\pi^{2}\,\Lambda\allowbreak{}+{}\frac{(w^{2}-1)\bigl(7w^{4}+44w^{3}+162w^{2}+44w+7\bigr)}{32w^{3}}\,y\allowbreak{}-{}\frac{(w^{2}-1)^{3}}{192w^{3}}\bigl[1092\zeta(3)\,y \allowbreak {}+{}288\pi^{2}\log2\,y \allowbreak {}-{}34\pi^{2}\,G_{ry} \allowbreak {}+{}144\pi^{2}\,G_{yr} \allowbreak {}+{}864\log^{2}2\,y^{2} \allowbreak {}-{}13\pi^{2}\,y^{2} \allowbreak {}+{}156\pi^{2}\,G_{yh} \allowbreak {}+{}576\log2\,G_{ryy} \allowbreak {}-{}1152\log2\,G_{yry} \allowbreak {}+{}576\log2\,G_{yyr} \allowbreak {}+{}2688\,G_{yhh} \allowbreak {}+{}96\,G_{rrry} \allowbreak {}+{}96\,G_{rryy} \allowbreak {}+{}192\,G_{rryh} \allowbreak {}-{}192\,G_{ryry} \allowbreak {}-{}960\,G_{ryrh} \allowbreak {}+{}96\,G_{ryyr} \allowbreak {}-{}192\,G_{ryyy} \allowbreak {}-{}576\,G_{ryhh} \allowbreak {}-{}192\,G_{yrry} \allowbreak {}-{}1344\,G_{yrrh} \allowbreak {}-{}192\,G_{yryr} \allowbreak {}+{}384\,G_{yryy} \allowbreak {}-{}576\,G_{yrhy} \allowbreak {}-{}960\,G_{yrhh} \allowbreak {}+{}96\,G_{yyrr} \allowbreak {}-{}192\,G_{yyry} \allowbreak {}-{}8\,y^{4} \allowbreak {}-{}384\,G_{yyyh} \allowbreak {}-{}2304\,G_{yhrh} \allowbreak {}-{}1152\,G_{yhhh} \allowbreak {}-{}576\,G_{yh0y} \allowbreak {}-{}9984\pi^{2}\,\mathrm E_{-1,-2;1;2}^{-1,1}(\mathfrak q^2) \allowbreak {}-{}58368\pi^{2}\,\mathrm E_{-1,-2;1;2}^{1,-1}(\mathfrak q) \allowbreak {}+{}110592\pi^{2}\,\mathrm E_{-1,-2;1;2}^{1,-1}(\mathfrak q^2) \allowbreak {}-{}58368\pi^{2}\,\mathrm E_{-1,-2;1;2}(\mathfrak q) \allowbreak {}+{}89088\pi^{2}\,\mathrm E_{-1,-2;1;2}(\mathfrak q^2) \allowbreak {}-{}30720\pi^{2}\,\mathrm E_{-1,-2;1;2}(\mathfrak q^4) \allowbreak {}-{}159744\pi^{2}\,\operatorname{Re}\mathrm E_{-1,-2;1;2}^{1,i}(\mathfrak q) \allowbreak {}+{}9216\pi^{2}\,\operatorname{Re}\mathrm E_{-1,-2;1;2}^{i,1}(\mathfrak q) \allowbreak {}-{}96\pi^{2}\,\mathcal E_{-1;2} \allowbreak {}+{}384\pi^{2}\log2\,\mathcal E_{-2;1} \allowbreak {}+{}1536\pi^{2}\,\mathcal E_{-3,0;1;2} \allowbreak {}+{}768\,\mathcal E_{-3,0;3;2} \allowbreak {}+{}144\pi^{2}\,\mathcal E_{1;2} \allowbreak {}-{}576\pi^{2}\,\ell_{\mathfrak q}\,\mathcal E_{0;1}\bigr]\allowbreak{}-{}\frac{(w^{2}-1)(w^{2}+1)}{8w^{2}}\bigl[252\log2\,y \allowbreak {}-{}144\log^{2}2\,y \allowbreak {}+{}13\pi^{2}\,H \allowbreak {}+{}96\log2\,G_{ry} \allowbreak {}+{}42\,G_{yr} \allowbreak {}-{}48\log2\,G_{yr} \allowbreak {}+{}112\,G_{rrh} \allowbreak {}+{}16\,G_{ryr} \allowbreak {}+{}48\,G_{rhy} \allowbreak {}+{}80\,G_{rhh} \allowbreak {}-{}8\,G_{yrr} \allowbreak {}+{}32\,G_{yyh} \allowbreak {}+{}192\,G_{hrh} \allowbreak {}-{}16\,H^{3} \allowbreak {}+{}48\,G_{h0y}\bigr]\allowbreak{}-{}\frac{(w^{2}-1)\bigl(329w^{4}+104w^{3}-938w^{2}+104w+329\bigr)}{384w^{3}}\,\pi^{2}\,y\allowbreak{}+{}\frac{(w^{2}-1)(13w^{2}-35)}{4w^{2}}\,H\allowbreak{}-{}\frac{(w^{2}-1)\bigl(25w^{4}-328w^{3}+350w^{2}-8w+25\bigr)}{16w^{3}}\,G_{ry}\allowbreak{}+{}\frac{(w^{2}-1)(49w^{2}+1)}{w^{2}}\,G_{rh}\allowbreak{}-{}\frac{(w^{2}-1)\bigl(25w^{4}-168w^{3}+350w^{2}-168w+25\bigr)}{32w^{3}}\,y^{2}\allowbreak{}+{}\frac{(w^{2}-1)(17w^{4}+6w^{2}+17)}{8w^{3}}\bigl[3\log2\,y^{2} \allowbreak {}+{}2\,G_{ryh} \allowbreak {}+{}G_{yyr}\bigr]\allowbreak{}-{}\frac{25(w^{2}-1)(w^{4}+14w^{2}+1)}{8w^{3}}\,G_{yh}\allowbreak{}+{}\frac{10(w^{2}-1)^{2}}{w^{2}}\,G_{hy}\allowbreak{}+{}\frac{4(w^{2}-1)(3w^{2}-2)}{w^{2}}\,H^{2}\allowbreak{}+{}\frac{(w^{2}-1)\bigl(17w^{4}-16w^{3}+6w^{2}-16w+17\bigr)}{8w^{3}}\,G_{rry}\allowbreak{}+{}\frac{(w^{2}-1)\bigl(17w^{4}+32w^{3}+6w^{2}+32w+17\bigr)}{8w^{3}}\,G_{ryy}\allowbreak{}-{}\frac{(w^{2}-1)\bigl(17w^{4}+8w^{3}+6w^{2}+8w+17\bigr)}{24w^{3}}\bigl[6\,G_{yry} \allowbreak {}+{}y^{3}\bigr]\allowbreak{}-{}\frac{(w^{2}-1)(9w^{4}-10w^{2}+9)}{2w^{3}}\bigl[5\,G_{yrh} \allowbreak {}+{}2\pi^{2}\,\mathrm E_{-2;1}(\mathfrak q)\bigr]\allowbreak{}+{}\frac{(w^{2}-1)\bigl(81w^{4}+56w^{3}-90w^{2}+56w+81\bigr)}{2w^{3}}\,\pi^{2}\,\mathrm E_{-2;1}(\mathfrak q^2)\allowbreak{}-{}\frac{2(w^{2}-1)\bigl(9w^{4}+52w^{3}-10w^{2}+52w+9\bigr)}{w^{3}}\,\pi^{2}\,\mathrm E_{-2;1}(\mathfrak q^4)\allowbreak{}+{}\frac{4(w^{2}-1)(k+28q)(w^{2}+1)}{kw^{2}}\,\mathcal E_{-1;2}\allowbreak{}-{}\frac{56(w^{2}-1)^{2}}{k^{2}w^{2}}\,\mathcal E_{-2;1}\allowbreak{}+{}\frac{2}{w^{2}}\bigl(k^{2}w^{4}+k^{2}-4kqw^{4}-8kqw^{2}-4kq-56q^{2}w^{4}-112q^{2}w^{2}-56q^{2}\bigr)\,\mathcal E_{0;3}}

\newentry{1}{\text{Omit }D_2,D_3,D_4\qquad\text{Numerator }1}
\coef{1}{-1}{0}
\coef{1}{0}{2w^{2}}
\coef{1}{1}{\frac{4(2w-1)(w^{2}+w+1)}{w}\allowbreak{}-{}8w^{2}\,\Lambda\allowbreak{}-{}\frac{2(w^{2}-1)(w^{2}+1)}{w^{2}}\,y\allowbreak{}+{}\frac{4(3w^{4}-1)}{w^{2}}\,H}
\coef{1}{2}{\frac{56(w^{2}+w-1)}{w}\allowbreak{}-{}\frac{48(w^{2}-1)}{w}\,\log2\allowbreak{}+{}\frac{w^{2}}{2}\bigl[13\pi^{2} \allowbreak {}+{}32\,\Lambda^{2} \allowbreak {}+{}64\,H^{2}\bigr]\allowbreak{}-{}\frac{8\bigl(4w^{3}+w^{2}+2w-1\bigr)}{w}\,\Lambda\allowbreak{}-{}\frac{8(w^{2}-1)(w-1)^{2}}{w^{2}}\,y\allowbreak{}+{}\frac{4(w^{2}-1)(w^{2}+1)}{w^{2}}\bigl[6\log2\,y \allowbreak {}+{}G_{yr} \allowbreak {}-{}y^{2}\bigr]\allowbreak{}+{}\frac{16(3w^{4}+w^{2}-1)}{w^{2}}\,H\allowbreak{}+{}\frac{16}{w^{2}}\,G_{ry}\allowbreak{}+{}\frac{8(w^{4}+1)}{w^{2}}\bigl[4\,G_{rh} \allowbreak {}+{}G_{hy}\bigr]\allowbreak{}+{}\frac{16(3w^{4}-1)}{w^{2}}\,G_{hr}}

\newentry{2}{\text{Omit }D_2,D_3,D_4\qquad\text{Numerator }D_2}
\coef{2}{-1}{0}
\coef{2}{0}{-\frac{w^{4}(5w^{4}-12w^{2}+9)}{3(w^{2}-1)^{2}}}
\coef{2}{1}{-\frac{1}{9w^{3}(w^{2}-1)^{2}}\bigl(25w^{11}+30w^{10}-78w^{9}-62w^{8}+96w^{7}+36w^{6}+28w^{5}-36w^{4}-57w^{3}+62w^{2}+30w-30\bigr)\allowbreak{}+{}\frac{4w^{4}(5w^{4}-12w^{2}+9)}{3(w^{2}-1)^{2}}\,\Lambda\allowbreak{}+{}\frac{(w^{2}-1)(w^{2}+1)(5w^{4}-2w^{2}+5)}{3w^{4}}\,y\allowbreak{}-{}\frac{2\bigl(15w^{12}-36w^{10}+27w^{8}-9w^{4}+12w^{2}-5\bigr)}{3w^{4}(w^{2}-1)^{2}}\,H}
\coef{2}{2}{\frac{2}{27w^{3}(w^{2}-1)^{2}}\bigl(275w^{11}-525w^{10}-489w^{9}+1149w^{8}-12w^{7}-786w^{6}-678w^{5}+786w^{4}+1089w^{3}-1149w^{2}-525w+525\bigr)\allowbreak{}+{}\frac{8(w^{2}-1)(15w^{4}+14w^{2}+15)}{3w^{3}}\,\log2\allowbreak{}-{}\frac{w^{4}(5w^{4}-12w^{2}+9)}{12(w^{2}-1)^{2}}\bigl[13\pi^{2} \allowbreak {}+{}32\,\Lambda^{2} \allowbreak {}+{}64\,H^{2}\bigr]\allowbreak{}+{}\frac{4}{9w^{3}(w^{2}-1)^{2}}\bigl(25w^{11}+15w^{10}-78w^{9}-31w^{8}+96w^{7}+18w^{6}+28w^{5}-18w^{4}-57w^{3}+31w^{2}+30w-15\bigr)\,\Lambda\allowbreak{}+{}\frac{1}{9w^{4}(w^{2}-1)}\bigl(25w^{10}-120w^{9}-83w^{8}+128w^{7}+70w^{6}-16w^{5}+70w^{4}+128w^{3}-83w^{2}-120w+25\bigr)\,y\allowbreak{}-{}\frac{2(w^{2}-1)(w^{2}+1)(5w^{4}-2w^{2}+5)}{3w^{4}}\bigl[6\log2\,y \allowbreak {}+{}G_{yr} \allowbreak {}-{}y^{2}\bigr]\allowbreak{}-{}\frac{2}{9w^{4}(w^{2}-1)^{2}}\bigl(75w^{12}-264w^{10}+345w^{8}+56w^{6}-267w^{4}+168w^{2}-25\bigr)\,H\allowbreak{}-{}\frac{8(9w^{4}-12w^{2}+5)}{3w^{4}(w^{2}-1)^{2}}\,G_{ry}\allowbreak{}-{}\frac{4\bigl(5w^{12}-12w^{10}+9w^{8}+9w^{4}-12w^{2}+5\bigr)}{3w^{4}(w^{2}-1)^{2}}\bigl[4\,G_{rh} \allowbreak {}+{}G_{hy}\bigr]\allowbreak{}-{}\frac{8\bigl(15w^{12}-36w^{10}+27w^{8}-9w^{4}+12w^{2}-5\bigr)}{3w^{4}(w^{2}-1)^{2}}\,G_{hr}}

\newentry{3}{\text{Omit }D_2,D_3,D_4\qquad\text{Numerator }D_3}
\coef{3}{-1}{0}
\coef{3}{0}{w^{4}}
\coef{3}{1}{\frac{1}{3w^{3}}\bigl(7w^{7}+6w^{6}+2w^{5}+2w^{4}+3w^{3}-2w^{2}+6w-6\bigr)\allowbreak{}-{}4w^{4}\,\Lambda\allowbreak{}-{}\frac{(w^{2}-1)(w^{2}+1)(w^{4}+1)}{w^{4}}\,y\allowbreak{}+{}\frac{2(3w^{8}-1)}{w^{4}}\,H}
\coef{3}{2}{-\frac{2}{9w^{3}}\bigl(44w^{7}-111w^{6}-5w^{5}-41w^{4}-54w^{3}+41w^{2}-111w+111\bigr)\allowbreak{}-{}\frac{8(w^{2}-1)(3w^{4}+4w^{2}+3)}{w^{3}}\,\log2\allowbreak{}+{}\frac{w^{4}}{4}\bigl[13\pi^{2} \allowbreak {}+{}32\,\Lambda^{2} \allowbreak {}+{}64\,H^{2}\bigr]\allowbreak{}-{}\frac{4}{3w^{3}}\bigl(7w^{7}+3w^{6}+2w^{5}+w^{4}+3w^{3}-w^{2}+6w-3\bigr)\,\Lambda\allowbreak{}-{}\frac{(w^{2}-1)\bigl(7w^{6}-24w^{5}+3w^{4}-32w^{3}+3w^{2}-24w+7\bigr)}{3w^{4}}\,y\allowbreak{}+{}\frac{2(w^{2}-1)(w^{2}+1)(w^{4}+1)}{w^{4}}\bigl[6\log2\,y \allowbreak {}+{}G_{yr} \allowbreak {}-{}y^{2}\bigr]\allowbreak{}+{}\frac{2\bigl(21w^{8}+6w^{4}+16w^{2}-7\bigr)}{3w^{4}}\,H\allowbreak{}+{}\frac{8}{w^{4}}\,G_{ry}\allowbreak{}+{}\frac{4(w^{8}+1)}{w^{4}}\bigl[4\,G_{rh} \allowbreak {}+{}G_{hy}\bigr]\allowbreak{}+{}\frac{8(3w^{8}-1)}{w^{4}}\,G_{hr}}

\newentry{4}{\text{Omit }D_2,D_3,D_5\qquad\text{Numerator }1}
\coef{4}{-1}{0}
\coef{4}{0}{-\frac{2(w^{2}-1)^{2}}{w^{2}+1}}
\coef{4}{1}{-\frac{4(w^{2}-1)(w-1)(6w^{2}+7w-1)}{w(w^{2}+1)}\allowbreak{}+{}\frac{8w^{2}(w^{2}-1)}{w^{2}+1}\,\Lambda\allowbreak{}+{}\frac{2(w^{2}-1)^{3}}{w^{2}(w^{2}+1)}\bigl[y \allowbreak {}-{}4\,\log(1+w^2)\bigr]\allowbreak{}-{}\frac{4(w^{2}-1)(5w^{4}-4w^{2}+1)}{w^{2}(w^{2}+1)}\,H}
\coef{4}{2}{-\frac{8(w^{2}-1)(w-1)(26w^{2}+37w-11)}{w(w^{2}+1)}\allowbreak{}+{}\frac{48(w^{2}-1)}{w}\,\log2\allowbreak{}-{}\frac{(w^{2}-1)(39w^{2}-23)}{6(w^{2}+1)}\,\pi^{2}\allowbreak{}+{}\frac{8(w^{2}-1)\bigl(12w^{3}+w^{2}-2w+1\bigr)}{w(w^{2}+1)}\,\Lambda\allowbreak{}+{}\frac{8(w^{2}-1)\bigl(3w^{4}-4w^{3}-8w^{2}-4w+3\bigr)}{w^{2}(w^{2}+1)}\,y\allowbreak{}-{}\frac{4(w^{2}-1)^{3}}{w^{2}(w^{2}+1)}\bigl[6\log2\,y \allowbreak {}+{}G_{yr} \allowbreak {}-{}2\,y^{2} \allowbreak {}-{}4\,G_{cr} \allowbreak {}-{}4\,G_{cy} \allowbreak {}-{}20\,G_{ch} \allowbreak {}+{}8\,\log^{2}(1+w^2)\bigr]\allowbreak{}-{}\frac{16(w^{2}-1)(15w^{4}-17w^{2}+3)}{w^{2}(w^{2}+1)}\,H\allowbreak{}-{}\frac{32(w^{2}-1)(3w^{4}-8w^{2}+3)}{w^{2}(w^{2}+1)}\,\log(1+w^2)\allowbreak{}-{}\frac{16w^{2}(w^{2}-1)}{w^{2}+1}\,\Lambda^{2}\allowbreak{}-{}\frac{16(w^{2}-1)^{2}}{w^{2}}\bigl[G_{ry} \allowbreak {}-{}4\,G_{rc}\bigr]\allowbreak{}-{}\frac{32(w^{2}-1)(3w^{4}-1)}{w^{2}(w^{2}+1)}\,G_{rh}\allowbreak{}-{}\frac{32(w^{2}-1)(2w^{2}-1)}{w^{2}+1}\,G_{hr}\allowbreak{}-{}\frac{32(w^{2}-1)^{2}}{w^{2}+1}\bigl[G_{hy} \allowbreak {}-{}4\,G_{hc}\bigr]\allowbreak{}-{}\frac{8(w^{2}-1)(13w^{4}-10w^{2}+1)}{w^{2}(w^{2}+1)}\,H^{2}}

\newentry{5}{\text{Omit }D_2,D_3,D_5\qquad\text{Numerator }D_2}
\coef{5}{-1}{0}
\coef{5}{0}{-\frac{(w^{2}-1)^{2}\bigl(5w^{10}+33w^{8}+92w^{6}+132w^{4}+23w^{2}+3\bigr)}{9(w^{2}+1)^{5}}}
\coef{5}{1}{-\frac{(w^{2}-1)(w-1)}{27w^{3}(w^{2}+1)^{5}}\bigl(135w^{14}+165w^{13}+891w^{12}+1069w^{11}+2500w^{10}+2898w^{9}+3796w^{8}+4022w^{7}+1339w^{6}+1565w^{5}+63w^{4}+461w^{3}-118w^{2}+60w-30\bigr)\allowbreak{}+{}\frac{4w^{4}(w^{2}-1)(w^{2}+3)\bigl(5w^{6}+13w^{4}+23w^{2}-9\bigr)}{9(w^{2}+1)^{5}}\,\Lambda\allowbreak{}+{}\frac{(w^{2}-1)^{3}(w^{4}+4w^{2}+1)\bigl(5w^{8}+18w^{6}+50w^{4}+18w^{2}+5\bigr)}{9w^{4}(w^{2}+1)^{5}}\bigl[y \allowbreak {}-{}4\,\log(1+w^2)\bigr]\allowbreak{}-{}\frac{2(w^{2}-1)}{9w^{4}(w^{2}+1)^{5}}\bigl(25w^{16}+140w^{14}+298w^{12}+220w^{10}-490w^{8}-20w^{6}+50w^{4}+28w^{2}+5\bigr)\,H}
\coef{5}{2}{-\frac{2(w^{2}-1)(w-1)}{81w^{3}(w^{2}+1)^{5}}\bigl(1430w^{14}+2285w^{13}+9366w^{12}+14519w^{11}+26257w^{10}+38468w^{9}+41741w^{8}+52546w^{7}+16516w^{6}+27321w^{5}-2940w^{4}+9271w^{3}-3803w^{2}+1350w-855\bigr)\allowbreak{}+{}\frac{8(w^{2}-1)}{9w^{3}(w^{2}+1)^{4}}\bigl(15w^{12}+74w^{10}+125w^{8}-12w^{6}+125w^{4}+74w^{2}+15\bigr)\,\log2\allowbreak{}-{}\frac{w^{2}-1}{108(w^{2}+1)^{5}}\bigl(195w^{12}+1092w^{10}+2349w^{8}+1880w^{6}-2939w^{4}-460w^{2}-69\bigr)\,\pi^{2}\allowbreak{}+{}\frac{4(w^{2}-1)}{27w^{3}(w^{2}+1)^{5}}\bigl(135w^{15}+15w^{14}+786w^{13}+89w^{12}+1857w^{11}+199w^{10}+2174w^{9}+113w^{8}+w^{7}+113w^{6}-226w^{5}+199w^{4}-153w^{3}+89w^{2}-30w+15\bigr)\,\Lambda\allowbreak{}+{}\frac{w^{2}-1}{27w^{4}(w^{2}+1)^{5}}\bigl(135w^{16}-240w^{15}+636w^{14}-1424w^{13}+852w^{12}-3184w^{11}-604w^{10}-1808w^{9}-5366w^{8}-1808w^{7}-604w^{6}-3184w^{5}+852w^{4}-1424w^{3}+636w^{2}-240w+135\bigr)\,y\allowbreak{}-{}\frac{2(w^{2}-1)^{3}(w^{4}+4w^{2}+1)\bigl(5w^{8}+18w^{6}+50w^{4}+18w^{2}+5\bigr)}{9w^{4}(w^{2}+1)^{5}}\bigl[6\log2\,y \allowbreak {}+{}G_{yr} \allowbreak {}-{}2\,y^{2} \allowbreak {}-{}4\,G_{cr} \allowbreak {}-{}4\,G_{cy} \allowbreak {}-{}20\,G_{ch} \allowbreak {}+{}8\,\log^{2}(1+w^2)\bigr]\allowbreak{}-{}\frac{2(w^{2}-1)}{27w^{4}(w^{2}+1)^{5}}\bigl(675w^{16}+3660w^{14}+7428w^{12}+5540w^{10}-10730w^{8}-4060w^{6}-612w^{4}+396w^{2}+135\bigr)\,H\allowbreak{}-{}\frac{4(w^{2}-1)}{27w^{4}(w^{2}+1)^{5}}\bigl(135w^{16}+636w^{14}+852w^{12}-604w^{10}-5366w^{8}-604w^{6}+852w^{4}+636w^{2}+135\bigr)\,\log(1+w^2)\allowbreak{}-{}\frac{8w^{4}(w^{2}-1)(w^{2}+3)\bigl(5w^{6}+13w^{4}+23w^{2}-9\bigr)}{9(w^{2}+1)^{5}}\,\Lambda^{2}\allowbreak{}-{}\frac{8(w^{2}-1)^{2}(5w^{4}+8w^{2}+5)}{9w^{4}}\bigl[G_{ry} \allowbreak {}-{}4\,G_{rc}\bigr]\allowbreak{}-{}\frac{16(w^{2}-1)}{9w^{4}(w^{2}+1)^{5}}\bigl(15w^{16}+84w^{14}+186w^{12}+180w^{10}-54w^{8}-60w^{6}-62w^{4}-28w^{2}-5\bigr)\,G_{rh}\allowbreak{}-{}\frac{16(w^{2}-1)}{9(w^{2}+1)^{5}}\bigl(10w^{12}+56w^{10}+121w^{8}+100w^{6}-136w^{4}-20w^{2}-3\bigr)\,G_{hr}\allowbreak{}-{}\frac{16(w^{2}-1)^{2}\bigl(5w^{10}+33w^{8}+92w^{6}+132w^{4}+23w^{2}+3\bigr)}{9(w^{2}+1)^{5}}\bigl[G_{hy} \allowbreak {}-{}4\,G_{hc}\bigr]\allowbreak{}-{}\frac{4(w^{2}-1)}{9w^{4}(w^{2}+1)^{5}}\bigl(65w^{16}+364w^{14}+776w^{12}+580w^{10}-1198w^{8}-140w^{6}+32w^{4}+28w^{2}+5\bigr)\,H^{2}}

\newentry{6}{\text{Omit }D_2,D_3,D_5\qquad\text{Numerator }D_3}
\coef{6}{-1}{0}
\coef{6}{0}{-\frac{(w^{2}-1)^{2}(w^{2}+3)(w^{4}+4w^{2}+1)}{9(w^{2}+1)^{3}}}
\coef{6}{1}{-\frac{(w^{2}-1)(w-1)}{27w^{3}(w^{2}+1)^{3}}\bigl(27w^{10}+33w^{9}+213w^{8}+251w^{7}+395w^{6}+455w^{5}+109w^{4}+169w^{3}-26w^{2}+12w-6\bigr)\allowbreak{}+{}\frac{4w^{4}(w^{2}-1)(w^{2}+3)^{2}}{9(w^{2}+1)^{3}}\,\Lambda\allowbreak{}+{}\frac{(w^{2}-1)^{3}(w^{4}+4w^{2}+1)^{2}}{9w^{4}(w^{2}+1)^{3}}\bigl[y \allowbreak {}-{}4\,\log(1+w^2)\bigr]\allowbreak{}-{}\frac{2(w^{2}-1)}{9w^{4}(w^{2}+1)^{3}}\bigl(5w^{12}+30w^{10}+33w^{8}-40w^{6}-3w^{4}+6w^{2}+1\bigr)\,H}
\coef{6}{2}{-\frac{2(w^{2}-1)(w-1)}{81w^{3}(w^{2}+1)^{3}}\bigl(286w^{10}+457w^{9}+2470w^{8}+3641w^{7}+4391w^{6}+6521w^{5}+797w^{4}+2927w^{3}-901w^{2}+270w-171\bigr)\allowbreak{}+{}\frac{8(w^{2}-1)\bigl(3w^{8}+16w^{6}+14w^{4}+16w^{2}+3\bigr)}{9w^{3}(w^{2}+1)^{2}}\,\log2\allowbreak{}-{}\frac{(w^{2}-1)(w^{2}+3)\bigl(39w^{6}+117w^{4}-69w^{2}-23\bigr)}{108(w^{2}+1)^{3}}\,\pi^{2}\allowbreak{}+{}\frac{4(w^{2}-1)}{27w^{3}(w^{2}+1)^{3}}\bigl(27w^{11}+3w^{10}+192w^{9}+19w^{8}+306w^{7}+30w^{6}+34w^{5}+30w^{4}-33w^{3}+19w^{2}-6w+3\bigr)\,\Lambda\allowbreak{}+{}\frac{w^{2}-1}{27w^{4}(w^{2}+1)^{3}}\bigl(27w^{12}-48w^{11}+162w^{10}-304w^{9}-51w^{8}-480w^{7}-692w^{6}-480w^{5}-51w^{4}-304w^{3}+162w^{2}-48w+27\bigr)\,y\allowbreak{}-{}\frac{2(w^{2}-1)^{3}(w^{4}+4w^{2}+1)^{2}}{9w^{4}(w^{2}+1)^{3}}\bigl[6\log2\,y \allowbreak {}+{}G_{yr} \allowbreak {}-{}2\,y^{2} \allowbreak {}-{}4\,G_{cr} \allowbreak {}-{}4\,G_{cy} \allowbreak {}-{}20\,G_{ch} \allowbreak {}+{}8\,\log^{2}(1+w^2)\bigr]\allowbreak{}-{}\frac{2(w^{2}-1)}{27w^{4}(w^{2}+1)^{3}}\bigl(135w^{12}+906w^{10}+849w^{8}-1316w^{6}-507w^{4}+114w^{2}+27\bigr)\,H\allowbreak{}-{}\frac{4(w^{2}-1)}{27w^{4}(w^{2}+1)^{3}}\bigl(27w^{12}+162w^{10}-51w^{8}-692w^{6}-51w^{4}+162w^{2}+27\bigr)\,\log(1+w^2)\allowbreak{}-{}\frac{8w^{4}(w^{2}-1)(w^{2}+3)^{2}}{9(w^{2}+1)^{3}}\,\Lambda^{2}\allowbreak{}-{}\frac{8(w^{2}-1)^{2}(w^{4}+4w^{2}+1)}{9w^{4}}\bigl[G_{ry} \allowbreak {}-{}4\,G_{rc}\bigr]\allowbreak{}-{}\frac{16(w^{2}-1)\bigl(3w^{12}+18w^{10}+27w^{8}-9w^{4}-6w^{2}-1\bigr)}{9w^{4}(w^{2}+1)^{3}}\,G_{rh}\allowbreak{}-{}\frac{16(w^{2}-1)(w^{2}+3)\bigl(2w^{6}+6w^{4}-3w^{2}-1\bigr)}{9(w^{2}+1)^{3}}\,G_{hr}\allowbreak{}-{}\frac{16(w^{2}-1)^{2}(w^{2}+3)(w^{4}+4w^{2}+1)}{9(w^{2}+1)^{3}}\bigl[G_{hy} \allowbreak {}-{}4\,G_{hc}\bigr]\allowbreak{}-{}\frac{4(w^{2}-1)}{9w^{4}(w^{2}+1)^{3}}\bigl(13w^{12}+78w^{10}+87w^{8}-100w^{6}-21w^{4}+6w^{2}+1\bigr)\,H^{2}}

\newentry{7}{\text{Omit }D_2,D_3,D_5\qquad\text{Numerator }D_2^2}
\coef{7}{-1}{0}
\coef{7}{0}{-\frac{(w^{2}-1)^{2}}{225(w^{2}+1)^{9}}\bigl(63w^{20}+665w^{18}+3278w^{16}+10040w^{14}+21388w^{12}+33340w^{10}+41128w^{8}+3140w^{6}+1793w^{4}+335w^{2}+30\bigr)}
\coef{7}{1}{-\frac{(w^{2}-1)(w-1)}{6750w^{5}(w^{2}+1)^{9}}\bigl(15801w^{26}+19581w^{25}+161655w^{24}+199035w^{23}+778836w^{22}+948412w^{21}+2359336w^{20}+2823280w^{19}+5055356w^{18}+5889512w^{17}+8135924w^{16}+9129248w^{15}+11457866w^{14}+11140922w^{13}+4540654w^{12}+4223710w^{11}+1714303w^{10}+2707627w^{9}+338689w^{8}+1172845w^{7}-91030w^{6}+372914w^{5}-92926w^{4}+76650w^{3}-29820w^{2}+7560w-3780\bigr)\allowbreak{}+{}\frac{4w^{6}(w^{2}-1)}{225(w^{2}+1)^{9}}\bigl(63w^{16}+602w^{14}+2613w^{12}+6792w^{10}+11653w^{8}+13410w^{6}+10635w^{4}-14500w^{2}+1500\bigr)\,\Lambda\allowbreak{}+{}\frac{(w^{2}-1)^{3}}{225w^{6}(w^{2}+1)^{9}}\bigl(63w^{24}+728w^{22}+4006w^{20}+14016w^{18}+35069w^{16}+66616w^{14}+104604w^{12}+66616w^{10}+35069w^{8}+14016w^{6}+4006w^{4}+728w^{2}+63\bigr)\bigl[y \allowbreak {}-{}4\,\log(1+w^2)\bigr]\allowbreak{}-{}\frac{2(w^{2}-1)}{225w^{6}(w^{2}+1)^{9}}\bigl(315w^{28}+3010w^{26}+13065w^{24}+33840w^{22}+57045w^{20}+61218w^{18}+43287w^{16}-180952w^{14}+6747w^{12}+7578w^{10}+10433w^{8}+6672w^{6}+2613w^{4}+602w^{2}+63\bigr)\,H}
\coef{7}{2}{-\frac{(w^{2}-1)(w-1)}{101250w^{5}(w^{2}+1)^{9}}\bigl(1616526w^{26}+2657556w^{25}+16006430w^{24}+26247860w^{23}+75406061w^{22}+121832857w^{21}+226464511w^{20}+354578635w^{19}+489155216w^{18}+726538442w^{17}+806903864w^{16}+1115380418w^{15}+1274727356w^{14}+1342316132w^{13}+680520844w^{12}+748109620w^{11}+180273988w^{10}+488750542w^{9}-11278856w^{8}+226104370w^{7}-52647905w^{6}+75466219w^{5}-30353171w^{4}+16073625w^{3}-8612970w^{2}+1628460w-1041030\bigr)\allowbreak{}+{}\frac{8(w^{2}-1)}{1125w^{5}(w^{2}+1)^{8}}\bigl(945w^{24}+8400w^{22}+33994w^{20}+81992w^{18}+126547w^{16}+121784w^{14}-201020w^{12}+121784w^{10}+126547w^{8}+81992w^{6}+33994w^{4}+8400w^{2}+945\bigr)\,\log2\allowbreak{}-{}\frac{w^{2}-1}{2700(w^{2}+1)^{9}}\bigl(2457w^{22}+23478w^{20}+101907w^{18}+264198w^{16}+447452w^{14}+489456w^{12}+349284w^{10}-1105724w^{8}-6981w^{6}-33534w^{4}-7015w^{2}-690\bigr)\,\pi^{2}\allowbreak{}+{}\frac{2(w^{2}-1)}{3375w^{5}(w^{2}+1)^{9}}\bigl(15801w^{27}+1890w^{26}+149634w^{25}+18690w^{24}+652041w^{23}+84788w^{22}+1736784w^{21}+231972w^{20}+3162926w^{19}+417078w^{18}+4149144w^{17}+496662w^{16}+4791096w^{15}-158472w^{14}-679676w^{13}-158472w^{12}-46929w^{11}+496662w^{10}-466206w^{9}+417078w^{8}-333025w^{7}+231972w^{6}-139980w^{5}+84788w^{4}-34230w^{3}+18690w^{2}-3780w+1890\bigr)\,\Lambda\allowbreak{}+{}\frac{w^{2}-1}{6750w^{6}(w^{2}+1)^{9}}\bigl(15801w^{28}-30240w^{27}+130734w^{26}-299040w^{25}+473331w^{24}-1356608w^{23}+945084w^{22}-3711552w^{21}+968201w^{20}-6673248w^{19}-122526w^{18}-7946592w^{17}-180789w^{16}+2535552w^{15}-13200536w^{14}+2535552w^{13}-180789w^{12}-7946592w^{11}-122526w^{10}-6673248w^{9}+968201w^{8}-3711552w^{7}+945084w^{6}-1356608w^{5}+473331w^{4}-299040w^{3}+130734w^{2}-30240w+15801\bigr)\,y\allowbreak{}-{}\frac{2(w^{2}-1)^{3}}{225w^{6}(w^{2}+1)^{9}}\bigl(63w^{24}+728w^{22}+4006w^{20}+14016w^{18}+35069w^{16}+66616w^{14}+104604w^{12}+66616w^{10}+35069w^{8}+14016w^{6}+4006w^{4}+728w^{2}+63\bigr)\bigl[6\log2\,y \allowbreak {}+{}G_{yr} \allowbreak {}-{}2\,y^{2} \allowbreak {}-{}4\,G_{cr} \allowbreak {}-{}4\,G_{cy} \allowbreak {}-{}20\,G_{ch} \allowbreak {}+{}8\,\log^{2}(1+w^2)\bigr]\allowbreak{}-{}\frac{w^{2}-1}{3375w^{6}(w^{2}+1)^{9}}\bigl(79005w^{28}+714150w^{26}+2937015w^{24}+7240500w^{22}+11758205w^{20}+12668586w^{18}+14058639w^{16}-27760424w^{14}-5293461w^{12}-5792814w^{10}-2225599w^{8}-266556w^{6}+191931w^{4}+100494w^{2}+15801\bigr)\,H\allowbreak{}-{}\frac{2(w^{2}-1)}{3375w^{6}(w^{2}+1)^{9}}\bigl(15801w^{28}+130734w^{26}+473331w^{24}+945084w^{22}+968201w^{20}-122526w^{18}-180789w^{16}-13200536w^{14}-180789w^{12}-122526w^{10}+968201w^{8}+945084w^{6}+473331w^{4}+130734w^{2}+15801\bigr)\,\log(1+w^2)\allowbreak{}-{}\frac{8w^{6}(w^{2}-1)}{225(w^{2}+1)^{9}}\bigl(63w^{16}+602w^{14}+2613w^{12}+6792w^{10}+11653w^{8}+13410w^{6}+10635w^{4}-14500w^{2}+1500\bigr)\,\Lambda^{2}\allowbreak{}-{}\frac{8(w^{2}-1)^{2}\bigl(63w^{8}+98w^{6}+128w^{4}+98w^{2}+63\bigr)}{225w^{6}}\bigl[G_{ry} \allowbreak {}-{}4\,G_{rc}\bigr]\allowbreak{}-{}\frac{16(w^{2}-1)}{225w^{6}(w^{2}+1)^{9}}\bigl(189w^{28}+1806w^{26}+7839w^{24}+20376w^{22}+34959w^{20}+40230w^{18}+30405w^{16}-29000w^{14}-6135w^{12}-13410w^{10}-11653w^{8}-6792w^{6}-2613w^{4}-602w^{2}-63\bigr)\,G_{rh}\allowbreak{}-{}\frac{16(w^{2}-1)}{225(w^{2}+1)^{9}}\bigl(126w^{22}+1204w^{20}+5226w^{18}+13554w^{16}+23001w^{14}+25362w^{12}+18423w^{10}-52488w^{8}+153w^{6}-1458w^{4}-305w^{2}-30\bigr)\,G_{hr}\allowbreak{}-{}\frac{16(w^{2}-1)^{2}}{225(w^{2}+1)^{9}}\bigl(63w^{20}+665w^{18}+3278w^{16}+10040w^{14}+21388w^{12}+33340w^{10}+41128w^{8}+3140w^{6}+1793w^{4}+335w^{2}+30\bigr)\bigl[G_{hy} \allowbreak {}-{}4\,G_{hc}\bigr]\allowbreak{}-{}\frac{4(w^{2}-1)}{225w^{6}(w^{2}+1)^{9}}\bigl(819w^{28}+7826w^{26}+33969w^{24}+87996w^{22}+148439w^{20}+159750w^{18}+111285w^{16}-437880w^{14}+1665w^{12}-1170w^{10}+8603w^{8}+6492w^{6}+2613w^{4}+602w^{2}+63\bigr)\,H^{2}}

\newentry{8}{\text{Omit }D_1,D_2,D_4\qquad\text{Numerator }1}
\coef{8}{-1}{0}
\coef{8}{0}{\frac{2w^{2}}{(w^{2}-1)^{2}}}
\coef{8}{1}{\frac{2w^{2}}{(w^{2}-1)^{2}}\bigl[3 \allowbreak {}-{}4\,\Lambda\bigr]}
\coef{8}{2}{\frac{w^{2}}{2(w^{2}-1)^{2}}\bigl[20 \allowbreak {}+{}13\pi^{2} \allowbreak {}-{}48\,\Lambda \allowbreak {}+{}32\,\Lambda^{2}\bigr]}

\newentry{10}{\text{Omit }D_3,D_4,D_6\qquad\text{Numerator }D_3}
\coef{10}{-1}{0}
\coef{10}{0}{(w^{2}-1)(w^{2}+1)}
\coef{10}{1}{\frac{2(w^{2}-1)\bigl(11w^{5}+3w^{4}+15w^{3}+4w^{2}+3\bigr)}{3w^{3}}\allowbreak{}-{}\frac{(w^{2}-1)(w^{2}+1)(w^{4}+1)}{w^{4}}\,y\allowbreak{}+{}4(w^{2}-1)(w^{2}+1)\,H}
\coef{10}{2}{\frac{4(w^{2}-1)\bigl(83w^{5}+78w^{4}+141w^{3}+124w^{2}-18w+78\bigr)}{9w^{3}}\allowbreak{}-{}\frac{4(w^{2}-1)(3w^{4}+4w^{2}+3)}{3w^{3}}\bigl[6\log2 \allowbreak {}+{}\Lambda\bigr]\allowbreak{}+{}\frac{(w^{2}-1)(w^{2}+1)}{12}\bigl[23\pi^{2} \allowbreak {}+{}96\,H^{2}\bigr]\allowbreak{}-{}\frac{2(w^{2}-1)}{3w^{4}}\bigl(11w^{6}-12w^{5}+15w^{4}-16w^{3}+15w^{2}-12w+11\bigr)\,y\allowbreak{}+{}\frac{2(w^{2}-1)(w^{2}+1)(w^{4}+1)}{w^{4}}\bigl[6\log2\,y \allowbreak {}+{}G_{yr} \allowbreak {}-{}y^{2}\bigr]\allowbreak{}+{}\frac{8(w^{2}-1)(11w^{2}+15)}{3}\,H\allowbreak{}-{}\frac{8(w^{2}-1)(w^{2}+1)}{w^{4}}\,G_{ry}\allowbreak{}+{}\frac{4(w^{2}-1)^{2}(w^{2}+1)^{2}}{w^{4}}\,G_{hy}}

\newentry{11}{\text{Omit }D_3,D_4,D_6\qquad\text{Numerator }D_3^2}
\coef{11}{-1}{0}
\coef{11}{0}{\frac{2(w^{2}-1)(w^{2}+w+1)(w^{2}-w+1)}{3}}
\coef{11}{1}{\frac{w^{2}-1}{45w^{5}}\bigl(193w^{9}+60w^{8}+205w^{7}+80w^{6}+310w^{5}+92w^{4}+80w^{2}+60\bigr)\allowbreak{}-{}\frac{2(w^{2}-1)(w^{2}+1)(w^{2}+w+1)(w^{2}-w+1)(w^{4}-w^{2}+1)}{3w^{6}}\,y\allowbreak{}+{}\frac{8(w^{2}-1)(w^{2}+w+1)(w^{2}-w+1)}{3}\,H}
\coef{11}{2}{\frac{w^{2}-1}{675w^{5}}\bigl(13207w^{9}+14790w^{8}+11845w^{7}+21680w^{6}+28060w^{5}+29348w^{4}-6000w^{3}+21680w^{2}-3600w+14790\bigr)\allowbreak{}-{}\frac{8(w^{2}-1)\bigl(15w^{8}+20w^{6}+23w^{4}+20w^{2}+15\bigr)}{45w^{5}}\bigl[6\log2 \allowbreak {}+{}\Lambda\bigr]\allowbreak{}+{}\frac{(w^{2}-1)(w^{2}+w+1)(w^{2}-w+1)}{18}\bigl[23\pi^{2} \allowbreak {}+{}96\,H^{2}\bigr]\allowbreak{}-{}\frac{w^{2}-1}{45w^{6}}\bigl(193w^{10}-240w^{9}+205w^{8}-320w^{7}+310w^{6}-368w^{5}+310w^{4}-320w^{3}+205w^{2}-240w+193\bigr)\,y\allowbreak{}+{}\frac{4(w^{2}-1)(w^{2}+1)(w^{2}+w+1)(w^{2}-w+1)(w^{4}-w^{2}+1)}{3w^{6}}\bigl[6\log2\,y \allowbreak {}+{}G_{yr} \allowbreak {}-{}y^{2}\bigr]\allowbreak{}+{}\frac{4(w^{2}-1)(193w^{4}+205w^{2}+310)}{45}\,H\allowbreak{}-{}\frac{16(w^{2}-1)(w^{2}+w+1)(w^{2}-w+1)}{3w^{6}}\,G_{ry}\allowbreak{}+{}\frac{8(w^{2}-1)^{2}(w^{2}+w+1)^{2}(w^{2}-w+1)^{2}}{3w^{6}}\,G_{hy}}

\newentry{13}{\text{Omit }D_3,D_5\qquad\text{Numerator }1}
\coef{13}{-1}{0}
\coef{13}{0}{\frac{2(w^{2}-1)}{w}\,G_{y0}}
\coef{13}{1}{-\frac{2(w^{2}-1)}{3w}\bigl[\pi^{2}\,y \allowbreak {}+{}6\,G_{ry0} \allowbreak {}+{}12\,G_{y0r} \allowbreak {}+{}24\,G_{y0h}\bigr]}
\coef{13}{2}{-\frac{w^{2}-1}{6w}\bigl[240\zeta(3)\,y \allowbreak {}-{}8\pi^{2}\,G_{ry} \allowbreak {}-{}39\pi^{2}\,G_{y0} \allowbreak {}-{}48\,G_{rry0} \allowbreak {}-{}96\,G_{ry0r} \allowbreak {}-{}192\,G_{ry0h} \allowbreak {}-{}192\,G_{y0rr} \allowbreak {}-{}768\,G_{y0rh} \allowbreak {}-{}384\,G_{y0hr} \allowbreak {}-{}1152\,G_{y0hh} \allowbreak {}-{}192\,G_{y00y} \allowbreak {}+{}768\,G_{y00c}\bigr]}

\newentry{15}{\text{Omit }D_3,D_7\qquad\text{Numerator }D_3}
\coef{15}{-1}{0}
\coef{15}{0}{\frac{k^{2}w^{2}+4q^{2}w^{4}+8q^{2}w^{2}+4q^{2}}{2w^{2}}\,\pi^{2}}
\coef{15}{1}{-\frac{4(3w^{4}-2w^{2}+3)}{3w(w^{2}-1)}\allowbreak{}+{}\frac{1}{3kw^{2}}\bigl(7k^{3}w^{2}+20k^{2}qw^{4}+40k^{2}qw^{2}+20k^{2}q+60kq^{2}w^{4}+120kq^{2}w^{2}+60kq^{2}+4qw^{4}-4q\bigr)\,\pi^{2}\allowbreak{}+{}\frac{2\bigl(k^{2}w^{2}+4q^{2}w^{4}+8q^{2}w^{2}+4q^{2}\bigr)}{3w^{2}}\bigl[3\pi^{2}\log2 \allowbreak {}-{}\pi^{2}\,\ell_{\mathfrak q} \allowbreak {}+{}\pi^{2}\,\Lambda \allowbreak {}-{}6\,\mathcal E_{0;3}\bigr]\allowbreak{}+{}\frac{16q(w^{2}-1)(w^{2}+1)}{kw^{2}}\,\mathcal E_{-1;2}\allowbreak{}-{}\frac{8(w^{2}-1)^{2}}{k^{2}w^{2}}\,\mathcal E_{-2;1}}
\coef{15}{2}{-\frac{16(45w^{4}-44w^{2}+45)}{9w(w^{2}-1)}\allowbreak{}+{}\frac{8(3w^{4}-2w^{2}+3)}{3w(w^{2}-1)}\bigl[6\log2 \allowbreak {}+{}\Lambda\bigr]\allowbreak{}+{}\frac{2}{9k^{2}w^{2}}\bigl(29k^{4}w^{4}+64k^{4}w^{2}+29k^{4}+300k^{3}qw^{4}+600k^{3}qw^{2}+300k^{3}q+756k^{2}q^{2}w^{4}+1512k^{2}q^{2}w^{2}+756k^{2}q^{2}+10k^{2}w^{4}-10k^{2}+60kqw^{4}-60kq-19w^{4}+38w^{2}-19\bigr)\,\pi^{2}\allowbreak{}+{}\frac{4}{9kw^{2}}\bigl(7k^{3}w^{2}+20k^{2}qw^{4}+40k^{2}qw^{2}+20k^{2}q+60kq^{2}w^{4}+120kq^{2}w^{2}+60kq^{2}+4qw^{4}-4q\bigr)\bigl[3\pi^{2}\log2 \allowbreak {}-{}\pi^{2}\,\ell_{\mathfrak q} \allowbreak {}+{}\pi^{2}\,\Lambda\bigr]\allowbreak{}+{}\frac{k^{2}w^{2}+4q^{2}w^{4}+8q^{2}w^{2}+4q^{2}}{72w^{2}}\bigl[288\pi^{2}\log^{2}2 \allowbreak {}+{}141\pi^{4} \allowbreak {}-{}192\pi^{2}\log2\,\ell_{\mathfrak q} \allowbreak {}+{}192\pi^{2}\log2\,\Lambda \allowbreak {}-{}32\pi^{2}\,\ell_{\mathfrak q}^{2} \allowbreak {}+{}32\pi^{2}\,\Lambda^{2} \allowbreak {}-{}2304\pi^{2}\,\mathrm E_{-1;2}(\mathfrak q^2) \allowbreak {}+{}10656\pi^{2}\,\mathrm E_{-1;2}(\mathfrak q^4) \allowbreak {}-{}4608\,\mathcal E_{-1,-1;2;4} \allowbreak {}-{}4608\,\mathcal E_{-1,-2;1;6} \allowbreak {}-{}4608\,\mathcal E_{-1,0;3;2} \allowbreak {}+{}6912\,\mathcal E_{-3,0;1;6} \allowbreak {}+{}3456\log2\,\mathcal E_{0;3} \allowbreak {}-{}720\,\mathcal E_{1;4} \allowbreak {}-{}768\pi^{2}\,\ell_{\mathfrak q}\,\mathrm E_{0;1}(\mathfrak q^2) \allowbreak {}+{}768\pi^{2}\,\ell_{\mathfrak q}\,\mathrm E_{0;1}(\mathfrak q^4) \allowbreak {}+{}576\,\ell_{\mathfrak q}\,\mathcal E_{0;3}\bigr]\allowbreak{}+{}\frac{32q(w^{2}-1)(w^{2}+1)}{kw^{2}}\bigl[4\pi^{2}\,\mathrm E_{-2;1}(\mathfrak q^2) \allowbreak {}-{}37\pi^{2}\,\mathrm E_{-2;1}(\mathfrak q^4) \allowbreak {}+{}8\,\mathcal E_{-1,-1;2;2} \allowbreak {}+{}8\,\mathcal E_{-1,-2;1;4} \allowbreak {}-{}6\log2\,\mathcal E_{-1;2} \allowbreak {}-{}12\,\mathcal E_{-3,0;1;4} \allowbreak {}-{}\ell_{\mathfrak q}\,\mathcal E_{-1;2}\bigr]\allowbreak{}-{}\frac{16(w^{2}-1)^{2}}{k^{2}w^{2}}\bigl[8\,\mathcal E_{-1,-2;1;2} \allowbreak {}+{}5\,\mathcal E_{-2;1} \allowbreak {}-{}6\log2\,\mathcal E_{-2;1} \allowbreak {}-{}12\,\mathcal E_{-3,0;1;2} \allowbreak {}-{}\ell_{\mathfrak q}\,\mathcal E_{-2;1}\bigr]\allowbreak{}+{}\frac{40(w^{2}-1)\bigl(2k^{2}w^{2}+2k^{2}+12kqw^{2}+12kq-w^{2}+1\bigr)}{3k^{2}w^{2}}\,\mathcal E_{-1;2}\allowbreak{}-{}\frac{8}{3kw^{2}}\bigl(7k^{3}w^{2}+20k^{2}qw^{4}+40k^{2}qw^{2}+20k^{2}q+60kq^{2}w^{4}+120kq^{2}w^{2}+60kq^{2}-20qw^{4}+20q\bigr)\,\mathcal E_{0;3}}

\newentry{16}{\text{Omit }D_3,D_7\qquad\text{Numerator }D_3^2}
\coef{16}{-1}{0}
\coef{16}{0}{\frac{1}{12w^{4}}\bigl(5k^{2}w^{4}+4kqw^{6}+8kqw^{4}+4kqw^{2}+8q^{2}w^{8}+44q^{2}w^{6}+72q^{2}w^{4}+44q^{2}w^{2}+8q^{2}\bigr)\,\pi^{2}}
\coef{16}{1}{-\frac{2}{315w^{3}(w^{2}-1)^{3}}\bigl(210w^{12}-35w^{10}-1078w^{8}+1038w^{6}-1078w^{4}-35w^{2}+210\bigr)\allowbreak{}+{}\frac{1}{36kw^{4}}\bigl(20k^{3}w^{6}+107k^{3}w^{4}+20k^{3}w^{2}+80k^{2}qw^{8}+400k^{2}qw^{6}+640k^{2}qw^{4}+400k^{2}qw^{2}+80k^{2}q+160kq^{2}w^{8}+1156kq^{2}w^{6}+1992kq^{2}w^{4}+1156kq^{2}w^{2}+160kq^{2}+4kw^{6}-4kw^{2}+16qw^{8}+56qw^{6}-56qw^{2}-16q\bigr)\,\pi^{2}\allowbreak{}+{}\frac{1}{9w^{4}}\bigl(5k^{2}w^{4}+4kqw^{6}+8kqw^{4}+4kqw^{2}+8q^{2}w^{8}+44q^{2}w^{6}+72q^{2}w^{4}+44q^{2}w^{2}+8q^{2}\bigr)\bigl[3\pi^{2}\log2 \allowbreak {}-{}\pi^{2}\,\ell_{\mathfrak q} \allowbreak {}+{}\pi^{2}\,\Lambda \allowbreak {}-{}6\,\mathcal E_{0;3}\bigr]\allowbreak{}+{}\frac{4(w^{2}-1)(w^{2}+1)\bigl(kw^{2}+4qw^{4}+14qw^{2}+4q\bigr)}{3kw^{4}}\,\mathcal E_{-1;2}\allowbreak{}-{}\frac{4(w^{2}-1)^{2}(2w^{4}+7w^{2}+2)}{3k^{2}w^{4}}\,\mathcal E_{-2;1}}
\coef{16}{2}{-\frac{2}{2205w^{3}(w^{2}-1)^{3}}\bigl(24500w^{12}+9555w^{10}-180712w^{8}+208578w^{6}-180712w^{4}+9555w^{2}+24500\bigr)\allowbreak{}+{}\frac{4}{315w^{3}(w^{2}-1)^{3}}\bigl(210w^{12}-35w^{10}-1078w^{8}+1038w^{6}-1078w^{4}-35w^{2}+210\bigr)\bigl[6\log2 \allowbreak {}+{}\Lambda\bigr]\allowbreak{}+{}\frac{1}{108k^{2}w^{4}}\bigl(232k^{4}w^{8}+980k^{4}w^{6}+2161k^{4}w^{4}+980k^{4}w^{2}+232k^{4}+1600k^{3}qw^{8}+11168k^{3}qw^{6}+19136k^{3}qw^{4}+11168k^{3}qw^{2}+1600k^{3}q+3440k^{2}q^{2}w^{8}+27932k^{2}q^{2}w^{6}+48984k^{2}q^{2}w^{4}+27932k^{2}q^{2}w^{2}+3440k^{2}q^{2}+80k^{2}w^{8}+240k^{2}w^{6}-240k^{2}w^{2}-80k^{2}+320kqw^{8}+1672kqw^{6}-1672kqw^{2}-320kq-152w^{8}-228w^{6}+760w^{4}-228w^{2}-152\bigr)\,\pi^{2}\allowbreak{}+{}\frac{1}{27kw^{4}}\bigl(20k^{3}w^{6}+107k^{3}w^{4}+20k^{3}w^{2}+80k^{2}qw^{8}+400k^{2}qw^{6}+640k^{2}qw^{4}+400k^{2}qw^{2}+80k^{2}q+160kq^{2}w^{8}+1156kq^{2}w^{6}+1992kq^{2}w^{4}+1156kq^{2}w^{2}+160kq^{2}+4kw^{6}-4kw^{2}+16qw^{8}+56qw^{6}-56qw^{2}-16q\bigr)\bigl[3\pi^{2}\log2 \allowbreak {}-{}\pi^{2}\,\ell_{\mathfrak q} \allowbreak {}+{}\pi^{2}\,\Lambda\bigr]\allowbreak{}+{}\frac{1}{432w^{4}}\bigl(5k^{2}w^{4}+4kqw^{6}+8kqw^{4}+4kqw^{2}+8q^{2}w^{8}+44q^{2}w^{6}+72q^{2}w^{4}+44q^{2}w^{2}+8q^{2}\bigr)\bigl[288\pi^{2}\log^{2}2 \allowbreak {}+{}141\pi^{4} \allowbreak {}-{}192\pi^{2}\log2\,\ell_{\mathfrak q} \allowbreak {}+{}192\pi^{2}\log2\,\Lambda \allowbreak {}-{}32\pi^{2}\,\ell_{\mathfrak q}^{2} \allowbreak {}+{}32\pi^{2}\,\Lambda^{2} \allowbreak {}-{}2304\pi^{2}\,\mathrm E_{-1;2}(\mathfrak q^2) \allowbreak {}+{}10656\pi^{2}\,\mathrm E_{-1;2}(\mathfrak q^4) \allowbreak {}-{}4608\,\mathcal E_{-1,-1;2;4} \allowbreak {}-{}4608\,\mathcal E_{-1,-2;1;6} \allowbreak {}-{}4608\,\mathcal E_{-1,0;3;2} \allowbreak {}+{}6912\,\mathcal E_{-3,0;1;6} \allowbreak {}+{}3456\log2\,\mathcal E_{0;3} \allowbreak {}-{}720\,\mathcal E_{1;4} \allowbreak {}-{}768\pi^{2}\,\ell_{\mathfrak q}\,\mathrm E_{0;1}(\mathfrak q^2) \allowbreak {}+{}768\pi^{2}\,\ell_{\mathfrak q}\,\mathrm E_{0;1}(\mathfrak q^4) \allowbreak {}+{}576\,\ell_{\mathfrak q}\,\mathcal E_{0;3}\bigr]\allowbreak{}+{}\frac{8(w^{2}-1)(w^{2}+1)\bigl(kw^{2}+4qw^{4}+14qw^{2}+4q\bigr)}{3kw^{4}}\bigl[4\pi^{2}\,\mathrm E_{-2;1}(\mathfrak q^2) \allowbreak {}-{}37\pi^{2}\,\mathrm E_{-2;1}(\mathfrak q^4) \allowbreak {}+{}8\,\mathcal E_{-1,-1;2;2} \allowbreak {}+{}8\,\mathcal E_{-1,-2;1;4} \allowbreak {}-{}6\log2\,\mathcal E_{-1;2} \allowbreak {}-{}12\,\mathcal E_{-3,0;1;4} \allowbreak {}-{}\ell_{\mathfrak q}\,\mathcal E_{-1;2}\bigr]\allowbreak{}-{}\frac{8(w^{2}-1)^{2}(2w^{4}+7w^{2}+2)}{3k^{2}w^{4}}\bigl[8\,\mathcal E_{-1,-2;1;2} \allowbreak {}-{}6\log2\,\mathcal E_{-2;1} \allowbreak {}-{}12\,\mathcal E_{-3,0;1;2} \allowbreak {}-{}\ell_{\mathfrak q}\,\mathcal E_{-2;1}\bigr]\allowbreak{}+{}\frac{4(w^{2}-1)}{9k^{2}w^{4}}\bigl(20k^{2}w^{6}+80k^{2}w^{4}+80k^{2}w^{2}+20k^{2}+80kqw^{6}+498kqw^{4}+498kqw^{2}+80kq-10w^{6}-25w^{4}+25w^{2}+10\bigr)\,\mathcal E_{-1;2}\allowbreak{}-{}\frac{4(w^{2}-1)^{2}(40w^{4}+209w^{2}+40)}{9k^{2}w^{4}}\,\mathcal E_{-2;1}\allowbreak{}-{}\frac{2}{9kw^{4}}\bigl(20k^{3}w^{6}+107k^{3}w^{4}+20k^{3}w^{2}+80k^{2}qw^{8}+400k^{2}qw^{6}+640k^{2}qw^{4}+400k^{2}qw^{2}+80k^{2}q+160kq^{2}w^{8}+1156kq^{2}w^{6}+1992kq^{2}w^{4}+1156kq^{2}w^{2}+160kq^{2}-20kw^{6}+20kw^{2}-80qw^{8}-280qw^{6}+280qw^{2}+80q\bigr)\,\mathcal E_{0;3}}

\newentry{19}{\text{Omit }D_2,D_3,D_4\qquad\text{Numerator }(k\cdot v)/(w\cdot v)}
\coef{19}{-1}{0}
\coef{19}{0}{-2w^{2}\allowbreak{}+{}\frac{w(w^{2}+1)}{(w^{2}-1)^{2}}\,y}
\coef{19}{1}{-\frac{2}{w(w^{2}-1)^{2}}\bigl(3w^{7}+2w^{6}-2w^{5}-6w^{4}+5w^{3}+6w^{2}+2w-2\bigr)\allowbreak{}+{}\frac{w(w^{2}+1)}{2(w^{2}-1)^{2}}\bigl[\pi^{2} \allowbreak {}-{}4\,G_{ry} \allowbreak {}-{}8\,G_{y0}\bigr]\allowbreak{}+{}8w^{2}\,\Lambda\allowbreak{}+{}\frac{2(w^{2}+1)\bigl(w^{6}-3w^{4}+3w^{3}+3w^{2}-1\bigr)}{w^{2}(w^{2}-1)^{2}}\,y\allowbreak{}-{}\frac{4(3w^{4}-1)}{w^{2}}\,H}
\coef{19}{2}{\frac{4}{w(w^{2}-1)^{2}}\bigl(3w^{7}-13w^{6}-43w^{5}+43w^{4}-3w^{3}-43w^{2}-13w+13\bigr)\allowbreak{}+{}\frac{w(w^{2}+1)}{4(w^{2}-1)^{2}}\bigl[112\zeta(3) \allowbreak {}-{}8\pi^{2}\log2 \allowbreak {}-{}4\pi^{2}\,\Lambda \allowbreak {}+{}13\pi^{2}\,y \allowbreak {}-{}96\,G_{yh} \allowbreak {}+{}16\,G_{rry} \allowbreak {}+{}32\,G_{ry0} \allowbreak {}+{}64\,G_{y0r} \allowbreak {}+{}32\,G_{y0y} \allowbreak {}+{}128\,G_{y0h}\bigr]\allowbreak{}+{}\frac{48(w^{2}-1)}{w}\,\log2\allowbreak{}-{}\frac{w\bigl(13w^{5}-26w^{3}-6w^{2}+13w-6\bigr)}{2(w^{2}-1)^{2}}\,\pi^{2}\allowbreak{}+{}\frac{8}{w(w^{2}-1)^{2}}\bigl(3w^{7}+w^{6}-2w^{5}-3w^{4}+5w^{3}+3w^{2}+2w-1\bigr)\,\Lambda\allowbreak{}+{}\frac{2}{w^{2}(w^{2}-1)^{2}}\bigl(3w^{8}-8w^{7}-4w^{6}+46w^{5}-2w^{3}+4w^{2}+8w-3\bigr)\,y\allowbreak{}-{}\frac{4(w^{2}-1)(w^{2}+1)}{w^{2}}\bigl[6\log2\,y \allowbreak {}-{}y^{2}\bigr]\allowbreak{}-{}\frac{4\bigl(9w^{8}-8w^{6}+10w^{4}+8w^{2}-3\bigr)}{w^{2}(w^{2}-1)^{2}}\,H\allowbreak{}-{}16w^{2}\bigl[\Lambda^{2} \allowbreak {}+{}2\,H^{2}\bigr]\allowbreak{}-{}\frac{4\bigl(3w^{5}+4w^{4}+3w^{3}-8w^{2}+4\bigr)}{w^{2}(w^{2}-1)^{2}}\,G_{ry}\allowbreak{}-{}\frac{8(w^{4}+1)}{w^{2}}\bigl[4\,G_{rh} \allowbreak {}+{}G_{hy}\bigr]\allowbreak{}-{}\frac{4(w^{2}+1)\bigl(w^{6}-3w^{4}+6w^{3}+3w^{2}-1\bigr)}{w^{2}(w^{2}-1)^{2}}\,G_{yr}\allowbreak{}-{}\frac{16(3w^{4}-1)}{w^{2}}\,G_{hr}}

\newentry{20}{\text{Omit }D_2,D_3,D_5\qquad\text{Numerator }(k\cdot v)/(w\cdot v)}
\coef{20}{-1}{0}
\coef{20}{0}{\frac{(w^{2}-1)(3w^{4}+1)}{w^{2}(w^{2}+1)}\allowbreak{}-{}\frac{(w^{2}-1)(3w^{4}+1)}{2w^{3}}\,y}
\coef{20}{1}{\frac{4(w^{2}-1)\bigl(9w^{4}+w^{3}-4w^{2}+w+3\bigr)}{w^{2}(w^{2}+1)}\allowbreak{}-{}\frac{w(w^{2}-1)}{2}\bigl[\pi^{2} \allowbreak {}-{}8\,G_{yr}\bigr]\allowbreak{}-{}\frac{8w^{2}(w^{2}-1)}{w^{2}+1}\,\Lambda\allowbreak{}-{}\frac{(w^{2}-1)\bigl(9w^{6}+4w^{5}+9w^{4}+3w^{2}+4w+3\bigr)}{w^{3}(w^{2}+1)}\,y\allowbreak{}+{}\frac{4(w^{2}-1)(7w^{4}+3)}{w^{2}(w^{2}+1)}\,H\allowbreak{}+{}\frac{16(w^{2}-1)(w^{4}+1)}{w^{2}(w^{2}+1)}\,\log(1+w^2)\allowbreak{}+{}\frac{3(w^{2}-1)^{2}(w^{2}+1)}{w^{3}}\,G_{ry}\allowbreak{}+{}\frac{(w^{2}-1)(w^{4}+1)}{w^{3}}\bigl[y^{2} \allowbreak {}-{}8\,G_{yc}\bigr]\allowbreak{}+{}\frac{2(w^{2}-1)(7w^{4}+3)}{w^{3}}\,G_{yh}\allowbreak{}+{}\frac{2(w^{2}-1)(3w^{4}-1)}{w^{3}}\,G_{hy}}
\coef{20}{2}{\frac{4(w^{2}-1)\bigl(83w^{4}+20w^{3}-68w^{2}+20w+29\bigr)}{w^{2}(w^{2}+1)}\allowbreak{}-{}w(w^{2}-1)\bigl[28\zeta(3) \allowbreak {}-{}2\pi^{2}\log2 \allowbreak {}-{}\pi^{2}\,\Lambda \allowbreak {}+{}2\pi^{2}\,H \allowbreak {}+{}8\,G_{ryr} \allowbreak {}+{}16\,G_{yrr} \allowbreak {}+{}16\,G_{hyr}\bigr]\allowbreak{}-{}\frac{48(w^{2}-1)}{w}\,\log2\allowbreak{}-{}\frac{(w^{2}-1)\bigl(36w^{5}-101w^{4}+36w^{3}-23\bigr)}{12w^{2}(w^{2}+1)}\,\pi^{2}\allowbreak{}-{}\frac{8(w^{2}-1)\bigl(12w^{3}+w^{2}-4w+1\bigr)}{w(w^{2}+1)}\,\Lambda\allowbreak{}-{}\frac{2(w^{2}-1)}{w^{3}(w^{2}+1)}\bigl(33w^{6}+24w^{5}+17w^{4}-16w^{3}-5w^{2}+24w+11\bigr)\,y\allowbreak{}+{}\frac{16(w^{2}-1)(w^{4}+1)}{w^{2}(w^{2}+1)}\bigl[3\log2\,y \allowbreak {}-{}2\,G_{cr} \allowbreak {}-{}2\,G_{cy} \allowbreak {}-{}10\,G_{ch} \allowbreak {}+{}4\,\log^{2}(1+w^2)\bigr]\allowbreak{}-{}\frac{(w^{2}-1)(101w^{4}+23)}{24w^{3}}\,\pi^{2}\,y\allowbreak{}+{}\frac{16(w^{2}-1)(21w^{4}-10w^{2}+9)}{w^{2}(w^{2}+1)}\,H\allowbreak{}+{}\frac{64(w^{2}-1)(3w^{4}-2w^{2}+3)}{w^{2}(w^{2}+1)}\,\log(1+w^2)\allowbreak{}+{}\frac{16w^{2}(w^{2}-1)}{w^{2}+1}\,\Lambda^{2}\allowbreak{}+{}\frac{2(w^{2}-1)^{2}(9w^{2}+8w+9)}{w^{3}}\,G_{ry}\allowbreak{}+{}\frac{32(w^{2}-1)(3w^{4}-1)}{w^{2}(w^{2}+1)}\,G_{rh}\allowbreak{}-{}\frac{64(w^{2}-1)^{2}}{w^{2}}\,G_{rc}\allowbreak{}+{}\frac{8(w^{2}-1)\bigl(3w^{5}+w^{4}+3w^{3}+1\bigr)}{w^{2}(w^{2}+1)}\,G_{yr}\allowbreak{}+{}\frac{2(w^{2}-1)(w^{4}+1)(3w^{2}-8w+3)}{w^{3}(w^{2}+1)}\,y^{2}\allowbreak{}-{}\frac{4(w^{2}-1)(w^{4}+1)}{3w^{3}}\bigl[9\log2\,y^{2} \allowbreak {}+{}36\,G_{yc} \allowbreak {}+{}9\,G_{rhy} \allowbreak {}+{}3\,G_{yyr} \allowbreak {}-{}2\,y^{3} \allowbreak {}-{}12\,G_{ycr} \allowbreak {}-{}12\,G_{ycy} \allowbreak {}-{}60\,G_{ych} \allowbreak {}+{}48\,G_{ycc} \allowbreak {}+{}9\,G_{hry}\bigr]\allowbreak{}+{}\frac{12(w^{2}-1)(7w^{4}+3)}{w^{3}}\,G_{yh}\allowbreak{}+{}\frac{16(w^{2}-1)(5w^{4}+1)}{w^{2}(w^{2}+1)}\,G_{hr}\allowbreak{}+{}\frac{4(w^{2}-1)\bigl(9w^{6}+12w^{5}+9w^{4}-3w^{2}+4w-3\bigr)}{w^{3}(w^{2}+1)}\,G_{hy}\allowbreak{}+{}\frac{16(w^{2}-1)(3w^{4}+1)}{w^{2}(w^{2}+1)}\bigl[3\,H^{2} \allowbreak {}-{}4\,G_{hc}\bigr]\allowbreak{}-{}\frac{6(w^{2}-1)(w^{4}+3)}{w^{3}}\,G_{rry}\allowbreak{}-{}\frac{4(w^{2}-1)(w^{4}-3)}{w^{3}}\bigl[G_{ryy} \allowbreak {}-{}4\,G_{ryc}\bigr]\allowbreak{}-{}\frac{4(w^{2}-1)(7w^{4}-9)}{w^{3}}\,G_{ryh}\allowbreak{}-{}\frac{8(w^{2}-1)^{2}(w^{2}+1)}{w^{3}}\bigl[G_{yry} \allowbreak {}-{}4\,G_{yrc} \allowbreak {}+{}G_{hyy} \allowbreak {}-{}4\,G_{hyc}\bigr]\allowbreak{}-{}\frac{16(w^{2}-1)(3w^{4}-1)}{w^{3}}\,G_{yrh}\allowbreak{}-{}\frac{8(w^{2}-1)(5w^{4}+1)}{w^{3}}\,G_{yhr}\allowbreak{}-{}\frac{16(w^{2}-1)(3w^{4}+1)}{w^{3}}\bigl[3\,G_{yhh} \allowbreak {}-{}2\,G_{yhc} \allowbreak {}+{}G_{\bar1hy}\bigr]\allowbreak{}-{}\frac{8(w^{2}-1)(7w^{4}-3)}{w^{3}}\,G_{hyh}}

\newentry{21}{\text{Omit }D_2,D_3,D_5\qquad\text{Numerator }(\ell\cdot u)/(w\cdot v)}
\coef{21}{-1}{0}
\coef{21}{0}{\frac{(w^{2}-1)^{2}}{w^{2}}\allowbreak{}-{}\frac{(w^{2}-1)(3w^{4}-1)}{2w^{3}}\,y}
\coef{21}{1}{\frac{4(w^{2}-1)(4w^{2}-3)}{w^{2}}\allowbreak{}-{}\frac{w(w^{2}-1)}{2}\bigl[\pi^{2} \allowbreak {}-{}8\,G_{yr}\bigr]\allowbreak{}-{}\frac{(w^{2}-1)\bigl(9w^{4}+2w^{3}-2w-3\bigr)}{w^{3}}\,y\allowbreak{}+{}\frac{8(w^{2}-1)^{2}}{w^{2}}\bigl[H \allowbreak {}+{}\log(1+w^2)\bigr]\allowbreak{}+{}\frac{3(w^{2}-1)(w^{4}+1)}{w^{3}}\,G_{ry}\allowbreak{}+{}\frac{(w^{2}-1)^{2}(w^{2}+1)}{w^{3}}\bigl[y^{2} \allowbreak {}-{}8\,G_{yc}\bigr]\allowbreak{}+{}\frac{2(w^{2}-1)(7w^{4}-3)}{w^{3}}\,G_{yh}\allowbreak{}+{}\frac{2(w^{2}-1)(3w^{4}+1)}{w^{3}}\,G_{hy}}
\coef{21}{2}{\frac{4(w^{2}-1)(45w^{2}-29)}{w^{2}}\allowbreak{}-{}w(w^{2}-1)\bigl[28\zeta(3) \allowbreak {}-{}2\pi^{2}\log2 \allowbreak {}-{}\pi^{2}\,\Lambda \allowbreak {}+{}2\pi^{2}\,H \allowbreak {}+{}8\,G_{ryr} \allowbreak {}+{}16\,G_{yrr} \allowbreak {}+{}16\,G_{hyr}\bigr]\allowbreak{}-{}\frac{(w^{2}-1)(36w^{3}-23w^{2}+23)}{12w^{2}}\,\pi^{2}\allowbreak{}-{}16(w^{2}-1)\,\Lambda\allowbreak{}-{}\frac{2(w^{2}-1)\bigl(33w^{4}+14w^{3}-14w-11\bigr)}{w^{3}}\,y\allowbreak{}+{}\frac{8(w^{2}-1)^{2}}{w^{2}}\bigl[3\log2\,y \allowbreak {}+{}14\,\log(1+w^2) \allowbreak {}+{}2\,G_{hr} \allowbreak {}+{}5\,H^{2} \allowbreak {}-{}8\,G_{hc} \allowbreak {}-{}2\,G_{cr} \allowbreak {}-{}2\,G_{cy} \allowbreak {}-{}10\,G_{ch} \allowbreak {}+{}4\,\log^{2}(1+w^2)\bigr]\allowbreak{}-{}\frac{(w^{2}-1)(101w^{4}-23)}{24w^{3}}\,\pi^{2}\,y\allowbreak{}+{}\frac{8(w^{2}-1)(17w^{2}-13)}{w^{2}}\,H\allowbreak{}+{}\frac{2(w^{2}-1)(w^{4}+1)}{w^{3}}\bigl[9\,G_{ry} \allowbreak {}-{}4\,G_{yry} \allowbreak {}+{}16\,G_{yrc} \allowbreak {}-{}4\,G_{hyy} \allowbreak {}+{}16\,G_{hyc}\bigr]\allowbreak{}+{}\frac{4(w^{2}-1)(2w-1)(3w^{2}+2w+1)}{w^{2}}\,G_{yr}\allowbreak{}+{}\frac{2(w^{2}-1)^{2}(3w^{2}-4w+3)}{w^{3}}\,y^{2}\allowbreak{}-{}\frac{4(w^{2}-1)^{2}(w^{2}+1)}{3w^{3}}\bigl[9\log2\,y^{2} \allowbreak {}+{}36\,G_{yc} \allowbreak {}+{}9\,G_{rhy} \allowbreak {}+{}3\,G_{yyr} \allowbreak {}-{}2\,y^{3} \allowbreak {}-{}12\,G_{ycr} \allowbreak {}-{}12\,G_{ycy} \allowbreak {}-{}60\,G_{ych} \allowbreak {}+{}48\,G_{ycc} \allowbreak {}+{}9\,G_{hry}\bigr]\allowbreak{}+{}\frac{12(w^{2}-1)(7w^{4}-3)}{w^{3}}\,G_{yh}\allowbreak{}+{}\frac{4(w^{2}-1)\bigl(9w^{4}+4w^{3}-4w+3\bigr)}{w^{3}}\,G_{hy}\allowbreak{}-{}\frac{6(w^{2}-1)(w^{4}-3)}{w^{3}}\,G_{rry}\allowbreak{}-{}\frac{4(w^{2}-1)(w^{4}+3)}{w^{3}}\bigl[G_{ryy} \allowbreak {}-{}4\,G_{ryc}\bigr]\allowbreak{}-{}\frac{4(w^{2}-1)(7w^{4}+9)}{w^{3}}\,G_{ryh}\allowbreak{}-{}\frac{16(w^{2}-1)(3w^{4}+1)}{w^{3}}\,G_{yrh}\allowbreak{}-{}\frac{8(w^{2}-1)(5w^{4}-1)}{w^{3}}\,G_{yhr}\allowbreak{}-{}\frac{16(w^{2}-1)(3w^{4}-1)}{w^{3}}\bigl[3\,G_{yhh} \allowbreak {}-{}2\,G_{yhc} \allowbreak {}+{}G_{\bar1hy}\bigr]\allowbreak{}-{}\frac{8(w^{2}-1)(7w^{4}+3)}{w^{3}}\,G_{hyh}}

\newentry{22}{\text{Omit }D_3,D_4,D_6\qquad\text{Numerator }(k\cdot v)/(w\cdot v)}
\coef{22}{-1}{0}
\coef{22}{0}{-\frac{(w^{2}-1)(w^{2}+1)}{w^{2}}\allowbreak{}-{}\frac{(w^{2}-1)^{2}(w^{2}+1)}{2w^{3}}\,y}
\coef{22}{1}{-\frac{4(w^{2}-1)(2w^{2}+w+3)}{w^{2}}\allowbreak{}-{}\frac{w(w^{2}-1)}{2}\,\pi^{2}\allowbreak{}-{}\frac{(w^{2}-1)(w^{2}+1)(3w^{2}-2w-3)}{w^{3}}\,y\allowbreak{}-{}\frac{4(w^{2}-1)(w^{2}+1)}{w^{2}}\,H\allowbreak{}+{}\frac{(w^{2}-1)(w^{4}+3)}{w^{3}}\,G_{ry}\allowbreak{}+{}\frac{2(w^{2}-1)^{2}(w^{2}+1)}{w^{3}}\,G_{yh}\allowbreak{}+{}\frac{2(w^{2}-1)(w^{4}+1)}{w^{3}}\,G_{hy}}
\coef{22}{2}{-\frac{4(w^{2}-1)(9w^{2}+18w+29)}{w^{2}}\allowbreak{}-{}w(w^{2}-1)\bigl[28\zeta(3) \allowbreak {}-{}2\pi^{2}\log2 \allowbreak {}-{}\pi^{2}\,\Lambda \allowbreak {}+{}2\pi^{2}\,H\bigr]\allowbreak{}+{}\frac{8(w^{2}-1)}{w}\bigl[6\log2 \allowbreak {}+{}\Lambda\bigr]\allowbreak{}-{}\frac{(w^{2}-1)(36w^{3}+23w^{2}+23)}{12w^{2}}\,\pi^{2}\allowbreak{}-{}\frac{2(w^{2}-1)\bigl(11w^{4}-10w^{3}+8w^{2}-10w-11\bigr)}{w^{3}}\,y\allowbreak{}-{}\frac{4(w^{2}-1)(w^{2}+1)}{w^{2}}\bigl[6\log2\,y \allowbreak {}+{}G_{yr} \allowbreak {}-{}y^{2} \allowbreak {}+{}2\,H^{2}\bigr]\allowbreak{}-{}\frac{(w^{2}-1)^{2}(w^{2}+1)}{24w^{3}}\bigl[23\pi^{2}\,y \allowbreak {}-{}288\,G_{yh} \allowbreak {}+{}192\,G_{yhh} \allowbreak {}+{}96\,G_{y0y} \allowbreak {}+{}192\,G_{hhy}\bigr]\allowbreak{}-{}\frac{16(w^{2}-1)(2w^{2}+3)}{w^{2}}\,H\allowbreak{}+{}\frac{2(w^{2}-1)\bigl(3w^{4}+4w^{3}+4w+9\bigr)}{w^{3}}\,G_{ry}\allowbreak{}+{}\frac{4(w^{2}-1)(w^{4}+1)}{w^{3}}\bigl[3\,G_{hy} \allowbreak {}-{}2\,G_{hyh}\bigr]\allowbreak{}-{}\frac{2(w^{2}-1)(w^{2}+3)(w^{2}-3)}{w^{3}}\,G_{rry}\allowbreak{}-{}\frac{4(w^{2}-1)(w^{4}+3)}{w^{3}}\,G_{ryh}\allowbreak{}-{}\frac{4(w^{2}-1)(w^{4}-3)}{w^{3}}\bigl[G_{rhy} \allowbreak {}+{}G_{hry}\bigr]}

\newentry{23}{\text{Omit }D_3,D_4,D_6\qquad\text{Numerator }(\ell\cdot u)/(w\cdot v)}
\coef{23}{-1}{0}
\coef{23}{0}{\frac{(w^{2}-1)(w^{2}+1)}{w^{2}}\allowbreak{}-{}\frac{(w^{2}-1)(w^{4}+1)}{2w^{3}}\,y}
\coef{23}{1}{\frac{4(w^{2}-1)(2w^{2}+3)}{w^{2}}\allowbreak{}-{}\frac{w(w^{2}-1)}{2}\,\pi^{2}\allowbreak{}-{}\frac{(w^{2}-1)(w^{4}+1)}{w^{3}}\bigl[3\,y \allowbreak {}-{}2\,G_{yh}\bigr]\allowbreak{}+{}\frac{4(w^{2}-1)(w^{2}+1)}{w^{2}}\,H\allowbreak{}+{}\frac{(w^{2}-1)(w^{4}-3)}{w^{3}}\,G_{ry}\allowbreak{}+{}\frac{2(w^{2}-1)^{2}(w^{2}+1)}{w^{3}}\,G_{hy}}
\coef{23}{2}{\frac{4(w^{2}-1)(13w^{2}+29)}{w^{2}}\allowbreak{}-{}w(w^{2}-1)\bigl[28\zeta(3) \allowbreak {}-{}2\pi^{2}\log2 \allowbreak {}-{}\pi^{2}\,\Lambda \allowbreak {}+{}2\pi^{2}\,H\bigr]\allowbreak{}-{}\frac{(w^{2}-1)(36w^{3}-23w^{2}-23)}{12w^{2}}\,\pi^{2}\allowbreak{}-{}\frac{2(w^{2}-1)\bigl(11w^{4}-2w^{3}+2w+11\bigr)}{w^{3}}\,y\allowbreak{}-{}\frac{(w^{2}-1)(w^{4}+1)}{24w^{3}}\bigl[23\pi^{2}\,y \allowbreak {}-{}288\,G_{yh} \allowbreak {}+{}192\,G_{yhh} \allowbreak {}+{}96\,G_{y0y} \allowbreak {}+{}192\,G_{hhy}\bigr]\allowbreak{}+{}\frac{16(w^{2}-1)(2w^{2}+3)}{w^{2}}\,H\allowbreak{}+{}\frac{2(w^{2}-1)\bigl(3w^{4}+4w^{3}+4w-9\bigr)}{w^{3}}\,G_{ry}\allowbreak{}+{}\frac{4(w^{2}-1)(w^{2}+1)(3w^{2}+2w-3)}{w^{3}}\,G_{hy}\allowbreak{}+{}\frac{8(w^{2}-1)(w^{2}+1)}{w^{2}}\,H^{2}\allowbreak{}-{}\frac{2(w^{2}-1)(w^{4}+9)}{w^{3}}\,G_{rry}\allowbreak{}-{}\frac{4(w^{2}-1)(w^{4}-3)}{w^{3}}\,G_{ryh}\allowbreak{}-{}\frac{4(w^{2}-1)(w^{4}+3)}{w^{3}}\bigl[G_{rhy} \allowbreak {}+{}G_{hry}\bigr]\allowbreak{}-{}\frac{8(w^{2}-1)^{2}(w^{2}+1)}{w^{3}}\,G_{hyh}}

\newentry{24}{\text{Omit }D_3,D_5,D_6\qquad\text{Numerator }(k\cdot v)/(w\cdot v)}
\coef{24}{-1}{0}
\coef{24}{0}{0}
\coef{24}{1}{\frac{w}{6(w^{2}-1)}\bigl[32 \allowbreak {}-{}3\pi^{2}\bigr]}
\coef{24}{2}{\frac{w}{9(w^{2}-1)}\bigl[904 \allowbreak {}-{}252\zeta(3) \allowbreak {}-{}576\log2 \allowbreak {}-{}27\pi^{2} \allowbreak {}+{}18\pi^{2}\log2 \allowbreak {}-{}96\,\Lambda \allowbreak {}+{}9\pi^{2}\,\Lambda\bigr]}

\newentry{25}{\text{Omit }D_3\qquad\text{Numerator }1}
\coef{25}{-1}{0}
\coef{25}{0}{\frac{w^{2}-1}{w}\,y}
\coef{25}{1}{4(w^{2}-1)\bigl[1 \allowbreak {}+{}2\,\Lambda\bigr]\allowbreak{}-{}\frac{w^{2}-1}{w}\bigl[4\,y \allowbreak {}-{}6\,G_{ry} \allowbreak {}-{}8\,G_{yr} \allowbreak {}+{}y^{2} \allowbreak {}-{}4\,G_{yh}\bigr]\allowbreak{}-{}\frac{4(w^{2}-1)(w^{2}+1)}{w^{2}}\,H}
\coef{25}{2}{-\frac{8(w^{2}-1)(6w-1)}{w}\allowbreak{}-{}\frac{4}{3w^{2}}\bigl(3k^{2}w^{2}-12q^{2}w^{4}-24q^{2}w^{2}-12q^{2}-w^{4}+w^{2}\bigr)\,\pi^{2}\allowbreak{}-{}16(w^{2}-1)\bigl[4\,\Lambda \allowbreak {}+{}\Lambda^{2}\bigr]\allowbreak{}-{}\frac{4(w^{2}-1)(w^{2}+8w+1)}{w^{2}}\,y\allowbreak{}+{}\frac{w^{2}-1}{4w}\bigl[13\pi^{2}\,y \allowbreak {}+{}160\,G_{ry} \allowbreak {}+{}224\,G_{yr} \allowbreak {}+{}48\log2\,y^{2} \allowbreak {}+{}416\,G_{yh} \allowbreak {}-{}256\,G_{yc} \allowbreak {}-{}112\,G_{rry} \allowbreak {}-{}64\,G_{ryr} \allowbreak {}-{}48\,G_{ryy} \allowbreak {}-{}288\,G_{ryh} \allowbreak {}+{}256\,G_{ryc} \allowbreak {}-{}128\,G_{yrr} \allowbreak {}-{}32\,G_{yry} \allowbreak {}+{}16\,G_{yyr} \allowbreak {}+{}16\,y^{3} \allowbreak {}-{}192\,G_{yhr} \allowbreak {}-{}64\,G_{y0h}\bigr]\allowbreak{}+{}\frac{8(w^{2}-1)(w^{2}+1)}{w^{2}}\bigl[7\,H \allowbreak {}+{}4\,\log(1+w^2)\bigr]\allowbreak{}-{}\frac{16(w^{2}-1)(6w^{2}+1)}{w^{2}}\,G_{rh}\allowbreak{}-{}\frac{4(w^{2}-1)(2w^{2}-w+2)}{w^{2}}\,y^{2}\allowbreak{}+{}\frac{32(w^{2}-1)}{w^{2}}\,G_{hr}\allowbreak{}-{}\frac{4(w^{2}-1)(5w^{2}+1)}{w^{2}}\,H^{2}}

\newentry{26}{\text{Omit }D_3\qquad\text{Numerator }D_3}
\coef{26}{-1}{0}
\coef{26}{0}{-4(w^{2}-1)\,\Lambda\allowbreak{}+{}\frac{w^{2}-1}{w}\bigl[y \allowbreak {}+{}2\,G_{y0}\bigr]\allowbreak{}+{}\frac{2(w^{2}-1)(w^{2}+1)}{w^{2}}\,H}
\coef{26}{1}{\frac{2(w^{2}-1)}{3}\bigl[6 \allowbreak {}-{}\pi^{2} \allowbreak {}+{}36\,\Lambda \allowbreak {}+{}12\,\Lambda^{2}\bigr]\allowbreak{}-{}\frac{2(w^{2}-1)}{3w}\bigl[6\,y \allowbreak {}+{}\pi^{2}\,y \allowbreak {}+{}15\,G_{ry} \allowbreak {}+{}36\,G_{yr} \allowbreak {}+{}42\,G_{yh} \allowbreak {}+{}6\,G_{ry0} \allowbreak {}+{}12\,G_{y0r} \allowbreak {}+{}24\,G_{y0h}\bigr]\allowbreak{}-{}\frac{12(w^{2}-1)(w^{2}+1)}{w^{2}}\,H\allowbreak{}+{}\frac{8(w^{2}-1)(6w^{2}+1)}{w^{2}}\,G_{rh}\allowbreak{}+{}\frac{(w^{2}-1)(4w^{2}-w+4)}{w^{2}}\,y^{2}\allowbreak{}-{}\frac{16(w^{2}-1)}{w^{2}}\,G_{hr}\allowbreak{}+{}\frac{2(w^{2}-1)(5w^{2}+1)}{w^{2}}\,H^{2}}
\coef{26}{2}{-\frac{8(w^{2}-1)(6w-1)}{w}\allowbreak{}+{}\frac{w^{2}-1}{3}\bigl[240\zeta(3) \allowbreak {}-{}24\pi^{2}\log2 \allowbreak {}+{}12\pi^{2}\,\ell_{\mathfrak q} \allowbreak {}-{}384\,\Lambda \allowbreak {}-{}51\pi^{2}\,\Lambda \allowbreak {}-{}144\,\Lambda^{2} \allowbreak {}-{}32\,\Lambda^{3} \allowbreak {}-{}144\,G_{rhy} \allowbreak {}+{}384\,G_{r0c}\bigr]\allowbreak{}-{}\frac{4}{w^{2}}\bigl(k^{2}w^{2}-4q^{2}w^{4}-8q^{2}w^{2}-4q^{2}-w^{4}+w^{2}\bigr)\,\pi^{2}\allowbreak{}-{}\frac{4(w^{2}-1)(w^{2}+8w+1)}{w^{2}}\,y\allowbreak{}-{}\frac{w^{2}-1}{12w}\bigl[480\zeta(3)\,y \allowbreak {}-{}71\pi^{2}\,y \allowbreak {}-{}1248\,G_{ry} \allowbreak {}-{}16\pi^{2}\,G_{ry} \allowbreak {}-{}2208\,G_{yr} \allowbreak {}-{}78\pi^{2}\,G_{yr} \allowbreak {}-{}144\log2\,y^{2} \allowbreak {}-{}2784\,G_{yh} \allowbreak {}-{}78\pi^{2}\,G_{yh} \allowbreak {}+{}768\,G_{yc} \allowbreak {}-{}576\,G_{ryr} \allowbreak {}-{}1440\,G_{ryh} \allowbreak {}+{}768\,G_{ryc} \allowbreak {}-{}1152\,G_{yrr} \allowbreak {}-{}1728\,G_{yrh} \allowbreak {}-{}1344\,G_{yhr} \allowbreak {}-{}2112\,G_{yhh} \allowbreak {}-{}96\,G_{rry0} \allowbreak {}-{}192\,G_{ry0r} \allowbreak {}-{}384\,G_{ry0h} \allowbreak {}-{}384\,G_{y0rr} \allowbreak {}-{}1536\,G_{y0rh} \allowbreak {}-{}768\,G_{y0hr} \allowbreak {}-{}2304\,G_{y0hh} \allowbreak {}-{}384\,G_{y00y} \allowbreak {}+{}1536\,G_{y00c}\bigr]\allowbreak{}+{}\frac{8(w^{2}-1)(w^{2}+1)}{w^{2}}\bigl[11\,H \allowbreak {}+{}4\,\log(1+w^2) \allowbreak {}-{}12\,G_{yyh} \allowbreak {}+{}8\,G_{yyc} \allowbreak {}-{}3\,G_{h0y} \allowbreak {}+{}8\,G_{h0c}\bigr]\allowbreak{}+{}\frac{(w^{2}-1)(59w^{2}+27)}{6w^{2}}\,\pi^{2}\,H\allowbreak{}-{}\frac{48(w^{2}-1)(6w^{2}+1)}{w^{2}}\,G_{rh}\allowbreak{}-{}\frac{4(w^{2}-1)(6w^{2}-w+6)}{w^{2}}\,y^{2}\allowbreak{}+{}\frac{32(w^{2}-1)}{w^{2}}\bigl[3\,G_{hr} \allowbreak {}+{}2\,G_{hrr} \allowbreak {}-{}\pi^{2}\,\mathrm E_{-2;1}(\mathfrak q^2)\bigr]\allowbreak{}-{}\frac{12(w^{2}-1)(5w^{2}+1)}{w^{2}}\,H^{2}\allowbreak{}-{}\frac{12(w^{2}-1)(4w-3)}{w}\,G_{rry}\allowbreak{}-{}\frac{16(w^{2}-1)(w^{2}+2)}{w^{2}}\,G_{rrh}\allowbreak{}+{}\frac{4(w^{2}-1)(24w^{2}+5w-8)}{w^{2}}\,G_{ryy}\allowbreak{}-{}\frac{64(w^{2}-1)(3w^{2}-1)}{w^{2}}\,G_{rhr}\allowbreak{}-{}\frac{16(w^{2}-1)(19w^{2}+1)}{w^{2}}\,G_{rhh}\allowbreak{}-{}\frac{8(w^{2}-1)(4w^{2}+w+4)}{w^{2}}\,G_{yry}\allowbreak{}-{}\frac{4(w^{2}-1)(8w^{2}-w+8)}{w^{2}}\,G_{yyr}\allowbreak{}-{}\frac{4(w^{2}-1)(2w+1)(w+2)}{3w^{2}}\,y^{3}\allowbreak{}+{}\frac{8(w^{2}-1)(11w^{2}+3)}{w^{2}}\,G_{hrh}\allowbreak{}+{}\frac{64(w^{2}-1)^{2}}{w^{2}}\bigl[G_{hyy} \allowbreak {}+{}2\pi^{2}\,\mathrm E_{-2;1}(\mathfrak q^8)\bigr]\allowbreak{}-{}\frac{32(w^{2}-1)(3w^{2}-4)}{w^{2}}\,G_{hhr}\allowbreak{}+{}\frac{8(w^{2}-1)(7w^{2}+1)}{3w^{2}}\,H^{3}\allowbreak{}-{}\frac{16(w^{2}-1)(w^{2}-17)}{w^{2}}\,\pi^{2}\,\mathrm E_{-2;1}(\mathfrak q^4)}

\newentry{27}{\text{Omit }D_3\qquad\text{Numerator }D_3^2}
\coef{27}{-1}{0}
\coef{27}{0}{1\allowbreak{}-{}\frac{8w^{4}-15w^{2}+9}{(w^{2}-1)}\,\Lambda\allowbreak{}+{}\frac{w^{2}-1}{2w}\bigl[2\,y \allowbreak {}+{}9\,G_{y0}\bigr]\allowbreak{}+{}\frac{(w^{2}+1)(4w^{4}-7w^{2}+4)}{w^{2}(w^{2}-1)}\,H}
\coef{27}{1}{-4(w+2)(w-2)\allowbreak{}-{}\frac{1}{3w^{2}(w^{2}-1)}\bigl(6k^{2}w^{4}-6k^{2}w^{2}+12kqw^{6}+12kqw^{4}-12kqw^{2}-12kq+24q^{2}w^{6}+24q^{2}w^{4}-24q^{2}w^{2}-24q^{2}+4w^{6}-9w^{4}+3w^{2}\bigr)\,\pi^{2}\allowbreak{}+{}\frac{2(24w^{4}-53w^{2}+23)}{(w^{2}-1)}\,\Lambda\allowbreak{}-{}\frac{w^{2}-1}{2w}\bigl[8\,y \allowbreak {}+{}3\pi^{2}\,y \allowbreak {}+{}52\,G_{ry} \allowbreak {}+{}18\,G_{ry0} \allowbreak {}+{}36\,G_{y0r} \allowbreak {}+{}72\,G_{y0h}\bigr]\allowbreak{}-{}\frac{2\bigl(14w^{6}-25w^{4}-5w^{2}+10\bigr)}{w^{2}(w^{2}-1)}\,H\allowbreak{}+{}\frac{2(8w^{4}-15w^{2}+9)}{(w^{2}-1)}\,\Lambda^{2}\allowbreak{}+{}\frac{8\bigl(12w^{6}-21w^{4}+9w^{2}+2\bigr)}{w^{2}(w^{2}-1)}\,G_{rh}\allowbreak{}-{}\frac{4(3w^{2}-4)(4w^{2}-3)}{w(w^{2}-1)}\,G_{yr}\allowbreak{}+{}\frac{(w^{2}-1)(8w^{2}-w+8)}{w^{2}}\,y^{2}\allowbreak{}-{}\frac{4(13w^{4}-27w^{2}+13)}{w(w^{2}-1)}\,G_{yh}\allowbreak{}-{}\frac{4(7w^{4}-17w^{2}+8)}{w^{2}(w^{2}-1)}\,G_{hr}\allowbreak{}+{}\frac{4\bigl(5w^{6}-8w^{4}+4w^{2}+1\bigr)}{w^{2}(w^{2}-1)}\,H^{2}}
\coef{27}{2}{-\frac{4\bigl(78w^{5}-6w^{4}-243w^{3}-16w^{2}+165w-6\bigr)}{3w(w^{2}-1)}\allowbreak{}+{}\frac{4(8w^{4}-15w^{2}+9)}{3(w^{2}-1)}\bigl[15\zeta(3) \allowbreak {}-{}2\,\Lambda^{3}\bigr]\allowbreak{}-{}\frac{1}{12kw^{2}(w^{2}-1)}\bigl(16k^{3}w^{6}+80k^{3}w^{4}-80k^{3}w^{2}-16k^{3}+224k^{2}qw^{6}+224k^{2}qw^{4}-224k^{2}qw^{2}-224k^{2}q+384kq^{2}w^{6}+384kq^{2}w^{4}-384kq^{2}w^{2}-384kq^{2}-32kw^{6}+17kw^{4}-49kw^{2}+16k+64qw^{6}-64qw^{4}-64qw^{2}+64q\bigr)\,\pi^{2}\allowbreak{}-{}\frac{8}{w^{2}}\bigl(k^{2}w^{2}+2kqw^{4}+4kqw^{2}+2kq+4q^{2}w^{4}+8q^{2}w^{2}+4q^{2}+2w^{4}-2w^{2}\bigr)\,\pi^{2}\log2\allowbreak{}+{}\frac{8}{3w^{2}}\bigl(k^{2}w^{2}+2kqw^{4}+4kqw^{2}+2kq+4q^{2}w^{4}+8q^{2}w^{2}+4q^{2}+3w^{4}-3w^{2}\bigr)\,\pi^{2}\,\ell_{\mathfrak q}\allowbreak{}+{}\frac{4(12w^{4}-47w^{2}+13)}{(w^{2}-1)}\,\Lambda\allowbreak{}-{}\frac{1}{12w^{2}(w^{2}-1)}\bigl(32k^{2}w^{4}-32k^{2}w^{2}+64kqw^{6}+64kqw^{4}-64kqw^{2}-64kq+128q^{2}w^{6}+128q^{2}w^{4}-128q^{2}w^{2}-128q^{2}+408w^{6}-777w^{4}+447w^{2}\bigr)\,\pi^{2}\,\Lambda\allowbreak{}+{}\frac{4(w^{2}-1)(w^{2}+20w+1)}{w^{2}}\,y\allowbreak{}-{}\frac{w^{2}-1}{8w}\bigl[720\zeta(3)\,y \allowbreak {}-{}24\pi^{2}\,G_{ry} \allowbreak {}-{}117\pi^{2}\,G_{yr} \allowbreak {}-{}96\log2\,y^{2} \allowbreak {}-{}117\pi^{2}\,G_{yh} \allowbreak {}+{}512\,G_{yc} \allowbreak {}+{}1536\,G_{ryc} \allowbreak {}-{}144\,G_{rry0} \allowbreak {}-{}288\,G_{ry0r} \allowbreak {}-{}576\,G_{ry0h} \allowbreak {}-{}576\,G_{y0rr} \allowbreak {}-{}2304\,G_{y0rh} \allowbreak {}-{}1152\,G_{y0hr} \allowbreak {}-{}3456\,G_{y0hh} \allowbreak {}-{}576\,G_{y00y} \allowbreak {}+{}2304\,G_{y00c}\bigr]\allowbreak{}+{}\frac{71w^{4}-158w^{2}+71}{12w(w^{2}-1)}\,\pi^{2}\,y\allowbreak{}-{}\frac{4\bigl(22w^{6}-77w^{4}+31w^{2}+2\bigr)}{w^{2}(w^{2}-1)}\,H\allowbreak{}+{}\frac{236w^{6}-325w^{4}+59w^{2}+108}{12w^{2}(w^{2}-1)}\,\pi^{2}\,H\allowbreak{}-{}\frac{32(w^{2}-1)(w^{2}+1)}{w^{2}}\bigl[\log(1+w^2) \allowbreak {}+{}6\,G_{yyh} \allowbreak {}-{}4\,G_{yyc}\bigr]\allowbreak{}-{}\frac{4(24w^{4}-53w^{2}+23)}{(w^{2}-1)}\,\Lambda^{2}\allowbreak{}-{}\frac{8\bigl(w^{4}-5w^{3}-4w^{2}+5w+1\bigr)}{w^{2}}\,G_{ry}\allowbreak{}-{}\frac{16\bigl(30w^{6}-70w^{4}+37w^{2}-3\bigr)}{w^{2}(w^{2}-1)}\,G_{rh}\allowbreak{}+{}\frac{4(41w^{4}-76w^{2}+41)}{w(w^{2}-1)}\,G_{yr}\allowbreak{}-{}\frac{4(w^{2}-1)(2w^{2}-w+2)}{w^{2}}\,y^{2}\allowbreak{}+{}\frac{4(53w^{4}-100w^{2}+53)}{w(w^{2}-1)}\,G_{yh}\allowbreak{}-{}\frac{8\bigl(16w^{6}-51w^{4}+41w^{2}-12\bigr)}{w^{2}(w^{2}-1)}\,G_{hr}\allowbreak{}-{}\frac{8(w^{4}-4w^{2}+1)}{w^{2}}\,G_{hy}\allowbreak{}-{}\frac{4\bigl(37w^{6}-95w^{4}+49w^{2}-3\bigr)}{w^{2}(w^{2}-1)}\,H^{2}\allowbreak{}+{}\frac{64(w^{2}+w-1)(w^{2}-w-1)}{w^{2}}\,G_{0c}\allowbreak{}-{}\frac{4\bigl(24w^{5}-25w^{4}-44w^{3}+50w^{2}+28w-25\bigr)}{w(w^{2}-1)}\,G_{rry}\allowbreak{}-{}\frac{32\bigl(w^{6}+2w^{4}-w^{2}+2\bigr)}{w^{2}(w^{2}-1)}\,G_{rrh}\allowbreak{}+{}\frac{8(3w^{2}-4)(4w^{2}-3)}{w(w^{2}-1)}\bigl[G_{ryr} \allowbreak {}+{}2\,G_{yrr}\bigr]\allowbreak{}+{}\frac{4(w^{2}-1)(48w^{2}+13w-16)}{w^{2}}\,G_{ryy}\allowbreak{}+{}\frac{8(37w^{4}-75w^{2}+37)}{w(w^{2}-1)}\,G_{ryh}\allowbreak{}-{}\frac{32\bigl(12w^{6}-27w^{4}+21w^{2}-4\bigr)}{w^{2}(w^{2}-1)}\,G_{rhr}\allowbreak{}-{}\frac{16(6w^{4}-11w^{2}+7)}{(w^{2}-1)}\,G_{rhy}\allowbreak{}-{}\frac{32\bigl(19w^{6}-34w^{4}+20w^{2}+1\bigr)}{w^{2}(w^{2}-1)}\,G_{rhh}\allowbreak{}+{}\frac{64(4w^{4}-7w^{2}+5)}{(w^{2}-1)}\,G_{r0c}\allowbreak{}-{}\frac{8(w^{2}-1)(8w^{2}+w+8)}{w^{2}}\,G_{yry}\allowbreak{}+{}\frac{16(15w^{4}-32w^{2}+15)}{w(w^{2}-1)}\,G_{yrh}\allowbreak{}-{}\frac{4(w^{2}-1)(16w^{2}-w+16)}{w^{2}}\,G_{yyr}\allowbreak{}-{}\frac{4(w^{2}-1)(4w^{2}+13w+4)}{3w^{2}}\,y^{3}\allowbreak{}+{}\frac{16(15w^{4}-31w^{2}+15)}{w(w^{2}-1)}\,G_{yhr}\allowbreak{}+{}\frac{16(19w^{4}-40w^{2}+19)}{w(w^{2}-1)}\,G_{yhh}\allowbreak{}+{}\frac{16(7w^{4}-17w^{2}+8)}{w^{2}(w^{2}-1)}\,G_{hrr}\allowbreak{}+{}\frac{16\bigl(11w^{6}-23w^{4}+w^{2}+3\bigr)}{w^{2}(w^{2}-1)}\,G_{hrh}\allowbreak{}+{}\frac{128(w^{2}-1)^{2}}{w^{2}}\bigl[G_{hyy} \allowbreak {}+{}2\pi^{2}\,\mathrm E_{-2;1}(\mathfrak q^8)\bigr]\allowbreak{}-{}\frac{32\bigl(6w^{6}-19w^{4}+23w^{2}-8\bigr)}{w^{2}(w^{2}-1)}\,G_{hhr}\allowbreak{}+{}\frac{16\bigl(7w^{6}-10w^{4}+8w^{2}+1\bigr)}{3w^{2}(w^{2}-1)}\,H^{3}\allowbreak{}-{}\frac{16(w^{2}+1)(3w^{4}-5w^{2}+3)}{w^{2}(w^{2}-1)}\,G_{h0y}\allowbreak{}+{}\frac{64(w^{2}+1)(2w^{4}-3w^{2}+2)}{w^{2}(w^{2}-1)}\,G_{h0c}\allowbreak{}-{}\frac{64(w^{2}-1)}{w^{2}}\,\pi^{2}\,\mathrm E_{-2;1}(\mathfrak q^2)\allowbreak{}-{}\frac{32(w^{2}-1)(w^{2}-17)}{w^{2}}\,\pi^{2}\,\mathrm E_{-2;1}(\mathfrak q^4)\allowbreak{}-{}\frac{16(w^{2}-1)(k+4q)(w^{2}+1)}{kw^{2}}\,\mathcal E_{-1;2}\allowbreak{}+{}\frac{32(w^{2}-1)^{2}}{k^{2}w^{2}}\,\mathcal E_{-2;1}\allowbreak{}+{}\frac{16(k+2qw^{2}+2q)(kw^{2}+2qw^{2}+2q)}{w^{2}}\,\mathcal E_{0;3}}

\newentry{28}{\text{Omit }D_3\qquad\text{Numerator }(k\cdot v)^2}
\coef{28}{-1}{\frac{w}{2(w^{2}-1)}\,y}
\coef{28}{0}{-\frac{10w^{2}}{(w^{2}-1)}\allowbreak{}-{}\frac{w}{2(w^{2}-1)}\bigl[12\,y \allowbreak {}-{}6\,G_{ry} \allowbreak {}+{}y^{2} \allowbreak {}+{}4\,G_{yh}\bigr]\allowbreak{}+{}\frac{4(w^{2}+1)}{(w^{2}-1)}\bigl[H \allowbreak {}+{}2\,\log(1+w^2)\bigr]}
\coef{28}{1}{-\frac{4w(8w+9)}{(w^{2}-1)}\allowbreak{}-{}\frac{1}{(w^{2}-1)^{2}}\bigl(k^{2}w^{4}+k^{2}+16kqw^{4}+32kqw^{2}+16kq+56q^{2}w^{4}+112q^{2}w^{2}+56q^{2}+w^{4}-1\bigr)\,\pi^{2}\allowbreak{}+{}\frac{40w^{2}}{(w^{2}-1)}\,\Lambda\allowbreak{}+{}\frac{2(5w^{2}+14w+5)}{(w^{2}-1)}\,y\allowbreak{}+{}\frac{w}{24(w^{2}-1)}\bigl[71\pi^{2}\,y \allowbreak {}-{}288\,G_{yr} \allowbreak {}+{}144\log2\,y^{2} \allowbreak {}+{}1440\,G_{yh} \allowbreak {}-{}2304\,G_{yc} \allowbreak {}-{}336\,G_{rry} \allowbreak {}-{}144\,G_{ryy} \allowbreak {}-{}672\,G_{ryh} \allowbreak {}+{}768\,G_{ryc} \allowbreak {}-{}96\,G_{yry} \allowbreak {}-{}192\,G_{yrh} \allowbreak {}+{}48\,G_{yyr} \allowbreak {}+{}48\,y^{3} \allowbreak {}+{}192\,G_{yh0}\bigr]\allowbreak{}-{}\frac{16(3w^{2}+2)}{(w^{2}-1)}\,H\allowbreak{}+{}\frac{4(2w^{2}+7w+2)}{(w^{2}-1)}\,G_{ry}\allowbreak{}+{}\frac{2(w^{2}+1)}{(w^{2}-1)}\bigl[14\,G_{rh} \allowbreak {}+{}8\,G_{hy} \allowbreak {}+{}19\,H^{2} \allowbreak {}-{}32\,G_{hc} \allowbreak {}-{}8\,G_{cr} \allowbreak {}-{}8\,G_{cy} \allowbreak {}-{}40\,G_{ch} \allowbreak {}+{}16\,\log^{2}(1+w^2)\bigr]\allowbreak{}-{}\frac{2(4w^{2}-3w+4)}{(w^{2}-1)}\,y^{2}}
\coef{28}{2}{-\frac{8w(38w+21)}{(w^{2}-1)}\allowbreak{}+{}\frac{w}{24(w^{2}-1)}\bigl[10368\log2 \allowbreak {}-{}900\zeta(3)\,y \allowbreak {}+{}12\pi^{2}\,y \allowbreak {}+{}192\pi^{2}\log2\,y \allowbreak {}+{}42\pi^{2}\,G_{ry} \allowbreak {}+{}96\pi^{2}\,G_{yr} \allowbreak {}-{}1728\log2\,y^{2} \allowbreak {}-{}864\log^{2}2\,y^{2} \allowbreak {}+{}13\pi^{2}\,y^{2} \allowbreak {}-{}7296\,G_{yh} \allowbreak {}-{}252\pi^{2}\,G_{yh} \allowbreak {}-{}1344\,G_{ryy} \allowbreak {}+{}1728\log2\,G_{ryy} \allowbreak {}-{}5952\,G_{ryh} \allowbreak {}+{}7680\,G_{ryc} \allowbreak {}+{}1152\,G_{yrr} \allowbreak {}+{}1152\log2\,G_{yry} \allowbreak {}-{}5376\,G_{yrh} \allowbreak {}-{}576\,G_{yyr} \allowbreak {}-{}576\log2\,G_{yyr} \allowbreak {}+{}768\,G_{yhr} \allowbreak {}-{}4608\,G_{yhy} \allowbreak {}-{}21888\,G_{yhh} \allowbreak {}+{}18432\,G_{yhc} \allowbreak {}+{}4608\,G_{ycr} \allowbreak {}+{}4608\,G_{ycy} \allowbreak {}+{}23040\,G_{ych} \allowbreak {}-{}18432\,G_{ycc} \allowbreak {}+{}1056\,G_{rrry} \allowbreak {}+{}672\,G_{rryy} \allowbreak {}+{}2880\,G_{rryh} \allowbreak {}-{}3072\,G_{rryc} \allowbreak {}+{}192\,G_{ryry} \allowbreak {}+{}1920\,G_{ryrh} \allowbreak {}+{}288\,G_{ryyr} \allowbreak {}-{}2112\,G_{ryyy} \allowbreak {}+{}384\,G_{ryhr} \allowbreak {}+{}1536\,G_{ryhy} \allowbreak {}+{}8064\,G_{ryhh} \allowbreak {}-{}6144\,G_{ryhc} \allowbreak {}-{}1536\,G_{rycr} \allowbreak {}-{}1536\,G_{rycy} \allowbreak {}-{}7680\,G_{rych} \allowbreak {}+{}6144\,G_{rycc} \allowbreak {}-{}768\,G_{yrry} \allowbreak {}-{}1920\,G_{yrrh} \allowbreak {}+{}192\,G_{yryr} \allowbreak {}+{}1152\,G_{yryy} \allowbreak {}+{}1536\,G_{yrhr} \allowbreak {}-{}384\,G_{yrhy} \allowbreak {}-{}96\,G_{yyrr} \allowbreak {}-{}1344\,G_{yyry} \allowbreak {}+{}384\,G_{yyyr} \allowbreak {}-{}24\,y^{4} \allowbreak {}-{}2304\,G_{yyyh} \allowbreak {}+{}3072\,G_{yyyc} \allowbreak {}-{}1152\,G_{yhrh} \allowbreak {}-{}1536\,G_{yhhh} \allowbreak {}-{}768\,G_{yh0r} \allowbreak {}-{}384\,G_{yh0y} \allowbreak {}+{}3072\pi^{2}\,\mathrm E_{-1,-2;1;2}^{-1,1}(\mathfrak q^2) \allowbreak {}-{}43008\pi^{2}\,\mathrm E_{-1,-2;1;2}^{1,-1}(\mathfrak q) \allowbreak {}+{}73728\pi^{2}\,\mathrm E_{-1,-2;1;2}^{1,-1}(\mathfrak q^2) \allowbreak {}-{}43008\pi^{2}\,\mathrm E_{-1,-2;1;2}(\mathfrak q) \allowbreak {}+{}67584\pi^{2}\,\mathrm E_{-1,-2;1;2}(\mathfrak q^2) \allowbreak {}-{}24576\pi^{2}\,\mathrm E_{-1,-2;1;2}(\mathfrak q^4) \allowbreak {}-{}98304\pi^{2}\,\operatorname{Re}\mathrm E_{-1,-2;1;2}^{1,i}(\mathfrak q) \allowbreak {}+{}96\pi^{2}\,\mathcal E_{1;2} \allowbreak {}-{}384\pi^{2}\,\ell_{\mathfrak q}\,\mathcal E_{0;1}\bigr]\allowbreak{}-{}\frac{1}{6k(w^{2}-1)^{2}}\bigl(44k^{3}w^{4}+48k^{3}w^{2}+44k^{3}+256k^{2}qw^{4}+512k^{2}qw^{2}+256k^{2}q+672kq^{2}w^{4}+1344kq^{2}w^{2}+672kq^{2}+287kw^{4}-243kw^{2}-44k+224qw^{4}-224q\bigr)\,\pi^{2}\allowbreak{}-{}\frac{4}{(w^{2}-1)^{2}}\bigl(k^{2}w^{4}+k^{2}+16kqw^{4}+32kqw^{2}+16kq+56q^{2}w^{4}+112q^{2}w^{2}+56q^{2}+w^{4}-1\bigr)\,\pi^{2}\log2\allowbreak{}+{}\frac{2}{3(w^{2}-1)^{2}}\bigl(2k^{2}w^{4}+2k^{2}+32kqw^{4}+64kqw^{2}+32kq+112q^{2}w^{4}+224q^{2}w^{2}+112q^{2}+3w^{4}-3\bigr)\bigl[\pi^{2}\,\ell_{\mathfrak q} \allowbreak {}-{}\pi^{2}\,\Lambda\bigr]\allowbreak{}+{}\frac{24w(10w+3)}{(w^{2}-1)}\,\Lambda\allowbreak{}+{}\frac{8(4w^{2}-23w+4)}{(w^{2}-1)}\,y\allowbreak{}-{}\frac{w^{2}+1}{3(w^{2}-1)}\bigl[360\log2\,y \allowbreak {}-{}17\pi^{2}\,H \allowbreak {}-{}672\,\log(1+w^2) \allowbreak {}-{}62\pi^{2}\,\log(1+w^2) \allowbreak {}+{}288\log2\,G_{ry} \allowbreak {}+{}576\log2\,G_{hy} \allowbreak {}-{}576\log2\,G_{cy} \allowbreak {}-{}120\,G_{rrh} \allowbreak {}+{}384\,G_{rhr} \allowbreak {}-{}24\,G_{rhy} \allowbreak {}+{}576\,G_{rhh} \allowbreak {}-{}576\,G_{rhc} \allowbreak {}-{}480\,G_{yyh} \allowbreak {}+{}576\,G_{yyc} \allowbreak {}-{}24\,G_{hry} \allowbreak {}+{}312\,G_{hrh} \allowbreak {}+{}96\,G_{hyr} \allowbreak {}-{}384\,G_{hyy} \allowbreak {}+{}528\,G_{hhr} \allowbreak {}+{}360\,G_{hhy} \allowbreak {}-{}416\,H^{3} \allowbreak {}-{}2112\,G_{hhc} \allowbreak {}-{}384\,G_{hcr} \allowbreak {}-{}384\,G_{hcy} \allowbreak {}-{}1920\,G_{hch} \allowbreak {}+{}1536\,G_{hcc} \allowbreak {}-{}576\,G_{0rc} \allowbreak {}-{}192\,G_{crr} \allowbreak {}-{}384\,G_{crh} \allowbreak {}-{}96\,G_{cyr} \allowbreak {}-{}576\,G_{chr} \allowbreak {}-{}2304\,G_{chh} \allowbreak {}+{}1536\,G_{chc} \allowbreak {}-{}768\,G_{c1y} \allowbreak {}+{}384\,G_{ccr} \allowbreak {}+{}384\,G_{ccy} \allowbreak {}+{}1920\,G_{cch} \allowbreak {}-{}256\,\log^{3}(1+w^2) \allowbreak {}+{}48\pi^{2}\,\mathrm E_{-2;1}(\mathfrak q^2) \allowbreak {}-{}384\pi^{2}\,\mathrm E_{-2;1}(\mathfrak q^4)\bigr]\allowbreak{}-{}\frac{8(13w^{2}+5)}{(w^{2}-1)}\,H\allowbreak{}-{}\frac{80w^{2}}{(w^{2}-1)}\,\Lambda^{2}\allowbreak{}+{}\frac{8(3w^{2}+9w+7)}{(w^{2}-1)}\,G_{ry}\allowbreak{}-{}\frac{8(w^{2}-11)}{(w^{2}-1)}\,G_{rh}\allowbreak{}-{}\frac{4(5w^{2}+48w+5)}{(w^{2}-1)}\,G_{yr}\allowbreak{}-{}\frac{4(w^{2}+7w+1)}{(w^{2}-1)}\,y^{2}\allowbreak{}-{}\frac{32(7w^{2}+5)}{(w^{2}-1)}\,G_{hr}\allowbreak{}-{}16\,G_{hy}\allowbreak{}-{}192\,G_{0c}\allowbreak{}-{}\frac{4(15w^{2}+23)}{(w^{2}-1)}\,H^{2}\allowbreak{}+{}\frac{8(5w^{2}-11w+5)}{(w^{2}-1)}\,G_{rry}\allowbreak{}-{}\frac{8(2w^{2}-3w+2)}{(w^{2}-1)}\,G_{ryr}\allowbreak{}+{}\frac{48(w^{2}-w+1)}{(w^{2}-1)}\,G_{yry}\allowbreak{}+{}\frac{8(2w^{2}+13w+2)}{3(w^{2}-1)}\,y^{3}\allowbreak{}-{}\frac{64(k+7q)(w^{2}+1)}{k(w^{2}-1)}\,\mathcal E_{-1;2}\allowbreak{}+{}\frac{224}{k^{2}}\,\mathcal E_{-2;1}\allowbreak{}+{}\frac{8}{(w^{2}-1)^{2}}\bigl(k^{2}w^{4}+k^{2}+16kqw^{4}+32kqw^{2}+16kq+56q^{2}w^{4}+112q^{2}w^{2}+56q^{2}\bigr)\,\mathcal E_{0;3}}

\newentry{30}{\text{Omit }D_6\qquad\text{Numerator }D_6^2}
\coef{30}{-1}{0}
\coef{30}{0}{\frac{2\bigl(3w^{6}-9w^{4}+10w^{2}-3\bigr)}{3(w^{2}-1)^{2}}\allowbreak{}+{}\frac{q(w^{2}+1)^{2}\bigl(kw^{2}+4qw^{4}-4qw^{2}+4q\bigr)}{2w^{2}(w^{2}-1)^{2}}\,\pi^{2}\allowbreak{}-{}\frac{w^{2}-1}{w}\,y\allowbreak{}-{}2\,H}
\coef{30}{1}{\frac{2\bigl(48w^{6}-147w^{4}-15w^{3}+155w^{2}+15w-49\bigr)}{3(w^{2}-1)^{2}}\allowbreak{}-{}\frac{1}{12kw^{2}(w^{2}-1)^{2}}\bigl(9k^{3}w^{6}-42k^{3}w^{4}+9k^{3}w^{2}-80k^{2}qw^{8}-74k^{2}qw^{6}+12k^{2}qw^{4}-74k^{2}qw^{2}-80k^{2}q-288kq^{2}w^{8}-216kq^{2}w^{6}+144kq^{2}w^{4}-216kq^{2}w^{2}-288kq^{2}-13kw^{6}+32kw^{4}-19kw^{2}-16qw^{8}+16qw^{6}-16qw^{2}+16q\bigr)\,\pi^{2}\allowbreak{}+{}\frac{2q(w^{2}+1)^{2}\bigl(kw^{2}+4qw^{4}-4qw^{2}+4q\bigr)}{3w^{2}(w^{2}-1)^{2}}\bigl[3\pi^{2}\log2 \allowbreak {}-{}\pi^{2}\,\ell_{\mathfrak q} \allowbreak {}+{}\pi^{2}\,\Lambda \allowbreak {}-{}6\,\mathcal E_{0;3}\bigr]\allowbreak{}-{}\frac{2(w^{2}-1)(3w^{2}+29w+3)}{3w^{2}}\,y\allowbreak{}-{}\frac{w^{2}-1}{8w}\bigl[5\pi^{2}\,y \allowbreak {}-{}8\,y^{2} \allowbreak {}-{}32\,G_{yh} \allowbreak {}+{}60\,G_{y0h} \allowbreak {}+{}12\pi^{2}\,\mathcal E_{-2;1}\bigr]\allowbreak{}+{}\frac{24w^{6}-123w^{4}+166w^{2}-75}{3(w^{2}-1)^{2}}\,H\allowbreak{}+{}\frac{2(w^{2}-2w-1)}{w}\,G_{ry}\allowbreak{}-{}\frac{21w^{2}-11}{(w^{2}-1)}\,G_{rh}\allowbreak{}-{}4\,G_{hy}\allowbreak{}-{}\frac{13w^{2}-3}{2(w^{2}-1)}\,H^{2}\allowbreak{}+{}\frac{2(w^{2}+1)\bigl(kw^{2}+8qw^{4}-8qw^{2}+8q\bigr)}{kw^{2}(w^{2}-1)}\,\mathcal E_{-1;2}\allowbreak{}-{}\frac{8(w^{4}-w^{2}+1)}{k^{2}w^{2}}\,\mathcal E_{-2;1}}
\coef{30}{2}{\frac{2}{3w(w^{2}-1)^{2}}\bigl(576w^{7}+24w^{6}-1769w^{5}-343w^{4}+1821w^{3}+343w^{2}-587w-24\bigr)\allowbreak{}-{}\frac{2(5w^{2}-3)}{(w^{2}-1)}\,\zeta(3)\allowbreak{}+{}\frac{20w}{(w^{2}-1)}\bigl[6\log2 \allowbreak {}+{}\Lambda\bigr]\allowbreak{}+{}\frac{1}{36k^{2}w^{2}(w^{2}-1)^{2}}\bigl(232k^{4}w^{8}-341k^{4}w^{6}+834k^{4}w^{4}-341k^{4}w^{2}+232k^{4}+2880k^{3}qw^{8}+1638k^{3}qw^{6}-2484k^{3}qw^{4}+1638k^{3}qw^{2}+2880k^{3}q+8112k^{2}q^{2}w^{8}+4392k^{2}q^{2}w^{6}-7440k^{2}q^{2}w^{4}+4392k^{2}q^{2}w^{2}+8112k^{2}q^{2}+218k^{2}w^{8}-293k^{2}w^{6}-164k^{2}w^{4}+365k^{2}w^{2}-80k^{2}+576kqw^{8}-720kqw^{6}+720kqw^{2}-576kq-152w^{8}+456w^{6}-608w^{4}+456w^{2}-152\bigr)\,\pi^{2}\allowbreak{}-{}\frac{1}{3kw^{2}(w^{2}-1)^{2}}\bigl(9k^{3}w^{6}-42k^{3}w^{4}+9k^{3}w^{2}-80k^{2}qw^{8}-74k^{2}qw^{6}+12k^{2}qw^{4}-74k^{2}qw^{2}-80k^{2}q-288kq^{2}w^{8}-216kq^{2}w^{6}+144kq^{2}w^{4}-216kq^{2}w^{2}-288kq^{2}+7kw^{6}-7kw^{2}-16qw^{8}+16qw^{6}-16qw^{2}+16q\bigr)\,\pi^{2}\log2\allowbreak{}+{}\frac{q(w^{2}+1)^{2}\bigl(kw^{2}+4qw^{4}-4qw^{2}+4q\bigr)}{72w^{2}(w^{2}-1)^{2}}\bigl[288\pi^{2}\log^{2}2 \allowbreak {}+{}141\pi^{4} \allowbreak {}-{}192\pi^{2}\log2\,\ell_{\mathfrak q} \allowbreak {}+{}192\pi^{2}\log2\,\Lambda \allowbreak {}-{}32\pi^{2}\,\ell_{\mathfrak q}^{2} \allowbreak {}+{}32\pi^{2}\,\Lambda^{2} \allowbreak {}-{}2304\pi^{2}\,\mathrm E_{-1;2}(\mathfrak q^2) \allowbreak {}+{}10656\pi^{2}\,\mathrm E_{-1;2}(\mathfrak q^4) \allowbreak {}-{}4608\,\mathcal E_{-1,-1;2;4} \allowbreak {}-{}4608\,\mathcal E_{-1,-2;1;6} \allowbreak {}-{}4608\,\mathcal E_{-1,0;3;2} \allowbreak {}+{}6912\,\mathcal E_{-3,0;1;6} \allowbreak {}+{}3456\log2\,\mathcal E_{0;3} \allowbreak {}-{}720\,\mathcal E_{1;4} \allowbreak {}-{}768\pi^{2}\,\ell_{\mathfrak q}\,\mathrm E_{0;1}(\mathfrak q^2) \allowbreak {}+{}768\pi^{2}\,\ell_{\mathfrak q}\,\mathrm E_{0;1}(\mathfrak q^4) \allowbreak {}+{}576\,\ell_{\mathfrak q}\,\mathcal E_{0;3}\bigr]\allowbreak{}+{}\frac{1}{18kw^{2}(w^{2}-1)^{2}}\bigl(18k^{3}w^{6}-84k^{3}w^{4}+18k^{3}w^{2}-160k^{2}qw^{8}-148k^{2}qw^{6}+24k^{2}qw^{4}-148k^{2}qw^{2}-160k^{2}q-576kq^{2}w^{8}-432kq^{2}w^{6}+288kq^{2}w^{4}-432kq^{2}w^{2}-576kq^{2}+23kw^{6}-23kw^{2}-32qw^{8}+32qw^{6}-32qw^{2}+32q\bigr)\bigl[\pi^{2}\,\ell_{\mathfrak q} \allowbreak {}-{}\pi^{2}\,\Lambda\bigr]\allowbreak{}-{}\frac{4}{3w^{2}(w^{2}-1)}\bigl(24w^{6}+173w^{5}-25w^{4}-346w^{3}-25w^{2}+173w+24\bigr)\,y\allowbreak{}-{}\frac{w^{2}-1}{12w}\bigl[36\zeta(3)\,y \allowbreak {}+{}54\pi^{2}\log2\,y \allowbreak {}-{}15\pi^{2}\,G_{ry} \allowbreak {}+{}27\pi^{2}\,G_{yr} \allowbreak {}+{}144\log2\,y^{2} \allowbreak {}-{}928\,G_{yh} \allowbreak {}+{}12\pi^{2}\,G_{yh} \allowbreak {}+{}96\,G_{ryh} \allowbreak {}-{}96\,G_{yry} \allowbreak {}+{}48\,G_{yyr} \allowbreak {}-{}16\,y^{3} \allowbreak {}-{}180\,G_{ry0h} \allowbreak {}-{}180\,G_{yrry} \allowbreak {}-{}252\,G_{yrrh} \allowbreak {}-{}360\,G_{yrh\bar1} \allowbreak {}-{}432\,G_{yhrh} \allowbreak {}-{}360\,G_{yhhh} \allowbreak {}-{}180\,G_{yh0y} \allowbreak {}-{}1872\pi^{2}\,\mathrm E_{-1,-2;1;2}^{-1,1}(\mathfrak q^2) \allowbreak {}-{}10944\pi^{2}\,\mathrm E_{-1,-2;1;2}^{1,-1}(\mathfrak q) \allowbreak {}+{}20736\pi^{2}\,\mathrm E_{-1,-2;1;2}^{1,-1}(\mathfrak q^2) \allowbreak {}-{}10944\pi^{2}\,\mathrm E_{-1,-2;1;2}(\mathfrak q) \allowbreak {}+{}16704\pi^{2}\,\mathrm E_{-1,-2;1;2}(\mathfrak q^2) \allowbreak {}-{}5760\pi^{2}\,\mathrm E_{-1,-2;1;2}(\mathfrak q^4) \allowbreak {}-{}29952\pi^{2}\,\operatorname{Re}\mathrm E_{-1,-2;1;2}^{1,i}(\mathfrak q) \allowbreak {}+{}1728\pi^{2}\,\operatorname{Re}\mathrm E_{-1,-2;1;2}^{i,1}(\mathfrak q) \allowbreak {}-{}18\pi^{2}\,\mathcal E_{-1;2} \allowbreak {}+{}72\pi^{2}\log2\,\mathcal E_{-2;1} \allowbreak {}+{}288\pi^{2}\,\mathcal E_{-3,0;1;2} \allowbreak {}+{}144\,\mathcal E_{-3,0;3;2} \allowbreak {}+{}27\pi^{2}\,\mathcal E_{1;2} \allowbreak {}-{}108\pi^{2}\,\ell_{\mathfrak q}\,\mathcal E_{0;1}\bigr]\allowbreak{}+{}\frac{4(w^{2}-1)(w^{2}+1)}{w^{2}}\bigl[6\log2\,y \allowbreak {}+{}G_{yr}\bigr]\allowbreak{}-{}\frac{131w^{4}-302w^{2}+131}{24w(w^{2}-1)}\,\pi^{2}\,y\allowbreak{}+{}\frac{384w^{6}-1513w^{4}+1802w^{2}-729}{3(w^{2}-1)^{2}}\,H\allowbreak{}-{}\frac{19w^{2}-27}{6(w^{2}-1)}\,\pi^{2}\,H\allowbreak{}+{}\frac{2}{3w^{2}(w^{2}-1)^{2}}\bigl(58w^{7}-75w^{6}-174w^{5}+166w^{4}+174w^{3}-123w^{2}-58w+24\bigr)\,G_{ry}\allowbreak{}+{}48\log2\,G_{ry}\allowbreak{}+{}48\log2\,G_{hy}\allowbreak{}-{}16\,G_{hyy}\allowbreak{}+{}8\,G_{0yr}\allowbreak{}-{}\frac{465w^{4}-656w^{2}+255}{3(w^{2}-1)^{2}}\,G_{rh}\allowbreak{}-{}\frac{2(w^{2}-1)(6w^{2}-29w+6)}{3w^{2}}\,y^{2}\allowbreak{}+{}\frac{2\bigl(12w^{8}-99w^{6}+166w^{4}-99w^{2}+12\bigr)}{3w^{2}(w^{2}-1)^{2}}\,G_{hy}\allowbreak{}+{}\frac{96w^{6}-597w^{4}+664w^{2}-195}{6(w^{2}-1)^{2}}\,H^{2}\allowbreak{}-{}\frac{2\bigl(2w^{4}-5w^{3}-4w^{2}-5w+2\bigr)}{w(w^{2}-1)}\,G_{rry}\allowbreak{}+{}\frac{2(39w^{2}-25)}{(w^{2}-1)}\,G_{rrh}\allowbreak{}-{}\frac{4(w^{2}+4w-1)}{w}\,G_{ryy}\allowbreak{}+{}\frac{2(13w^{2}-3)}{3(w^{2}-1)}\bigl[3\,G_{rhy} \allowbreak {}-{}H^{3}\bigr]\allowbreak{}+{}\frac{2(37w^{2}-27)}{(w^{2}-1)}\,G_{rhh}\allowbreak{}-{}\frac{17w^{4}-42w^{2}+17}{2w(w^{2}-1)}\bigl[5\,G_{yrh} \allowbreak {}+{}2\pi^{2}\,\mathrm E_{-2;1}(\mathfrak q)\bigr]\allowbreak{}-{}\frac{117w^{4}-274w^{2}+117}{2w(w^{2}-1)}\,G_{yhh}\allowbreak{}-{}\frac{2(3w^{2}-13)}{(w^{2}-1)}\,G_{hry}\allowbreak{}+{}\frac{2(w^{2}+1)}{(w^{2}-1)}\bigl[12\,G_{hrh} \allowbreak {}+{}5\,G_{hhy}\bigr]\allowbreak{}+{}\frac{1}{2kw^{2}(w^{2}-1)}\bigl(153kw^{5}-24kw^{4}-378kw^{3}-24kw^{2}+153kw+256qw^{6}+256q\bigr)\,\pi^{2}\,\mathrm E_{-2;1}(\mathfrak q^2)\allowbreak{}-{}\frac{2}{kw^{2}(w^{2}-1)}\bigl(17kw^{5}+22kw^{4}-42kw^{3}+22kw^{2}+17kw+592qw^{6}+592q\bigr)\,\pi^{2}\,\mathrm E_{-2;1}(\mathfrak q^4)\allowbreak{}+{}\frac{4(w^{2}+1)\bigl(kw^{2}+8qw^{4}-8qw^{2}+8q\bigr)}{kw^{2}(w^{2}-1)}\bigl[8\,\mathcal E_{-1,-1;2;2} \allowbreak {}+{}8\,\mathcal E_{-1,-2;1;4} \allowbreak {}-{}6\log2\,\mathcal E_{-1;2} \allowbreak {}-{}12\,\mathcal E_{-3,0;1;4} \allowbreak {}-{}\ell_{\mathfrak q}\,\mathcal E_{-1;2}\bigr]\allowbreak{}-{}\frac{16(w^{4}-w^{2}+1)}{k^{2}w^{2}}\bigl[8\,\mathcal E_{-1,-2;1;2} \allowbreak {}-{}6\log2\,\mathcal E_{-2;1} \allowbreak {}-{}12\,\mathcal E_{-3,0;1;2} \allowbreak {}-{}\ell_{\mathfrak q}\,\mathcal E_{-2;1}\bigr]\allowbreak{}+{}\frac{2}{3k^{2}w^{2}(w^{2}-1)}\bigl(40k^{2}w^{6}-3k^{2}w^{4}-3k^{2}w^{2}+40k^{2}+288kqw^{6}-72kqw^{4}-72kqw^{2}+288kq-20w^{6}+40w^{4}-40w^{2}+20\bigr)\,\mathcal E_{-1;2}\allowbreak{}-{}\frac{24(4w^{4}-5w^{2}+4)}{k^{2}w^{2}}\,\mathcal E_{-2;1}\allowbreak{}+{}\frac{2}{3kw^{2}(w^{2}-1)^{2}}\bigl(9k^{3}w^{6}-42k^{3}w^{4}+9k^{3}w^{2}-80k^{2}qw^{8}-74k^{2}qw^{6}+12k^{2}qw^{4}-74k^{2}qw^{2}-80k^{2}q-288kq^{2}w^{8}-216kq^{2}w^{6}+144kq^{2}w^{4}-216kq^{2}w^{2}-288kq^{2}+10kw^{6}-10kw^{2}+80qw^{8}-80qw^{6}+80qw^{2}-80q\bigr)\,\mathcal E_{0;3}}

\newentry{31}{\text{Omit }D_3\qquad\text{Numerator }(k\cdot v)/(w\cdot v)}
\coef{31}{-1}{0}
\coef{31}{0}{2(w^{2}-1)\allowbreak{}-{}\frac{w^{2}-1}{w}\bigl[5\,y \allowbreak {}-{}2\,G_{ry} \allowbreak {}+{}2\,G_{hy}\bigr]}
\coef{31}{1}{-\frac{4(w^{2}-1)(5w-1)}{w}\allowbreak{}+{}\frac{2\bigl(k^{2}w^{2}+4q^{2}w^{4}+8q^{2}w^{2}+4q^{2}\bigr)}{w^{2}}\,\pi^{2}\allowbreak{}-{}8(w^{2}-1)\,\Lambda\allowbreak{}-{}\frac{2(w^{2}-1)(w+1)^{2}}{w^{2}}\,y\allowbreak{}+{}\frac{16(w^{2}-1)(w^{2}+1)}{w^{2}}\bigl[H \allowbreak {}+{}\log(1+w^2)\bigr]\allowbreak{}+{}\frac{w^{2}-1}{w}\bigl[\pi^{2}\,H \allowbreak {}+{}10\,G_{ry} \allowbreak {}+{}4\,G_{yr} \allowbreak {}+{}5\,y^{2} \allowbreak {}+{}40\,G_{yh} \allowbreak {}-{}32\,G_{yc} \allowbreak {}-{}8\,G_{hy} \allowbreak {}-{}8\,G_{rry} \allowbreak {}-{}8\,G_{ryy} \allowbreak {}-{}36\,G_{ryh} \allowbreak {}+{}32\,G_{ryc} \allowbreak {}-{}16\,G_{rhy} \allowbreak {}+{}8\,G_{hyr} \allowbreak {}+{}4\,G_{hyh} \allowbreak {}-{}8\,G_{hhy} \allowbreak {}+{}4\pi^{2}\,\mathcal E_{-2;1}\bigr]}
\coef{31}{2}{\frac{16(w^{2}-1)(9w-4)}{w}\allowbreak{}-{}\frac{w^{2}-1}{12w}\bigl[576\log2 \allowbreak {}+{}179\pi^{2}\,y \allowbreak {}-{}672\zeta(3)\,H \allowbreak {}-{}48\pi^{2}\,H \allowbreak {}+{}48\pi^{2}\log2\,H \allowbreak {}-{}22\pi^{2}\,G_{ry} \allowbreak {}+{}72\pi^{2}\,G_{rh} \allowbreak {}+{}720\log2\,y^{2} \allowbreak {}-{}480\,G_{yh} \allowbreak {}+{}768\,G_{yc} \allowbreak {}-{}24\pi^{2}\,G_{hr} \allowbreak {}+{}102\pi^{2}\,G_{hy} \allowbreak {}+{}12\pi^{2}\,H^{2} \allowbreak {}+{}240\,G_{rry} \allowbreak {}+{}96\,G_{ryr} \allowbreak {}+{}432\,G_{ryy} \allowbreak {}-{}1152\log2\,G_{ryy} \allowbreak {}+{}1920\,G_{ryh} \allowbreak {}-{}1536\,G_{ryc} \allowbreak {}+{}768\,G_{rhy} \allowbreak {}+{}192\,G_{yrr} \allowbreak {}-{}96\,G_{yry} \allowbreak {}+{}576\,G_{yrh} \allowbreak {}+{}240\,G_{yyr} \allowbreak {}-{}80\,y^{3} \allowbreak {}+{}960\,G_{yhr} \allowbreak {}+{}768\,G_{yhy} \allowbreak {}+{}4608\,G_{yhh} \allowbreak {}-{}3072\,G_{yhc} \allowbreak {}-{}768\,G_{ycr} \allowbreak {}-{}768\,G_{ycy} \allowbreak {}-{}3840\,G_{ych} \allowbreak {}+{}3072\,G_{ycc} \allowbreak {}-{}384\,G_{hyr} \allowbreak {}-{}192\,G_{hyh} \allowbreak {}+{}384\,G_{hhy} \allowbreak {}-{}288\,G_{rrry} \allowbreak {}-{}1152\,G_{rryh} \allowbreak {}-{}672\,G_{rrhy} \allowbreak {}+{}96\,G_{ryry} \allowbreak {}-{}480\,G_{ryrh} \allowbreak {}+{}768\,G_{ryrc} \allowbreak {}-{}192\,G_{ryyr} \allowbreak {}+{}768\,G_{ryyy} \allowbreak {}-{}960\,G_{ryhr} \allowbreak {}-{}672\,G_{ryhy} \allowbreak {}-{}4608\,G_{ryhh} \allowbreak {}+{}3840\,G_{ryhc} \allowbreak {}+{}768\,G_{rycr} \allowbreak {}+{}768\,G_{rycy} \allowbreak {}+{}3840\,G_{rych} \allowbreak {}-{}3072\,G_{rycc} \allowbreak {}-{}480\,G_{rhry} \allowbreak {}-{}384\,G_{rhyr} \allowbreak {}-{}1536\,G_{rhyh} \allowbreak {}-{}864\,G_{rhhy} \allowbreak {}-{}96\,G_{hrry} \allowbreak {}+{}192\,G_{hryr} \allowbreak {}-{}576\,G_{hryh} \allowbreak {}+{}384\,G_{hyrr} \allowbreak {}+{}288\,G_{hyrh} \allowbreak {}+{}192\,G_{hyhr} \allowbreak {}+{}96\,G_{hy0y} \allowbreak {}+{}768\,G_{hy0c} \allowbreak {}-{}288\,G_{hhry} \allowbreak {}-{}192\,G_{hhyr} \allowbreak {}-{}960\,G_{hhyh} \allowbreak {}-{}480\,G_{h0hy} \allowbreak {}-{}192\,G_{00yy} \allowbreak {}+{}768\,G_{00yc} \allowbreak {}-{}192\pi^{2}\,\mathcal E_{-2;1} \allowbreak {}-{}192\pi^{2}\log2\,\mathcal E_{-2;1} \allowbreak {}-{}768\pi^{2}\,\mathcal E_{-3,0;1;2} \allowbreak {}-{}384\,\mathcal E_{-3,0;3;2}\bigr]\allowbreak{}-{}\frac{1}{6kw^{2}}\bigl(16k^{3}w^{2}+128k^{2}qw^{4}+256k^{2}qw^{2}+128k^{2}q+768kq^{2}w^{4}+1536kq^{2}w^{2}+768kq^{2}-39kw^{4}+39kw^{2}-32qw^{4}+32q\bigr)\,\pi^{2}\allowbreak{}+{}\frac{8\bigl(k^{2}w^{2}+4q^{2}w^{4}+8q^{2}w^{2}+4q^{2}\bigr)}{3w^{2}}\bigl[3\pi^{2}\log2 \allowbreak {}-{}\pi^{2}\,\ell_{\mathfrak q} \allowbreak {}+{}\pi^{2}\,\Lambda \allowbreak {}-{}6\,\mathcal E_{0;3}\bigr]\allowbreak{}+{}\frac{8(w^{2}-1)(8w-1)}{w}\,\Lambda\allowbreak{}+{}\frac{20(w^{2}-1)(w^{2}+8w+1)}{w^{2}}\,y\allowbreak{}+{}\frac{8(w^{2}-1)(w^{2}+1)}{w^{2}}\bigl[3\log2\,y \allowbreak {}-{}19\,H \allowbreak {}-{}20\,\log(1+w^2) \allowbreak {}+{}8\,G_{rh} \allowbreak {}+{}4\,G_{hr} \allowbreak {}-{}4\,G_{cr} \allowbreak {}-{}4\,G_{cy} \allowbreak {}-{}20\,G_{ch} \allowbreak {}+{}8\,\log^{2}(1+w^2)\bigr]\allowbreak{}+{}16(w^{2}-1)\,\Lambda^{2}\allowbreak{}+{}\frac{8(w^{2}-1)(w^{2}-3w+1)}{w^{2}}\,G_{ry}\allowbreak{}+{}\frac{64(w^{2}-1)^{2}}{w^{2}}\,G_{rc}\allowbreak{}+{}\frac{4(w^{2}-1)(w-1)^{2}}{w^{2}}\,G_{yr}\allowbreak{}-{}\frac{4(w^{2}-1)(3w^{2}-w+3)}{w^{2}}\,y^{2}\allowbreak{}+{}\frac{32(w^{2}-1)(w^{2}+w+1)}{w^{2}}\,G_{hy}\allowbreak{}+{}\frac{16(w^{2}-1)(5w^{2}+7)}{w^{2}}\,H^{2}\allowbreak{}-{}\frac{64(w^{2}-1)(w^{2}+3)}{w^{2}}\,G_{hc}\allowbreak{}+{}\frac{64q(w^{2}-1)(w^{2}+1)}{kw^{2}}\,\mathcal E_{-1;2}\allowbreak{}-{}\frac{32(w^{2}-1)^{2}}{k^{2}w^{2}}\,\mathcal E_{-2;1}}

\newentry{32}{\text{Omit }D_3\qquad\text{Numerator }(\ell\cdot u)/(w\cdot v)}
\coef{32}{-1}{0}
\coef{32}{0}{-4(w^{2}-1)\,\Lambda\allowbreak{}+{}\frac{2(w^{2}-1)^{2}}{w^{2}}\,H\allowbreak{}+{}\frac{2(w^{2}-1)}{w}\bigl[G_{ry} \allowbreak {}+{}G_{yr}\bigr]}
\coef{32}{1}{-\frac{2(w^{2}-1)}{3}\bigl[\pi^{2} \allowbreak {}-{}24\,\Lambda \allowbreak {}-{}12\,\Lambda^{2}\bigr]\allowbreak{}+{}\frac{w^{2}-1}{3w}\bigl[\pi^{2}\,y \allowbreak {}+{}3\pi^{2}\,H \allowbreak {}+{}24\,G_{ry} \allowbreak {}+{}24\,G_{yr} \allowbreak {}-{}24\,G_{rry} \allowbreak {}-{}12\,G_{ryr} \allowbreak {}-{}36\,G_{ryh} \allowbreak {}-{}36\,G_{rhy} \allowbreak {}-{}24\,G_{yrr} \allowbreak {}-{}60\,G_{yrh} \allowbreak {}-{}24\,G_{yh0} \allowbreak {}-{}12\,G_{h0y}\bigr]\allowbreak{}-{}\frac{4(w^{2}-1)^{2}}{w^{2}}\bigl[2\,H \allowbreak {}-{}y^{2}\bigr]\allowbreak{}+{}\frac{8(w^{2}-1)(6w^{2}-1)}{w^{2}}\,G_{rh}\allowbreak{}+{}\frac{16(w^{2}-1)}{w^{2}}\,G_{hr}\allowbreak{}+{}\frac{2(w^{2}-1)(5w^{2}-1)}{w^{2}}\,H^{2}}
\coef{32}{2}{\frac{w^{2}-1}{3}\bigl[240\zeta(3) \allowbreak {}+{}8\pi^{2} \allowbreak {}-{}24\pi^{2}\log2 \allowbreak {}+{}12\pi^{2}\,\ell_{\mathfrak q} \allowbreak {}-{}192\,\Lambda \allowbreak {}-{}51\pi^{2}\,\Lambda \allowbreak {}-{}96\,\Lambda^{2} \allowbreak {}-{}32\,\Lambda^{3} \allowbreak {}+{}384\,G_{r0c}\bigr]\allowbreak{}-{}\frac{w^{2}-1}{6w}\bigl[240\zeta(3)\,y \allowbreak {}-{}8\pi^{2}\,y \allowbreak {}-{}24\pi^{2}\log2\,y \allowbreak {}-{}336\zeta(3)\,H \allowbreak {}+{}24\pi^{2}\log2\,H \allowbreak {}+{}192\,G_{ry} \allowbreak {}-{}31\pi^{2}\,G_{ry} \allowbreak {}+{}36\pi^{2}\,G_{rh} \allowbreak {}+{}192\,G_{yr} \allowbreak {}-{}51\pi^{2}\,G_{yr} \allowbreak {}-{}16\pi^{2}\,G_{yh} \allowbreak {}-{}12\pi^{2}\,G_{hr} \allowbreak {}+{}6\pi^{2}\,H^{2} \allowbreak {}+{}96\,G_{ryr} \allowbreak {}+{}288\,G_{ryh} \allowbreak {}+{}192\,G_{yrr} \allowbreak {}+{}480\,G_{yrh} \allowbreak {}+{}192\,G_{yh0} \allowbreak {}-{}144\,G_{rrry} \allowbreak {}-{}48\,G_{rryr} \allowbreak {}-{}576\,G_{rryh} \allowbreak {}-{}384\,G_{rrhy} \allowbreak {}-{}96\,G_{ryrr} \allowbreak {}-{}384\,G_{ryrh} \allowbreak {}-{}192\,G_{ryhr} \allowbreak {}-{}672\,G_{ryhh} \allowbreak {}-{}144\,G_{ry0y} \allowbreak {}+{}384\,G_{ry0c} \allowbreak {}-{}192\,G_{rhry} \allowbreak {}-{}96\,G_{rhyr} \allowbreak {}-{}720\,G_{rhyh} \allowbreak {}-{}480\,G_{rhhy} \allowbreak {}-{}96\,G_{r0yy} \allowbreak {}+{}384\,G_{r0yc} \allowbreak {}+{}48\,G_{yrrh} \allowbreak {}-{}768\,G_{yrhr} \allowbreak {}-{}864\,G_{yrhh} \allowbreak {}-{}144\,G_{yr0y} \allowbreak {}+{}384\,G_{yr0c} \allowbreak {}+{}192\,G_{yhrh} \allowbreak {}-{}672\,G_{yhhr} \allowbreak {}-{}288\,G_{yhhh} \allowbreak {}-{}192\,G_{y0rr} \allowbreak {}+{}384\,G_{y0yy} \allowbreak {}-{}96\,G_{h0ry} \allowbreak {}-{}240\,G_{h0yh} \allowbreak {}-{}288\,G_{h0hy} \allowbreak {}-{}1344\pi^{2}\,\mathrm E_{-1,-2;1;2}^{-1,1}(\mathfrak q^2) \allowbreak {}-{}1536\pi^{2}\,\mathrm E_{-1,-2;1;2}^{-1,1}(\mathfrak q^4) \allowbreak {}+{}384\pi^{2}\,\mathrm E_{-1,-2;1;2}^{1,-1}(\mathfrak q^2) \allowbreak {}+{}3072\pi^{2}\,\mathrm E_{-1,-2;1;2}^{1,-1}(\mathfrak q^4) \allowbreak {}-{}384\pi^{2}\,\mathrm E_{-1,-2;1;2}(\mathfrak q^2) \allowbreak {}+{}384\pi^{2}\,\mathrm E_{-1,-2;1;2}(\mathfrak q^4) \allowbreak {}+{}12288\pi^{2}\,\operatorname{Re}\mathrm E_{-1,-2;1;2}^{1,e^{3i\pi/4}}(\mathfrak q) \allowbreak {}+{}12288\pi^{2}\,\operatorname{Re}\mathrm E_{-1,-2;1;2}^{1,e^{i\pi/4}}(\mathfrak q) \allowbreak {}-{}1536\pi^{2}\,\operatorname{Re}\mathrm E_{-1,-2;1;2}^{1,i}(\mathfrak q) \allowbreak {}-{}18432\pi^{2}\,\operatorname{Re}\mathrm E_{-1,-2;1;2}^{1,i}(\mathfrak q^2) \allowbreak {}-{}1536\pi^{2}\,\operatorname{Re}\mathrm E_{-1,-2;1;2}^{e^{3i\pi/4},1}(\mathfrak q) \allowbreak {}-{}1536\pi^{2}\,\operatorname{Re}\mathrm E_{-1,-2;1;2}^{e^{i\pi/4},1}(\mathfrak q) \allowbreak {}+{}768\pi^{2}\,\operatorname{Re}\mathrm E_{-1,-2;1;2}^{i,1}(\mathfrak q) \allowbreak {}+{}6912\pi^{2}\,\operatorname{Re}\mathrm E_{-1,-2;1;2}^{i,1}(\mathfrak q^2) \allowbreak {}+{}24\pi^{2}\,\mathcal E_{-1;2} \allowbreak {}-{}12\pi^{2}\,\mathcal E_{1;2} \allowbreak {}+{}48\pi^{2}\,\ell_{\mathfrak q}\,\mathcal E_{0;1}\bigr]\allowbreak{}+{}\frac{8(w^{2}-1)^{2}}{3w^{2}}\bigl[12\,H \allowbreak {}-{}6\,y^{2} \allowbreak {}-{}12\,G_{yry} \allowbreak {}-{}12\,G_{yyr} \allowbreak {}-{}y^{3} \allowbreak {}-{}36\,G_{yyh} \allowbreak {}+{}24\,G_{yyc} \allowbreak {}+{}24\,G_{h0c}\bigr]\allowbreak{}+{}\frac{(w^{2}-1)(59w^{2}+24w-27)}{6w^{2}}\,\pi^{2}\,H\allowbreak{}-{}\frac{32(w^{2}-1)(6w^{2}-1)}{w^{2}}\,G_{rh}\allowbreak{}-{}\frac{32(w^{2}-1)}{w^{2}}\bigl[2\,G_{hr} \allowbreak {}+{}2\,G_{hrr} \allowbreak {}-{}\pi^{2}\,\mathrm E_{-2;1}(\mathfrak q^2)\bigr]\allowbreak{}-{}\frac{8(w^{2}-1)(5w^{2}-1)}{w^{2}}\,H^{2}\allowbreak{}-{}\frac{16(w^{2}-1)(3w+2)}{w}\,G_{rry}\allowbreak{}-{}\frac{16(w^{2}-1)(w^{2}-2)}{w^{2}}\,G_{rrh}\allowbreak{}+{}\frac{32(w^{2}-1)(3w^{2}+1)}{w^{2}}\bigl[G_{ryy} \allowbreak {}-{}2\,G_{rhr}\bigr]\allowbreak{}-{}\frac{48(w^{2}-1)(w+1)}{w}\,G_{rhy}\allowbreak{}-{}\frac{16(w^{2}-1)(19w^{2}-1)}{w^{2}}\,G_{rhh}\allowbreak{}+{}\frac{8(w^{2}-1)(11w^{2}-3)}{w^{2}}\,G_{hrh}\allowbreak{}+{}\frac{64(w^{2}-1)(w^{2}+1)}{w^{2}}\bigl[G_{hyy} \allowbreak {}+{}2\pi^{2}\,\mathrm E_{-2;1}(\mathfrak q^8)\bigr]\allowbreak{}-{}\frac{32(w^{2}-1)(3w^{2}+4)}{w^{2}}\,G_{hhr}\allowbreak{}+{}\frac{8(w^{2}-1)(7w^{2}-1)}{3w^{2}}\,H^{3}\allowbreak{}-{}\frac{8(w^{2}-1)(3w^{2}+2w-3)}{w^{2}}\,G_{h0y}\allowbreak{}-{}\frac{16(w^{2}-1)(w^{2}+17)}{w^{2}}\,\pi^{2}\,\mathrm E_{-2;1}(\mathfrak q^4)}

\newentry{33}{\text{All seven denominators}\qquad\text{Numerator }1}
\coef{33}{-1}{0}
\coef{33}{0}{\frac{2(w^{2}-1)}{w}\,y}
\coef{33}{1}{8(w^{2}-1)\allowbreak{}-{}\frac{4(w^{2}-1)}{w}\bigl[2\,y \allowbreak {}-{}11\,G_{ry} \allowbreak {}-{}12\,G_{yr} \allowbreak {}-{}10\,G_{yh}\bigr]\allowbreak{}-{}\frac{8(w^{2}-1)(3w^{2}+1)}{w^{2}}\,G_{rh}\allowbreak{}-{}\frac{2(w^{2}-1)(4w^{2}+w+4)}{w^{2}}\,y^{2}\allowbreak{}+{}\frac{8(w^{2}-1)(w^{2}+3)}{w^{2}}\,G_{hr}\allowbreak{}-{}\frac{4(w^{2}-1)^{2}}{w^{2}}\,H^{2}}
\coef{33}{2}{-\frac{16(w^{2}-1)(6w-1)}{w}\allowbreak{}-{}\frac{8}{3w^{2}}\bigl(3k^{2}w^{2}-12q^{2}w^{4}-24q^{2}w^{2}-12q^{2}+5w^{4}-5w^{2}\bigr)\,\pi^{2}\allowbreak{}-{}\frac{8(w^{2}-1)(w^{2}-8w+1)}{w^{2}}\,y\allowbreak{}+{}\frac{w^{2}-1}{6w}\bigl[151\pi^{2}\,y \allowbreak {}+{}1248\,G_{ry} \allowbreak {}+{}1440\,G_{yr} \allowbreak {}+{}144\log2\,y^{2} \allowbreak {}+{}2016\,G_{yh} \allowbreak {}-{}768\,G_{yc} \allowbreak {}-{}1104\,G_{rry} \allowbreak {}-{}576\,G_{ryr} \allowbreak {}-{}2784\,G_{ryh} \allowbreak {}+{}2304\,G_{ryc} \allowbreak {}-{}1152\,G_{yrr} \allowbreak {}+{}384\,G_{yrh} \allowbreak {}-{}1728\,G_{yhr} \allowbreak {}+{}384\pi^{2}\,\mathrm E_{-2;1}(\mathfrak q)\bigr]\allowbreak{}-{}\frac{16(w^{2}-1)(5w^{2}-3)}{w^{2}}\,H\allowbreak{}-{}\frac{8(w^{2}-1)(3w^{2}+4)}{3w^{2}}\,\pi^{2}\,H\allowbreak{}-{}\frac{32(w^{2}-1)(w^{2}+1)}{w^{2}}\bigl[2\,\log(1+w^2) \allowbreak {}-{}2\,G_{rrh} \allowbreak {}-{}5\,G_{yyh} \allowbreak {}+{}4\,G_{yyc} \allowbreak {}-{}3\,G_{hhr} \allowbreak {}+{}4\,G_{00c}\bigr]\allowbreak{}-{}\frac{32(w^{2}-1)(4w+1)(4w-1)}{w^{2}}\,G_{rh}\allowbreak{}-{}\frac{8(w^{2}-1)(6w^{2}-w+6)}{w^{2}}\,y^{2}\allowbreak{}-{}\frac{32(w^{2}-1)(w+3)(w-3)}{w^{2}}\,G_{hr}\allowbreak{}-{}\frac{56(w^{2}-1)(3w^{2}-1)}{w^{2}}\,H^{2}\allowbreak{}+{}\frac{128(w^{2}-1)^{2}}{w^{2}}\,G_{0c}\allowbreak{}-{}\frac{8(w^{2}-1)(8w^{2}+11w+8)}{w^{2}}\,G_{ryy}\allowbreak{}+{}\frac{32(w^{2}-1)(5w^{2}+7)}{w^{2}}\,G_{rhr}\allowbreak{}+{}\frac{32(w^{2}-1)(5w^{2}+4)}{w^{2}}\,G_{rhh}\allowbreak{}+{}\frac{16(w^{2}-1)(4w^{2}-w+4)}{w^{2}}\,G_{yry}\allowbreak{}+{}\frac{8(w^{2}-1)(4w^{2}+w+4)}{w^{2}}\,G_{yyr}\allowbreak{}+{}\frac{8(w^{2}-1)(2w^{2}+11w+2)}{3w^{2}}\,y^{3}\allowbreak{}-{}\frac{32(w^{2}-1)(w^{2}+3)}{w^{2}}\,G_{hrr}\allowbreak{}+{}\frac{32(w^{2}-1)(6w^{2}+1)}{w^{2}}\,G_{hrh}\allowbreak{}-{}\frac{8(w^{2}-1)(13w^{2}+7)}{3w^{2}}\,H^{3}\allowbreak{}-{}\frac{32(w^{2}-1)(4w^{2}+9w+4)}{w^{2}}\,\pi^{2}\,\mathrm E_{-2;1}(\mathfrak q^2)\allowbreak{}+{}\frac{64(w^{2}-1)(w+1)^{2}}{w^{2}}\,\pi^{2}\,\mathrm E_{-2;1}(\mathfrak q^4)}

\newentry{34}{\text{All seven denominators}\qquad\text{Numerator }k\cdot\ell}
\coef{34}{-1}{\frac{w^{2}-1}{4w}\,y}
\coef{34}{0}{-(w^{2}-1)\allowbreak{}+{}\frac{w^{2}-1}{4w}\bigl[2\,y \allowbreak {}+{}6\,G_{ry} \allowbreak {}-{}y^{2} \allowbreak {}-{}4\,G_{yh}\bigr]}
\coef{34}{1}{\frac{2(w^{2}-1)(5w-1)}{w}\allowbreak{}+{}\frac{1}{3w^{2}}\bigl(3k^{2}w^{2}-12q^{2}w^{4}-24q^{2}w^{2}-12q^{2}-11w^{4}+11w^{2}\bigr)\,\pi^{2}\allowbreak{}+{}4(w^{2}-1)\bigl[\Lambda \allowbreak {}-{}5\,G_{rh}\bigr]\allowbreak{}+{}\frac{(w^{2}-1)(w^{2}+26w+1)}{w^{2}}\,y\allowbreak{}+{}\frac{w^{2}-1}{48w}\bigl[71\pi^{2}\,y \allowbreak {}+{}912\,G_{ry} \allowbreak {}-{}96\,G_{yr} \allowbreak {}+{}144\log2\,y^{2} \allowbreak {}-{}576\,G_{yh} \allowbreak {}+{}768\,G_{yc} \allowbreak {}-{}336\,G_{rry} \allowbreak {}-{}144\,G_{ryy} \allowbreak {}-{}672\,G_{ryh} \allowbreak {}+{}768\,G_{ryc} \allowbreak {}-{}96\,G_{yry} \allowbreak {}-{}192\,G_{yrh} \allowbreak {}+{}48\,G_{yyr} \allowbreak {}+{}48\,y^{3} \allowbreak {}+{}192\,G_{yh0}\bigr]\allowbreak{}-{}\frac{8(w^{2}-1)(3w^{2}+1)}{w^{2}}\,H\allowbreak{}-{}\frac{24(w^{2}-1)(w^{2}+1)}{w^{2}}\,\log(1+w^2)\allowbreak{}-{}\frac{(w^{2}-1)(12w^{2}+w+12)}{2w^{2}}\,y^{2}\allowbreak{}-{}\frac{(w^{2}-1)(9w^{2}+1)}{w^{2}}\,H^{2}\allowbreak{}+{}\frac{16(w^{2}-1)^{2}}{w^{2}}\,G_{0c}}
\coef{34}{2}{-\frac{8(w^{2}-1)(9w-4)}{w}\allowbreak{}-{}8(w^{2}-1)\bigl[\zeta(3) \allowbreak {}+{}\Lambda^{2} \allowbreak {}-{}21\,G_{rrh}\bigr]\allowbreak{}+{}\frac{w^{2}-1}{48w}\bigl[1152\log2 \allowbreak {}-{}900\zeta(3)\,y \allowbreak {}+{}878\pi^{2}\,y \allowbreak {}+{}192\pi^{2}\log2\,y \allowbreak {}+{}42\pi^{2}\,G_{ry} \allowbreak {}+{}96\pi^{2}\,G_{yr} \allowbreak {}+{}288\log2\,y^{2} \allowbreak {}-{}864\log^{2}2\,y^{2} \allowbreak {}+{}13\pi^{2}\,y^{2} \allowbreak {}-{}11712\,G_{yh} \allowbreak {}-{}252\pi^{2}\,G_{yh} \allowbreak {}+{}13824\,G_{yc} \allowbreak {}+{}192\,G_{ryr} \allowbreak {}+{}1728\log2\,G_{ryy} \allowbreak {}-{}6528\,G_{ryh} \allowbreak {}+{}6144\,G_{ryc} \allowbreak {}+{}384\,G_{yrr} \allowbreak {}+{}1152\log2\,G_{yry} \allowbreak {}+{}3456\,G_{yrh} \allowbreak {}+{}96\,G_{yyr} \allowbreak {}-{}576\log2\,G_{yyr} \allowbreak {}+{}3456\,G_{yhr} \allowbreak {}+{}1536\,G_{yhy} \allowbreak {}+{}11520\,G_{yhh} \allowbreak {}-{}6144\,G_{yhc} \allowbreak {}-{}1536\,G_{ycr} \allowbreak {}-{}1536\,G_{ycy} \allowbreak {}-{}7680\,G_{ych} \allowbreak {}+{}6144\,G_{ycc} \allowbreak {}+{}1056\,G_{rrry} \allowbreak {}+{}672\,G_{rryy} \allowbreak {}+{}2880\,G_{rryh} \allowbreak {}-{}3072\,G_{rryc} \allowbreak {}+{}192\,G_{ryry} \allowbreak {}+{}1920\,G_{ryrh} \allowbreak {}+{}288\,G_{ryyr} \allowbreak {}-{}2112\,G_{ryyy} \allowbreak {}+{}384\,G_{ryhr} \allowbreak {}+{}1536\,G_{ryhy} \allowbreak {}+{}8064\,G_{ryhh} \allowbreak {}-{}6144\,G_{ryhc} \allowbreak {}-{}1536\,G_{rycr} \allowbreak {}-{}1536\,G_{rycy} \allowbreak {}-{}7680\,G_{rych} \allowbreak {}+{}6144\,G_{rycc} \allowbreak {}-{}768\,G_{yrry} \allowbreak {}-{}1920\,G_{yrrh} \allowbreak {}+{}192\,G_{yryr} \allowbreak {}+{}1152\,G_{yryy} \allowbreak {}+{}1536\,G_{yrhr} \allowbreak {}-{}384\,G_{yrhy} \allowbreak {}-{}96\,G_{yyrr} \allowbreak {}-{}1344\,G_{yyry} \allowbreak {}+{}384\,G_{yyyr} \allowbreak {}-{}24\,y^{4} \allowbreak {}-{}2304\,G_{yyyh} \allowbreak {}+{}3072\,G_{yyyc} \allowbreak {}-{}1152\,G_{yhrh} \allowbreak {}-{}1536\,G_{yhhh} \allowbreak {}-{}768\,G_{yh0r} \allowbreak {}-{}384\,G_{yh0y} \allowbreak {}+{}3072\pi^{2}\,\mathrm E_{-1,-2;1;2}^{-1,1}(\mathfrak q^2) \allowbreak {}-{}43008\pi^{2}\,\mathrm E_{-1,-2;1;2}^{1,-1}(\mathfrak q) \allowbreak {}+{}73728\pi^{2}\,\mathrm E_{-1,-2;1;2}^{1,-1}(\mathfrak q^2) \allowbreak {}-{}43008\pi^{2}\,\mathrm E_{-1,-2;1;2}(\mathfrak q) \allowbreak {}+{}67584\pi^{2}\,\mathrm E_{-1,-2;1;2}(\mathfrak q^2) \allowbreak {}-{}24576\pi^{2}\,\mathrm E_{-1,-2;1;2}(\mathfrak q^4) \allowbreak {}-{}98304\pi^{2}\,\operatorname{Re}\mathrm E_{-1,-2;1;2}^{1,i}(\mathfrak q) \allowbreak {}+{}1536\pi^{2}\,\mathrm E_{-2;1}(\mathfrak q) \allowbreak {}+{}96\pi^{2}\,\mathcal E_{1;2} \allowbreak {}-{}384\pi^{2}\,\ell_{\mathfrak q}\,\mathcal E_{0;1}\bigr]\allowbreak{}-{}\frac{1}{12kw^{2}}\bigl(80k^{3}w^{2}-128k^{2}qw^{4}-256k^{2}qw^{2}-128k^{2}q-768kq^{2}w^{4}-1536kq^{2}w^{2}-768kq^{2}-137kw^{4}+137kw^{2}+32qw^{4}-32q\bigr)\,\pi^{2}\allowbreak{}+{}\frac{4}{w^{2}}\bigl(k^{2}w^{2}-4q^{2}w^{4}-8q^{2}w^{2}-4q^{2}-5w^{4}+5w^{2}\bigr)\,\pi^{2}\log2\allowbreak{}-{}\frac{2}{3w^{2}}\bigl(2k^{2}w^{2}-8q^{2}w^{4}-16q^{2}w^{2}-8q^{2}-15w^{4}+15w^{2}\bigr)\bigl[\pi^{2}\,\ell_{\mathfrak q} \allowbreak {}-{}\pi^{2}\,\Lambda\bigr]\allowbreak{}-{}\frac{4(w^{2}-1)(8w-1)}{w}\,\Lambda\allowbreak{}-{}\frac{10(w^{2}-1)(w^{2}+24w+1)}{w^{2}}\,y\allowbreak{}-{}\frac{4(w^{2}-1)(w^{2}+1)}{w^{2}}\bigl[3\log2\,y \allowbreak {}-{}52\,\log(1+w^2) \allowbreak {}-{}12\,G_{cr} \allowbreak {}-{}12\,G_{cy} \allowbreak {}-{}60\,G_{ch} \allowbreak {}+{}24\,\log^{2}(1+w^2) \allowbreak {}-{}24\,G_{yyh} \allowbreak {}+{}24\,G_{yyc} \allowbreak {}+{}8\,G_{hrc}\bigr]\allowbreak{}+{}\frac{4(w^{2}-1)(51w^{2}+19)}{w^{2}}\,H\allowbreak{}+{}\frac{(w^{2}-1)(37w^{2}-63)}{3w^{2}}\,\pi^{2}\,H\allowbreak{}-{}\frac{4(w^{2}-1)(9w^{2}+29w+1)}{w^{2}}\,G_{ry}\allowbreak{}-{}\frac{16(w^{2}-1)(5w^{2}+2)}{w^{2}}\,G_{rh}\allowbreak{}-{}\frac{16(w^{2}-1)^{2}}{w^{2}}\bigl[10\,G_{rc} \allowbreak {}+{}7\,G_{hyy} \allowbreak {}+{}2\,G_{0cr} \allowbreak {}+{}2\,G_{0cy} \allowbreak {}+{}10\,G_{0ch} \allowbreak {}-{}8\,G_{0cc} \allowbreak {}-{}20\pi^{2}\,\mathrm E_{-2;1}(\mathfrak q^8)\bigr]\allowbreak{}-{}\frac{2(w^{2}-1)(w-1)^{2}}{w^{2}}\,G_{yr}\allowbreak{}+{}\frac{2(w^{2}-1)(19w^{2}-13w+19)}{w^{2}}\,y^{2}\allowbreak{}-{}\frac{16(w^{2}-1)(3w^{2}-1)}{w^{2}}\,G_{hr}\allowbreak{}-{}\frac{32(w^{2}-1)(2w^{2}+1)}{w^{2}}\,G_{hy}\allowbreak{}-{}\frac{4(w^{2}-1)(25w^{2}+29)}{w^{2}}\,H^{2}\allowbreak{}+{}\frac{32(w^{2}-1)(w^{2}+11)}{w^{2}}\,G_{hc}\allowbreak{}+{}\frac{2(w^{2}-1)(20w-39)}{w}\,G_{rry}\allowbreak{}-{}\frac{64(w^{2}-1)(3w^{2}-2)}{w^{2}}\,G_{rrc}\allowbreak{}-{}\frac{2(w^{2}-1)(80w^{2}+19w-32)}{w^{2}}\,G_{ryy}\allowbreak{}+{}\frac{32(w^{2}-1)}{w^{2}}\,G_{rhr}\allowbreak{}+{}\frac{8(w^{2}-1)(7w^{2}-2)}{w^{2}}\,G_{rhy}\allowbreak{}+{}\frac{8(w^{2}-1)(29w^{2}-15)}{w^{2}}\,G_{rhh}\allowbreak{}-{}\frac{64(w^{2}-1)(5w^{2}-4)}{w^{2}}\,G_{rhc}\allowbreak{}+{}\frac{12(w^{2}-1)(4w^{2}+w+4)}{w^{2}}\,G_{yry}\allowbreak{}+{}\frac{2(w^{2}-1)(2w+1)(w+2)}{w^{2}}\,y^{3}\allowbreak{}+{}\frac{4(w^{2}-1)(9w^{2}+1)}{w^{2}}\,G_{hry}\allowbreak{}+{}\frac{4(w^{2}-1)(27w^{2}+23)}{w^{2}}\,G_{hrh}\allowbreak{}+{}\frac{16(w^{2}-1)(w^{2}+4)}{w^{2}}\,G_{hhr}\allowbreak{}+{}\frac{4(w^{2}-1)(13w^{2}-3)}{w^{2}}\,G_{hhy}\allowbreak{}-{}\frac{8(w^{2}-1)(11w^{2}+1)}{3w^{2}}\,H^{3}\allowbreak{}-{}\frac{32(w^{2}-1)(5w^{2}-3)}{w^{2}}\,G_{hhc}\allowbreak{}-{}\frac{16(w^{2}-1)(4w^{2}+9w+9)}{w^{2}}\,\pi^{2}\,\mathrm E_{-2;1}(\mathfrak q^2)\allowbreak{}-{}\frac{8(w^{2}-1)(w^{2}-8w-89)}{w^{2}}\,\pi^{2}\,\mathrm E_{-2;1}(\mathfrak q^4)\allowbreak{}-{}\frac{32q(w^{2}-1)(w^{2}+1)}{kw^{2}}\,\mathcal E_{-1;2}\allowbreak{}+{}\frac{16(w^{2}-1)^{2}}{k^{2}w^{2}}\,\mathcal E_{-2;1}\allowbreak{}-{}\frac{8(kw+2qw^{2}+2q)(kw-2qw^{2}-2q)}{w^{2}}\,\mathcal E_{0;3}}

\newentry{35}{\text{All seven denominators}\qquad\text{Numerator }(k\cdot\ell)^2}
\coef{35}{-1}{\frac{w^{2}-1}{4w}\,y}
\coef{35}{0}{2\allowbreak{}-{}3\,H\allowbreak{}+{}\frac{w^{2}-1}{4w}\bigl[7\,y \allowbreak {}-{}2\,G_{ry} \allowbreak {}-{}y^{2} \allowbreak {}-{}4\,G_{yh}\bigr]}
\coef{35}{1}{(11w^{2}+1)\allowbreak{}-{}\frac{1}{6w^{2}}\bigl(6k^{2}w^{2}+24q^{2}w^{4}+48q^{2}w^{2}+24q^{2}+11w^{4}-7w^{2}\bigr)\,\pi^{2}\allowbreak{}-{}4\,\Lambda\allowbreak{}-{}8\,G_{hr}\allowbreak{}-{}6\,G_{hy}\allowbreak{}+{}\frac{w^{2}-1}{48w}\bigl[1056\,y \allowbreak {}+{}3\pi^{2}\,y \allowbreak {}-{}96\,G_{yr} \allowbreak {}+{}144\log2\,y^{2} \allowbreak {}-{}816\,G_{yh} \allowbreak {}+{}768\,G_{yc} \allowbreak {}+{}48\,G_{rry} \allowbreak {}+{}48\,G_{ryy} \allowbreak {}+{}96\,G_{ryh} \allowbreak {}-{}96\,G_{yry} \allowbreak {}-{}240\,G_{yrh} \allowbreak {}+{}48\,G_{yyr} \allowbreak {}-{}16\,y^{3} \allowbreak {}-{}48\,G_{yhh} \allowbreak {}-{}48\pi^{2}\,\mathcal E_{-2;1}\bigr]\allowbreak{}-{}2(6w^{2}+1)\,H\allowbreak{}-{}\frac{12(w^{2}-1)(w^{2}+1)}{w^{2}}\,\log(1+w^2)\allowbreak{}-{}\frac{3(w^{2}+4w-1)}{2w}\,G_{ry}\allowbreak{}-{}2(5w^{2}+11)\,G_{rh}\allowbreak{}-{}\frac{(w^{2}-1)(12w^{2}+7w+12)}{4w^{2}}\,y^{2}\allowbreak{}-{}\frac{9w^{4}+20w^{2}-1}{2w^{2}}\,H^{2}\allowbreak{}+{}\frac{8(w^{4}+1)}{w^{2}}\,G_{0c}}
\coef{35}{2}{-\frac{2\bigl(10w^{3}-15w^{2}-42w+15\bigr)}{w}\allowbreak{}-{}4(w^{2}+1)\,\zeta(3)\allowbreak{}-{}\frac{1}{6kw^{2}}\bigl(70k^{3}w^{2}-64k^{2}qw^{4}-128k^{2}qw^{2}-64k^{2}q-312kq^{2}w^{4}-624kq^{2}w^{2}-312kq^{2}-22kw^{4}-17kw^{2}+16qw^{4}-16q\bigr)\,\pi^{2}\allowbreak{}-{}\frac{2}{w^{2}}\bigl(2k^{2}w^{2}+8q^{2}w^{4}+16q^{2}w^{2}+8q^{2}+5w^{4}-w^{2}\bigr)\,\pi^{2}\log2\allowbreak{}+{}\frac{1}{3w^{2}}\bigl(4k^{2}w^{2}+16q^{2}w^{4}+32q^{2}w^{2}+16q^{2}+15w^{4}-3w^{2}\bigr)\bigl[\pi^{2}\,\ell_{\mathfrak q} \allowbreak {}-{}\pi^{2}\,\Lambda\bigr]\allowbreak{}-{}4(5w^{2}-1)\,\Lambda\allowbreak{}-{}\frac{(w^{2}-1)(11w^{2}+74w+11)}{w^{2}}\,y\allowbreak{}-{}\frac{w^{2}-1}{48w}\bigl[996\zeta(3)\,y \allowbreak {}-{}241\pi^{2}\,y \allowbreak {}+{}144\pi^{2}\log2\,y \allowbreak {}+{}6\pi^{2}\,G_{ry} \allowbreak {}-{}288\,G_{yr} \allowbreak {}+{}72\pi^{2}\,G_{yr} \allowbreak {}-{}1008\log2\,y^{2} \allowbreak {}+{}864\log^{2}2\,y^{2} \allowbreak {}-{}13\pi^{2}\,y^{2} \allowbreak {}+{}7392\,G_{yh} \allowbreak {}+{}124\pi^{2}\,G_{yh} \allowbreak {}-{}6912\,G_{yc} \allowbreak {}+{}576\log2\,G_{ryy} \allowbreak {}-{}864\,G_{ryh} \allowbreak {}+{}768\,G_{ryc} \allowbreak {}-{}384\,G_{yrr} \allowbreak {}-{}1152\log2\,G_{yry} \allowbreak {}-{}1344\,G_{yrh} \allowbreak {}-{}336\,G_{yyr} \allowbreak {}+{}576\log2\,G_{yyr} \allowbreak {}-{}1728\,G_{yhr} \allowbreak {}-{}1536\,G_{yhy} \allowbreak {}-{}8640\,G_{yhh} \allowbreak {}+{}6144\,G_{yhc} \allowbreak {}+{}1536\,G_{ycr} \allowbreak {}+{}1536\,G_{ycy} \allowbreak {}+{}7680\,G_{ych} \allowbreak {}-{}6144\,G_{ycc} \allowbreak {}+{}96\,G_{rrry} \allowbreak {}+{}96\,G_{rryy} \allowbreak {}+{}192\,G_{rryh} \allowbreak {}-{}192\,G_{ryry} \allowbreak {}-{}480\,G_{ryrh} \allowbreak {}+{}96\,G_{ryyr} \allowbreak {}-{}192\,G_{ryyy} \allowbreak {}-{}96\,G_{ryhh} \allowbreak {}+{}288\,G_{yrry} \allowbreak {}-{}672\,G_{yrrh} \allowbreak {}-{}192\,G_{yryr} \allowbreak {}+{}384\,G_{yryy} \allowbreak {}-{}96\,G_{yrhy} \allowbreak {}-{}480\,G_{yrhh} \allowbreak {}+{}96\,G_{yyrr} \allowbreak {}-{}192\,G_{yyry} \allowbreak {}-{}8\,y^{4} \allowbreak {}-{}384\,G_{yyyh} \allowbreak {}-{}1152\,G_{yhrh} \allowbreak {}-{}192\,G_{yhhh} \allowbreak {}-{}96\,G_{yh0y} \allowbreak {}-{}4992\pi^{2}\,\mathrm E_{-1,-2;1;2}^{-1,1}(\mathfrak q^2) \allowbreak {}-{}29184\pi^{2}\,\mathrm E_{-1,-2;1;2}^{1,-1}(\mathfrak q) \allowbreak {}+{}55296\pi^{2}\,\mathrm E_{-1,-2;1;2}^{1,-1}(\mathfrak q^2) \allowbreak {}-{}29184\pi^{2}\,\mathrm E_{-1,-2;1;2}(\mathfrak q) \allowbreak {}+{}44544\pi^{2}\,\mathrm E_{-1,-2;1;2}(\mathfrak q^2) \allowbreak {}-{}15360\pi^{2}\,\mathrm E_{-1,-2;1;2}(\mathfrak q^4) \allowbreak {}-{}79872\pi^{2}\,\operatorname{Re}\mathrm E_{-1,-2;1;2}^{1,i}(\mathfrak q) \allowbreak {}+{}4608\pi^{2}\,\operatorname{Re}\mathrm E_{-1,-2;1;2}^{i,1}(\mathfrak q) \allowbreak {}-{}48\pi^{2}\,\mathcal E_{-1;2} \allowbreak {}+{}192\pi^{2}\log2\,\mathcal E_{-2;1} \allowbreak {}+{}768\pi^{2}\,\mathcal E_{-3,0;1;2} \allowbreak {}+{}384\,\mathcal E_{-3,0;3;2} \allowbreak {}+{}72\pi^{2}\,\mathcal E_{1;2} \allowbreak {}-{}288\pi^{2}\,\ell_{\mathfrak q}\,\mathcal E_{0;1}\bigr]\allowbreak{}+{}\frac{4(21w^{4}-21w^{2}-19)}{w^{2}}\,H\allowbreak{}+{}\frac{74w^{4}-157w^{2}+126}{12w^{2}}\,\pi^{2}\,H\allowbreak{}+{}\frac{8(w^{2}-1)(w^{2}+1)}{w^{2}}\bigl[12\,\log(1+w^2) \allowbreak {}+{}3\,G_{cr} \allowbreak {}+{}3\,G_{cy} \allowbreak {}+{}15\,G_{ch} \allowbreak {}-{}6\,\log^{2}(1+w^2) \allowbreak {}+{}6\,G_{yyh} \allowbreak {}-{}6\,G_{yyc} \allowbreak {}-{}2\,G_{hrc}\bigr]\allowbreak{}+{}8\,\Lambda^{2}\allowbreak{}+{}72\log2\,G_{ry}\allowbreak{}+{}72\log2\,G_{hy}\allowbreak{}+{}32\,G_{hrr}\allowbreak{}+{}12\,G_{hyr}\allowbreak{}-{}\frac{4\bigl(6w^{3}+15w^{2}+w-15\bigr)}{w}\,G_{ry}\allowbreak{}-{}4(19w^{2}+13)\,G_{rh}\allowbreak{}-{}\frac{32(2w^{2}-1)(w^{2}-2)}{w^{2}}\,G_{rc}\allowbreak{}+{}\frac{(w^{2}-1)(6w^{2}-11w+6)}{3w^{2}}\bigl[6\,y^{2} \allowbreak {}+{}y^{3}\bigr]\allowbreak{}-{}\frac{8(3w^{4}-4w^{2}+3)}{w^{2}}\,G_{hr}\allowbreak{}-{}\frac{4(9w^{4}+w^{2}-3)}{w^{2}}\,G_{hy}\allowbreak{}-{}\frac{63w^{4}+28w^{2}-47}{w^{2}}\,H^{2}\allowbreak{}+{}\frac{32(w^{4}+5w^{2}-5)}{w^{2}}\,G_{hc}\allowbreak{}+{}\frac{(w^{2}-1)(20w-1)}{w}\,G_{rry}\allowbreak{}+{}12(7w^{2}+1)\,G_{rrh}\allowbreak{}-{}\frac{32(3w^{4}-2w^{2}+2)}{w^{2}}\,G_{rrc}\allowbreak{}+{}\frac{4(w^{2}+3w-1)}{w}\,G_{ryr}\allowbreak{}-{}\frac{80w^{4}-3w^{3}-8w^{2}+3w+32}{w^{2}}\,G_{ryy}\allowbreak{}+{}\frac{16(2w+1)(2w-1)}{w^{2}}\,G_{rhr}\allowbreak{}+{}\frac{4(7w^{4}+w^{2}+2)}{w^{2}}\,G_{rhy}\allowbreak{}+{}\frac{4(29w^{4}+16w^{2}+15)}{w^{2}}\,G_{rhh}\allowbreak{}-{}\frac{32(5w^{4}-2w^{2}+4)}{w^{2}}\,G_{rhc}\allowbreak{}+{}\frac{2(w^{2}-1)(12w^{2}+w+12)}{w^{2}}\,G_{yry}\allowbreak{}+{}\frac{2(9w^{4}-12w^{2}-1)}{w^{2}}\,G_{hry}\allowbreak{}+{}\frac{2(27w^{2}-23)(w^{2}+1)}{w^{2}}\,G_{hrh}\allowbreak{}-{}\frac{8(7w^{4}-w^{2}+7)}{w^{2}}\,G_{hyy}\allowbreak{}+{}\frac{8(w^{4}+9w^{2}-4)}{w^{2}}\,G_{hhr}\allowbreak{}+{}\frac{2(13w^{4}+3)}{w^{2}}\,G_{hhy}\allowbreak{}-{}\frac{4(11w^{4}+12w^{2}-1)}{3w^{2}}\,H^{3}\allowbreak{}-{}\frac{16(5w^{4}+3)}{w^{2}}\,G_{hhc}\allowbreak{}-{}\frac{16(w^{4}+1)}{w^{2}}\bigl[G_{0cr} \allowbreak {}+{}G_{0cy} \allowbreak {}+{}5\,G_{0ch} \allowbreak {}-{}4\,G_{0cc}\bigr]\allowbreak{}-{}\frac{8(4w^{4}+w^{2}-9)}{w^{2}}\,\pi^{2}\,\mathrm E_{-2;1}(\mathfrak q^2)\allowbreak{}-{}\frac{4(w^{4}-18w^{2}+89)}{w^{2}}\,\pi^{2}\,\mathrm E_{-2;1}(\mathfrak q^4)\allowbreak{}+{}\frac{32(5w^{4}-2w^{2}+5)}{w^{2}}\,\pi^{2}\,\mathrm E_{-2;1}(\mathfrak q^8)\allowbreak{}-{}\frac{32q(w^{2}-1)(w^{2}+1)}{kw^{2}}\,\mathcal E_{-1;2}\allowbreak{}+{}\frac{16(w^{2}-1)^{2}}{k^{2}w^{2}}\,\mathcal E_{-2;1}\allowbreak{}+{}\frac{8\bigl(k^{2}w^{2}+4q^{2}w^{4}+8q^{2}w^{2}+4q^{2}\bigr)}{w^{2}}\,\mathcal E_{0;3}}